\documentclass[12pt,english]{article}
\usepackage[T1]{fontenc}
\usepackage[utf8]{inputenc}
\usepackage{microtype}
\usepackage{color}
\usepackage{babel}
\usepackage{enumitem}
\usepackage{bm}
\usepackage{amsmath}
\usepackage{amsthm}
\usepackage{amssymb}
\usepackage{graphicx}
\usepackage{geometry}
\usepackage{setspace}
\usepackage[authoryear]{natbib}
\usepackage[pdfusetitle,
 bookmarks=true,bookmarksnumbered=false,bookmarksopen=false,
 breaklinks=false,pdfborder={0 0 1},colorlinks=true]
 {hyperref}
\hypersetup{
 linkcolor=[RGB]{139,10,0},citecolor=[RGB]{0,20,120},urlcolor=[RGB]{0,0,139}}
\DeclareRobustCommand{\extref}[1]{{\hypersetup{linkcolor=black}\ref{#1}}%
  \ifhmode\setbox0\hbox{\ref*{#1}\xdef\creSF{\the\spacefactor}}\spacefactor\creSF\relax\fi}
\DeclareRobustCommand{\exteqref}[1]{\textup{({\hypersetup{linkcolor=black}\ref{#1}})}}
\makeatletter

\usepackage{babel}
\usepackage{bm}
\usepackage{pdflscape}
\usepackage[bottom]{footmisc}

\setlist[enumerate]{label=(\roman*), font=\upshape, itemsep=0pt}
\usepackage{etoolbox}
\patchcmd{\abstract}{\small}{\normalsize}{}{\typeout{CRE: abstract font patch failed}}
\newcommand{\creEnumerateAlpha}{\setlist[enumerate,1]{label=(\alph*), font=\upshape, itemsep=0pt}}
\AtBeginEnvironment{lem}{\creEnumerateAlpha}
\AtBeginEnvironment{thm}{\creEnumerateAlpha}
\AtBeginEnvironment{prop}{\creEnumerateAlpha}
\AtBeginEnvironment{rem}{\creEnumerateAlpha}
\AtBeginEnvironment{cor}{\creEnumerateAlpha}
\AtBeginEnvironment{assumption}{\setlist[enumerate,1]{label=(\roman*), font=\upshape, itemsep=0pt}}

\usepackage{siunitx}
\usepackage{dcolumn}
\newcolumntype{d}[1]{D{.}{.}{#1}}
\usepackage{booktabs}
\usepackage{threeparttable}
\usepackage{needspace}
\usepackage{array,longtable}
\usepackage{tikz}
\usetikzlibrary{arrows.meta,fit,positioning,calc}
\usepackage{caption}
\renewcommand{\topfraction}{.9}
\renewcommand{\bottomfraction}{.6}
\renewcommand{\textfraction}{.08}
\renewcommand{\floatpagefraction}{.75}

\DeclareMathOperator{\diag}{diag}
\DeclareMathOperator{\tr}{tr}
\DeclareMathOperator{\Var}{Var}
\DeclareMathOperator{\Cov}{Cov}
\DeclareMathOperator{\KL}{KL}
\newcommand{\pto}{\overset{p}{\longrightarrow}}
\newcommand{\dto}{\overset{d}{\longrightarrow}}
\newcommand{\Op}{O_p}
\newcommand{\op}{o_p}
\newcommand{\Nn}{\mathcal N_n}
\newcommand{\Xn}{\mathcal X_n}
\newcommand{\En}{\mathcal E_n}
\newcommand{\R}{\mathbb R}

\let\bar\overline

\def\thm@space@setup{%
  \thm@preskip=12pt plus 4pt minus 3pt
  \thm@postskip=1.05\thm@preskip
}

\def\th@remark{%
  \thm@headfont{\bfseries}
  \normalfont
  \thm@preskip=12pt plus 4pt minus 3pt
  \thm@postskip\thm@preskip
}

\renewenvironment{proof}[1][\proofname]{\par
    \pushQED{\qed}%
    \normalfont \topsep12\p@\@plus4\p@\@minus3\p@\relax
    \trivlist
    \item\relax
          {\bfseries
      #1\@addpunct{.}}\hspace\labelsep\ignorespaces
  }{%
    \popQED\endtrivlist\@endpefalse
    \addvspace{13pt plus 4pt minus 3pt}
  }

\usepackage{titlesec}
\titlelabel{\thetitle.\quad}
\titleformat{\section}{\normalfont\Large\bfseries}{\thesection.}{0.75em}{}
\titleformat{\subsection}{\normalfont\large\bfseries}{\thesubsection.}{0.75em}{}

\allowdisplaybreaks
\theoremstyle{plain}
\newtheorem{assumption}{\protect\assumptionname}\theoremstyle{remark}
\theoremstyle{plain}
\newtheorem{thm}{\protect\theoremname}\newtheorem{lem}{\protect\lemmaname}\newtheorem{prop}[lem]{\protect\propositionname}\newtheorem{cor}{\protect\corollaryname}\providecommand{\assumptionname}{Assumption}
\providecommand{\lemmaname}{Lemma}
\providecommand{\propositionname}{Proposition}
\providecommand{\remarkname}{Remark}
\providecommand{\theoremname}{Theorem}
\providecommand{\corollaryname}{Corollary}

\apptocmd{\appendix}{%
  \titleformat{\subsection}{\normalfont\large\bfseries}{\thesubsection}{1em}{}%
  \counterwithin{equation}{section}%
  \counterwithin{thm}{section}%
  \counterwithin{lem}{section}%
  \counterwithin{cor}{section}%
  \counterwithin{rem}{section}%
  \counterwithin{assumption}{section}%
  \counterwithin{table}{section}%
  \counterwithin{figure}{section}%
}{}{}

\makeatother

\providecommand{\assumptionname}{Assumption}
\providecommand{\corollaryname}{Corollary}
\providecommand{\lemmaname}{Lemma}
\providecommand{\remarkname}{Remark}
\providecommand{\theoremname}{Theorem}

\AtBeginEnvironment{thebibliography}{\setstretch{1}}
\makeatletter\apptocmd{\thebibliography}{\clubpenalty\z@ \@clubpenalty\z@ \widowpenalty\z@ \@itempenalty\z@}{}{}\makeatother
\newcommand{\dyE}{e}
\newcommand{\dyF}{e'}
\newcommand{\dyG}{e''}
\newcommand{\dyH}{e'''}

\makeatletter
\@for\cre@c:=title,author,date,and,thanks,maketitle,@maketitle\do{%
  \expandafter\let\csname cre@\cre@c\expandafter\endcsname\csname\cre@c\endcsname}
\newcommand{\onlineappendix}{%
  \clearpage
  \setcounter{section}{0}\setcounter{subsection}{0}\setcounter{footnote}{0}%
  \@for\cre@c:=equation,thm,lem,cor,rem,assumption,table,figure\do{%
    \expandafter\counterwithout\expandafter{\cre@c}{section}%
    \setcounter{\cre@c}{0}%
    \expandafter\gdef\csname the\cre@c\expandafter\endcsname\expandafter{%
      \expandafter O\expandafter A\expandafter.\expandafter\@arabic\csname c@\cre@c\endcsname}%
    \expandafter\gdef\csname theH\cre@c\expandafter\endcsname\expandafter{%
      \expandafter O\expandafter A\expandafter.\expandafter\@arabic\csname c@\cre@c\endcsname}}%
  \gdef\thesection{OA.\arabic{section}}%
  \gdef\theHsection{OA.\arabic{section}}%
  \gdef\theHsubsection{OA.\arabic{section}.\arabic{subsection}}%
  \renewcommand{\topfraction}{.7}\renewcommand{\bottomfraction}{.3}%
  \renewcommand{\textfraction}{.2}\renewcommand{\floatpagefraction}{.5}%
  \let\@afterindentfalse\@afterindenttrue\@afterindenttrue
  \hypersetup{linkcolor=[RGB]{139,0,0},citecolor=[RGB]{0,0,139}}%
  \@for\cre@c:=title,author,date,and,thanks,maketitle,@maketitle\do{%
    \expandafter\let\csname\cre@c\expandafter\endcsname\csname cre@\cre@c\endcsname}%
}
\makeatother
\begin{document}
\title{Laplace Approximation for Sparse Network Formation with Correlated
Random Effects}
\author{Wayne Yuan Gao \and Ming Li \and Yapeng Zheng\thanks{Gao: Department of Economics, University of Pennsylvania, \href{mailto:waynegao@upenn.edu}{waynegao@upenn.edu}. Li: Department of Economics and Risk Management Institute, National University of Singapore, \href{mailto:mli@nus.edu.sg}{mli@nus.edu.sg}. Zheng: Department of Economics, The Chinese University of Hong Kong, \href{mailto:yapengzheng@link.cuhk.edu.hk}{yapengzheng@link.cuhk.edu.hk}. We used GPT (6.2 Astra), Claude (Fable 5.2), and Refine.ink for research assistance; all remaining errors are ours.}}
\date{December 17, 2026}
\maketitle
\begin{abstract}
\noindent This paper proposes a Laplace maximum integrated likelihood estimator
(LMILE) for a network formation model with correlated random effects, in which homophily effects as well as the conditional mean and scale of node heterogeneity are jointly identified. We establish consistency, asymptotic normality, and efficiency of the exact maximum integrated likelihood estimator (MILE) under network density of order $n^{-\alpha}$ with
$0\leq\alpha<1$, obtaining distinct rates for dyadic and node-level parameters. We then show that the LMILE is asymptotically equivalent to the MILE for homophily when $\alpha<4/5$ and jointly when ${\alpha<3/4}$, with both conditions being sharp. 
We also provide consistent standard error estimators for inference.  In simulations, our constructed confidence intervals have close-to-nominal coverage, %
and the LMILE estimates homophily at least as accurately as fixed-effects estimators. An empirical application to defense cooperation agreements finds a substantial positive association between economic size and
connectivity.

\bigskip{}

\noindent\textit{Keywords}: network formation, latent heterogeneity,
sparse networks, correlated random effects, Laplace approximation, maximum likelihood

\smallskip{}

\noindent\textit{JEL codes}: C13, C25, C31, D85, F53

\end{abstract}

\section{Introduction}

\label{sec:introduction}

In network formation, agents may differ both in whom they connect with
and in how many links they form. Similarities between linked agents may
reflect homophily, while differences in degree may arise from observed
or latent node characteristics. Fixed-effects approaches typically focus
on estimating homophily without specifying a distribution for node
heterogeneity. In such models, however, node-level covariates are often absorbed into the node fixed effects, and consequently their coefficients
cannot be separately identified. Yet understanding node-level heterogeneity
is economically important in its own right. It allows researchers to
assess which observed characteristics are associated with greater
connectivity, how much heterogeneity remains latent, and how to predict
links for new nodes.

Defense cooperation agreements between governments, our application, are a case in point. The economic theory of alliances emphasizes economic size \citep{OlsonZeckhauser1966}, so a natural question is whether political entities with larger economies have more partners. The difference in log GDP between two entities cannot answer it, because a pair of large economies and a pair of small ones can have the same difference. Node fixed effects identify the coefficient of the difference and absorb the level. One would also like to know how much of the heterogeneity in the number of partners the observed characteristics leave unexplained.

This paper develops a Laplace maximum integrated likelihood estimator
(LMILE) for an undirected network formation model with correlated random
effects (CRE). Following \citet{Mundlak1978} and \citet{Chamberlain1980},
we parameterize the conditional mean and scale of node heterogeneity
using observed characteristics, with normally distributed residual
effects. Each of the $n$ latent node effects is shared by all dyads
incident to its node, so the likelihood requires an $n$-dimensional
integral over the node effects that, unlike in panel data, does not
factor into node-specific integrals. The growing dimension of this
integral, the dependence across dyads that share a node, and the vanishing
information per dyad in a sparse network make the exact maximum
integrated likelihood estimator (MILE) both computationally infeasible
and theoretically challenging. For a directed CRE probit,
\citet{Graham2020} lists the rate of convergence of the maximum integrated likelihood estimator as an open question. The LMILE maximizes a first-order Laplace approximation to the integrated likelihood.

This paper makes three contributions. First, for network density of order
$\rho_n=n^{-\alpha}$ with $0\leq\alpha<1$, we establish joint
identification of all parameters and the consistency, asymptotic
normality, and efficiency of the exact MILE, with optimal rates $n\sqrt{\rho_n}$ for homophily and $\sqrt{n}$ for the
node-level mean and scale parameters, whose estimates attain the precision
available if the node effects were observed. Second, the feasible LMILE is
consistent on the same range and first-order equivalent to the MILE, and
hence efficient, jointly when $\alpha<3/4$ and for homophily when $\alpha<4/5$. The observed
information gives a consistent variance estimator that requires no
knowledge of~$\alpha$. To prove the equivalence, we bound the derivatives
of the Laplace approximation error. An explicit design in which the LMILE
has a nonzero limiting bias jointly at $\alpha=3/4$ and for homophily at
${\alpha=4/5}$, while the MILE stays centered, shows that both ranges are
sharp. Third, the LMILE estimates the coefficients of node covariates and the
scale of latent heterogeneity, while joint maximum likelihood and tetrad logit
\citep{Graham2017} estimate neither, because they leave the node effects
unrestricted. To our knowledge, no earlier limit theory covers both parameters
in sparse networks. The LMILE also uses every node. Joint maximum likelihood drops
nodes without links and no informative tetrad contains them, while pooled
logit uses their dyads but estimates no node effects. The integrated
likelihood uses their non-links, and the fitted model gives a posterior
for their effects and predictions for them.

In simulations, nominal 95\% confidence intervals have coverage
between .934 and~.972 for every parameter in the Gaussian designs with
$\alpha<3/4$. The root-mean-squared error of the LMILE for homophily is at
or below that of bias-corrected joint maximum likelihood and tetrad logit
in every design. For the node-covariate coefficient and both scale
parameters, the LMILE has lower root-mean-squared error than a two-step
procedure based on the fixed effects of joint maximum likelihood in every
design with $\alpha>0$. On the nodes that joint maximum likelihood retains, the fixed
effects have a 14 to 73 percent larger average squared error than the
node-effect estimates of the LMILE.

In the application, political entities with larger economies have more partners. The estimated average marginal effect of log GDP corresponds to 4.3 additional partners per standard deviation, nearly half the mean degree, and log GDP is the only node characteristic with a significant coefficient. Pooled logit, which omits the latent node effects, gives an association about a quarter larger. Observed characteristics account for about one third of the model-implied variance of the node effects, so most of the heterogeneity across entities remains latent. The estimates use all 157 political entities, including the 18 without a partner.

\subsection*{Related Literature}

This paper contributes to the econometric literature on dyadic network
formation, building on \citet{Graham2017}, who develops joint maximum likelihood and
tetrad-logit estimators that allow unrestricted node fixed effects in
undirected networks. A substantial line of subsequent work follows this
fixed-effects approach, including \citet{Jochmans2018} and
\citet{Dzemski2019} for directed networks, and \citet{gao2023logical}
under nontransferable utilities. These methods estimate unrestricted node
effects, each from the dyads of its node alone, or difference the effects
out. We instead model the distribution of the node effects given the
covariates. This adds the coefficients of node covariates and the scale of
the latent effects, and the posterior of each node's effect combines its
dyads with this fitted distribution. Homophily is identified from the same
variation across pairs and, when $\alpha<4/5$, needs no bias correction.

A complementary literature in statistics models node heterogeneity through random
effects. The $p_2$ model of \citet{vanDuijnEtAl2004} incorporates node and
dyad covariates, correlated sender and receiver effects, and reciprocity
in directed networks, and \citet{ZijlstraEtAl2009} develop MCMC estimation.
\citet{BellioSoriani2021} maximize a Laplace approximation of the $p_2$
likelihood. They state that the estimator has the same limiting
distribution as exact maximum likelihood, citing general approximation
results \citep{ShunMcCullagh1995,ogden2017asymptotic}, without deriving
that distribution. In econometrics, \citet{Graham2020}
proposes a triad composite likelihood for a directed CRE probit. Both
models have constant variances. Neither nests our undirected logit, whose
node-effect scale depends on the covariates. We derive the limiting
distributions of the exact and the Laplace-based maximum likelihood
estimators and show that their equivalence requires that the network is not
too sparse.

Our use of Laplace approximation builds on classical work on  Laplace likelihood and posterior
approximations \citep{TierneyKadane1986,BreslowClayton1993}. However, the accuracy of the Laplace approximation is delicate when the dimension of integration increases: 
\citet{ShunMcCullagh1995} demonstrate that high-dimensional Laplace
errors can accumulate, while \citet{ogden2017asymptotic,Ogden2021} studies
approximation errors and their implications for inference. The closest work is by \citet{jiang2025asymptotic}, who establishes
asymptotic normality of exact maximum likelihood in generalized linear mixed models with independent row and column random effects. In this setting,  given the column effects, the posterior factors across row effects,
enabling one-dimensional  Laplace expansions. In contrast, our undirected
network contains a single population of nodes, which renders the factorization in \citet{jiang2025asymptotic} unavailable. We handle this more complicated  dependence structure.

Composite likelihood offers an alternative route to estimation and inference. \citet{graham2024sparse} studies bipartite networks with
independent row and column latent variables and bounded expected degree,
targeting a marginal logistic approximation under possible
misspecification.
\citet{BellioGhoshOwenVarin2025} recover regression coefficients and
variance components in probit models with independent
Gaussian row and column effects and constant variances. Both papers, like \citet{jiang2025asymptotic}, separate row and column effects, and thus their results do not directly cover the additional dependence structure  in our undirected setting.

\medskip{}

The rest of the paper is organized as follows. Section \ref{sec:model}
introduces the network formation model with correlated random effects and our proposed estimator. Section \ref{sec:asymptotic-theory} develops
the asymptotic theory. Section \ref{sec:monte-carlo} reports the
Monte Carlo evidence, and Section \ref{sec:empirical-applications}
presents the empirical application. Section \ref{sec:conclusion} concludes. Proofs of the main results are in the appendices. The Online Appendix contains the remaining proofs and additional simulation results.

\section{Model and Estimation}

\label{sec:model}

\subsection{Model Setup}

\label{subsec:setup}

We consider an undirected network on $n$ nodes indexed by $i=1,\dots,n$, where each node has a vector of observed covariates $X_i\in\mathbb{R}^{d_X}$. A \emph{dyad} is an unordered pair of nodes, written $ij$ with $i<j$. Let $N=\binom{n}{2}$ denote the number of possible links, and let $Y_{ij}$ denote the observed binary variable indicating the presence of a link between $i$ and $j$.  We assume that each link $Y_{ij}$ is formed according to the following model
\begin{align}
 Y_{ij} &=1\big\{ Y^{*}_{ij}\geq0\big\},\text{ where}\nonumber\\*
 Y^{*}_{ij} &=W_{ij}'\gamma_{0}+(X_{i}+X_{j})'\delta_{0}+\mu_{0,n}+\sigma_{0}(X_{i})A_{i}+\sigma_{0}(X_{j})A_{j}-U_{ij},\nonumber\\*
\mu_{0,n}&=-\alpha\log n+\mu_{0} \text{ with }\alpha\in[0,1),\text{ and }
\sigma_{0}(x)=\exp(\tau_{0}/2+x'\zeta_{0}).
\label{eq:model}
\end{align}
The latent index $Y^{*}_{ij}$ has five parts, corresponding to different ingredients in  network formation. The first is the homophily effect
$W_{ij}'\gamma_{0}$, where $W_{ij}\in\mathbb{R}^{d_W}$ is a dyadic
regressor measuring (dis)similarity or distance between $i$ and $j$, either generated from the node covariates $X_i$ (often in the form of component-wise distance $|X_i-X_j|$) or observed directly, such as geographic distance. The second is the level effect $(X_{i}+X_{j})'\delta_{0}$, which captures how link probability varies systematically with the levels of observed node characteristics. The third is a drifting intercept term $\mu_{0,n}$,
which controls the sparsity of the network.\footnote{We say that a network is sparse if its density, defined as $N^{-1}\sum_{1\leq i<j\leq n}Y_{ij}$,
converges to zero as $n\to\infty$. Under the regularity conditions
in Section \ref{sec:asymptotic-theory}, the induced network density is stochastically of the order
$\rho_{n}=n^{-\alpha}$, and hence the network is sparse
for every fixed $\alpha>0$ and dense when $\alpha=0$. We maintain
$\alpha<1$ so that expected degree, of order $n\rho_{n}$, diverges.
A bipartite analogue of the boundary case $\alpha=1$ is studied by
\citet{graham2024sparse}.} We choose to index the population by $n$ so that the limit keeps the sparsity of the
network in hand, in the manner of weak-instrument asymptotics
\citep{StaigerStock1997} and of the sparse network asymptotics of
\citet{graham2024sparse}. The fourth is the correlated random effect $\sigma_{0}(X_{i})A_{i}+\sigma_{0}(X_{j})A_{j}$
with a log-linear scale specification in $X_i$, and the fifth is the idiosyncratic dyadic error $U_{ij}$.

We consider a fully parametric model where, conditional on $\{X_{i}\}^{n}_{i=1}$ and $\{W_{ij}\}_{i<j}$,
the random effects $\{A_{i}\}^{n}_{i=1}$ are i.i.d.~$N(0,1)$,
the idiosyncratic errors $\{U_{ij}\}_{i<j}$ are i.i.d.~$\text{Logistic}(0,1)$, with $\{A_{i}\}^{n}_{i=1}$ and $\{U_{ij}\}_{i<j}$ independent of each other. Together, these assumptions specify a conditional distribution for
node-level heterogeneity $\nu_{0,i}=\mu_{0,n}/2+X_i'\delta_0+\sigma_0(X_i)A_i$, whose mean and variance depend on
$X_i$, yielding a correlated random effects (CRE) model.

The restriction on the conditional law of $\nu_{0,i}$ separates
this model from a fixed-effects (FE) specification, which leaves that law
unrestricted and so absorbs the level effect ${(X_i+X_j)'\delta_0}$ into the
node effects \citep{Graham2017}. Here $\delta_0$ and $\sigma_0(\cdot)$ are
identified jointly with $\gamma_0$. Beyond the linear mean and log-linear scale, the restriction is that the design
affects the law of the node effects only through $X_i$, with normal
standardized innovations $A_i$. Section~\ref{sec:sim-misspec} examines the
estimator when the innovations are skewed.

\subsection{Estimation via Laplace Approximation}

\label{sec:estimators}

To formulate the integrated likelihood and its Laplace approximation,
we first collect the parameters into three blocks: dyadic homophily,
node-level location, and node-level scale. Let $z_i=(1/2,X_i')'$,
$\lambda_{0,n}=(\mu_{0,n},\delta_0')'$, and
$\varsigma_0=(\tau_0,\zeta_0')'$. Then $z_i'\lambda_{0,n}$ and
$z_i'\varsigma_0$ are the conditional mean and log standard deviation
of $\nu_{0,i}$, respectively. Thus $\tau_0$ is the log variance at
$X_i=0$, while $\zeta_0$ governs how the log standard deviation varies with $X_i$. Write
$\sigma_{0,i}=\sigma_0(X_i)$ and $\lambda_0=(\mu_0,\delta_0')'$.
Our parameter of interest is
$\theta_{0,n}=(\gamma_0',\lambda_{0,n}',\varsigma_0')'$, and a generic value is written $\theta=(\gamma',\lambda_n',\varsigma')'$ with $\lambda_n=(\mu_n,\delta')'$ and $\varsigma=(\tau,\zeta')'$. Throughout the paper,
 the subscript $0$ denotes quantities evaluated
at the true value. 

Let $\Theta=\Theta_{\gamma}\times\Theta_{\lambda}\times\Theta_{\varsigma}$ be a fixed compact convex set
with  $\Theta_{\gamma}\subset\mathbb{R}^{d_W}$,
$\Theta_{\lambda}\subset\mathbb{R}^{d_X+1}$, and $\Theta_{\varsigma}\subset\mathbb{R}^{d_X+1}$,
and define the drifting parameter space by
\[
\Theta_{n}=\big\{(\gamma',\mu-\alpha\log n,\delta',\varsigma')':(\gamma',\mu,\delta',\varsigma')'\in\Theta\big\}.
\]
The shift $-\alpha\log n$ makes $\Theta_{n}$ follow the diverging intercept $\mu_{0,n}$. It serves the asymptotic analysis only, and the estimators defined below are computed without knowledge of $\alpha$.\footnote{\label{fn:search}The criteria $\ell_{n}$ and $\ell^{*}_{n}$ defined below are functions of the intercept $\mu_{n}$ itself, so evaluating them does not require $\alpha$. The proofs use the maximization only through the comparison with $\theta_{0,n}$ and the first-order condition, so the results of Section~\ref{sec:asymptotic-theory} hold for a maximizer over any search set, possibly data-dependent, that with probability approaching one lies in $\Theta_{n}$ and contains a ball of fixed radius around $\theta_{0,n}$, such as a suitable fixed set shifted in the intercept by the log of the observed density.}

Let $\bm{A}=(A_{1},\dots,A_{n})'$ and $\bm{X}=(X_{1},\dots,X_{n})'$, and let conditioning on $\bm{X}$ include the dyadic regressors $\{W_{ij}\}_{i<j}$.
Under model (\ref{eq:model}), define the conditional link probability
at a generic parameter value by 
\[
\begin{aligned}p_{ij}(\bm{A};\theta) & =P_{\theta}(Y_{ij}=1|\bm{A},\bm{X})=\frac{\exp(\eta_{ij}(\bm{A};\theta))}{1+\exp(\eta_{ij}(\bm{A};\theta))},\text{ where }\\
\eta_{ij}(\bm{A};\theta) & =W_{ij}'\gamma+\mu_{n}+(X_{i}+X_{j})'\delta+\sigma_{i}A_{i}+\sigma_{j}A_{j}\text{ and }\sigma_{i}=\mathrm{e}^{z_{i}'\varsigma}.
\end{aligned}
\]
The conditional likelihood function of the observed network is 
\[
L_{n}(\bm{A};\theta)=\prod_{1\leq i<j\leq n}p_{ij}(\bm{A};\theta)^{Y_{ij}}[1-p_{ij}(\bm{A};\theta)]^{1-Y_{ij}}.
\]
Instead of treating the components of $\bm{A}$ as unrestricted nuisance
parameters, as in \citet{Graham2017}, we integrate them out using
their Gaussian random-effects density ${\pi_{n}(\bm{A}|\bm{X})=(2\pi)^{-n/2}\mathrm{e}^{-\|\bm{A}\|^{2}/2}}$
to obtain the integrated likelihood function: 
\begin{equation}
L_{n}(\theta)=\int_{\mathbb{R}^{n}}L_{n}(\bm{A};\theta)\pi_{n}(\bm{A}|\bm{X})d\bm{A}.\label{eq:integrated-likelihood-function}
\end{equation}
The maximum integrated likelihood estimator (MILE) is then given by
\[
\widehat{\theta}_{n}=\arg\max_{\theta\in\Theta_{n}}\ell_{n}(\theta),\quad\ell_{n}(\theta):=\log L_{n}(\theta).
\]
The integral in (\ref{eq:integrated-likelihood-function}) has no
tractable closed form, and direct high-dimensional quadrature is infeasible
when $n$ is large. Adaptive Gauss--Hermite quadrature, widely used
for random-effects models,
is difficult to apply here because we cannot factorize (\ref{eq:integrated-likelihood-function})
into $n$ separate integrals \citep[Section 6.1]{Graham2020}.

We propose to approximate (\ref{eq:integrated-likelihood-function})
using Laplace's method. With
the link index $\eta_{ij}(\bm{A};\theta)$ defined above, the integrand
exponent can be written as
\begin{align*}
h_{n}(\bm{A};\theta) & =\log(L_{n}(\bm{A};\theta)\pi_{n}(\bm{A}|\bm{X}))\\
 & =\sum_{1\leq i<j\leq n}[Y_{ij}\eta_{ij}(\bm{A};\theta)-\log(1+\mathrm{e}^{\eta_{ij}(\bm{A};\theta)})]-\frac{1}{2}\|\bm{A}\|^{2}-\frac{n}{2}\log(2\pi).
\end{align*}
The (plain) Laplace integrated log-likelihood function is 
\begin{align}
\ell^{*}_{n}(\theta) & =h_{n}(\widehat{\bm{A}}(\theta);\theta)-\frac{1}{2}\log\det\widehat{\bm{H}}(\theta)+\frac{n}{2}\log(2\pi)\nonumber \\
  \text{ with }& \widehat{\bm{A}}(\theta) =\arg\max_{\bm{A}\in\mathbb{R}^{n}}h_{n}(\bm{A};\theta)\text{ and }\widehat{\bm{H}}(\theta)=-\frac{\partial^{2}h_{n}(\widehat{\bm{A}}(\theta);\theta)}{\partial\bm{A}\partial\bm{A}'},\label{eq:laplace-approximation}
\end{align}
where $\widehat{\bm{A}}(\theta)$ is the profile mode and $\widehat{\bm{H}}(\theta)$
is the profile negative Hessian matrix. The \textit{Laplace maximum
integrated likelihood estimator} (LMILE) is then
\[
\widehat{\theta}^{*}_{n}=\arg\max_{\theta\in\Theta_{n}}\ell^{*}_{n}(\theta).
\]

Relative to the MILE, our LMILE
is much simpler to compute because it circumvents the $n$-dimensional
integral. The Laplace approximation exploits concentration of the high-dimensional integrand around its mode. For every $\theta$, $h_{n}(\bm{A};\theta)$ is strictly concave in $\bm{A}$, so
the mode in (\ref{eq:laplace-approximation}) is unique, and
minimizing $-h_{n}$ is a standard convex optimization problem. It avoids both the use of a grid whose
size grows exponentially with $n$ and the long
runs associated with MCMC.
The median time of running our estimation and inference procedure is under half a second for $n\leq200$ and at most seven minutes at $n=2{,}000$ on a single core.

\section{Asymptotic Theory}

\label{sec:asymptotic-theory}

In this section, we develop the asymptotic theory
for the LMILE, establishing its consistency, asymptotic normality, efficiency, and the validity of the associated inference procedure. We start by deriving the consistency and asymptotic normality of the exact MILE, and then show that these asymptotic properties also hold for the feasible LMILE, on the ranges of $\alpha$ given in Theorem~\ref{thm:lmile}, by controlling the errors induced by the Laplace approximation.

Before stating the formal results, we introduce some additional notation
and assumptions. Let $\bm{B}$ be the $N\times n$ matrix whose row for
dyad $(i,j)$ has ones in columns $i$ and $j$ and zeros elsewhere, and let
$\bm{W}$ stack the dyadic regressors $W_{ij}'$. At the realized effects
$\bm{A}$ and the true parameter, write
$p_{0,ij}=p_{ij}(\bm{A};\theta_{0,n})$, 
$\omega_{0,ij}=p_{0,ij}(1-p_{0,ij})$, and
\[
\bm{\Omega}_{0}=\mathrm{diag}(\omega_{0,ij}),\quad
\bm{M}_{0}=\bm{I}_{N}-\bm{B}(\bm{B}'\bm{\Omega}_{0}\bm{B})^{-1}\bm{B}'\bm{\Omega}_{0}.
\]
The columns of $\bm{M}_{0}\bm{W}$ are the residuals from projecting the
dyadic regressors onto additive node components $c_i+c_j$, using weights
$\omega_{0,ij}$.

Define the rate matrix for the parameters $(\gamma',\lambda_{n}',\varsigma')'$:
\begin{equation}
R_{n}=\text{diag}\big((n^{2}\rho_{n})^{1/2}I_{d_W},n^{1/2}I_{d_X+1},n^{1/2}I_{d_X+1}\big),\label{eq:rate-matrix}
\end{equation}
whose blocks correspond to the convergence rates to be established for the three parameter components.
Heuristically, the information about $\gamma$ accumulates over order
$n^{2}$ dyads, each contributing information of order $\rho_n$, giving
the rate $(n^{2}\rho_n)^{1/2}$. The node parameters $\lambda_n$ and
$\varsigma$ describe the distribution of $n$ conditionally independent
node effects. If these effects were observed, a heteroskedastic Gaussian
regression of $\nu_{0,i}$ on $z_i$ would estimate its mean and scale
parameters at rate $n^{1/2}$. As expected degree $n\rho_n$ diverges,
the network reveals each node effect increasingly well, suggesting that
integrating out the effects can recover these oracle rates.\looseness=-1

We first impose the following assumption to establish the consistency of the MILE $\widehat{\theta}_{n}$. 
\begin{assumption}[Regularity Conditions]
 \label{assu:design} Assume that:
\begin{enumerate}
\item \label{enu:parameter-space} The true parameter $\theta_{0,n}$ lies in the interior of $\Theta_{n}$ for every $n$. 
\item \label{enu:design} There are fixed constants $C_{X}<\infty$ and
$C_{W}<\infty$ such that $\max_{1\leq i\leq n}\|X_{i}\|\leq C_{X}$
and $\max_{1\leq i<j\leq n}\|W_{ij}\|\leq C_{W}$. Moreover,
$n^{-1}\sum^{n}_{i=1}z_{i}z_{i}'\stackrel{p}{\longrightarrow}Q_{z}$ for a deterministic matrix $Q_{z}$ with
$0<\lambda_{\min}(Q_{z})\leq\lambda_{\max}(Q_{z})<\infty$.
\item \label{enu:dyadic-gram-matrix} There exists a deterministic positive-definite
matrix $Q_{w}$ such that $0<\lambda_{\min}(Q_{w})\leq\lambda_{\max}(Q_{w})<\infty$
with $\|(n^{2}\rho_{n})^{-1}\bm{W}'\bm{\Omega}_{0}\bm{M}_{0}\bm{W}-Q_{w}\|\stackrel{p}{\longrightarrow}0$.
\end{enumerate}
\end{assumption}

Assumption~\ref{assu:design} essentially assumes an interior true parameter, uniformly bounded covariates, and limiting covariate moment matrices whose eigenvalues are bounded away from zero and infinity. Together with compactness of $\Theta$, bounded covariates keep the node scales uniformly bounded above and away from zero. The sparsity of the network therefore comes from the intercept $\mu_{0,n}$. Positive definiteness of $Q_z$ ensures sufficient node-covariate variation to identify the mean and scale parameters, while positive definiteness of $Q_w$ ensures sufficient dyadic variation after removing additive node components to identify
$\gamma$.

Let $\mathbb{D}_{n}(\theta)=E[\ell_{n}(\theta_{0,n})-\ell_{n}(\theta)\mid\bm{X}]$
denote the expected log-likelihood ratio conditional on the covariates. The first result
is a quantitative Kullback--Leibler separation, which establishes (strong) identification of the true parameters under the model, and whose sample counterpart yields the consistency of the exact MILE.  
\begin{thm}[Identification and Consistency of  MILE]
\label{thm:identification} Under Assumption \ref{assu:design}, for each fixed
$0\leq\alpha<1$ there exists a constant $c_{\star}>0$ such that, with probability approaching one (w.p.a.1),
\[
\mathbb{D}_{n}(\theta)\geq c_{\star}\big(n^{2}\rho_{n}\|\gamma-\gamma_{0}\|^{2}+n\|(\lambda_{n}',\varsigma')'-(\lambda_{0,n}',\varsigma_{0}')'\|^{2}\big)\quad\text{for every }\theta\in\Theta_{n},
\]
and consequently $\theta_{0,n}$ is the unique maximizer of
$E[\ell_{n}(\theta)\mid\bm{X}]$ over $\Theta_{n}$. Moreover, the exact MILE is
consistent, i.e., $\widehat{\theta}_{n}-\theta_{0,n}\stackrel{p}{\longrightarrow}0$.
\end{thm}

By Theorem~\ref{thm:identification}, all components of $\theta_{0,n}$ are
jointly identified, with a separation that persists as the dimension of latent
heterogeneity grows and the network becomes sparse. The proof in Appendix~\ref{app:B} moves from $\theta_{0,n}$ to
$\theta$ first in the node-level parameters, where the integrated likelihood
stays close to the Gaussian likelihood of the node effects because the posterior
of each effect concentrates as its degree grows, and then in $\gamma$, where the
curvature is of order $n^2\rho_n$ because the dyadic regressors are not
additive in the two nodes. Up to sampling error, the same bounds hold for the
realized log-likelihood and localize every near-maximizer.

Identification and consistency in Theorem~\ref{thm:identification} need only
a lower bound on the information, which Assumption~\ref{assu:design} provides.
The limit distributions also need the limit of the information, and hence the
convergence of the precision-weighted node-covariate moment matrix.
\begin{assumption}[Node Information]
\label{assu:node} There is a deterministic positive-definite matrix
$Q_{z\sigma}$ such that
$n^{-1}\sum^{n}_{i=1}\sigma^{-2}_{0,i}z_{i}z_{i}'\stackrel{p}{\longrightarrow}Q_{z\sigma}$.
\end{assumption}

Let $Q_{0}=\mathrm{diag}(Q_{w},Q_{z\sigma},2Q_{z})$. Its node blocks
$Q_{z\sigma}$ and $2Q_{z}$ are the limiting information per node about
$\lambda_{n}$ and $\varsigma$ in the heteroskedastic Gaussian regression of
$\nu_{0,i}$ on $z_i$ described above, which would be available if the node
effects were observed.

\begin{thm}[Asymptotic Normality of MILE]
\label{thm:mile} Under Assumptions \ref{assu:design} and \ref{assu:node},
for each fixed $0\leq\alpha<1$, with $R_{n}$ as in \eqref{eq:rate-matrix},
\[
R_{n}(\widehat{\theta}_{n}-\theta_{0,n})\stackrel{d}{\longrightarrow}N(0,Q^{-1}_{0})\quad\text{and}\quad R^{-1}_{n}[-\nabla^{2}_{\theta}\ell_{n}(\widehat{\theta}_{n})]R^{-1}_{n}\stackrel{p}{\longrightarrow}Q_{0}.
\]
\end{thm}

Theorem~\ref{thm:mile} establishes the asymptotic normality, with the oracle rates and limiting information, of the computationally infeasible exact MILE, which serves as the theoretical benchmark for the feasible LMILE. The proof in
Appendix~\ref{app:C} expands the score around $\theta_{0,n}$. At the truth, the
normalized score is asymptotically equivalent to an oracle score, whose
node-level part is the score of the Gaussian regression of the node effects on
$z_i$ and whose dyadic part sums the link residuals times the projected
regressors $\bm M_0\bm W$, a projection that makes it insensitive, to first
order, to the unobserved effects. Near the truth, the normalized Hessian is close to that of
the profile criterion $h_n(\widehat{\bm A}(\theta);\theta)$, which converges to
$Q_0$.

Let $\varphi_{n}=\exp(c\sqrt{\log n})=n^{o(1)}$ denote a generic
subpolynomial factor. Next, we present our main result, which establishes consistency, asymptotic normality, and valid variance estimation for the computationally feasible LMILE.
\begin{thm}[Consistency and Asymptotic Normality of LMILE]
\label{thm:lmile} Let Assumption \ref{assu:design} hold and fix
$0\leq\alpha<1$.
\begin{enumerate}
\item\label{thm:lmile:a} The LMILE is consistent, with $\|\widehat{\theta}^{*}_{n}-\theta_{0,n}\|=O_{p}(n^{(\alpha-1)/4}\varphi_{n}).$
\end{enumerate}
If Assumption \ref{assu:node} also holds, then
$\widehat{V}^{*}_{n}=[-\nabla^{2}_{\theta}\ell^{*}_{n}(\widehat{\theta}^{*}_{n})]^{-1}$
exists and is positive definite w.p.a.1, and the
following hold, where
$\widehat{V}^{*}_{n,\gamma\gamma}$ is the $\gamma\gamma$ block of
$\widehat{V}^{*}_{n}$.
\begin{enumerate}[resume]
\item\label{thm:lmile:b}
$R_{n}\widehat{V}^{*}_{n}R_{n}\stackrel{p}{\longrightarrow}Q^{-1}_{0}$.
\item\label{thm:lmile:c} If $0\leq\alpha<4/5$, then the dyadic component
$\widehat{\gamma}^{*}_{n}$ of $\widehat{\theta}^{*}_{n}$ satisfies
\[
(n^{2}\rho_{n})^{1/2}(\widehat{\gamma}^{*}_{n}-\gamma_{0})\stackrel{d}{\longrightarrow}N(0,Q^{-1}_{w})
\quad\text{and}\quad
(\widehat{V}^{*}_{n,\gamma\gamma})^{-1/2}(\widehat{\gamma}^{*}_{n}-\gamma_{0})\stackrel{d}{\longrightarrow}N(0,I_{d_W}).
\]
\item\label{thm:lmile:d} If $0\leq\alpha<3/4$, then $\widehat{\theta}^{*}_{n}$ satisfies
\[
R_{n}(\widehat{\theta}^{*}_{n}-\theta_{0,n})\stackrel{d}{\longrightarrow}N(0,Q^{-1}_{0})\quad\text{and}\quad (\widehat{V}^{*}_{n})^{-1/2}(\widehat{\theta}^{*}_{n}-\theta_{0,n})
\stackrel{d}{\longrightarrow}N(0,I_{d_W+2(d_X+1)}).
\]
\item\label{thm:lmile:e} The ranges of $\alpha$ in parts~\ref{thm:lmile:c} and~\ref{thm:lmile:d}
are sharp.
\end{enumerate}
\end{thm}

Parts~\ref{thm:lmile:a} and~\ref{thm:lmile:b} of Theorem~\ref{thm:lmile}
hold for every $0\leq\alpha<1$. The normal limits in
parts~\ref{thm:lmile:c} and~\ref{thm:lmile:d} are established by showing
that the LMILE is asymptotically equivalent to the exact MILE, so the LMILE has the
same limiting distribution as the MILE. This equivalence holds for the
homophily parameter $\gamma$ when $0\leq\alpha<4/5$ and for all parameters
jointly when $0\leq\alpha<3/4$, and on these ranges Wald inference on the
corresponding parameters, based on the corresponding block of
$\widehat{V}^{*}_{n}$, is asymptotically valid and requires no knowledge of
$\alpha$. The proof in Appendix~\ref{app:D} bounds the derivatives of the
Laplace error $\ell_n-\ell_n^*$ through the error of a second-order expansion
of the posterior mean of each link probability around the mode.

The threshold $3/4$ has a simple source. Each node effect is learned from
about $n\rho_{n}$ links, so its posterior variance is of order
$(n\rho_{n})^{-1}$. The Laplace criterion replaces each node's posterior by a
Gaussian and corrects for its spread through the log-determinant term. After
this correction, the error in each node's contribution to the score of the
node-level parameters is of order $(n\rho_{n})^{-2}$. These errors need
not cancel across nodes, so over the $n$ nodes they can accumulate to
order $n(n\rho_{n})^{-2}$, up to a subpolynomial factor, while the sampling
noise of the score is of order $n^{1/2}$. They are therefore negligible when
$n\rho_{n}$ grows faster than $n^{1/4}$, that is, when $\alpha<3/4$. The homophily
parameter tolerates more sparsity for two reasons. To leading order, the
expansion error of each link is the link variance times a sum
of two node terms. The projection that identifies
$\gamma$ removes such terms up to a fraction of order $(n\rho_{n})^{-1}$, which
the prior of the node effects leaves, so the error in the homophily score is at most of
order $1+n(n\rho_{n})^{-2}$ against sampling noise of order
$(n^{2}\rho_{n})^{1/2}$. Moreover, the block of the normalized information
that links $\gamma$ to the node-level parameters is only of order
$(n\rho_{n})^{-1/2}$, so the larger error in the node-level score, of relative
order $n^{2\alpha-3/2}$, moves $\widehat{\gamma}^{*}_{n}$ by at most order
$n^{2\alpha-3/2}(n\rho_{n})^{-1/2}=n^{5\alpha/2-2}$ standard errors. Both
effects are negligible when $n\rho_{n}$ grows faster than $n^{1/5}$, that is,
$\alpha<4/5$, subpolynomial factors aside.

Part~\ref{thm:lmile:e} is proved in Appendix~\ref{app:D:sharpness} in a design
with a scalar node covariate that takes the values $-1$, $0$, and $1$ on a
third of the nodes each, $W_{ij}=(X_i-X_j)^2$, $\delta_0\neq0$, and all other parameters zero. The design satisfies Assumptions~\ref{assu:design} and~\ref{assu:node}, so the MILE is centered for every $0<\alpha<1$. For the LMILE, the joint
limit at ${\alpha=3/4}$ and the limit for $\gamma$ at $\alpha=4/5$ are the normal
limits of parts~\ref{thm:lmile:d} and~\ref{thm:lmile:c}, respectively, but with nonzero means, and
its normalized errors diverge in probability at larger $\alpha$. The joint limit
shifts because the node-level errors have a nonzero average. For $\gamma$ both effects above are
attained. What the prior leaves in the homophily score weights the error of
node $i$ by its component $c_i$ in the additive projection of $W_{ij}$, and the
effect passed on through the cross information removes the linear projection of $c_i$
on $z_i$. In the design the residual is $X_i^2-2/3$ and the node
errors are on average proportional to $\exp(-2\delta_0X_i)$, so the sum of
their products is not zero when $\delta_0\neq0$.

\begin{cor}[Efficiency]\label{cor:efficiency}
Let Assumptions~\ref{assu:design} and~\ref{assu:node} hold and fix
$0\leq\alpha<1$. The model is locally asymptotically normal at $\theta_{0,n}$ with rate
matrix $R_n$ and information $Q_0$, and the MILE is regular and
asymptotically efficient. So is the LMILE when $\alpha<3/4$, and so is
$\widehat\gamma^*_n$ for $\gamma$ when $\alpha<4/5$.
\end{cor}

An estimator $\widetilde\theta_n$ is regular if
$R_n(\widetilde\theta_n-\theta_{0,n})-h$ has a limit law under
$\theta_{0,n}+R_n^{-1}h$ that does not depend on $h$. By H\'ajek's convolution theorem,
this law is $N(0,Q_0^{-1})$ convolved with another law, and the estimator is
efficient if this law is $N(0,Q_0^{-1})$ itself. For $\gamma$ alone, the same holds with $Q_w^{-1}$. Moreover, no estimator improves
on the rates in $R_n$ uniformly over these local alternatives
\citep[Section~3.11]{VanDerVaartWellner1996}. The proof in Appendix~\ref{app:D:efficiency} derives local asymptotic normality from the score and Hessian limits behind Theorem~\ref{thm:mile} and applies Le Cam's lemmas.

\section{Monte Carlo Experiments}

\label{sec:monte-carlo}

In this section, we use Monte Carlo simulations to compare the finite-sample performance of the LMILE with that of alternative estimators.

\subsection{Design and Performance of the LMILE}

\label{sec:simulation-results}

Recall that the node component is
$\nu_{0,i}=\mu_{0,n}/2+X_{i}\delta_{0}+\sigma_{0}(X_{i})A_{i}$ with
$\sigma_{0}(X_{i})=\exp(\tau_{0}/2+X_{i}\zeta_{0})$ and
$\mu_{0,n}=\mu_{0}-\alpha\log n$. We set $(\gamma_{0},\mu_{0},\delta_{0},\tau_{0},\zeta_{0})=(-.75,-.25,.6,-.18,.30)$,
$X_{i}\stackrel{i.i.d.}{\sim}U(-\sqrt{3},\sqrt{3})$, $A_{i}\stackrel{i.i.d.}{\sim}N(0,1)$, and $W_{ij}=|X_{i}-X_{j}|$. In place of $\tau$ we report
$\sigma(0)=\exp(\tau/2)$, the conditional scale at $X_{i}=0$, with true
value $\sigma_{0}(0)=.914$. The sparsity index takes values $\alpha\in\{0,.25,.5,.75,.9,1\}$,
and the sample size takes values $n\in\{50,100,200\}$. All simulation
results are based on $5{,}000$ replications. At $n=200$, the realized mean
degree, averaged over the replications, is $62.5$, $31.8$, $14.0$, $5.4$,
$2.9$, and $1.9$ for these six values of $\alpha$, and on average $3.7$, $19.3$, $34.6$, and $46.1$ percent of the nodes have no links for $\alpha=.5$, $.75$, $.9$, and $1$.

For each of the parameters $(\gamma,\delta,\mu,\sigma(0),\zeta)$, with $\mu$ short for the intercept $\mu_{n}$, Table~\ref{tab:heteroskedastic-lmile} reports the bias of the LMILE, its root-mean-squared error (RMSE),
and coverage probability (CP) of nominal 95 percent confidence
intervals, with the interval for $\sigma(0)$ formed on the log scale. 
In Table~\ref{tab:heteroskedastic-lmile} every RMSE falls as $n$ grows and rises with sparsity. The intervals for the location parameters of Panel A cover with probability between .934 and .959, even at $\alpha=1$, which is outside the theory. The CPs for the conditional-scale parameters of Panel B are near nominal except for \(\zeta\) at \(\alpha=1\) (again outside the theory), where they fall to \(.917\) and \(.898\) for \(n=100\) and \(200\), respectively. Although the ranges of Theorem~\ref{thm:lmile}\ref{thm:lmile:c} and~\ref{thm:lmile:d} are sharp by part~\ref{thm:lmile:e}, every coverage probability in Table~\ref{tab:heteroskedastic-lmile} at $\alpha=.75$ and $.9$ is at least .937. For larger $n$ up to 2{,}000, Table~\extref{sm:SE:tab:large-n} in the
Online Appendix shows coverage near nominal for $\alpha\leq.75$ and growing undercoverage for $\zeta$ at $\alpha\geq.9$.

\begin{table}
\centering
\setstretch{1}\setlength{\tabcolsep}{3pt}\renewcommand{\arraystretch}{0.9}
\begin{threeparttable}
\caption{Finite-Sample Performance of the LMILE}
\label{tab:heteroskedastic-lmile}
\begin{tabular}{D{.}{.}{1.3} *{9}{D{.}{.}{3.3}}}
\toprule
 & \multicolumn{3}{c}{ $n=50$} & \multicolumn{3}{c}{$n=100$} & \multicolumn{3}{c}{${n=200}$}\tabularnewline
\cmidrule(l){2-4}\cmidrule(l){5-7}\cmidrule(l){8-10}
\multicolumn{1}{c}{ $\alpha$} & \multicolumn{1}{c}{ Bias} & \multicolumn{1}{c}{ RMSE} & \multicolumn{1}{c}{ CP} & \multicolumn{1}{c}{ Bias} & \multicolumn{1}{c}{ RMSE} & \multicolumn{1}{c}{ CP} & \multicolumn{1}{c}{ Bias} & \multicolumn{1}{c}{ RMSE} & \multicolumn{1}{c}{ CP}\tabularnewline
\midrule
\multicolumn{10}{l}{ \emph{Panel A: Location parameters}}\tabularnewline
\addlinespace[2pt]
\multicolumn{10}{c}{\bfseries ${\gamma}$}\tabularnewline
.00  & -.003  & .122  & .951  & -.001  & .059  & .951  & .000  & .029  & .952\tabularnewline
.25  & -.003  & .145  & .953  & .000  & .074  & .953  & -.001  & .039  & .944\tabularnewline
.50  & -.003  & .191  & .953  & -.000  & .102  & .949  & -.001  & .057  & .946\tabularnewline
.75^{\dagger}  & -.019  & .269  & .955  & -.004  & .153  & .948  & -.002  & .089  & .953\tabularnewline
.90^{\ddagger}  & -.017  & .348  & .955  & -.005  & .202  & .952  & -.001  & .122  & .957\tabularnewline
1.00^{\S}  & -.021  & .412  & .959  & -.006  & .243  & .956  & -.000  & .158  & .950\tabularnewline
\addlinespace
\multicolumn{10}{c}{\bfseries ${\delta}$}\tabularnewline
.00  & .006  & .156  & .937  & .003  & .103  & .942  & .002  & .069  & .949\tabularnewline
.25  & .008  & .170  & .940  & -.001  & .107  & .947  & .002  & .072  & .949\tabularnewline
.50  & .015  & .198  & .940  & .005  & .122  & .948  & .002  & .082  & .948\tabularnewline
.75^{\dagger}  & .036  & .251  & .948  & .018  & .157  & .943  & .007  & .103  & .949\tabularnewline
.90^{\ddagger}  & .074  & .330  & .944  & .034  & .198  & .945  & .020  & .129  & .954\tabularnewline
1.00^{\S}  & .110  & .391  & .952  & .067  & .245  & .949  & .040  & .163  & .948\tabularnewline
\addlinespace
\multicolumn{10}{c}{\bfseries ${\mu}$}\tabularnewline
.00  & -.002  & .326  & .934  & .002  & .213  & .942  & .003  & .146  & .943\tabularnewline
.25  & -.009  & .335  & .944  & -.003  & .218  & .948  & .000  & .149  & .947\tabularnewline
.50  & -.026  & .389  & .943  & -.003  & .247  & .944  & -.002  & .161  & .947\tabularnewline
.75^{\dagger}  & -.055  & .518  & .952  & -.026  & .316  & .949  & -.010  & .203  & .949\tabularnewline
.90^{\ddagger}  & -.147  & .720  & .946  & -.051  & .413  & .948  & -.029  & .264  & .952\tabularnewline
1.00^{\S}  & -.225  & .905  & .954  & -.125  & .540  & .950  & -.086  & .357  & .946\tabularnewline
\midrule
\multicolumn{10}{l}{  \emph{Panel B: Conditional-scale parameters}}\tabularnewline
\addlinespace[2pt]
\multicolumn{10}{c}{\bfseries ${\sigma(0)}$}\tabularnewline
.00  & -.045  & .137  & .934  & -.021  & .080  & .940  & -.010  & .050  & .948\tabularnewline
.25  & -.055  & .155  & .956  & -.023  & .090  & .935  & -.011  & .055  & .946\tabularnewline
.50  & -.069  & .198  & .972  & -.031  & .109  & .957  & -.016  & .067  & .945\tabularnewline
.75^{\dagger}  & -.079  & .265  & .980  & -.038  & .153  & .970  & -.018  & .094  & .954\tabularnewline
.90^{\ddagger}  & -.069  & .335  & .978  & -.034  & .204  & .972  & -.006  & .125  & .967\tabularnewline
1.00^{\S}  & -.049  & .387  & .979  & -.003  & .251  & .958  & .016  & .172  & .939\tabularnewline
\addlinespace
\multicolumn{10}{c}{\bfseries ${\zeta}$}\tabularnewline
.00  & .019  & .156  & .954  & .005  & .089  & .949  & .002  & .056  & .947\tabularnewline
.25  & .022  & .184  & .961  & .010  & .102  & .948  & .004  & .062  & .950\tabularnewline
.50  & .038  & .246  & .963  & .014  & .129  & .949  & .007  & .075  & .952\tabularnewline
.75^{\dagger}  & .040  & .343  & .956  & .009  & .184  & .949  & .002  & .108  & .945\tabularnewline
.90^{\ddagger}  & .033  & .429  & .947  & .004  & .249  & .939  & -.017  & .146  & .937\tabularnewline
1.00^{\S}  & .003  & .485  & .946  & -.023  & .306  & .917  & -.040  & .200  & .898\tabularnewline
\bottomrule
\end{tabular}
\begin{tablenotes}[flushleft]\footnotesize
\item Notes: In this and the later tables, the marks on $\alpha$ give the scope of Theorem~\ref{thm:lmile}: normal limits for all parameters at unmarked values and for $\gamma$ alone at~$\dagger$, only consistency at~$\ddagger$, and no result at~$\S$.
\end{tablenotes}
\end{threeparttable}
\end{table}

\subsection{Comparison with Alternative Estimators}

\label{sec:sim-comparison}

We next compare the LMILE, on the same networks, with three estimators of $\gamma$ and a two-step estimator of the node-level parameters. The joint maximum likelihood (JML) estimator of \citet{Graham2017} treats the node effects as parameters and has an incidental-parameter bias of the same order as its standard error, which his analytic bias correction removes from its limiting distribution. We use this bias-corrected estimator, labeled JML-BC, and his tetrad logit, labeled Tetrad, with his standard errors. Both identify only
$\gamma$.\footnote{Tetrad conditioning removes the node effects and therefore does not
identify their conditional distribution.} Logit is the pooled dyadic logit, a composite-likelihood estimator
\citep{Lindsay1988} that omits the latent node heterogeneity and estimates $(\mu,\gamma,\delta)$,
with dyadic-robust standard errors \citep{FafchampsGubert2007}. JML-BC and the two-step estimator iteratively drop the nodes without links and those linked to all others, and no informative tetrad contains a node without links. Logit uses the dyads of such nodes but estimates no node effect, and the LMILE uses them.

\begin{table}
\centering
\setstretch{1}\setlength{\tabcolsep}{3pt}\renewcommand{\arraystretch}{0.9}
\begin{threeparttable}
\caption{Comparison with Alternative Estimators of $\gamma$}
\label{tab:compared-estimators}
\begin{tabular}{D{.}{.}{1.3} l *{9}{D{.}{.}{2.3}}}
\toprule
 &  & \multicolumn{3}{c}{$n=50$} & \multicolumn{3}{c}{$n=100$} & \multicolumn{3}{c}{$n=200$}\tabularnewline
\cmidrule(lr){3-5}\cmidrule(lr){6-8}\cmidrule(lr){9-11}
\multicolumn{1}{c}{$\alpha$} & & \multicolumn{1}{c}{Bias} & \multicolumn{1}{c}{RMSE} & \multicolumn{1}{c}{CP} & \multicolumn{1}{c}{Bias} & \multicolumn{1}{c}{RMSE} & \multicolumn{1}{c}{CP} & \multicolumn{1}{c}{Bias} & \multicolumn{1}{c}{RMSE} & \multicolumn{1}{c}{CP}\tabularnewline
\midrule
.00 & LMILE & -.003 & .122 & .951 & -.001 & .059 & .951 & .000 & .029 & .952\tabularnewline
 & JML-BC & -.004 & .124 & .957 & -.001 & .060 & .955 & .000 & .030 & .953\tabularnewline
 & Tetrad & -.009 & .131 & .974 & -.002 & .062 & .969 & .000 & .031 & .959\tabularnewline
 & Logit & .229 & .271 & .540 & .236 & .254 & .216 & .239 & .247 & .016\tabularnewline
\addlinespace[3pt]
.25 & LMILE & -.003 & .145 & .953 & .000 & .074 & .953 & -.001 & .039 & .944\tabularnewline
 & JML-BC & -.004 & .149 & .959 & .000 & .075 & .957 & -.001 & .039 & .944\tabularnewline
 & Tetrad & -.012 & .157 & .979 & -.002 & .078 & .970 & -.002 & .041 & .954\tabularnewline
 & Logit & .223 & .281 & .645 & .232 & .260 & .381 & .232 & .245 & .102\tabularnewline
\addlinespace[3pt]
.50 & LMILE & -.003 & .191 & .953 & -.000 & .102 & .949 & -.001 & .057 & .946\tabularnewline
 & JML-BC & -.003 & .195 & .964 & -.001 & .103 & .955 & -.002 & .057 & .951\tabularnewline
 & Tetrad & -.017 & .209 & .984 & -.005 & .109 & .966 & -.003 & .060 & .960\tabularnewline
 & Logit & .211 & .309 & .735 & .216 & .264 & .614 & .210 & .236 & .424\tabularnewline
\addlinespace[3pt]
.75^{\dagger} & LMILE & -.019 & .269 & .955 & -.004 & .153 & .948 & -.002 & .089 & .953\tabularnewline
 & JML-BC & -.016 & .281 & .968 & -.003 & .156 & .955 & -.002 & .090 & .958\tabularnewline
 & Tetrad & -.041 & .310 & .984 & -.012 & .166 & .973 & -.005 & .094 & .970\tabularnewline
 & Logit & .174 & .343 & .822 & .176 & .265 & .811 & .174 & .228 & .750\tabularnewline
\addlinespace[3pt]
.90^{\ddagger} & LMILE & -.017 & .348 & .955 & -.005 & .202 & .952 & -.001 & .122 & .957\tabularnewline
 & JML-BC & -.006 & .376 & .972 & -.004 & .209 & .960 & -.001 & .125 & .960\tabularnewline
 & Tetrad & -.048 & .430 & .990 & -.016 & .222 & .979 & -.006 & .133 & .969\tabularnewline
 & Logit & .156 & .405 & .827 & .159 & .293 & .850 & .148 & .231 & .857\tabularnewline
\addlinespace[3pt]
1.00^{\S} & LMILE & -.021 & .412 & .959 & -.006 & .243 & .956 & -.000 & .158 & .950\tabularnewline
 & JML-BC & -.002 & .458 & .978 & .000 & .253 & .968 & .001 & .162 & .957\tabularnewline
 & Tetrad & -.061 & .545 & .991 & -.018 & .274 & .983 & -.008 & .171 & .969\tabularnewline
 & Logit & .148 & .452 & .831 & .146 & .328 & .870 & .135 & .250 & .886\tabularnewline
\bottomrule
\end{tabular}
\end{threeparttable}
\end{table}

Within each $\alpha$, Table~\ref{tab:compared-estimators} lists the four estimators in consecutive rows. The LMILE matches or improves on the RMSE of JML-BC and has lower RMSE than Tetrad in every design, most in small sparse networks, for example .412 against .458 and .545 at $(\alpha,n)=(1,50)$. Its coverage lies between .944 and .959, while Tetrad and, to a lesser extent, JML-BC tend to overcover. JML-BC has less bias in small sparse networks but a larger RMSE. Pooled Logit has a bias between .135 and .239 and coverage as low as .016.

The JML two-step procedure, labeled Two-step, takes the node-effect estimates $\widehat{\bm{\nu}}$ of the uncorrected JML fit on the pruned network (the correction of JML-BC changes only $\gamma$) and the inverse $\widehat{\bm{V}}$ of the node block of the JML information at that fit, and maximizes
over $(\mu_n,\delta,\tau,\zeta)$ the likelihood of the Gaussian approximation
${\widehat{\bm{\nu}}\sim N(\bm{1}\mu_n/2+\bm{X}\delta,\widehat{\bm{V}}+\mathrm{diag}(\mathrm{e}^{\tau+2\bm{X}\zeta}))}$,
with the rows of $\bm{X}$ restricted to the retained nodes. Unlike the two-step procedure, the LMILE integrates the node effects in a joint likelihood and uses all nodes.

\begin{table}
\centering
\setstretch{1}\setlength{\tabcolsep}{3pt}\renewcommand{\arraystretch}{0.9}
\begin{threeparttable}
\caption{Comparison with the JML Two-Step Estimates of $\delta$, $\sigma(0)$, and $\zeta$}
\label{tab:two-step-estimator-delta}
\begin{tabular}{D{.}{.}{1.3} l *{9}{D{.}{.}{2.3}}}
\toprule
 &  & \multicolumn{3}{c}{$n=50$} & \multicolumn{3}{c}{$n=100$} & \multicolumn{3}{c}{$n=200$}\tabularnewline
\cmidrule(lr){3-5}\cmidrule(lr){6-8}\cmidrule(lr){9-11}
\multicolumn{1}{c}{$\alpha$} & & \multicolumn{1}{c}{Bias} & \multicolumn{1}{c}{RMSE} & \multicolumn{1}{c}{CP} & \multicolumn{1}{c}{Bias} & \multicolumn{1}{c}{RMSE} & \multicolumn{1}{c}{CP} & \multicolumn{1}{c}{Bias} & \multicolumn{1}{c}{RMSE} & \multicolumn{1}{c}{CP}\tabularnewline
\midrule
\multicolumn{11}{c}{\bfseries $\delta$}\tabularnewline
.00 & LMILE & .006 & .156 & .937 & .003 & .103 & .942 & .002 & .069 & .949\tabularnewline
 & Two-step & -.067 & .157 & .917 & -.029 & .103 & .932 & -.012 & .068 & .948\tabularnewline
\addlinespace[1pt]
.25 & LMILE & .008 & .170 & .940 & -.001 & .107 & .947 & .002 & .072 & .949\tabularnewline
 & Two-step & -.121 & .191 & .855 & -.073 & .124 & .879 & -.038 & .079 & .908\tabularnewline
\addlinespace[1pt]
.50 & LMILE & .015 & .198 & .940 & .005 & .122 & .948 & .002 & .082 & .948\tabularnewline
 & Two-step & -.200 & .252 & .741 & -.156 & .189 & .692 & -.119 & .141 & .628\tabularnewline
\addlinespace[1pt]
.75^{\dagger} & LMILE & .036 & .251 & .948 & .018 & .157 & .943 & .007 & .103 & .949\tabularnewline
 & Two-step & -.288 & .333 & .627 & -.264 & .288 & .412 & -.249 & .261 & .156\tabularnewline
\addlinespace[1pt]
.90^{\ddagger} & LMILE & .074 & .330 & .944 & .034 & .198 & .945 & .020 & .129 & .954\tabularnewline
 & Two-step & -.329 & .386 & .609 & -.325 & .349 & .328 & -.324 & .336 & .068\tabularnewline
\addlinespace[1pt]
1.00^{\S} & LMILE & .110 & .391 & .952 & .067 & .245 & .949 & .040 & .163 & .948\tabularnewline
 & Two-step & -.353 & .421 & .640 & -.357 & .383 & .335 & -.368 & .380 & .061\tabularnewline
\addlinespace
\multicolumn{11}{c}{\bfseries $\sigma(0)$}\tabularnewline
.00 & LMILE & -.045 & .137 & .934 & -.021 & .080 & .940 & -.010 & .050 & .948\tabularnewline
 & Two-step & -.144 & .189 & .853 & -.060 & .095 & .878 & -.026 & .055 & .917\tabularnewline
\addlinespace[1pt]
.25 & LMILE & -.055 & .155 & .956 & -.023 & .090 & .935 & -.011 & .055 & .946\tabularnewline
 & Two-step & -.234 & .275 & .791 & -.110 & .139 & .762 & -.057 & .077 & .817\tabularnewline
\addlinespace[1pt]
.50 & LMILE & -.069 & .198 & .972 & -.031 & .109 & .957 & -.016 & .067 & .945\tabularnewline
 & Two-step & -.389 & .428 & .782 & -.229 & .252 & .440 & -.151 & .164 & .361\tabularnewline
\addlinespace[1pt]
.75^{\dagger} & LMILE & -.079 & .265 & .980 & -.038 & .153 & .970 & -.018 & .094 & .954\tabularnewline
 & Two-step & -.579 & .609 & .932 & -.422 & .444 & .168 & -.334 & .346 & .020\tabularnewline
\addlinespace[1pt]
.90^{\ddagger} & LMILE & -.069 & .335 & .978 & -.034 & .204 & .972 & -.006 & .125 & .967\tabularnewline
 & Two-step & -.679 & .700 & .984 & -.556 & .577 & .263 & -.472 & .485 & .005\tabularnewline
\addlinespace[1pt]
1.00^{\S} & LMILE & -.049 & .387 & .979 & -.003 & .251 & .958 & .016 & .172 & .939\tabularnewline
 & Two-step & -.736 & .751 & .995 & -.637 & .656 & .502 & -.570 & .584 & .021\tabularnewline
\addlinespace
\multicolumn{11}{c}{\bfseries $\zeta$}\tabularnewline
.00 & LMILE & .019 & .156 & .954 & .005 & .089 & .949 & .002 & .056 & .947\tabularnewline
 & Two-step & .068 & .180 & .965 & .023 & .092 & .947 & .009 & .057 & .950\tabularnewline
\addlinespace[1pt]
.25 & LMILE & .022 & .184 & .961 & .010 & .102 & .948 & .004 & .062 & .950\tabularnewline
 & Two-step & .132 & .258 & .970 & .061 & .121 & .935 & .031 & .069 & .937\tabularnewline
\addlinespace[1pt]
.50 & LMILE & .038 & .246 & .963 & .014 & .129 & .949 & .007 & .075 & .952\tabularnewline
 & Two-step & .273 & .444 & .967 & .142 & .204 & .887 & .095 & .123 & .824\tabularnewline
\addlinespace[1pt]
.75^{\dagger} & LMILE & .040 & .343 & .956 & .009 & .184 & .949 & .002 & .108 & .945\tabularnewline
 & Two-step & .447 & .679 & .987 & .295 & .398 & .877 & .220 & .259 & .655\tabularnewline
\addlinespace[1pt]
.90^{\ddagger} & LMILE & .033 & .429 & .947 & .004 & .249 & .939 & -.017 & .146 & .937\tabularnewline
 & Two-step & .457 & .778 & .994 & .454 & .596 & .913 & .340 & .407 & .662\tabularnewline
\addlinespace[1pt]
1.00^{\S} & LMILE & .003 & .485 & .946 & -.023 & .306 & .917 & -.040 & .200 & .898\tabularnewline
 & Two-step & .388 & .830 & .998 & .535 & .714 & .947 & .459 & .556 & .726\tabularnewline
\bottomrule
\end{tabular}
\end{threeparttable}
\end{table}

In Table~\ref{tab:two-step-estimator-delta} each Two-step row follows the LMILE row of the same $\alpha$, taken from Table~\ref{tab:heteroskedastic-lmile}. The two-step procedure attains an RMSE comparable to that of the LMILE only in dense networks. For $\alpha\geq.75$ it understates $\delta$ and $\sigma(0)$, with biases between $-.368$ and $-.249$ and between $-.736$ and $-.334$, and overstates $\zeta$, with biases between .220 and .535, and its coverage for $\delta$ and $\sigma(0)$ falls as $n$ grows, to at most .156 at $n=200$, against .939 to .967 for the LMILE. 

\subsection{Node-Effect Risk}

\label{sec:sim-risk}

For node effects, the CRE (LMILE) and FE (JML) compound
risks are evaluated on the same set $\mathcal{I}$ of nodes retained by
the JML, as averages over replications of
$|\mathcal{I}|^{-1}\sum_{i\in\mathcal{I}}(\widehat{\nu}_{i}-\nu_{0,i})^{2}$,
where $\nu_{0,i}$ is the node component defined above, and
$\widehat{\nu}_{i}$ is the JML estimate or, for CRE, the plug-in
$\widehat{\mu}_{n}/2+X_{i}\widehat{\delta}+\widehat{\sigma}(X_{i})\widehat{A}_{i}$
at $\widehat{\theta}^{*}_{n}$, with $\widehat{A}_{i}$ the posterior
mode. The ratio divides the FE risk by the CRE risk. Nodes that JML drops, among them all nodes without links, are left out, although the LMILE estimates their effects too.

\begin{table}
\centering
\setstretch{1}\setlength{\tabcolsep}{3pt}\renewcommand{\arraystretch}{0.9}
\begin{threeparttable}
\caption{Compound Risk of Node-Effect Estimates}
\label{tab:Compound-risk}
\begin{tabular}{D{.}{.}{1.3} *{9}{D{.}{.}{3.3}}}
\toprule
 & \multicolumn{3}{c}{ ${n=50}$} & \multicolumn{3}{c}{ ${n=100}$} & \multicolumn{3}{c}{ ${n=200}$}\tabularnewline
\cmidrule(lr){2-4}\cmidrule(lr){5-7}\cmidrule(lr){8-10}
 \multicolumn{1}{c}{{ ${\alpha}$}} & \multicolumn{1}{c}{{ CRE}} & \multicolumn{1}{c}{{ FE}} & \multicolumn{1}{c}{{ Ratio}} & \multicolumn{1}{c}{{ CRE}} & \multicolumn{1}{c}{{ FE}} & \multicolumn{1}{c}{{ Ratio}} & \multicolumn{1}{c}{{ CRE}} & \multicolumn{1}{c}{{ FE}} & \multicolumn{1}{c}{{ Ratio}} \tabularnewline
\midrule
.00 & .140 & .205 & 1.46 & .073 & .092 & 1.26 & .038 & .043 & 1.14\tabularnewline
.25 & .185 & .278 & 1.50 & .111 & .162 & 1.46 & .067 & .093 & 1.39\tabularnewline
.50 & .263 & .369 & 1.40 & .181 & .255 & 1.40 & .132 & .191 & 1.44\tabularnewline
.75^{\dagger} & .375 & .537 & 1.43 & .287 & .393 & 1.37 & .238 & .321 & 1.35\tabularnewline
.90^{\ddagger} & .464 & .731 & 1.57 & .370 & .562 & 1.52 & .324 & .485 & 1.50\tabularnewline
1.00^{\S} & .542 & .938 & 1.73 & .441 & .734 & 1.66 & .397 & .671 & 1.69\tabularnewline
\bottomrule
\end{tabular}
\end{threeparttable}
\end{table}

Table~\ref{tab:Compound-risk} shows that the CRE node-effect estimates have lower risk than the JML fixed effects in every design, with ratios from 1.14 at $(\alpha,n)=(0,200)$ to 1.73 at $(1,50)$ and the largest gains in the sparsest networks, where the fitted CRE distribution regularizes estimates from few links. Shrinkage can bias the estimates for particular nodes, so the results support only the conclusion that the correct CRE specification reduces the average risk.

\subsection{Misspecified Distribution of Node Effects}

\label{sec:sim-misspec}

Theorems~\ref{thm:identification}--\ref{thm:lmile} assume Gaussian node effects. In a skewed design, $A_{i}=(Z_{i}+M_{i})/\sqrt{2}$, where $Z_{i}\sim N(0,1)$ is the draw of $A_{i}$ in the Gaussian design and the $M_{i}$ are i.i.d., independent of all other variables, and equal to $-1/2$ or $2$ with probabilities .8 and .2, so that $A_{i}$ has mean zero, variance one, and skewness .53, and everything else is as in Table~\ref{tab:heteroskedastic-lmile}. We generate data using the skewed design but apply the LMILE with standard normal node effects, computed exactly as before. It is then a quasi-maximum likelihood estimator whose pseudo-true values we did not compute, so each bias in Table~\ref{tab:misspec} mixes the gap between pseudo-true and data-generating values with finite-sample bias.

\begin{table}
\centering
\setstretch{1}\setlength{\tabcolsep}{3pt}\renewcommand{\arraystretch}{0.9}
\begin{threeparttable}
\caption{Finite-Sample Performance of the LMILE under Skewed Node Effects}
\label{tab:misspec}
\begin{tabular}{D{.}{.}{1.3} *{9}{D{.}{.}{3.3}}}
\toprule
 & \multicolumn{3}{c}{ $n=50$} & \multicolumn{3}{c}{$n=100$} & \multicolumn{3}{c}{${n=200}$}\tabularnewline
\cmidrule(l){2-4}\cmidrule(l){5-7}\cmidrule(l){8-10}
\multicolumn{1}{c}{ $\alpha$} & \multicolumn{1}{c}{ Bias} & \multicolumn{1}{c}{ RMSE} & \multicolumn{1}{c}{ CP} & \multicolumn{1}{c}{ Bias} & \multicolumn{1}{c}{ RMSE} & \multicolumn{1}{c}{ CP} & \multicolumn{1}{c}{ Bias} & \multicolumn{1}{c}{ RMSE} & \multicolumn{1}{c}{ CP}\tabularnewline
\midrule
\multicolumn{10}{l}{ \emph{Panel A: Location parameters}}\tabularnewline
\addlinespace[2pt]
\multicolumn{10}{c}{\bfseries ${\gamma}$}\tabularnewline
.00  & -.000  & .121  & .953  & .000  & .060  & .950  & -.000  & .029  & .953\tabularnewline
.25  & -.003  & .148  & .948  & .001  & .074  & .951  & -.001  & .038  & .951\tabularnewline
.50  & -.003  & .195  & .952  & .001  & .104  & .953  & .000  & .057  & .945\tabularnewline
.75^{\dagger}  & -.012  & .273  & .953  & -.002  & .154  & .946  & .003  & .088  & .948\tabularnewline
.90^{\ddagger}  & -.015  & .345  & .960  & -.002  & .203  & .949  & -.001  & .121  & .951\tabularnewline
1.00^{\S}  & -.011  & .407  & .961  & -.005  & .241  & .957  & .002  & .157  & .949\tabularnewline
\addlinespace
\multicolumn{10}{c}{\bfseries ${\delta}$}\tabularnewline
.00  & .002  & .159  & .935  & .000  & .103  & .939  & .000  & .069  & .947\tabularnewline
.25  & .002  & .171  & .941  & -.001  & .110  & .945  & .000  & .072  & .950\tabularnewline
.50  & .010  & .201  & .943  & .002  & .124  & .947  & .002  & .083  & .948\tabularnewline
.75^{\dagger}  & .029  & .258  & .945  & .011  & .159  & .953  & .004  & .104  & .952\tabularnewline
.90^{\ddagger}  & .057  & .333  & .949  & .021  & .200  & .943  & .011  & .130  & .953\tabularnewline
1.00^{\S}  & .088  & .395  & .956  & .050  & .246  & .954  & .022  & .162  & .948\tabularnewline
\addlinespace
\multicolumn{10}{c}{\bfseries ${\mu}$}\tabularnewline
.00  & -.026  & .322  & .944  & -.011  & .213  & .943  & -.002  & .146  & .946\tabularnewline
.25  & -.038  & .346  & .944  & -.021  & .221  & .950  & -.012  & .151  & .946\tabularnewline
.50  & -.069  & .404  & .952  & -.043  & .256  & .945  & -.033  & .165  & .950\tabularnewline
.75^{\dagger}  & -.129  & .546  & .962  & -.094  & .336  & .951  & -.077  & .225  & .938\tabularnewline
.90^{\ddagger}  & -.224  & .751  & .965  & -.152  & .446  & .956  & -.115  & .293  & .945\tabularnewline
1.00^{\S}  & -.323  & .974  & .963  & -.231  & .593  & .955  & -.187  & .398  & .937\tabularnewline
\midrule
\multicolumn{10}{l}{  \emph{Panel B: Conditional-scale parameters}}\tabularnewline
\addlinespace[2pt]
\multicolumn{10}{c}{\bfseries ${\sigma(0)}$}\tabularnewline
.00  & -.029  & .134  & .940  & -.008  & .078  & .943  & -.002  & .051  & .947\tabularnewline
.25  & -.019  & .150  & .959  & .005  & .085  & .948  & .009  & .055  & .945\tabularnewline
.50  & -.013  & .192  & .966  & .018  & .105  & .947  & .027  & .070  & .925\tabularnewline
.75^{\dagger}  & -.002  & .264  & .961  & .043  & .154  & .936  & .058  & .106  & .886\tabularnewline
.90^{\ddagger}  & .015  & .334  & .956  & .068  & .207  & .920  & .090  & .149  & .854\tabularnewline
1.00^{\S}  & .048  & .404  & .951  & .101  & .268  & .901  & .123  & .199  & .827\tabularnewline
\addlinespace
\multicolumn{10}{c}{\bfseries ${\zeta}$}\tabularnewline
.00  & .006  & .160  & .941  & -.004  & .090  & .937  & -.004  & .058  & .935\tabularnewline
.25  & .004  & .184  & .947  & -.006  & .099  & .942  & -.009  & .061  & .945\tabularnewline
.50  & .020  & .241  & .956  & -.010  & .123  & .940  & -.016  & .074  & .948\tabularnewline
.75^{\dagger}  & .020  & .341  & .949  & -.012  & .169  & .942  & -.024  & .101  & .935\tabularnewline
.90^{\ddagger}  & .030  & .410  & .952  & -.019  & .220  & .936  & -.033  & .131  & .932\tabularnewline
1.00^{\S}  & .013  & .457  & .952  & -.030  & .269  & .924  & -.049  & .165  & .911\tabularnewline
\bottomrule
\end{tabular}
\end{threeparttable}
\end{table}

Table~\ref{tab:misspec} shows that the estimates of $\gamma$ and $\delta$ are robust: their RMSEs are within 3 percent of those in Table~\ref{tab:heteroskedastic-lmile}, and their intervals cover with probability between .935 and .961. The skewed design lowers the estimates of $\mu$ and raises those of $\sigma(0)$ by up to .11 on average, and for $\alpha\geq.75$ these shifts are about as large at $n=200$ as at $n=50$. For $\alpha\geq.25$ the coverage for $\sigma(0)$ falls as $n$ grows, to .925, .886, .854, and .827 at $n=200$ and $\alpha=.5$, $.75$, $.9$, and $1$. The intervals for $\zeta$ cover with probability between .911 and .956, within .014 of Table~\ref{tab:heteroskedastic-lmile}, and those for $\mu$ between .937 and .965. 

\section{Application: Defense Cooperation Agreements}

\label{sec:empirical-applications}

We now consider an application to defense cooperation agreements (DCAs), which are bilateral framework treaties among governments 
that organize routine defense cooperation without the mutual-defense
commitment of a formal alliance. Our network comprises $157$ political
entities with at least $500{,}000$ inhabitants in 2000. The
entities are drawn from the \citet{CorrelatesOfWar2025}, and population
from its National Material Capabilities data
\citep{SingerBremerStuckey1972}.
A link records that the governments of two entities signed at least one
DCA in 2001--2010, as coded by \citet{Kinne2020}. The network has
$727$ links among $12{,}246$ dyads, a density of $.059$, and a mean degree
of $9.26$, and $18$ nodes have no partner.
The sparsity index $\alpha$ describes a sequence of networks and cannot be
read off a single one, but in size and mean degree this network lies between
the designs of Section~\ref{sec:monte-carlo} with $\alpha=.5$ and $n=100$
and $200$ (mean degrees $8.8$ and $14.0$), for which
Table~\ref{tab:heteroskedastic-lmile} shows coverage close to the nominal
level for every parameter.
The covariates are averages over 1996--2000.\footnote{Distances, colonial
ties, and common languages are from CEPII \citep{MayerZignago2011},
contiguity and bilateral trade from the Correlates of War data
\citep{Stinnett2002,BarbieriKeshkPollins2009}, GDP and trade openness from
the World Development Indicators \citep{WorldBank2026}, military expenditure
from SIPRI \citep{SIPRI2026}, regime type from the Polity project
\citep{MarshallGurr2020}, and ideal points from UN General Assembly votes
\citep{BaileyStrezhnevVoeten2017}.}
The eight dyadic regressors in $W_{ij}$ are log distance, contiguity, the
absolute differences in log GDP, in the Polity2 democracy score (divided
by $10$), and in the UN ideal point, the log of one plus bilateral trade,
and colonial-tie and common-language indicators. The four (standardized) node regressors
in $X_{i}$ are log GDP, military burden (the log of one
plus military expenditure in percent of GDP), openness (the log of trade
in percent of GDP), and the Polity2 score of regime type.

Table~\ref{tab:alliance} compares our LMILE with JML-BC, Tetrad, and
Logit as in Section~\ref{sec:monte-carlo}. JML-BC drops the $18$ isolated
nodes. The CRE specification places
the four node regressors in the conditional mean and allows the latent
scale to vary with economic size.\footnote{The scale is
$\log\sigma(x)=\tau/2+\zeta x_{\mathrm{GDP}}$, where $x_{\mathrm{GDP}}$
is standardized log GDP. The theory carries over with $(1/2,x_{\mathrm{GDP}})'$ in place of $z_i$ in the scale.}
This permits estimating associations with node characteristics, including
the economic size emphasized by \citet{OlsonZeckhauser1966}, which node
fixed effects absorb. The LMILE broadly agrees with JML-BC and Tetrad on the dyadic coefficients, which are robust to FE,
with a somewhat smaller common-language coefficient, while pooled Logit finds much weaker effects for trade, common language, and contiguity, highlighting the importance of accounting for latent heterogeneity.
In addition, the LMILE reveals that economic size is the only node
characteristic with a significant coefficient, yet substantial
heterogeneity remains unexplained, with $\widehat{\sigma}(0)=1.024$ and 95 percent interval $[.872,1.203]$, formed on the log scale.

\begin{table}
\centering
\setstretch{1}\setlength{\tabcolsep}{1pt}\renewcommand{\arraystretch}{0.9}
\begin{threeparttable}
\caption{Defense Cooperation Agreements, 2001--2010}
\label{tab:alliance}
\begin{tabular}{l@{\hspace{6pt}} d{6} d{6} d{6} d{5} d{5} d{6} d{5} d{6}}
\toprule
\multicolumn{9}{l}{\textit{Panel A: Dyadic coefficients $\gamma$}}\\
 & \multicolumn{1}{c}{distance} & \multicolumn{1}{c}{contiguity} & \multicolumn{1}{c}{$|\Delta$GDP$|$} & \multicolumn{1}{c}{$|\Delta$polity$|$} & \multicolumn{1}{c}{$|\Delta$UN$|$} & \multicolumn{1}{c}{trade} & \multicolumn{1}{c}{colonial} & \multicolumn{1}{c}{language}\\
\cmidrule(l){2-9}
LMILE & -.922^{***} & -.773^{***} & .104^{***} & .149 & -.100 & .191^{***} & .415 & .767^{***}\\
 & (.084) & (.222) & (.039) & (.103) & (.073) & (.042) & (.260) & (.172)\\
 JML-BC & -.846^{***} & -.822^{***} & .121^{***} & .144 & -.074 & .219^{***} & .245 & 1.005^{***}\\
 & (.092) & (.230) & (.042) & (.106) & (.077) & (.045) & (.266) & (.183)\\
Tetrad & -.839^{***} & -.915^{***} & .150^{***} & .088 & -.079 & .205^{***} & .056 & 1.120^{***}\\
 & (.120) & (.300) & (.051) & (.136) & (.096) & (.057) & (.371) & (.250)\\
Logit & -.945^{***} & -.237 & .089^{**} & .126 & -.239^{**} & .015 & .818^{**} & .050\\
 & (.126) & (.275) & (.044) & (.170) & (.096) & (.069) & (.412) & (.258)\\
\midrule
\multicolumn{9}{l}{\textit{Panel B: Node coefficients $\delta$, scale, and intercept}}\\
 & \multicolumn{1}{c}{log GDP} & \multicolumn{1}{c}{burden} & \multicolumn{1}{c}{openness} & \multicolumn{1}{c}{polity} & \multicolumn{1}{c}{$\sigma(0)$} & \multicolumn{1}{c}{$\zeta$} & \multicolumn{1}{c}{$\mu$} & \\
\cmidrule(l){2-8}
LMILE & .661^{***} & .177 & -.040 & .071 & 1.024 & -.007 & -4.570 & \\
 & (.125) & (.112) & (.099) & (.113) & (.084) & (.082) & (.204) & \\
Logit & .739^{***} & .129 & -.067 & .112 &  &  & -3.578 & \\
 & (.146) & (.085) & (.086) & (.110) &  &  & (.190) & \\
\midrule
\multicolumn{9}{l}{\textit{Panel C: Average marginal effects on the expected degree}}\\
 & \multicolumn{1}{c}{log GDP} & \multicolumn{1}{c}{burden} & \multicolumn{1}{c}{openness} & \multicolumn{1}{c}{polity} &  &  &  & \\
\cmidrule(l){2-5}
LMILE & 4.300^{***} & 1.159 & -.261 & .465 &  &  &  & \\
 & (.853) & (.727) & (.655) & (.782) &  &  &  & \\
Logit & 5.367^{***} & .939 & -.488 & .812 &  &  &  & \\
 & (1.138) & (.611) & (.644) & (.761) &  &  &  & \\
\bottomrule
\end{tabular}
\begin{tablenotes}[flushleft]\footnotesize
\item Notes: Standard errors are in parentheses. Stars mark significance at the 10, 5, and 1 percent levels and are not reported for the intercept and $\sigma(0)$.
\end{tablenotes}
\end{threeparttable}
\end{table}

Panel C of Table~\ref{tab:alliance} shows that the economic-size association
is substantial in terms of expected links. There, marginal effects are
derivatives of expected degree with respect to an entity's own standardized
covariates, holding $A_i$ and all other entities fixed, averaged over
entities.\footnote{At
$\widehat{\theta}^{*}_{n}$, the Laplace posterior of
$\bm{u}=(\sigma(X_i)A_i)_{i=1}^n$ is approximately normal with mean
$\widehat{\bm{u}}=\widehat{\bm{S}}\widehat{\bm{A}}$ and covariance
$\widehat{\bm{S}}\widehat{\bm{H}}^{-1}\widehat{\bm{S}}$, where
$\widehat{\bm{S}}=\operatorname{diag}(\widehat{\sigma}_1,\dots,
\widehat{\sigma}_n)$. For a link sharing these effects but not used in
estimation, averaging its logit probability over this posterior gives
$\bar p_{ij}$, and summing over $j\neq i$ gives expected degree.}
The LMILE average marginal
effect corresponds to $4.3$ additional partners per standard deviation
of log GDP, which is nearly half the mean degree. Pooled Logit gives an association about a quarter larger, showing that accounting for latent heterogeneity also matters for the magnitude of the estimated relationship.

\begin{figure}
\centering
\includegraphics[width=0.75\linewidth]{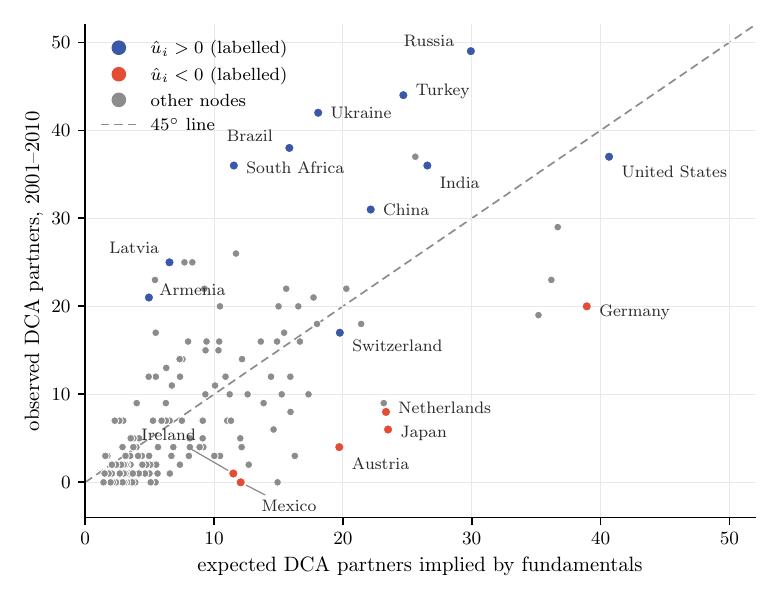}
\caption{Observed Partners and Partners Implied by Fundamentals}
\label{fig:alliance-degree}
\end{figure}

The LMILE also makes the estimated heterogeneity useful for prediction.
For observed nodes, it combines their covariates with information from
the network about their latent linking propensities. Under the fitted
CRE specification, predictions can be made for isolated nodes and
extend to new nodes with observed covariates. In contrast, estimated fixed effects cannot be directly used for counterfactuals about a new node without additional assumptions.
Treating an observed node $i$ as if it were new, with its latent effect integrated over $N(0,\widehat{\sigma}_i^2)$, gives a benchmark
for how many partners its observed characteristics would imply on average.
Figure~\ref{fig:alliance-degree} plots observed partners against this
benchmark and colors labeled nodes by the sign of their estimated latent
effect $\widehat{u}_i$. It shows that observed characteristics
provide only a partial account of defense cooperation: many nodes have
substantially more or fewer partners than what the fundamentals benchmark
predicts. A node with a positive estimated latent effect, such as Switzerland
or the United States, can still lie below the $45^{\circ}$ line, because the
benchmark averages over the latent effects, which raises every link
probability below one half. Consistent with these deviations, observed node characteristics
explain only about one third of the model-implied variance in node
effects. The LMILE thus distinguishes the
contribution of observed characteristics from unexplained heterogeneity
and makes this comparison available even for isolated nodes.

\section{Conclusion}

\label{sec:conclusion}

This paper develops the LMILE for an undirected network formation model with correlated random effects. The LMILE jointly estimates homophily and the conditional mean and scale of node heterogeneity, and it uses every node, including nodes without links. Despite dependence
from shared node effects, the exact but infeasible MILE is consistent,
asymptotically normal, and efficient for density of order $n^{-\alpha}$ with
$0\leq\alpha<1$, attaining distinct dyad and node rates and oracle
precision for node-level parameters. The LMILE and its normalized observed information are consistent over the same range of \(\alpha\). The LMILE is feasible and first-order equivalent to the exact MILE, and hence efficient, for the homophily parameter when \({\alpha<4/5}\) and for all parameters jointly when \(\alpha<3/4\). Both conditions are sharp.

Future work could allow certain slope coefficients to also vary across nodes, capturing
heterogeneity in how observed attributes affect link formation. Another direction is to relax the Gaussian specification for node effects through a more flexible conditional distribution. These extensions require further analysis of joint identification and the validity of Laplace-based inference.
Finally, our theory assumes that every dyad is observed, with partially observed networks offering a natural direction for further research.

\appendix

\section{Notation and posterior regularity}\label{app:A}

\subsection{Notation}\label{app:A:notation}

Let $c$ and $C$ denote some positive constants. $a\lesssim b$
means $a\le Cb$ and $a\gtrsim b$ means $b\lesssim a$. Let $d_n=n\rho_n$, the
order of the expected degree, let $E_0$ denote the expectation under the truth
given the design, so that
$\mathbb{D}_n(\theta)=E_0[\ell_n(\theta_{0,n})-\ell_n(\theta)\mid\bm{X}]$,
and let $\bm X$-measurable mean measurable with respect to $(\bm X,\bm W)$. In
the factor
$\varphi_n=\exp(c\sqrt{\log n})$ of Theorem~\ref{thm:lmile}, the constant $c$
may change between occurrences, so $\varphi_n$ absorbs fixed powers of $\log n$
and products of such factors, and $\varphi_n^kd_n^{-\nu}\to0$ for fixed $k$ and
$\nu>0$. The squared posterior spread per node is $\epsilon_n=d_n^{-1}\varphi_n$,
generic like $\varphi_n$.

Let $\bm Z=(z_1,\ldots,z_n)'$, $\bm S=\diag(\sigma_1,\ldots,\sigma_n)$,
$\bm\iota_i$ the $i$th standard basis vector of $\R^n$, and
$\bm\iota_{ij}=\bm\iota_i+\bm\iota_j$, so that $\bm\iota_{ij}'$ is the row of
$\bm B$ for dyad $ij$ and $(\bm B\bm c)_{ij}=c_i+c_j$. A node lies in $n-1$
dyads and two distinct nodes share exactly one, so
$\bm B'\bm B=(n-2)\bm I_n+\bm 1\bm 1'\succeq(n-2)\bm I_n$. Hence, for $n\ge3$,
assumed throughout, and a positive diagonal $\bm\Omega=\diag(\omega_{ij})$,
such as a matrix of link variances, the node Gram matrix
$\bm K=\bm B'\bm\Omega\bm B$, with
$\bm c'\bm K\bm c=\sum_{i<j}\omega_{ij}(c_i+c_j)^2$, is positive definite, and
the weighted residual maker is $\bm M=\bm I_N-\bm B\bm K^{-1}\bm B'\bm\Omega$.
At $\bm\Omega_0$ they are $\bm K_0=\bm B'\bm\Omega_0\bm B$ and the matrix $\bm M_0$ of
Section~\ref{sec:asymptotic-theory}. The matrix $\widehat{\bm H}$ of
\eqref{eq:laplace-approximation} equals $\bm S\widehat{\bm K}\bm S+\bm I_n$,
with $\widehat{\bm K}$ the $\bm K$ at the mode $\widehat{\bm A}(\theta)$, and
$\widehat{\bm D}=\widehat{\bm H}^{-1}$ and
$\widetilde{\bm D}=(\widehat{\bm K}+\bm S^{-2})^{-1}=\bm S\widehat{\bm D}\bm S$.
The link residuals at the truth are $e_{ij}=Y_{ij}-p_{0,ij}$, collected in
$\bm e=(e_{ij})_{i<j}$.

The vector $\bm A$ holds the realized effects and $\bm a$ is the integration
variable. A hat marks a value at the mode $\widehat{\bm A}(\theta)$, a subscript
$0$ a value at $(\bm A;\theta_{0,n})$, and a plain symbol, such as $\bm\Omega$,
$\bm K$, or $\bm M$, a value at $(\bm a;\theta)$. The node block of $\theta=(\gamma',\lambda_n',\varsigma')'$ is
$\beta=(\lambda_n',\varsigma')'$, with truth $\beta_0$, and
$r_\gamma(\theta)=\|\gamma-\gamma_0\|$ and $r_\beta(\theta)=\|\beta-\beta_0\|$,
with $\theta$ suppressed when understood. The node index is
$q_i=z_i'\lambda_n+\sigma_ia_i$, with
$\widehat{\bm q}=\bm Z\lambda_n+\bm S\widehat{\bm A}(\theta)$ and
$q_{0,i}=z_i'\lambda_{0,n}+\sigma_{0,i}A_i$, and the link index
$\eta_{ij}=W_{ij}'\gamma+q_i+q_j$ has probability $p_{ij}=\Lambda(\eta_{ij})$
and variance $\omega_{ij}=p_{ij}(1-p_{ij})$, where $\Lambda=\mathrm b'$ for
$\mathrm b(v)=\log(1+\mathrm e^v)$. The higher logistic cumulants
$\kappa_r(v)=\mathrm b^{(r)}(v)$, $r\ge3$, satisfy $|\kappa_3|\le\omega$ and
$|\kappa_4|\lesssim\omega$ with ${\omega=\Lambda(1-\Lambda)}$. As
${|(\log\omega)'|=|1-2\Lambda|\le1}$ and $0<(\log\Lambda)'=1-\Lambda<1$, all real
$u$ and $v$ satisfy the logistic comparison
$\mathrm e^{-|v|}\omega(u)\le\omega(u+v)\le\mathrm e^{|v|}\omega(u)$ and
$\Lambda(u+v)\le\mathrm e^{|v|}\Lambda(u)$.

The norm $\|\cdot\|$ is Euclidean or spectral, $\|\cdot\|_\infty$ is the largest
absolute entry of a vector or the largest absolute row sum of a matrix,
$\|\cdot\|_{\max}$ is the largest absolute matrix entry, and
$\partial_\beta f=\partial f/\partial\beta'$. Under $\theta$, $\pi_\theta$ is the
posterior law of $\bm a$ (or of $\bm q$) given the network, with density
proportional to $\mathrm e^{h_n(\bm a;\theta)}$ and moments $E_\theta$,
$\Var_\theta$, and $\Cov_\theta$, and
$\mathcal C_r(\theta)=\{\bm a:\|\bm q-\widehat{\bm q}(\theta)\|_\infty\le r\}$
is the posterior cube. A configuration is a realization of $(\bm A,\bm Y)$. Finally, let
${\Nn=\{\theta\in\Theta_n:\|\theta-\theta_{0,n}\|\le d_n^{-1/8}\}}$ and
$\Delta_n=\ell_n-\ell_n^*$.

\subsection{Likelihood identities}\label{app:A:identities}

The change of variables $\bm a=\bm S^{-1}(\bm q-\bm Z\lambda_n)$
makes $\ell_n(\theta)$ the logarithm of
$\int_{\R^n}\exp(\widetilde h_n(\bm q;\theta))\,d\bm q$, where the complete-data
log density $\widetilde h_n$ and its derivatives are
\begin{align}
 \widetilde h_n(\bm q;\theta)
 &=\sum_{i<j}[Y_{ij}\eta_{ij}-\mathrm b(\eta_{ij})]
   -\tfrac12\|\bm a\|^2-\sum_{i}z_i'\varsigma-\tfrac n2\log(2\pi),\notag\\
 \nabla_\gamma\widetilde h_n&=\bm W'(\bm Y-\bm p),\quad
 \nabla_\lambda\widetilde h_n=\bm Z'\bm S^{-1}\bm a,\quad
 \nabla_\varsigma\widetilde h_n=\sum_iz_i(a_i^2-1),\notag\\
 -\nabla^2_{\gamma\gamma'}\widetilde h_n&=\bm W'\bm\Omega\bm W,\quad
 -\nabla^2_{\lambda\lambda'}\widetilde h_n=\bm Z'\bm S^{-2}\bm Z,\quad
 -\nabla^2_{\varsigma\varsigma'}\widetilde h_n=2\sum_ia_i^2z_iz_i',\quad \notag\\
 -\nabla^2_{\lambda\varsigma_k}\widetilde h_n
 &=2\bm Z'\diag(\bm Z_k)\bm S^{-1}\bm a,\quad
 \nabla^2_{\gamma\lambda'}\widetilde h_n
 =\nabla^2_{\gamma\varsigma'}\widetilde h_n=0,
 \label{app:A:eq:node-derivatives}
\end{align}
with $\bm Z_k$ the $k$th column of $\bm Z$, $\bm p$ and $\bm\Omega$ at the
integration variable,
$\nabla_\beta\widetilde h_n=((\nabla_\lambda\widetilde h_n)',(\nabla_\varsigma\widetilde h_n)')'$,
and $-\nabla_q^2\widetilde h_n=\bm K+\bm S^{-2}\succeq c\bm I_n$, equal to
$\widetilde{\bm D}(\theta)^{-1}$ at the mode. Differentiating under the
integral sign yields Fisher's identity
$\nabla_\theta\ell_n(\theta)=E_\theta[\nabla_\theta\widetilde h_n(\bm q;\theta)]$
and the missing-information identity of \citet{Louis1982},
\begin{equation}
 \nabla^2_{\theta\theta'}\ell_n(\theta)
 =E_\theta[\nabla^2_{\theta\theta'}\widetilde h_n(\bm q;\theta)]
  +\Var_\theta(\nabla_\theta\widetilde h_n(\bm q;\theta)),
 \label{app:A:eq:louis}
\end{equation}
justified as in \citet{Louis1982} because at fixed $\bm q$ the integrand
and its first two $\theta$-derivatives are dominated, locally uniformly in
$\theta$, by a Gaussian factor times a polynomial in $\bm q$. The same holds
at fixed $\bm a$, with a polynomial in $\bm a$, so Fisher's identity also
holds in the form
$\nabla_\theta\ell_n(\theta)=E_\theta[\nabla_\theta h_n(\bm a;\theta)]$.
With $S_i(\bm a;\theta)=\sum_{j\ne i}[Y_{ij}-p_{ij}(\bm a;\theta)]$,
$\partial_{a_i}h_n=\sigma_iS_i-a_i$, so integrating by parts against the
posterior density, whose Gaussian tails remove the boundary terms, implies,
for every $\theta\in\Theta_n$, every configuration, and every continuously
differentiable $f$ with
$|f|+\|\nabla_af\|\le n^C\mathrm e^{C\|\bm a\|_\infty}$,
\begin{equation}
 E_\theta[\partial_{a_i}f]+E_\theta[f(\sigma_iS_i-a_i)]=0.
 \label{app:A:eq:posterior-ibp}
\end{equation}

Only at the truth is
$\pi_{\theta_{0,n}}$ the conditional law of the realized effects given the
network and the design, so the tower identities
\begin{gather}
 E_0E_{\theta_{0,n}}F(\bm a,\bm Y)=E_0F(\bm A,\bm Y)
 \quad\text{and}\notag\\
 E_0\|E_{\theta_{0,n}}g(\bm a,\bm Y)-g(\bm A,\bm Y)\|^2
 =E_0\tr\Var_{\theta_{0,n}}g(\bm a,\bm Y)
 \label{app:A:eq:tower}
\end{gather}
hold for integrable $F$ and square-integrable $g$. As
$-\nabla_q^2\widetilde h_n\succeq c\bm I_n$ and $-\nabla_a^2h_n\succeq\bm I_n$, the
Brascamp--Lieb (BL) inequality \citep{BrascampLieb1976} gives, for every
configuration and continuously differentiable $f$ such that $f$ and its gradient
grow at most exponentially,
\begin{equation}
 \Var_\theta(f)\le E_\theta[\nabla_qf'(\bm K+\bm S^{-2})^{-1}\nabla_qf]
 \quad\text{and}\quad
 \Var_\theta(f)\le E_\theta\|\nabla_af\|^2.
 \label{app:A:eq:BL}
\end{equation}

\subsection{Posterior regularity}\label{app:A:regularity}

The degree-matching shift $\bm t(\gamma)$
\citep[c.f.][]{Graham2017,LiShiZheng2025} is the unique solution of
$\sum_{j\ne i}\Lambda(\eta_{0,ij}+W_{ij}'(\gamma-\gamma_0)+t_i+t_j)=\sum_{j\ne i}p_{0,ij}$
for all $i$, is continuous in $\gamma$ (Lemma~\extref{sm:S2:lem:degree}), and has
$\bm t(\gamma_0)=0$. For $L>0$, the sampling event
\begin{align*}
 \En(L)={}&\{\|\bm A\|_\infty\le C_L\sqrt{\log n}\}
  \cap\{|J_u^c|\le2n\mathrm e^{-u^2/2}\text{ for every integer }1\le u\le\sqrt{\log n}\}\\
 &\cap\{\|\bm B'(\bm Y-\bm p_0)\|_\infty\le\sqrt{d_n}\,\varphi_n\}
\end{align*}
joins a sup-norm bound on the effects, a count clause on the node cores
$J_u=\{i:|A_i|\le u\}$, and a degree-error clause, with the constant of
$\varphi_n$ fixed for each $L$. A bound stated on $\En(L)$, for a fixed
$L$, concerns the realized $(\bm A,\bm Y)$ and, unless another set is named,
holds for all large $n$, uniformly over $\theta\in\Theta_n$, nodes, and dyads.

\begin{lem}[Posterior regularity]\label{app:A:lem:posterior}
Let Assumption \ref{assu:design} hold and fix $0\le\alpha<1$ and $L>0$.
The constants of $\En(L)$ can be chosen so that
$P(\En(L)^c\mid\bm X)\le C_Ln^{-L}$, parts
\ref{app:A:lem:posterior:a} to \ref{app:A:lem:posterior:d} hold on $\En(L)$ for all large $n$, and part~\ref{app:A:lem:posterior:e} holds for every configuration.
\begin{enumerate}
\item\label{app:A:lem:posterior:a}
$\|\widehat{\bm q}(\theta)-\bm q_0-\bm t(\gamma)\|_\infty=O(d_n^{-1/2}\varphi_n)$,
$\|\widehat{\bm A}(\theta)\|_\infty=O(\sqrt{\log n})$,
$\widehat\omega_{ij}(\theta)\in[\rho_n\varphi_n^{-1},\rho_n\varphi_n]$,
$\widehat p_{ij}(\theta)\le\rho_n\varphi_n$, and
$\sup_{\theta\in\Nn}\|\widehat{\bm A}(\theta)-\bm A\|_\infty=O(d_n^{-1/8}\varphi_n)$.
For every fixed integer $u\ge1$,
$\sup_{\gamma\in\Theta_\gamma}\max_{i\in J_u}|t_i(\gamma)|\le C_u$. For every
fixed $\nu>0$, uniformly over $\theta$ with $r_\gamma(\theta)\le n^{-\nu}$,
$\max_{i<j}(|\widehat\eta_{ij}(\theta)-\eta_{0,ij}|
 +|\widehat\omega_{ij}(\theta)/\omega_{0,ij}-1|)
 =O(\varphi_n[r_\gamma(\theta)+d_n^{-1/2}])$.
\item\label{app:A:lem:posterior:b}
For every fixed $r>0$, $M>0$, and integer $k\ge0$,
$E_\theta[(1+\|\bm a-\widehat{\bm A}(\theta)\|^k)1\{\|\bm q-\widehat{\bm q}(\theta)\|_\infty>r\}]=O(n^{-M})$,
so $E_\theta[|f(\bm a)|1_{\mathcal C_r(\theta)^c}]=O(n^{-M})$ whenever
$|f(\bm a)|\lesssim n^{m}(1+\|\bm a-\widehat{\bm A}(\theta)\|^k)$ for fixed $m$
and $k$.
\item\label{app:A:lem:posterior:c}
$\Var_\theta(f(\bm a))\lesssim d_n^{-1}\varphi_nE_\theta\|\nabla_af(\bm a)\|^2$
for every continuously differentiable $f$ with
$|f(\bm a)|+\|\nabla_af(\bm a)\|\le C_f\mathrm e^{c_f\|\bm a\|_\infty}$, where
$c_f$ is fixed and $C_f$ is polynomial in $n$.
\item\label{app:A:lem:posterior:d}
$\|E_\theta\bm q-\widehat{\bm q}(\theta)\|_\infty=O(d_n^{-1}\varphi_n)$,
$E_\theta\max_i|q_i-\widehat q_i(\theta)|^k\le(C\log n)^k\epsilon_n^{k/2}$
for every fixed integer $k\ge1$,
$\Var_\theta(w'\nabla_\beta\widetilde h_n)\lesssim(n/d_n)\varphi_n$ for unit
$w\in\R^{2(d_X+1)}$, and
$\|\nabla^2_{\gamma\beta'}\ell_n(\theta)\|\lesssim n\varphi_n$.
\item\label{app:A:lem:posterior:e}
For unit $v\in\R^{d_W}$ and $w$,
$E_\theta a_i^2\lesssim n^2$,
$|v'\nabla_\gamma\widetilde h_n|\lesssim n^2$, and
$\Var_\theta(w'\nabla_\beta\widetilde h_n)\lesssim n^3$.
\end{enumerate}
\end{lem}

By Lemma~\ref{app:A:lem:posterior}, proved in Section~\extref{sm:SA} of the
Online Appendix, the posterior mode tracks the shifted true node indices on
$\En(L)$ and the posterior concentrates about it, with variances of order
$\epsilon_n$ per node. All later proofs use it.

\begin{lem}[Completion off the high-probability events]\label{app:A:lem:completion}\label{app:A:convention}
Let Assumption~\ref{assu:design} hold and fix $0\le\alpha<1$, $L>0$, and $r>0$.
\begin{enumerate}
\item\label{app:A:lem:completion:a} A bound that holds on $\En(L)$ for all
$\theta\in\Theta_n$ at once also holds there at every random
$\widetilde\theta\in\Theta_n$, with $E_\theta F$ and $\mathbb D_n(\theta)$
formed at a fixed $\theta$ and then evaluated at $\widetilde\theta$, where they
are random variables by continuity in $\theta$.
\item\label{app:A:lem:completion:b} On $\En(L)$, the link variances
$\omega_{0,ij}$, $\widehat\omega_{ij}(\theta)$, and $\omega_{ij}$ on
$\mathcal C_r(\theta)$ lie in $[\rho_n\varphi_n^{-1},\rho_n\varphi_n]$, and the
corresponding probabilities satisfy $p_{ij}\le\rho_n\varphi_n$.
\item\label{app:A:lem:completion:c} Let $F$ be a function of $(\bm A,\bm Y)$,
possibly through posterior moments, and $b\ge0$ free of the configuration. If
$|F|\le bn^a$ for every configuration, or if $E_0[F^2\mid\bm X]\le b^2n^{2a}$,
then $E_0[|F|1_{\En(L)^c}\mid\bm X]$ is at most $C_Lbn^{a-L}$ or
$C_L^{1/2}bn^{a-L/2}$, respectively. Also,
$E_0[\mathrm e^{c\|\bm A\|_\infty}\mid\bm X]\le2n\mathrm e^{c^2/2}$ for $c\ge0$.
\end{enumerate}
\end{lem}

Lemma~\ref{app:A:lem:completion} completes bounds proved on $\En(L)$. In
part~\ref{app:A:lem:completion:c}, $L$ is chosen
after $a$, and the envelope comes from the crude bounds of
Lemma~\ref{app:A:lem:posterior}\ref{app:A:lem:posterior:e} or from a moment bound.
Proofs other than that of Lemma~\ref{app:A:lem:posterior} use
part~\ref{app:A:lem:completion:b} without citation.

\begin{proof}
Part~\ref{app:A:lem:completion:a} holds as $\En(L)$ does not depend on $\theta$.
Part~\ref{app:A:lem:completion:b} follows from
Lemma~\ref{app:A:lem:posterior}\ref{app:A:lem:posterior:a} and the logistic
comparison, as $|\eta_{ij}-\widehat\eta_{ij}|\le2r$ on $\mathcal C_r(\theta)$ and
$|\eta_{0,ij}-\log\rho_n|\lesssim\sqrt{\log n}$ on $\En(L)$ by the bounded design.
Part~\ref{app:A:lem:completion:c} follows from $P(\En(L)^c\mid\bm X)\le C_Ln^{-L}$
and the Cauchy--Schwarz (CS) inequality, and from
$\mathrm e^{c\|\bm A\|_\infty}\le\sum_i(\mathrm e^{cA_i}+\mathrm e^{-cA_i})$.
\end{proof}

\needspace{5\baselineskip}
\section{Identification and consistency}\label{app:B}

\subsection{Full rank of dyadic design}\label{app:B-1}

Let $G_n^u=\bm W'[\bm I_N-\bm B(\bm B'\bm B)^{-1}\bm B']\bm W$, the unweighted
counterpart of $\bm W'\bm\Omega_0\bm M_0\bm W$.

\begin{lem}[Design after deleting nodes]\label{app:B:lem:design}
For $J\subset\{1,\ldots,n\}$ with $|J|\geq3$ let $G_J^u$ be the counterpart
of $G_n^u$ from the dyads with both nodes in $J$. Under
Assumption~\ref{assu:design}, for each fixed $0\leq\alpha<1$ there are
fixed $c_w>0$ and $C_G<\infty$ with $P(G_n^u\succeq c_wn^2\bm I_{d_W})\to1$ and
$G_J^u\succeq G_n^u-C_Gn(n-|J|)\bm I_{d_W}$.
\end{lem}

Lemma~\ref{app:B:lem:design} says that the unweighted dyadic design has full
rank of order $n^2$ w.p.a.1, also after a small share of the nodes is deleted,
as Lemma~\ref{app:B:lem:separation}\ref{app:B:lem:separation:a} uses. With
Assumption~\ref{assu:design}\ref{enu:design} and $c_z=\lambda_{\min}(Q_z)/2$, it
gives $P(\Xn)\to1$ for the $\bm X$-measurable design event
$\Xn=\{G_n^u\succeq c_wn^2\bm I_{d_W}\}\cap\{\bm Z'\bm Z\succeq c_zn\bm I_{d_X+1}\}$.
A bound on $\Xn\cap\En(L)$ is read as one on $\En(L)$ and, as $\Xn$ has no
rate, stated as an $\Op$ or $\op$ bound or as holding w.p.a.1.

For a positive diagonal $\bm{\Omega}$, with $\bm{K}$ and $\bm{M}$ formed
from it as in Appendix~\ref{app:A:notation}, $\bm{M}\bm{W}v$ is the residual
of the weighted regression of $\bm{W}v$ on $\bm{B}$, so
\begin{equation}
 v'\bm{W}'\bm{\Omega}\bm{M}\bm{W}v
 =\min_{c\in\R^n}\sum_{i<j}\omega_{ij}(W_{ij}'v-c_i-c_j)^2,
 \label{app:B:eq:weighted-minimum}
\end{equation}
which equals $v'G_n^uv$ at $\bm{\Omega}=\bm{I}_N$.

\begin{proof}[Proof of Lemma \ref{app:B:lem:design}]
At $\bm\Omega=\bm I_N$ the minimum in \eqref{app:B:eq:weighted-minimum}
taken over $c\in\R^J$ on the dyads within $J$ is $v'G_J^uv$, and at
$\bm\Omega=\bm\Omega_0$ the minimum is $v'\bm\Psi_nv$ with
$\bm\Psi_n=\bm W'\bm\Omega_0\bm M_0\bm W\succeq0$, which is symmetric because
$\bm\Omega\bm M=\bm\Omega-\bm\Omega\bm B\bm K^{-1}\bm B'\bm\Omega$ is symmetric.

For the first claim, given $\bm X$ the $A_i$ are independent $N(0,1)$ and
$\eta_{0,ij}=\log\rho_n+b_{0,ij}+\sigma_{0,i}A_i+\sigma_{0,j}A_j$ with
$b_{0,ij}=\mu_0+W_{ij}'\gamma_0+(X_i+X_j)'\delta_0$ and
$|b_{0,ij}|+\sigma_{0,i}\lesssim1$ by Assumption \ref{assu:design}\ref{enu:design}.
As $\omega_{0,ij}\le\Lambda(\eta_{0,ij})\le \mathrm e^{\eta_{0,ij}}$, the first bound
below holds for every dyad by the Gaussian moment generating function. For
fixed $v$ the unweighted minimizer $c^u=(\bm B'\bm B)^{-1}\bm B'\bm Wv$ is
$\bm X$-measurable, and evaluating the criterion of
\eqref{app:B:eq:weighted-minimum} at $\bm\Omega=\bm\Omega_0$ and $c^u$
yields the second,
\[
 E_0[\omega_{0,ij}\mid\bm X]
 \le\rho_n\mathrm e^{b_{0,ij}+(\sigma_{0,i}^2+\sigma_{0,j}^2)/2}
 \le C_\omega\rho_n,\quad
 E_0[v'\bm\Psi_nv\mid\bm X]
 \le C_\omega\rho_n\,v'G_n^uv.
\]
As $\lambda_{\min}(\bm\Psi_n)\le v'\bm\Psi_nv$, letting $v$ run over a
countable dense subset of the unit sphere shows that
$E_0[\lambda_{\min}(\bm\Psi_n)\mid\bm X]\le
C_\omega\rho_n\lambda_{\min}(G_n^u)$ almost surely. Put
$\lambda_w=\lambda_{\min}(Q_w)>0$, $c_w=\lambda_w/(8C_\omega)$, the
$\bm X$-measurable event $\mathcal U_n=\{G_n^u\succeq c_wn^2\bm I_{d_W}\}$ and
$\mathcal W_n=\{\lambda_{\min}(\bm\Psi_n)\ge\lambda_wn^2\rho_n/2\}$. On
$\mathcal U_n^c$ the conditional Markov inequality, with
$\bm\Psi_n\succeq0$, implies
$P(\mathcal W_n\mid\bm X)\le2C_\omega c_w/\lambda_w=1/4$, so
$P(\mathcal W_n^c)\ge(3/4)P(\mathcal U_n^c)$. By Weyl's inequality and
Assumption \ref{assu:design}\ref{enu:dyadic-gram-matrix},
${|(n^2\rho_n)^{-1}\lambda_{\min}(\bm\Psi_n)-\lambda_w|}
\le\|(n^2\rho_n)^{-1}\bm\Psi_n-Q_w\|\pto0$, so $P(\mathcal W_n^c)\to0$ and
$P(\mathcal U_n^c)\le(4/3)P(\mathcal W_n^c)\to0$ for each fixed
$0\le\alpha<1$.

For the deletion bound fix $J$ with $m=|J|\ge3$ and $v\in\R^{d_W}$, and put
$f_{ij}=W_{ij}'v$ and $L_v=C_W\|v\|\ge|f_{ij}|$ (Assumption
\ref{assu:design}\ref{enu:design}). The within-$J$ normal equations
${(m-2)c_i+\sum_{a\in J}c_a=r_i}$, $r_i=\sum_{j\in J\setminus\{i\}}f_{ij}$,
sum over $i\in J$ to $(2m-2)\sum_{a\in J}c_a=\sum_{a\in J}r_a$, so
the within-$J$ minimizer is
$c_i=(m-2)^{-1}[r_i-(2m-2)^{-1}\sum_{a\in J}r_a]$, and $|r_i|\le(m-1)L_v$
implies $|c_i|\le(3m/2-1)L_v/(m-2)\le4L_v$, the ratio decreasing in
$m\ge3$. Extended by zero outside $J$, it leaves residuals
$|f_{ij}-c_i-c_j|\le5L_v$ on the $(n-m)(n+m-1)/2\le n(n-m)$ dyads not
within $J$, while the dyads within $J$ contribute $v'G_J^uv$. The full
unweighted minimum is at most this value, so
$v'G_n^uv\le v'G_J^uv+25C_W^2n(n-m)\|v\|^2$ for every $v$, that is
$G_J^u\succeq G_n^u-C_Gn(n-|J|)\bm I_{d_W}$ with $C_G=25C_W^2$, for every $J$
with $|J|\ge3$ and every design with all $\|W_{ij}\|\le C_W$.
\end{proof}

\subsection{Population separation bounds}\label{app:B-2}

\begin{lem}[Population separation bounds]\label{app:B:lem:separation}
Let Assumption~\ref{assu:design} hold, fix $0\leq\alpha<1$ and $L>4$,
let $g_{i,\beta}$ be the $N(z_i'\lambda_n,\sigma_i^2)$ density of $q_i$, and let
$\mathcal{G}_n(\beta)
 =\sum_{i=1}^n\log(g_{i,\beta}(q_{0,i})/g_{i,\beta_0}(q_{0,i}))$. Parts
\ref{app:B:lem:separation:a}--\ref{app:B:lem:separation:c} hold on $\Xn$ for all large $n$, with $c_\gamma$
and $c_\beta$ uniform.
\begin{enumerate}
\item\label{app:B:lem:separation:a} $-\nabla^2_{\gamma\gamma'}\ell_n(\theta)\succeq c_\gamma\,nd_n\bm I_{d_W}$
on $\En(L)$, and $\nabla^2_{\gamma\gamma'}\mathbb{D}_n(\theta)\succeq c_\gamma\,nd_n\bm I_{d_W}$.
\item\label{app:B:lem:separation:b} $\|\nabla^2_{\gamma\beta'}\mathbb{D}_n(\theta)\|
 \lesssim n\varphi_n$.
\item\label{app:B:lem:separation:c} $-E_0[\mathcal{G}_n(\beta)\mid\bm{X}]\geq c_\beta\,nr_\beta^2$
and $\mathbb{D}_n(\gamma_0,\beta)\geq\tfrac12c_\beta\,nr_\beta^2$ for every
$\beta\in\Theta_{\beta,n}$, and
$\sup_{\beta\in\Theta_{\beta,n}}|\ell_n(\gamma_0,\beta)-\ell_n(\theta_{0,n})
 -\mathcal{G}_n(\beta)|\lesssim nd_n^{-1/2}\varphi_n$ on $\En(L)$.
\item\label{app:B:lem:separation:d} $\sup_{\beta\in\Theta_{\beta,n}}
 |\mathcal{G}_n(\beta)-E_0[\mathcal{G}_n(\beta)\mid\bm{X}]|
 =\Op(n^{1/2}\varphi_n)$.
\end{enumerate}
\end{lem}

Lemma~\ref{app:B:lem:separation} bounds the curvature of $\mathbb D_n$ in
$\gamma$ below at order $nd_n$, its cross derivative above at order
$n\varphi_n$, and its growth in $\beta$ at $\gamma_0$ below at order $nr_\beta^2$.
These bounds give Theorem~\ref{thm:identification}, and their realized
versions give Lemma~\ref{app:B:lem:localization}.

\begin{proof}[Proof of Lemma \ref{app:B:lem:separation}]
Part~\ref{app:B:lem:separation:a}. Fix $\theta\in\Theta_n$ and a unit $v\in\R^{d_W}$. By
\eqref{app:A:eq:node-derivatives} the $\gamma\gamma$ block of
\eqref{app:A:eq:louis} is
$-\nabla^2_{\gamma\gamma'}\ell_n(\theta)
 =E_\theta[\bm W'\bm\Omega\bm W]-\Var_\theta(\bm W'(\bm Y-\bm p))$. For
$f=v'\bm W'(\bm Y-\bm p)$, $\nabla_qf=-\bm B'\bm\Omega\bm Wv$, so the
BL inequality \eqref{app:A:eq:BL} with $(\bm K+\bm S^{-2})^{-1}\preceq\bm K^{-1}$ implies
$\Var_\theta(f)\leq E_\theta[v'\bm W'\bm\Omega\bm B\bm K^{-1}\bm B'\bm\Omega\bm Wv]$,
and by $\bm\Omega\bm M=\bm\Omega-\bm\Omega\bm B\bm K^{-1}\bm B'\bm\Omega$ and
\eqref{app:B:eq:weighted-minimum},
$-v'\nabla^2_{\gamma\gamma'}\ell_n(\theta)\,v
 \geq E_\theta[v'\bm W'\bm\Omega\bm M\bm Wv]\geq0$ at every configuration of the data.

Fix an integer $u\geq1$ with $2\mathrm e^{-u^2/2}\leq\min\{1/4,c_w/(2C_G)\}$. On
$\Xn\cap\En(L)$ and for $n\geq\mathrm e^{u^2}$, $|J_u^c|\leq2n\mathrm e^{-u^2/2}\leq n/4$ by the count clause of $\En(L)$.
As $q_{0,i}=-(\alpha/2)\log n+\mu_0/2+X_i'\delta_0+\sigma_{0,i}A_i$ with
$|A_i|\leq u$ on $J_u$, the mode bound and the bound
$\max_{i\in J_u}|t_i(\gamma)|\leq C_u$ of Lemma
\ref{app:A:lem:posterior}\ref{app:A:lem:posterior:a}, and $d_n^{-1/2}\varphi_n\to0$ imply
$|\widehat q_i(\theta)+(\alpha/2)\log n|\leq C_u'$ for $i\in J_u$,
$\theta\in\Theta_n$, and $n\geq n_0$. On the cube $\mathcal C_1(\theta)$,
$\eta_{ij}=-\alpha\log n+b_{ij}$ with $|b_{ij}|\leq C_u''$ for $i,j\in J_u$,
so ${\omega_{ij}=\rho_n\mathrm e^{b_{ij}}(1+\rho_n\mathrm e^{b_{ij}})^{-2}\geq c_u\rho_n}$
with $c_u=\mathrm e^{-C_u''}(1+\mathrm e^{C_u''})^{-2}$. Dropping the summands of
\eqref{app:B:eq:weighted-minimum} with a node outside $J_u$ and using Lemma
\ref{app:B:lem:design}, with $|J_u|\geq3n/4\geq3$ and
$G_n^u\succeq c_wn^2\bm I_{d_W}$ on $\Xn$, yields on $\mathcal C_1(\theta)$
\[
 v'\bm W'\bm\Omega\bm M\bm Wv
 \geq c_u\rho_n\,v'G_{J_u}^uv
 \geq c_u\rho_n(c_wn^2-C_Gn|J_u^c|)
 \geq\tfrac12c_uc_w\,nd_n.
\]
The integrand is nonnegative and
$\pi_\theta(\mathcal C_1(\theta)^c)=O(n^{-M})$ by Lemma
\ref{app:A:lem:posterior}\ref{app:A:lem:posterior:b}, so
$-\nabla^2_{\gamma\gamma'}\ell_n(\theta)\succeq\tfrac14c_uc_w\,nd_n\bm I_{d_W}$ on
$\Xn\cap\En(L)$. Given $\bm X$, $\mathbb D_n$ is
a finite sum over networks, so
$\nabla^2_{\gamma\gamma'}\mathbb D_n(\theta)
 =E_0[-\nabla^2_{\gamma\gamma'}\ell_n(\theta)\mid\bm X]$, and restricting
the positive semidefinite integrand to $\En(L)$, with
$P(\En(L)\mid\bm X)\geq1-C_Ln^{-L}\geq1/2$, proves part~\ref{app:B:lem:separation:a} with
$c_\gamma=c_uc_w/8$.

Part~\ref{app:B:lem:separation:b}. The mixed derivatives in \eqref{app:A:eq:node-derivatives}
vanish, so by \eqref{app:A:eq:louis}
$\nabla^2_{\gamma\beta'}\ell_n(\theta)
 =\Cov_\theta(\nabla_\gamma\widetilde h_n,\nabla_\beta\widetilde h_n)$, whose
norm is $\lesssim n\varphi_n$ on $\En(L)$ by Lemma
\ref{app:A:lem:posterior}\ref{app:A:lem:posterior:d} and $\lesssim n^{7/2}$
for every configuration by the CS inequality and Lemma
\ref{app:A:lem:posterior}\ref{app:A:lem:posterior:e}. Since
$\nabla^2_{\gamma\beta'}\mathbb D_n
 =-E_0[\nabla^2_{\gamma\beta'}\ell_n\mid\bm X]$, part~\ref{app:B:lem:separation:b}
follows by the first bound of
Lemma~\ref{app:A:lem:completion}\ref{app:A:lem:completion:c}.

Part~\ref{app:B:lem:separation:c}. Fix $\beta\in\Theta_{\beta,n}$ and, for
$s\in[0,1]$, put $\beta_s=\beta_0+s(\beta-\beta_0)=(\lambda_s',\varsigma_s')'$
and $\theta_s=(\gamma_0',\beta_s')'$, let $g_\beta=\prod_ig_{i,\beta}$ and
$g_0=g_{\beta_0}$, and write
$m_{i,s}=z_i'\lambda_s$, $\sigma_{i,s}=\mathrm e^{z_i'\varsigma_s}$,
$m_{0,i}=m_{i,0}$, $\Delta m_i=z_i'(\lambda_n-\lambda_{0,n})$, and
$\xi_i=z_i'(\varsigma-\varsigma_0)$. By the bounded design and the compact
convex $\Theta_n$, $|\Delta m_i|+|\xi_i|\lesssim r_\beta$,
$c\leq\sigma_{i,s}\leq C$, and $\theta_s\in\Theta_n$. Let
$\mathcal G_n(\bm q;\beta)=\sum_i\log(g_{i,\beta}(q_i)/g_{i,\beta_0}(q_i))$,
so that $\mathcal G_n(\beta)=\mathcal G_n(\bm q_0;\beta)$, and let
$F_s(\bm q)=\partial_s\log g_{\beta_s}(\bm q)$ at fixed $\bm q$, so that
$\int_0^1F_s\,ds=\mathcal G_n(\cdot\,;\beta)$ and
$F_s(\bm q)=\sum_i\sigma_{i,s}^{-2}[\Delta m_i(q_i-m_{i,s})
 +\xi_i(q_i-m_{i,s})^2]-\sum_i\xi_i$. Since $m_{i,s}-m_{0,i}=s\Delta m_i$
carries no intercept drift,
\begin{equation}
 \|\nabla_qF_s(\bm q)\|^2
 \lesssim r_\beta^2\Big[n+\sum_{i=1}^n(q_i-m_{0,i})^2\Big]
 \quad\text{for all }s\in[0,1]\text{ and }\bm q\in\R^n.
 \label{app:B:eq:path-gradient}
\end{equation}

At $\gamma=\gamma_0$ and in $\bm q$ coordinates,
$\exp(\widetilde h_n(\bm q;\theta_u))$ is $g_{\beta_u}(\bm q)$ times the
network factor $\exp(\sum_{i<j}[Y_{ij}\eta_{ij}-\mathrm b(\eta_{ij})])$ with
$\eta_{ij}=W_{ij}'\gamma_0+q_i+q_j$, which does not depend on $u$, while in
$\bm a$ coordinates it would. Hence
$\partial_u\widetilde h_n(\bm q;\theta_u)=F_u(\bm q)$, and differentiating
${\ell_n(\theta_u)=\log\int\exp(\widetilde h_n(\bm q;\theta_u))\,d\bm q}$ and
the posterior density
$\pi_{\theta_u}(\bm q)=\exp(\widetilde h_n(\bm q;\theta_u)-\ell_n(\theta_u))$
in $u$, under the integral sign as for \eqref{app:A:eq:louis}, yields
\[
 \partial_u\ell_n(\theta_u)=E_{\theta_u}F_u
 \quad\text{and}\quad
 \partial_u\pi_{\theta_u}(\bm q)
 =\pi_{\theta_u}(\bm q)\,[F_u(\bm q)-E_{\theta_u}F_u].
\]
The first identity is Fisher's identity along the path, and it integrates to
$\ell_n(\gamma_0,\beta)-\ell_n(\theta_{0,n})=\int_0^1E_{\theta_s}F_s\,ds$. For
fixed $s$, multiplying the second by $F_s(\bm q)$ and integrating over
$\bm q$, with the same domination, shows that the posterior mean of $F_s$
moves along the path as
$\partial_uE_{\theta_u}F_s=\Cov_{\theta_u}(F_s,F_u)$, which at $u=s$ is the
variance term of \eqref{app:A:eq:louis} in the direction of the path. Hence
$E_{\theta_s}F_s=E_{\theta_{0,n}}F_s+\int_0^s\Cov_{\theta_u}(F_s,F_u)\,du$,
and integrating over $s$ with ${\int_0^1F_s\,ds=\mathcal G_n(\cdot\,;\beta)}$~yields
\[
 \ell_n(\gamma_0,\beta)-\ell_n(\theta_{0,n})
 =E_{\theta_{0,n}}\mathcal G_n(\bm q;\beta)+\mathcal V_n(\beta),
 \quad
 \mathcal V_n(\beta)=\int_0^1\!\!\int_0^s\Cov_{\theta_u}(F_s,F_u)\,du\,ds.
\]
At the truth $\pi_{\theta_{0,n}}$ is the conditional law of $\bm q_0$ given the
network and the design, so by the tower identity \eqref{app:A:eq:tower},
$E_0[E_{\theta_{0,n}}\mathcal G_n(\bm q;\beta)\mid\bm X]
 =E_0[\mathcal G_n(\beta)\mid\bm X]$, applied to the whole conditional
expectation before $\En(L)$ enters because $\En(L)$ restricts the realized
$\bm A$. Hence
$\mathbb D_n(\gamma_0,\beta)
 =-E_0[\mathcal G_n(\beta)\mid\bm X]-E_0[\mathcal V_n(\beta)\mid\bm X]$ for every $\beta\in\Theta_{\beta,n}$.

On $\En(L)$, under $\pi_{\theta_u}$,
$q_i-m_{0,i}=(q_i-\widehat q_i)+u\Delta m_i+\sigma_{i,u}\widehat A_i(\theta_u)$
with $\|\widehat{\bm A}(\theta_u)\|_\infty=O(\sqrt{\log n})$ by Lemma
\ref{app:A:lem:posterior}\ref{app:A:lem:posterior:a}, so the bracket in \eqref{app:B:eq:path-gradient}
is $O(n\log n)$ on $\mathcal C_1(\theta_u)$ and
$O(n\log n)(1+\|\bm a-\widehat{\bm A}(\theta_u)\|^2)$ off it. In the
coordinates $\bm a$ of $\theta_u$, $F_s$ is a quadratic polynomial with
$|F_s|+\|\nabla_aF_s\|\lesssim n\mathrm e^{\|\bm a\|_\infty}$ and
$\nabla_aF_s=\bm S\nabla_qF_s$ with $\bm S$ at $\theta_u$, so Lemma
\ref{app:A:lem:posterior}\ref{app:A:lem:posterior:c} yields
$\Var_{\theta_u}(F_s)\lesssim d_n^{-1}\varphi_nE_{\theta_u}\|\nabla_qF_s\|^2$,
which is $\lesssim(n/d_n)\varphi_n\,r_\beta^2$ by
\eqref{app:B:eq:path-gradient}, with Lemma
\ref{app:A:lem:posterior}\ref{app:A:lem:posterior:b} for the part off the
cube. For every
configuration, by the BL inequality \eqref{app:A:eq:BL} with
$(\bm K+\bm S^{-2})^{-1}\preceq\bm S^2\preceq C\bm I_n$,
$(q_i-m_{0,i})^2\lesssim1+a_i^2$, and $E_{\theta_u}a_i^2\lesssim n^2$ (Lemma
\ref{app:A:lem:posterior}\ref{app:A:lem:posterior:e}),
$\Var_{\theta_u}(F_s)\lesssim n^3r_\beta^2$. Both bounds are uniform over
$s,u\in[0,1]$ and $\beta\in\Theta_{\beta,n}$, and the CS inequality carries them
to $\mathcal V_n(\beta)$, so the first bound of
Lemma~\ref{app:A:lem:completion}\ref{app:A:lem:completion:c}, with
$b=r_\beta^2$, yields
$|E_0[\mathcal V_n(\beta)\mid\bm X]|\lesssim(n/d_n)\varphi_n\,r_\beta^2$.
Given $\bm X$ the $q_{0,i}$ are independent with densities $g_{i,\beta_0}$,
and $h(\xi)=\xi+(\mathrm e^{-2\xi}-1)/2$ has $h(0)=h'(0)=0$ and
$h''(\xi)=2\mathrm e^{-2\xi}\geq2\mathrm e^{-2C}$ for $|\xi|\leq C$, so on
$\{\bm Z'\bm Z\succeq c_zn\bm I_{d_X+1}\}$
\[
 -E_0[\mathcal G_n(\beta)\mid\bm X]=\KL(g_0\|g_\beta)
 =\sum_{i=1}^n\Big[h(\xi_i)+\frac{\Delta m_i^2}{2\sigma_{i,1}^2}\Big]
 \gtrsim\sum_{i=1}^n(\xi_i^2+\Delta m_i^2)\geq c_\beta\,nr_\beta^2,
\]
hence $\mathbb D_n(\gamma_0,\beta)
 \geq(c_\beta-C\varphi_n/d_n)\,nr_\beta^2
 \geq\tfrac12c_\beta\,nr_\beta^2$ for all large $n$.

For the realized bound,
\[
 F_s(\bm q)-F_s(\bm q_0)=\sum_i\sigma_{i,s}^{-2}
 \{[\Delta m_i+2\xi_i(\sigma_{0,i}A_i-s\Delta m_i)](q_i-q_{0,i})
 +\xi_i(q_i-q_{0,i})^2\}.
\]
On $\En(L)$, Lemma
\ref{app:A:lem:posterior}\ref{app:A:lem:posterior:a} with $\bm t(\gamma_0)=0$ and the mean-mode
bound of Lemma \ref{app:A:lem:posterior}\ref{app:A:lem:posterior:d} imply
$\max_i|E_{\theta_s}q_i-q_{0,i}|\lesssim d_n^{-1/2}\varphi_n$. The same mode
bound with the maximum moments of Lemma \ref{app:A:lem:posterior}\ref{app:A:lem:posterior:d} bounds
$\max_iE_{\theta_s}(q_i-q_{0,i})^2$ by $Cd_n^{-1}\varphi_n$. With
$\|\bm A\|_\infty\lesssim\sqrt{\log n}$ and $r_\beta\lesssim1$, it follows that
$|E_{\theta_s}F_s-F_s(\bm q_0)|\lesssim r_\beta\sum_i(1+|A_i|)\,
 d_n^{-1/2}\varphi_n\lesssim nd_n^{-1/2}\varphi_n$ uniformly over $s$ and
$\beta$. As
$\ell_n(\gamma_0,\beta)-\ell_n(\theta_{0,n})=\int_0^1E_{\theta_s}F_s\,ds$ and
$\mathcal G_n(\beta)=\int_0^1F_s(\bm q_0)\,ds$, integrating over $s$ proves the
realized bound.

Part~\ref{app:B:lem:separation:d}. Given $\bm X$ the $A_i$ are independent $N(0,1)$, and
$q_{0,i}-z_i'\lambda_n=\sigma_{0,i}A_i-\Delta m_i$ with the mean computed for part~\ref{app:B:lem:separation:c}
implies
$\mathcal G_n(\beta)-E_0[\mathcal G_n(\beta)\mid\bm X]=\sum_i\chi_i(\beta)$
with ${\chi_i(\beta)=\sigma_{0,i}\sigma_{i,1}^{-2}\Delta m_i\,A_i
 +\tfrac12(1-\mathrm e^{-2\xi_i})(A_i^2-1)}$. As the intercept drift cancels from
$\Delta m_i$ and ${\beta-\beta_0}$ ranges over a fixed compact set,
$\|\chi_i(\beta)\|_{\psi_1}\lesssim1$ and
$|\chi_i(\beta)-\chi_i(\beta')|\lesssim\|\beta-\beta'\|(1+A_i^2)$. Bernstein's
inequality \citep[Theorem 2.8.1]{Vershynin2018} and a union bound over a
grid $\mathcal B_n$ of mesh $n^{-1}$ in $\Theta_{\beta,n}$, with
$|\mathcal B_n|\lesssim n^{2(d_X+1)}$, bound
$\max_{\beta\in\mathcal B_n}|\sum_i\chi_i(\beta)|$ by $C_1\sqrt{n\log n}$
with conditional probability at least
$1-Cn^{2(d_X+1)-cC_1^2}\geq1-Cn^{-1}$ for $C_1$ large and $n\geq n_0$, and
Lipschitz interpolation between grid points adds
$O(n^{-1}\sum_i(1+A_i^2))=\Op(1)$, so the supremum is
$\Op(\sqrt{n\log n})=\Op(n^{1/2}\varphi_n)$.
\end{proof}

\subsection{Localization of near-maximizers}\label{sec:app-b-3}

For $F$ twice continuously differentiable on an open set containing
$\Theta_n$, by Taylor's formula
along the second segment and the fundamental theorem of calculus along the
first,
\begin{align}
 F(\theta)-F(\theta_{0,n})
 ={}&[F(\gamma_0,\beta)-F(\theta_{0,n})]
   +(\gamma-\gamma_0)'\nabla_\gamma F(\gamma_0,\beta)\notag\\
 &+\int_0^1(1-s)\,(\gamma-\gamma_0)'
   \nabla^2_{\gamma\gamma'}F(\gamma_0+s(\gamma-\gamma_0),\beta)\,
   (\gamma-\gamma_0)\,ds,\quad\text{and}\notag\\
 \nabla_\gamma F(\gamma_0,\beta)
 ={}&\nabla_\gamma F(\theta_{0,n})
   +\int_0^1\nabla^2_{\gamma\beta'}F(\gamma_0,\beta_0+t(\beta-\beta_0))\,
   (\beta-\beta_0)\,dt,
 \label{app:B:eq:two-segment}
\end{align}
the path staying in the convex product $\Theta_n$. It is used for
$F=\mathbb{D}_n$, with $\nabla F(\theta_{0,n})=0$, and for $F=\ell_n$. Here
$\beta$ lies in the section $\Theta_{\beta,n}=\{\beta:(\gamma_0',\beta')'\in\Theta_n\}$
of $\Theta_n$ at $\gamma_0$.

\begin{lem}[Localization of near-maximizers]\label{app:B:lem:localization}
Let Assumption~\ref{assu:design} hold and fix $0\leq\alpha<1$. There
are fixed $C_\star<\infty$ and $n_0$, events $\mathcal{L}_n$ with
$P(\mathcal{L}_n)\to1$, and a nonnegative random variable
$B_n=\Op(nd_n^{-1/2}\varphi_n)$,
such that for $n\geq n_0$, on $\mathcal{L}_n$,
\[
 nd_n\,r_\gamma(\theta)^2+n\,r_\beta(\theta)^2
 \leq C_\star[\ell_n(\theta_{0,n})-\ell_n(\theta)+B_n]
 \quad\text{for every }\theta\in\Theta_n.
\]
Consequently, if $\kappa_n\geq0$ is a random variable and
$\widetilde{\theta}_n$ is a measurable random element of $\Theta_n$ with
$\ell_n(\widetilde{\theta}_n)\geq\ell_n(\theta_{0,n})-\kappa_n$
w.p.a.1, then
$nd_n\,r_\gamma(\widetilde{\theta}_n)^2+n\,r_\beta(\widetilde{\theta}_n)^2
 \leq C_\star(\kappa_n+B_n)$ w.p.a.1. If moreover
$\kappa_n=\Op(nd_n^{-1/2}\varphi_n)$, then
$\|\widetilde{\theta}_n-\theta_{0,n}\|=\Op(d_n^{-1/4}\varphi_n)$ and
$\widetilde{\theta}_n\in\Nn$ w.p.a.1.
\end{lem}

Lemma~\ref{app:B:lem:localization} says that a parameter value whose
log-likelihood comes within $\kappa_n$ of its value at $\theta_{0,n}$ lies near
$\theta_{0,n}$. It yields the consistency and localization of the MILE, with $\kappa_n=0$, and of
the LMILE in Theorems~\ref{thm:identification} to~\ref{thm:lmile}.

The proof uses the dyadic score at the truth,
\begin{equation}
 \|\nabla_\gamma\ell_n(\theta_{0,n})\|=\Op((nd_n)^{1/2}).
 \label{app:B:eq:score-truth}
\end{equation}
By Fisher's identity,
$\nabla_\gamma\ell_n(\theta_{0,n})=E_{\theta_{0,n}}[\bm{W}'(\bm{Y}-\bm{p})]$,
so Jensen's inequality under $\pi_{\theta_{0,n}}$, the tower identity
\eqref{app:A:eq:tower} at the truth, the conditional independence of the edges given $(\bm{A},\bm{X})$,
and $\omega_{0,ij}\leq \mathrm e^{\eta_{0,ij}}$ with the Gaussian moment generating
function yield
\[
 E_0[\|\nabla_\gamma\ell_n(\theta_{0,n})\|^2\mid\bm{X}]
 \leq E_0[\|\bm{W}'\bm{e}\|^2\mid\bm{X}]
 =\sum_{i<j}\|W_{ij}\|^2E_0[\omega_{0,ij}\mid\bm{X}]
 \lesssim n^2\rho_n=nd_n,
\]
and \eqref{app:B:eq:score-truth} follows by Markov's inequality.

\begin{proof}[Proof of Lemma \ref{app:B:lem:localization}]
Fix $L>4$, put $\mathcal{L}_n=\Xn\cap\En(L)$, so that
$P(\mathcal{L}_n^c)\to0$,
and let $n_0$ be such that Lemma~\ref{app:A:lem:posterior}\ref{app:A:lem:posterior:a}--\ref{app:A:lem:posterior:d} and
Lemma~\ref{app:B:lem:separation}\ref{app:B:lem:separation:a} and \ref{app:B:lem:separation:c} hold for $n\geq n_0$, with
constants $c_\gamma$ and $c_\beta$ as there. For
$\theta=(\gamma',\beta')'\in\Theta_n$, \eqref{app:B:eq:two-segment} holds
with $F=\ell_n$, twice continuously differentiable for every configuration,
and every bound below holds on $\mathcal{L}_n$ for $n\geq n_0$
simultaneously for all $\theta\in\Theta_n$. With $S_n=\nabla_\gamma\ell_n(\theta_{0,n})$,
$V_n=\sup_{\beta\in\Theta_{\beta,n}}
 |\mathcal{G}_n(\beta)-E_0[\mathcal{G}_n(\beta)\mid\bm{X}]|$, the
conditional expectation formed at a fixed $\beta$, and
$\gamma_s=\gamma_0+s(\gamma-\gamma_0)$, the three terms of
\eqref{app:B:eq:two-segment} satisfy
\begin{align}
 \ell_n(\gamma_0,\beta)-\ell_n(\theta_{0,n})
 &\leq-c_\beta\,nr_\beta^2+V_n+C_1nd_n^{-1/2}\varphi_n,\notag\\
 (\gamma-\gamma_0)'\nabla_\gamma\ell_n(\gamma_0,\beta)
 &\leq r_\gamma\|S_n\|+C_2n\varphi_n\,r_\gamma r_\beta,
 \quad\text{and}\notag\\
 \int_0^1(1-s)\,(\gamma-\gamma_0)'\nabla^2_{\gamma\gamma'}
  \ell_n(\gamma_s,\beta)(\gamma-\gamma_0)\,ds
 &\leq-\tfrac12c_\gamma\,nd_nr_\gamma^2,
 \label{app:B:eq:realized}
\end{align}
the first by Lemma~\ref{app:B:lem:separation}\ref{app:B:lem:separation:c}, with
$E_0[\mathcal{G}_n(\beta)\mid\bm{X}]\leq-c_\beta\,nr_\beta^2$ on $\Xn$
and $|\ell_n(\gamma_0,\beta)-\ell_n(\theta_{0,n})-\mathcal{G}_n(\beta)|
\leq C_1nd_n^{-1/2}\varphi_n$ on $\En(L)$, the
second by the second identity in \eqref{app:B:eq:two-segment} and the bound
$\|\nabla^2_{\gamma\beta'}\ell_n\|\leq C_2n\varphi_n$ of
Lemma~\ref{app:A:lem:posterior}\ref{app:A:lem:posterior:d}, and the third by
Lemma~\ref{app:B:lem:separation}\ref{app:B:lem:separation:a}. By Young's inequality,
$r_\gamma\|S_n\|\leq\tfrac18c_\gamma\,nd_nr_\gamma^2+2\|S_n\|^2/(c_\gamma\,nd_n)$ and
$C_2n\varphi_n\,r_\gamma r_\beta
 \leq\tfrac18c_\gamma\,nd_nr_\gamma^2+[2C_2^2\varphi_n^2/(c_\gamma\,d_n)]nr_\beta^2$,
and we enlarge $n_0$ so that $2C_2^2\varphi_n^2/(c_\gamma\,d_n)\leq c_\beta/2$,
using $\varphi_n^2/d_n=n^{-(1-\alpha)+o(1)}$. With
$B_n=V_n+C_1nd_n^{-1/2}\varphi_n+2\|S_n\|^2/(c_\gamma\,nd_n)$, the sum of the
three lines of \eqref{app:B:eq:realized} becomes
$\tfrac14c_\gamma\,nd_nr_\gamma^2+\tfrac12c_\beta\,nr_\beta^2
 \leq\ell_n(\theta_{0,n})-\ell_n(\theta)+B_n$ on $\mathcal{L}_n$ for every
$\theta\in\Theta_n$, which is the separation inequality of the lemma with
$C_\star=\max\{4/c_\gamma,2/c_\beta\}$. The variable $B_n$ does not depend on
$\theta$, $V_n=\Op(n^{1/2}\varphi_n)$ by
Lemma~\ref{app:B:lem:separation}\ref{app:B:lem:separation:d}, and $\|S_n\|^2/(nd_n)=\Op(1)$ by
\eqref{app:B:eq:score-truth}, so $B_n=\Op(nd_n^{-1/2}\varphi_n)$ because
$n^{1/2}\leq nd_n^{-1/2}$.

Holding simultaneously for all $\theta$, the separation inequality holds at
$\widetilde{\theta}_n(\omega)$
for every $\omega\in\mathcal{L}_n$, and with
$\ell_n(\widetilde{\theta}_n)\geq\ell_n(\theta_{0,n})-\kappa_n$ it implies
the bound $C_\star(\kappa_n+B_n)$, with measurability making both sides
random variables. If $\kappa_n=\Op(nd_n^{-1/2}\varphi_n)$, dividing by
$n$ and using $d_n\geq1$ shows that
$\|\widetilde{\theta}_n-\theta_{0,n}\|^2
 =r_\gamma(\widetilde{\theta}_n)^2+r_\beta(\widetilde{\theta}_n)^2
 =\Op(d_n^{-1/2}\varphi_n)$, so
$\|\widetilde{\theta}_n-\theta_{0,n}\|=\Op(d_n^{-1/4}\varphi_n)$, and
$d_n^{-1/4}\varphi_n/d_n^{-1/8}=d_n^{-1/8}\varphi_n
 =n^{-(1-\alpha)/8+o(1)}\to0$ implies $\widetilde{\theta}_n\in\Nn$
w.p.a.1.
\end{proof}

\subsection{Proof of Theorem~\ref{thm:identification}}\label{app:B:identification}

The MILE and the LMILE are any measurable maximizers of $\ell_n$ and
$\ell_n^*$ over $\Theta_n$, which exist by continuity in $\theta$ on the compact
$\Theta_n$ and measurability in the data,
and suprema over $\Theta_n$ are measurable. The proofs use them only through
$\ell_n(\widehat\theta_n)\ge\ell_n(\theta_{0,n})$,
$\ell_n^*(\widehat\theta_n^*)\ge\ell_n^*(\theta_{0,n})$, membership of
$\Theta_n$, and the first-order conditions on $\Nn$, so the results also hold
for measurable maximizers over the search sets of footnote~\ref{fn:search}, with the maximizer
set to $\theta_{0,n}$ where the search set is not contained in $\Theta_n$.

\begin{proof}[Proof of Theorem \ref{thm:identification}]
Fix $L>4$ and let $n_0$ be such that Lemma~\ref{app:B:lem:separation}\ref{app:B:lem:separation:a}
to \ref{app:B:lem:separation:c} hold on $\Xn$ for $n\geq n_0$, with constants $c_\gamma$,
$c_\beta$, and $C$, so the population bounds below hold on $\Xn$ for $n\geq n_0$, that is, w.p.a.1.
Given $\bm X$, let $f_\theta(\bm y)>0$ be the probability under $\theta$ of
the configuration $\bm y$ with the node effects integrated out, so
$\ell_n(\theta)=\log f_\theta(\bm Y)$ and
$\mathbb D_n(\theta)=\KL(f_{\theta_{0,n}}\|f_\theta)\geq0$ is a finite sum
over the $2^N$ configurations, twice continuously differentiable by the
Gaussian domination behind \eqref{app:A:eq:louis}, with minimum zero at the
interior point $\theta_{0,n}$ (Assumption~\ref{assu:design}\ref{enu:parameter-space}), so
$\nabla\mathbb D_n(\theta_{0,n})=0$.

Fix $\theta=(\gamma',\beta')'\in\Theta_n$ and apply
\eqref{app:B:eq:two-segment} with $F=\mathbb D_n$, which has no constant
or score term at the truth. On the first segment,
$\mathbb D_n(\gamma_0,\beta)\geq\tfrac12c_\beta\,nr_\beta^2$ by
Lemma~\ref{app:B:lem:separation}\ref{app:B:lem:separation:c}. Along it,
$\|\nabla^2_{\gamma\beta'}\mathbb D_n\|\leq Cn\varphi_n$ by
Lemma~\ref{app:B:lem:separation}\ref{app:B:lem:separation:b}, so the second identity in \eqref{app:B:eq:two-segment} and the CS inequality bound the linear
term below by $-Cn\varphi_n\,r_\gamma r_\beta$. Along the second segment,
Lemma~\ref{app:B:lem:separation}\ref{app:B:lem:separation:a} and $\int_0^1(1-s)\,ds=1/2$ bound the
integral remainder below by $\tfrac12c_\gamma\,nd_nr_\gamma^2$. In the normalized
coordinates $u=(nd_n)^{1/2}r_\gamma$ and $v=n^{1/2}r_\beta$, where
$n\varphi_n\,r_\gamma r_\beta=d_n^{-1/2}\varphi_n\,uv$, the three bounds
and $k_nuv\leq\tfrac14c_\gamma\,u^2+(k_n^2/c_\gamma)v^2$, with
$k_n=Cd_n^{-1/2}\varphi_n=n^{-(1-\alpha)/2+o(1)}$, imply
\[
 \mathbb D_n(\theta)\geq\tfrac12c_\gamma\,u^2-k_nuv+\tfrac12c_\beta v^2
 \geq\tfrac14c_\gamma\,u^2+\Big(\tfrac12c_\beta-\frac{k_n^2}{c_\gamma}\Big)v^2
 \geq c_\star(n^2\rho_n\,r_\gamma^2+n\,r_\beta^2),
\]
with $c_\star=\tfrac14\min\{c_\gamma,c_\beta\}$, $u^2=n^2\rho_nr_\gamma^2$, and
$v^2=nr_\beta^2$, once $n_0$ is enlarged so that
$k_n^2\leq\tfrac14c_\gamma\,c_\beta$. Hence every $\theta\neq\theta_{0,n}$ in $\Theta_n$ has
$\mathbb D_n(\theta)>0$, so $\theta_{0,n}$ is the unique maximizer of
$E_0[\ell_n(\theta)\mid\bm X]$ over $\Theta_n$, and a parameter in
$\Theta_n$ generating the true marginal network law has
$f_\theta=f_{\theta_{0,n}}$, hence $\mathbb D_n(\theta)=0$ and
$\theta=\theta_{0,n}$.

For consistency, the MILE maximizes $\ell_n$ over $\Theta_n$, which contains
$\theta_{0,n}$, so Lemma~\ref{app:B:lem:localization} with $\kappa_n=0$ yields
$\|\widehat{\theta}_n-\theta_{0,n}\|=\Op(d_n^{-1/4}\varphi_n)=\op(1)$ for
each fixed $\alpha<1$.
\end{proof}

\section{Asymptotic normality of the MILE}\label{app:C}

\subsection{The score at the truth}\label{app:C:score}

Here $\bm{p}(\bm{a})$, $\bm{\Omega}(\bm{a})$, $\bm{K}(\bm{a})$, and
$\bm{M}(\bm{a})$ are as in Appendix~\ref{app:A:notation} at
$(\bm{a};\theta_{0,n})$,
$\bm{\Xi}(\bm{a})=\bm{K}(\bm{a})^{-1}\bm{B}'\bm{\Omega}(\bm{a})\bm{W}$, so
$\bm{M}(\bm{a})\bm{W}=\bm{W}-\bm{B}\bm{\Xi}(\bm{a})$ and
$\bm{B}'\bm{\Omega}(\bm{a})\bm{M}(\bm{a})\bm{W}=0$, and
$[\operatorname{div}\bm{F}(\bm{a})]_m=\sum_i\partial_{a_i}F_{im}(\bm{a})$ for
$n\times d_W$ matrices $\bm{F}$.

\begin{lem}[Projection bounds]\label{app:C:lem:projection}
Let Assumption~\ref{assu:design} hold and fix $0\le\alpha<1$ and \mbox{$C_1>0$}. For every
$\bm a\in\R^n$, the envelope bound
\[
 \|\bm\Xi(\bm a)\|_F+\max_k\|\partial_{a_k}\bm\Xi(\bm a)\|_F
 +\max_{k,l}\|\partial_{a_k}\partial_{a_l}\bm\Xi(\bm a)\|_F
 \le n^C\exp(C(1+\|\bm a\|_\infty))
\]
holds, and parts~\ref{app:C:lem:projection:a}--\ref{app:C:lem:projection:c} hold uniformly over
$\|\bm a\|_\infty\le C_1\sqrt{\log n}$.
\begin{enumerate}
\item\label{app:C:lem:projection:a} $\max_i\|\bm\Xi_{i:}\|+\max_{i<j}\|(\bm M\bm W)_{ij}\|=O(\varphi_n)$.
\item\label{app:C:lem:projection:b} $\|(\partial_{a_k}\bm\Xi)_{i:}\|=O(\varphi_n)$ for $i=k$ and
$O(\varphi_n/n)$ for $i\ne k$.
\item\label{app:C:lem:projection:c} $\|\partial_{a_l}\operatorname{div}(\bm S_0^{-1}\bm\Xi)\|=O(\varphi_n)$
for every $l$.
\item\label{app:C:lem:projection:d} $E_0\big[\|\bm\Xi(\bm A)\|_F^2+\sum_k\|\partial_{A_k}\bm\Xi(\bm A)\|_F^2\bigm|\bm X\big]
=O(n\varphi_n)$ with $\bm A\sim N(0,\bm I_n)$.
\end{enumerate}
\end{lem}

Lemma~\ref{app:C:lem:projection}, proved in Section~\extref{sm:SC} of the
Online Appendix, bounds the coefficients $\bm\Xi$ of the weighted projection of
the dyadic regressors on the additive node components and their derivatives in
the effects, for the correction terms of the score in
Proposition~\ref{app:C:prop:score}.

\begin{prop}[Oracle score and joint limit]\label{app:C:prop:score}
Under Assumptions~\ref{assu:design} and~\ref{assu:node}, fix
$0\leq\alpha<1$ and let the projected oracle score $s_n$, the augmented
dyadic score $g_\gamma$, and the Stein term $\mathcal{S}_n$ be
\begin{align*}
 s_n&=\Big[\bm{e}'\bm{M}_0\bm{W},\;
   \sum\nolimits_i\sigma_{0,i}^{-1}A_iz_i',\;
   \sum\nolimits_i(A_i^2-1)z_i'\Big]',\\
 g_\gamma(\bm{a})
 &=[\bm{M}(\bm{a})\bm{W}]'[\bm{Y}-\bm{p}(\bm{a})]
   +\bm{\Xi}(\bm{a})'\bm{S}_0^{-1}\bm{a}
   -\operatorname{div}(\bm{S}_0^{-1}\bm{\Xi}(\bm{a})),\\
 \nabla_\gamma\ell_n(\theta_{0,n})
 &=E_{\theta_{0,n}}[g_\gamma(\bm{a})]
  =s_{n,\gamma}+\{E_{\theta_{0,n}}[g_\gamma(\bm{a})]-g_\gamma(\bm{A})\}
   +\mathcal{S}_n,
 \quad\text{and}\\
 \mathcal{S}_n&=\bm{\Xi}(\bm{A})'\bm{S}_0^{-1}\bm{A}
   -\operatorname{div}(\bm{S}_0^{-1}\bm{\Xi}(\bm{A})).
\end{align*}
Then $R_n^{-1}[\nabla_\theta\ell_n(\theta_{0,n})-s_n]=\op(1)$ and $R_n^{-1}s_n\dto N(0,Q_0)$.
\end{prop}

Proposition~\ref{app:C:prop:score} says that the normalized score at the truth
is, up to $\op(1)$, the asymptotically normal score $s_n$ of the model with
observed node effects and projected dyadic regressors. It gives the limit in
Theorem~\ref{thm:mile}, which Theorem~\ref{thm:lmile} inherits.

\begin{proof}[Proof of Proposition \ref{app:C:prop:score}]
For a $C^1$ vector function $g(\bm a,\bm Y)$ with
$\|g\|+\|\nabla_ag\|_F\le n^C\mathrm e^{C\|\bm a\|_\infty}$,
$G=\|\nabla_ag(\bm A,\bm Y)\|_F$, and $L$ large enough given $C$, we have
$\tr\Var_{\theta_{0,n}}(g)\le(Cd_n^{-1}\varphi_n1_{\En(L)}+1_{\En(L)^c})
E_{\theta_{0,n}}\|\nabla_ag\|_F^2$ by
Lemma~\ref{app:A:lem:posterior}\ref{app:A:lem:posterior:c} and the second
inequality of \eqref{app:A:eq:BL}. By Jensen's inequality and
\eqref{app:A:eq:tower}, the posterior mean on the right has conditional second
moment at most $E_0G^4$, which the growth condition and the moment bound of
Lemma~\ref{app:A:lem:completion}\ref{app:A:lem:completion:c} make polynomial in
$n$, so \eqref{app:A:eq:tower} and the second bound of
Lemma~\ref{app:A:lem:completion}\ref{app:A:lem:completion:c} give
\begin{equation}
 E_0\|E_{\theta_{0,n}}g-g(\bm A,\bm Y)\|^2
 \lesssim d_n^{-1}\varphi_nE_0G^2+n^{-1}.
 \label{app:C:eq:fluctuation}
\end{equation}
By Fisher's identity and \eqref{app:A:eq:node-derivatives},
$\nabla_\beta\ell_n(\theta_{0,n})-s_{n,\beta}=E_{\theta_{0,n}}g-g(\bm A)$
for $g=\nabla_\beta\widetilde h_n(\cdot;\theta_{0,n})$, and
$\tr\Var_{\theta_{0,n}}(g)$ is $O((n/d_n)\varphi_n)$ on $\En(L)$ by
Lemma~\ref{app:A:lem:posterior}\ref{app:A:lem:posterior:d} and $O(n^3)$ for
every configuration by
Lemma~\ref{app:A:lem:posterior}\ref{app:A:lem:posterior:e}. Thus, by
\eqref{app:A:eq:tower} and the first bound of
Lemma~\ref{app:A:lem:completion}\ref{app:A:lem:completion:c},
$E_0\|\nabla_\beta\ell_n(\theta_{0,n})-s_{n,\beta}\|^2\lesssim(n/d_n)\varphi_n=o(n)$.

With $f=\Xi_{im}/\sigma_{0,i}$, admissible by the envelope bound of
Lemma~\ref{app:C:lem:projection}, the
identity \eqref{app:A:eq:posterior-ibp} at $\theta_{0,n}$ gives
$E_{\theta_{0,n}}[\Xi_{im}S_i]
=E_{\theta_{0,n}}[\sigma_{0,i}^{-1}(\Xi_{im}a_i-\partial_{a_i}\Xi_{im})]$.
By $\bm W=\bm M\bm W+\bm B\bm\Xi$, we have
$\bm W'(\bm Y-\bm p)=(\bm M\bm W)'(\bm Y-\bm p)+\sum_i\bm\Xi_{i:}'S_i$.
Then by $\nabla_\gamma\ell_n=E_\theta[\bm W'(\bm Y-\bm p)]$, we obtain
${\nabla_\gamma\ell_n(\theta_{0,n})=E_{\theta_{0,n}}[g_\gamma(\bm a)]}$.
The decomposition of $\nabla_\gamma\ell_n(\theta_{0,n})$ in the display of
Proposition~\ref{app:C:prop:score} follows from $g_\gamma(\bm A)=s_{n,\gamma}+\mathcal S_n$. As $\bm\Xi(\bm A)$ is free of $\bm Y$, the
$m$th entry of $\mathcal S_n$ is $\delta(c)=\sum_i(A_ic_i-\partial_ic_i)$ for
$c=\bm S_0^{-1}\bm\Xi_{:m}(\bm A)$, where $\partial_i=\partial_{A_i}$.
By Gaussian integration by parts,
$E_0[A_kf(\bm A)]=E_0[\partial_kf(\bm A)]$ for the functions below, which
with their gradients grow at most exponentially in $\|\bm A\|_\infty$ by the
envelope bound of Lemma~\ref{app:C:lem:projection}. With $(k,f)=(i,c_i\delta(c))$ in the second
equality below and $(k,f)=(j,c_i\partial_ic_j)$ in the fourth, 
\begin{align*}
 E_0\delta(c)^2
 &=\sum\nolimits_iE_0[(A_ic_i-\partial_ic_i)\delta(c)]
  =\sum\nolimits_iE_0[c_i\,\partial_i\delta(c)]\\
 &=\sum\nolimits_iE_0\big[c_i^2
   +\sum\nolimits_jc_i(A_j\partial_ic_j-\partial_j\partial_ic_j)\big]=E_0\|c\|^2+\sum\nolimits_{i,j}E_0[\partial_jc_i\,\partial_ic_j].
\end{align*}
As $\sum_{i,j}\partial_jc_i\,\partial_ic_j\le\|\nabla c\|_F^2$ by the CS
inequality, summing over $m$ shows 
$E_0\|\mathcal S_n\|^2=O(n\varphi_n)$ using
Lemma~\ref{app:C:lem:projection}\ref{app:C:lem:projection:d}.

As $(\bm M\bm W)'\partial_{a_i}\bm p
=\sigma_{0,i}(\bm B'\bm\Omega\bm M\bm W)'\bm\iota_i=0$ and
$\partial_{a_i}(\bm M\bm W)=-\bm B\,\partial_{a_i}\bm\Xi$,
\[
 \partial_{a_i}g_{\gamma,m}
 ={\sum_l}(\partial_{a_i}\Xi_{lm})(\sigma_{0,l}^{-1}a_l-S_l)
 +\sigma_{0,i}^{-1}\Xi_{im}
 -\partial_{a_i}[\operatorname{div}(\bm S_0^{-1}\bm\Xi)]_m.
\]
At $\bm a=\bm A$, $(S_l)_l=\bm B'\bm e$ has mean zero and variance $\bm K_0$
given $(\bm A,\bm X)$, so $G$ in \eqref{app:C:eq:fluctuation} for
$g=g_\gamma$ has $E_0[G^2\mid\bm A,\bm X]=\sum_{i,m}[U_{im}^2
+(\partial_{A_i}\bm\Xi_{:m})'\bm K_0\,\partial_{A_i}\bm\Xi_{:m}]$, where
$U_{im}=\partial_{A_i}g_{\gamma,m}+{\sum_l}(\partial_{a_i}\Xi_{lm})S_l$. On
$\En(L)$, where $\|\bm A\|_\infty\le C_L\sqrt{\log n}$,
$\|\bm K_0\|\le\|\bm K_0\|_\infty=O(d_n\varphi_n)$ by $\omega_{0,ij}\le\rho_n\varphi_n$, and
$\sum_i\|\partial_{A_i}\bm\Xi\|_F^2+\sum_{i,m}U_{im}^2=O(n\varphi_n)$ by
Lemma~\ref{app:C:lem:projection}\ref{app:C:lem:projection:a}--\ref{app:C:lem:projection:c}
with $C_1=C_L$, so $E_0[G^2\mid\bm A,\bm X]=O(nd_n\varphi_n)$. For every
$\bm a$, the envelope bound of Lemma~\ref{app:C:lem:projection} and $|S_l|\le n$ imply
$\|g_\gamma\|+\|\nabla_ag_\gamma\|_F\le n^C\mathrm e^{C\|\bm a\|_\infty}$, the growth
condition of \eqref{app:C:eq:fluctuation}, under which $E_0G^4$ is polynomial
in $n$, so $E_0G^2=O(nd_n\varphi_n)$ by the second bound of
Lemma~\ref{app:A:lem:completion}\ref{app:A:lem:completion:c}. With the bound on
$\mathcal S_n$,
$E_0\|\nabla_\gamma\ell_n(\theta_{0,n})-s_{n,\gamma}\|^2=O(n\varphi_n)$.
By Markov's inequality with the node blocks,
$R_n^{-1}[\nabla_\theta\ell_n(\theta_{0,n})-s_n]=\op(1),$ which proves the first result.

Fix $x=(x_\gamma',x_\lambda',x_\varsigma')'$. Let
$\xi_{n,i}(x)=n^{-1/2}[\sigma_{0,i}^{-1}A_iz_i'x_\lambda+(A_i^2-1)z_i'x_\varsigma]$
and $\xi_{n,ij}(x)=(nd_n)^{-1/2}e_{ij}(\bm M_0\bm W)_{ij}'x_\gamma$, so that
$x'R_n^{-1}s_n=\sum_{i}\xi_{n,i}(x)+\sum_{1\leq i<j\leq n}\xi_{n,ij}(x)$.
Because $A_i$ is independent of the past given
$\bm X$, $(\bm M_0\bm W)_{ij}$ is $\sigma(\bm A,\bm X)$-measurable with the
envelope bound of Lemma~\ref{app:C:lem:projection}, and $e_{ij}$ is bounded by one in absolute value and has mean zero and
variance $\omega_{0,ij}$ given $(\bm A,\bm X)$ and the other edges, the sequence $(\{\xi_{n,i}(x)\}_{i=1}^n,\{\xi_{n,ij}(x)\}_{1\leq i<j\leq n})$ forms a square-integrable martingale difference sequence using the $\sigma$-field filtering by $\sigma(\bm X)$, then $A_1,\ldots,A_n$, then the $N$ edges.  Since
$\bm M_0'\bm\Omega_0\bm M_0=\bm\Omega_0\bm M_0$,
$E[A_i(A_i^2-1)]=0$, and $E(A_i^2-1)^2=2$, the sum of the conditional variances of these differences is
\[
 n^{-1}x_\lambda'\bm Z'\bm S_0^{-2}\bm Zx_\lambda
 +2n^{-1}x_\varsigma'\bm Z'\bm Zx_\varsigma
 +(n^2\rho_n)^{-1}x_\gamma'\bm W'\bm\Omega_0\bm M_0\bm Wx_\gamma
 \pto x'Q_0x
\]
by Assumptions~\ref{assu:design}\ref{enu:design}, \ref{enu:dyadic-gram-matrix}
and~\ref{assu:node}. The conditional Lindeberg condition holds for each
$\varepsilon>0$ because
$\varepsilon^{-2}\sum_iE_0\xi_{n,i}(x)^4\lesssim\varepsilon^{-2}/n$ and the edge
part goes to zero on 
$\{\|x\|\max_{i<j}\|(\bm M_0\bm W)_{ij}\|\le\varepsilon(nd_n)^{1/2}\}$, which
contains $\En(L)$ for large $n$ by
Lemma~\ref{app:C:lem:projection}\ref{app:C:lem:projection:a} with $C_1=C_L$
and so holds w.p.a.1. By Corollary~3.1 of
\citet{HallHeyde1980} and the Cram\'er--Wold method, we have
$R_n^{-1}s_n\dto N(0,Q_0)$.
\end{proof}

\subsection{Information and linear representation}\label{app:C:information}

Let $\bar h_n(\theta)=h_n(\widehat{\bm{A}}(\theta);\theta)
=\widetilde h_n(\widehat{\bm{q}};\theta)+\sum_iz_i'\varsigma$ be
the profile criterion. As $\nabla_{\bm{q}}\widetilde h_n(\widehat{\bm{q}};\theta)=0$ and
$-\nabla_{\bm{q}}^2\widetilde h_n(\widehat{\bm{q}};\theta)=\widetilde{\bm{D}}^{-1}\succ0$
by \eqref{app:A:eq:node-derivatives}, the implicit function theorem gives the
mode derivative
$\partial_\theta\widehat{\bm q}=\widetilde{\bm D}\widetilde h_{q\theta}$, with
mixed derivatives taken at fixed $\bm{q}$ and evaluated at the mode.
Differentiating
$\nabla_q\widetilde h_n=\bm B'(\bm Y-\bm p)-\bm S^{-2}(\bm q-\bm Z\lambda_n)$
at fixed $\bm q$ gives
$\widetilde h_{q\gamma}=-\bm B'\widehat{\bm\Omega}\bm W$,
$\widetilde h_{q\lambda}=\bm S^{-2}\bm Z$, and
$\widetilde h_{q\varsigma_k}=2\bm S^{-1}\bm Z_k^d\widehat{\bm A}$ with
$\bm{Z}_k^d=\diag(\bm{Z}_k)$. By the envelope theorem and the chain rule, the profile Hessian
$\bar H_n=-\nabla_\theta^2\bar h_n
=-\widetilde h_{\theta\theta'}-\widetilde h_{\theta q}\widetilde{\bm{D}}\widetilde h_{q\theta}$
is the Schur complement of the complete-data Hessian, and with
\eqref{app:A:eq:node-derivatives} it has blocks
\begin{align}
 \bar H_{\gamma\gamma'}
 &=\bm{W}'\widehat{\bm{\Omega}}
   (\bm{I}_N-\bm{B}\widetilde{\bm{D}}\bm{B}'\widehat{\bm{\Omega}})\bm{W},
 \quad
 \bar H_{\lambda\lambda'}
 =\bm{Z}'\bm{S}^{-2}\bm{Z}
  -\bm{Z}'\bm{S}^{-2}\widetilde{\bm{D}}\bm{S}^{-2}\bm{Z},
 \notag\\
 \bar H_{\varsigma_k\varsigma_l}
 &=2\sum\nolimits_iz_{ik}z_{il}\widehat{A}_i^2
  -4\widehat{\bm{A}}'\bm{Z}_k^d\widehat{\bm{D}}\bm{Z}_l^d\widehat{\bm{A}},
 \quad
 \bar H_{\gamma\lambda'}
 =\bm{W}'\widehat{\bm{\Omega}}\bm{B}\widetilde{\bm{D}}\bm{S}^{-2}\bm{Z},
 \notag\\
 \bar H_{\gamma\varsigma_k}
 &=2\bm{W}'\widehat{\bm{\Omega}}\bm{B}\bm{S}\widehat{\bm{D}}
   \bm{Z}_k^d\widehat{\bm{A}},
 \text{ and }
 \bar H_{\lambda\varsigma_k}
 =2\bm{Z}'\bm{Z}_k^d\bm{S}^{-1}\widehat{\bm{A}}
  -2\bm{Z}'\bm{S}^{-1}\widehat{\bm{D}}\bm{Z}_k^d\widehat{\bm{A}}.
 \label{app:C:eq:profile-hessian}
\end{align}

\begin{lem}[Information]\label{app:C:lem:information}
Under Assumption~\ref{assu:design}, fix $0\leq\alpha<1$:
\begin{enumerate}
\item\label{app:C:lem:information:a}
under Assumption~\ref{assu:node} as well,
$\sup_{\theta\in\Nn}\|R_n^{-1}\bar H_n(\theta)R_n^{-1}-Q_0\|\pto0$,
\item\label{app:C:lem:information:b}
$\sup_{\theta\in\Nn}\|R_n^{-1}[-\nabla_\theta^2\ell_n(\theta)
 -\bar H_n(\theta)]R_n^{-1}\|\pto0$.
\end{enumerate}
\end{lem}

Part~\ref{app:C:lem:information:a} gives the limit of the normalized profile
Hessian and part~\ref{app:C:lem:information:b} puts the Hessian of $\ell_n$
close to it. Sections~\ref{app:C:proof-mile} and~\ref{app:D:proof-lmile} use both
through \eqref{app:C:eq:hessian-uniform}, the limit \eqref{app:D:eq:laplace-hessian}
uses part~\ref{app:C:lem:information:a}, and Section~\extref{sm:SC} proves them.

\begin{lem}[Asymptotically linear representation]\label{app:C:lem:linearization}
Under Assumptions~\ref{assu:design} and~\ref{assu:node}, fix
$0\leq\alpha<1$ and let $\ell_n^\circ$ be a random criterion, twice
continuously differentiable on an open set containing $\Theta_n$, such that
$\sup_{\theta\in\Nn}\|R_n^{-1}[-\nabla_\theta^2\ell_n^\circ(\theta)]R_n^{-1}-Q_0\|=\op(1)$.
Let $\widetilde{\theta}_n$ be a measurable random element of $\Theta_n$ such
that, w.p.a.1, $\widetilde{\theta}_n\in\Nn$ and
$\nabla_\theta \ell_n^\circ(\widetilde{\theta}_n)=0$. Then
$J_n=\int_0^1R_n^{-1}\{-\nabla_\theta^2\ell_n^\circ(\theta_{0,n}+s(\widetilde{\theta}_n-\theta_{0,n}))\}R_n^{-1}\,ds
=Q_0+\op(1)$ and, w.p.a.1,
$
 R_n(\widetilde{\theta}_n-\theta_{0,n})
 =J_n^{-1}R_n^{-1}\nabla_\theta \ell_n^\circ(\theta_{0,n}).
$
\end{lem}

This mean-value expansion is applied to $\ell_n$ in
Section~\ref{app:C:proof-mile} and to $\ell_n^*$ in Appendix~\ref{app:D}.

\begin{proof}
On $\{\widetilde{\theta}_n\in\Nn\}$, the segment from $\theta_{0,n}$ to
$\widetilde{\theta}_n$ lies in the convex set $\Nn$, hence $\|J_n-Q_0\|$ is at
most the supremum in the hypothesis, which is $\op(1)$. As $Q_0\succ0$ by
Assumptions~\ref{assu:design} and~\ref{assu:node}, we have
$\|J_n^{-1}\|\leq2/\lambda_{\min}(Q_0)$ w.p.a.1. As $\ell_n^\circ$ is twice
continuously differentiable, the representation holds by the integral form of the mean-value theorem and $\nabla_\theta \ell_n^\circ(\widetilde{\theta}_n)=0$.
\end{proof}

\subsection{Proof of Theorem~\ref{thm:mile}}\label{app:C:proof-mile}
\begin{proof}[Proof of Theorem~\ref{thm:mile}]
By Lemma~\ref{app:B:lem:localization} with $\kappa_n=0$,
${P(\widehat{\theta}_n\in\Nn)\to1}$. Shifting the intercept by $\alpha\log n$
maps $\Theta_n$ onto $\Theta$ and $\theta_{0,n}$ onto
$(\gamma_0',\lambda_0',\varsigma_0')'$, an interior point of $\Theta$ by
Assumption~\ref{assu:design}\ref{enu:parameter-space}, so the distance
$r_\Theta>0$ from $\theta_{0,n}$ to the complement of $\Theta_n$ does not depend
on $n$, and $\Nn\subset\operatorname{int}\Theta_n$ once $d_n^{-1/8}<r_\Theta$. As
$\ell_n$ is twice continuously differentiable by the argument after
\eqref{app:A:eq:louis} and $\widehat\theta_n$ maximizes $\ell_n$ over
$\Theta_n$, for large $n$ the maximizer is an interior point on
$\{\widehat{\theta}_n\in\Nn\}$, so $\nabla_\theta\ell_n(\widehat{\theta}_n)=0$
w.p.a.1.

Under Assumptions~\ref{assu:design} and~\ref{assu:node},
Lemma~\ref{app:C:lem:information}\ref{app:C:lem:information:a}
and~\ref{app:C:lem:information:b} and the triangle inequality give
\begin{equation}
 \sup_{\theta\in\Nn}\|R_n^{-1}[-\nabla_\theta^2\ell_n(\theta)]R_n^{-1}-Q_0\|=\op(1).
 \label{app:C:eq:hessian-uniform}
\end{equation}
In consequence, Lemma~\ref{app:C:lem:linearization} applies to $\ell_n$ and
$\widehat{\theta}_n$, so $J_n=Q_0+\op(1)$ and its representation holds at
$\widehat{\theta}_n$.

By continuity of inversion at $Q_0\succ0$, $J_n^{-1}=Q_0^{-1}+\op(1)$, and
$R_n^{-1}\nabla_\theta\ell_n(\theta_{0,n})=R_n^{-1}s_n+\op(1)=\Op(1)$ by
Proposition~\ref{app:C:prop:score}. Thus, w.p.a.1,
\[
 R_n(\widehat{\theta}_n-\theta_{0,n})-Q_0^{-1}R_n^{-1}s_n
 =(J_n^{-1}-Q_0^{-1})R_n^{-1}\nabla_\theta\ell_n(\theta_{0,n})
 +Q_0^{-1}R_n^{-1}[\nabla_\theta\ell_n(\theta_{0,n})-s_n]=\op(1).
\]
Since $R_n^{-1}s_n\dto N(0,Q_0)$, the continuous mapping theorem and Slutsky's
lemma give
$R_n(\widehat{\theta}_n-\theta_{0,n})\dto N(0,Q_0^{-1}Q_0Q_0^{-1})=N(0,Q_0^{-1})$.
As $\widehat{\theta}_n\in\Nn$ w.p.a.1,
$R_n^{-1}[-\nabla_\theta^2\ell_n(\widehat{\theta}_n)]R_n^{-1}\pto Q_0$ by
\eqref{app:C:eq:hessian-uniform}.
\end{proof}

\section{Laplace approximation}\label{app:D}

\subsection{The Laplace score and information}\label{app:D:laplace-score}

We introduce more notation to this appendix and Section~\extref{sm:SD}. Hats
denote values at the mode $\widehat{\bm A}(\theta)$, with $\theta$ suppressed.
Let $\bm x=\bm q-\widehat{\bm q}=\bm S(\bm a-\widehat{\bm A})$,
$\bm m=E_\theta\bm x$, $m_{ij}=m_i+m_j$,
$\widehat\kappa_{r,ij}=\kappa_r(\widehat\eta_{ij})$ for $r\geq3$, and
$\widehat{\bm\kappa}_3=(\widehat\kappa_{3,ij})_{i<j}$. The Laplace approximation
to the posterior variance of $x_i+x_j=\eta_{ij}-\widehat\eta_{ij}$ is
$\widetilde d_{ij}=\bm\iota_{ij}'\widetilde{\bm D}\bm\iota_{ij}$, collected in
$\widetilde{\bm d}$. The Jacobians of the mode
index ${\widehat{\bm\eta}=(\widehat\eta_{ij})_{i<j}}$ are
$\bm J_\gamma=\partial_\gamma\widehat{\bm\eta}$,
$\bm J_\lambda=\partial_\lambda\widehat{\bm\eta}$, and
$\bm J_\varsigma=\partial_\varsigma\widehat{\bm\eta}$, with columns
$\bm J_{\varsigma_k}$. By \eqref{eq:laplace-approximation} and
Section~\ref{app:C:information},
\begin{equation}
 \ell_n^*=\bar h_n-\tfrac12\log\det\widehat{\bm{H}}+\tfrac n2\log(2\pi),
 \label{app:C:eq:profile-laplace}
\end{equation}
and the derivatives of the Laplace error $\Delta_n$ are expressed through
the posterior link residual
\begin{equation}
 \mathfrak r_{ij}(\theta)
 =E_\theta[p_{ij}(\bm a;\theta)]-\widehat p_{ij}-\widehat\omega_{ij}m_{ij}
  -\tfrac12\widehat\kappa_{3,ij}\widetilde d_{ij}
 \text{ and }\bm{\mathfrak r}=(\mathfrak r_{ij})_{i<j}\in\R^N,
 \label{app:D:eq:residual}
\end{equation}
the error of a second-order expansion of $E_\theta p_{ij}$ around the mode.

\begin{prop}[Laplace score identities]\label{app:D:prop:laplace-score}

For every $\theta\in\Theta_n$ and every configuration,
$\nabla_\gamma\Delta_n=-\bm J_\gamma'\bm{\mathfrak r}$,
$\nabla_\lambda\Delta_n=-\bm J_\lambda'\bm{\mathfrak r}$, and
\[
 \partial_{\varsigma_k}\Delta_n
 =\sum\nolimits_{i=1}^n z_{ik}\big[(E_\theta a_i-\widehat A_i)^2
   +\Var_\theta(a_i)-\widehat D_{ii}\big]-\bm J_{\varsigma_k}'\bm{\mathfrak r},
\]
where, for the $k$-th column $\bm Z_k$ of $\bm Z$,
$\bm J_\gamma=(\bm I_N-\bm B\widetilde{\bm D}\bm B'\widehat{\bm\Omega})\bm W$,
$\bm J_\lambda=\bm B\widetilde{\bm D}\bm S^{-2}\bm Z$, and
$\bm J_{\varsigma_k}=2\bm B\widetilde{\bm D}\bm S^{-1}\diag(\bm Z_k)\widehat{\bm A}$.
The blocks of $\nabla_\theta\log\det\widehat{\bm H}$ are
$\bm J_\gamma'(\widehat{\bm\kappa}_3\circ\widetilde{\bm d})$,
$\bm J_\lambda'(\widehat{\bm\kappa}_3\circ\widetilde{\bm d})$, and
$2\sum_iz_{ik}(1-\widehat D_{ii})+\bm J_{\varsigma_k}'(\widehat{\bm\kappa}_3\circ\widetilde{\bm d})$.
\end{prop}

These exact identities write the score of the Laplace error through the
posterior link residual, and Proposition~\ref{app:D:prop:laplace-bounds} and
Lemma~\ref{app:D:lem:signed} start from them.

\begin{proof}
Substituting the mode derivative
$\partial_\theta\widehat{\bm q}=\widetilde{\bm D}\widetilde h_{q\theta}$ and the
mixed derivatives derived before \eqref{app:C:eq:profile-hessian} into
$\partial_\theta\widehat{\bm\eta}=\partial_\theta(\bm W\gamma)+\bm B\partial_\theta\widehat{\bm q}$
gives the Jacobians. Next, let $\partial$ be the derivative with respect to
one coordinate of $\theta$. By
$\log\det\widehat{\bm H}=2\sum_iz_i'\varsigma+\log\det\widetilde{\bm D}^{-1}$
and Jacobi's formula in the first equality below,
$\widetilde{\bm D}^{-1}=\bm B'\widehat{\bm\Omega}\bm B+\bm S^{-2}$,
$\partial\widehat{\bm\Omega}=\diag(\widehat{\bm\kappa}_3\circ\partial\widehat{\bm\eta})$,
and $\partial\sigma_i^{-2}=-2\sigma_i^{-2}\partial(z_i'\varsigma)$ in the
second, and $\tr(\widetilde{\bm D}\bm B'\diag(\bm v)\bm B)=\bm v'\widetilde{\bm d}$
and $\widetilde D_{ii}=\sigma_i^2\widehat D_{ii}$ in the third,
\begin{align*}
 \partial\log\det\widehat{\bm H}
 &=2\sum\nolimits_i\partial(z_i'\varsigma)
  +\tr(\widetilde{\bm D}\,\partial\widetilde{\bm D}^{-1})\\
 &=2\sum\nolimits_i\partial(z_i'\varsigma)
  +\tr(\widetilde{\bm D}\bm B'\diag(\widehat{\bm\kappa}_3\circ\partial\widehat{\bm\eta})\bm B)
  -2\sum\nolimits_i\sigma_i^{-2}\widetilde D_{ii}\,\partial(z_i'\varsigma)\\
 &=2\sum\nolimits_i(1-\widehat D_{ii})\,\partial(z_i'\varsigma)
  +(\partial\widehat{\bm\eta})'(\widehat{\bm\kappa}_3\circ\widetilde{\bm d}).
\end{align*}
For a coordinate of $\gamma$ or $\lambda$, $\partial(z_i'\varsigma)=0$ and
$\partial\widehat{\bm\eta}$ is the matching column of $\bm J_\gamma$ or
$\bm J_\lambda$, and for $\varsigma_k$, $\partial(z_i'\varsigma)=z_{ik}$ and
$\partial\widehat{\bm\eta}=\bm J_{\varsigma_k}$, which gives the blocks of
$\nabla_\theta\log\det\widehat{\bm H}$.

Let $\bm u=\bm{\mathfrak r}+\tfrac12\widehat{\bm\kappa}_3\circ\widetilde{\bm d}$
and $\widehat{\bm K}=\bm B'\widehat{\bm\Omega}\bm B$. Then
\[
 \bm S^{-2}\bm m
 =\bm S^{-1}(E_\theta\bm a-\widehat{\bm A})
 =\bm B'(\bm Y-E_\theta\bm p)-\bm B'(\bm Y-\widehat{\bm p})
 =-\widehat{\bm K}\bm m-\bm B'\bm u,
\]
where the second equality uses $E_\theta a_i=\sigma_iE_\theta S_i$, which is
\eqref{app:A:eq:posterior-ibp} with $f=1$, the mode equation
$\widehat A_i=\sigma_iS_i(\widehat{\bm A};\theta)$, and
$(S_i)_i=\bm B'(\bm Y-\bm p)$. The third uses
$E_\theta\bm p-\widehat{\bm p}=\widehat{\bm\Omega}\bm B\bm m+\bm u$. As $(\widehat{\bm K}+\bm S^{-2})\widetilde{\bm D}=\bm I_n$,
we have the mean-mode identity $\bm m=-\widetilde{\bm D}\bm B'\bm u$, and hence
\[E_\theta\bm p-\widehat{\bm p}
=(\bm I_N-\widehat{\bm\Omega}\bm B\widetilde{\bm D}\bm B')\bm u.\]

By \eqref{app:C:eq:profile-laplace},
$\Delta_n=\ell_n-\bar h_n+\tfrac12\log\det\widehat{\bm H}-\tfrac n2\log(2\pi)$, so
\begin{align*}
 \nabla_{(\gamma,\lambda)}\Delta_n
 &=-[\bm W,\bm B\bm Z]'(E_\theta\bm p-\widehat{\bm p})
  +\tfrac12[\bm J_\gamma,\bm J_\lambda]'(\widehat{\bm\kappa}_3\circ\widetilde{\bm d})\\
 &=-[\bm J_\gamma,\bm J_\lambda]'\bm u
  +\tfrac12[\bm J_\gamma,\bm J_\lambda]'(\widehat{\bm\kappa}_3\circ\widetilde{\bm d})
  =-[\bm J_\gamma,\bm J_\lambda]'\bm{\mathfrak r},
\end{align*}
where the first equality uses Fisher's identity for the complete-data score
$[\bm W,\bm B\bm Z]'(\bm Y-\bm p)$ in $(\gamma,\lambda_n)$ and the envelope
theorem at the mode. The second uses the expression for
$E_\theta\bm p-\widehat{\bm p}$ and
$[\bm W,\bm B\bm Z]'(\bm I_N-\widehat{\bm\Omega}\bm B\widetilde{\bm D}\bm B')
=[\bm J_\gamma,\bm J_\lambda]'$,
and the third the definition of $\bm u$. Similarly,
\begin{align*}
 \partial_{\varsigma_k}\Delta_n
 &=\sum\nolimits_iz_{ik}(E_\theta a_i^2-\widehat A_i^2-\widehat D_{ii})
  +\tfrac12\bm J_{\varsigma_k}'(\widehat{\bm\kappa}_3\circ\widetilde{\bm d})\\
 &=\sum\nolimits_iz_{ik}\big[(E_\theta a_i-\widehat A_i)^2+\Var_\theta(a_i)
  -\widehat D_{ii}\big]
  +2\widehat{\bm A}'\diag(\bm Z_k)\bm S^{-1}\bm m
  +\tfrac12\bm J_{\varsigma_k}'(\widehat{\bm\kappa}_3\circ\widetilde{\bm d})\\
 &=\sum\nolimits_iz_{ik}\big[(E_\theta a_i-\widehat A_i)^2+\Var_\theta(a_i)
  -\widehat D_{ii}\big]-\bm J_{\varsigma_k}'\bm{\mathfrak r},
\end{align*}
where the first equality uses Fisher's identity, in which
$\bar h_n=\widetilde h_n(\widehat{\bm q};\theta)+\sum_iz_i'\varsigma$ and
$\partial_{\varsigma_k}\widetilde h_n=\sum_iz_{ik}(a_i^2-1)$ by
\eqref{app:A:eq:node-derivatives}, so
$\partial_{\varsigma_k}(\ell_n-\bar h_n)=\sum_iz_{ik}(E_\theta a_i^2-\widehat A_i^2-1)$,
and the $\varsigma_k$ block of $\nabla_\theta\log\det\widehat{\bm H}$.
The second uses $E_\theta a_i^2-\widehat A_i^2=(E_\theta a_i-\widehat A_i)^2
+\Var_\theta(a_i)+2\widehat A_i\sigma_i^{-1}m_i$, and the third the
definition of $\bm u$ and the mean-mode identity, which give
$2\widehat{\bm A}'\diag(\bm Z_k)\bm S^{-1}\bm m=-\bm J_{\varsigma_k}'\bm u$.
\end{proof}

\begin{prop}[Laplace score bounds]\label{app:D:prop:laplace-bounds}
Let Assumption \ref{assu:design} hold and fix $0\leq\alpha<1$ and $L>0$.
On $\En(L)$, uniformly over $\Theta_n$, the following hold.
\begin{enumerate}
\item\label{app:D:prop:laplace-bounds:a}
$\|\bm J_\gamma\|_{\max}\lesssim\varphi_n$ and
$\|\bm J_\lambda\|_{\max}+\|\bm J_\varsigma\|_{\max}\lesssim\epsilon_n\varphi_n$.
\item\label{app:D:prop:laplace-bounds:b}
$\|\nabla_\gamma\Delta_n\|\lesssim(1+nd_n^{-2})\varphi_n$ and
$\|\nabla_\beta\Delta_n\|\lesssim nd_n^{-2}\varphi_n$.
\end{enumerate}
\end{prop}

Section~\extref{sm:SD} proves it. Part~\ref{app:D:prop:laplace-bounds:b} gives
the orders behind the thresholds of Theorem~\ref{thm:lmile}.

\begin{lem}[Laplace information]\label{app:D:lem:laplace-hessian}
Let Assumption~\ref{assu:design} hold and fix $0\leq\alpha<1$ and $L>0$. On
$\En(L)$, uniformly over $\Theta_n$, the $\gamma\gamma'$ block of
$\nabla_\theta^2\log\det\widehat{\bm H}$ has norm at most $Cn\varphi_n$ and each
of its other blocks has norm at most $Cn\epsilon_n\varphi_n$. As
$-\nabla_\theta^2\ell_n^*=\bar H_n+\tfrac12\nabla_\theta^2\log\det\widehat{\bm H}$,
it follows that
$\sup_{\theta\in\Theta_n}\|R_n^{-1}[-\nabla_\theta^2\ell_n^*(\theta)-\bar H_n(\theta)]R_n^{-1}\|
\lesssim d_n^{-1}\varphi_n$ on $\En(L)$.
\end{lem}

With Lemma~\ref{app:C:lem:information}\ref{app:C:lem:information:a}, it gives
the limit \eqref{app:D:eq:laplace-hessian} of the normalized Laplace Hessian,
used for Theorem~\ref{thm:lmile}\ref{thm:lmile:b} and~\ref{thm:lmile:e}. The
proof is in Section~\extref{sm:SD}.

\subsection{Proof of Theorem~\ref{thm:lmile}\ref{thm:lmile:a}--\ref{thm:lmile:d}}\label{app:D:proof-lmile}

\begin{proof}[Proof of Theorem~\ref{thm:lmile}\ref{thm:lmile:a}--\ref{thm:lmile:d}]
Integrating $\nabla_\theta\Delta_n$ along the segment from $\theta_{0,n}$ to
$\theta$ in the bounded convex set $\Theta_n$ shows that, for every
configuration,
$\kappa_n=\sup_{\theta\in\Theta_n}|\Delta_n(\theta)-\Delta_n(\theta_{0,n})|
\lesssim\sup_{\Theta_n}\|\nabla_\gamma\Delta_n\|+\sup_{\Theta_n}\|\nabla_\beta\Delta_n\|$.
By Proposition
\ref{app:D:prop:laplace-bounds}\ref{app:D:prop:laplace-bounds:b},
$\kappa_n=\Op((1+nd_n^{-2})\varphi_n)$, which is $\Op(nd_n^{-1/2}\varphi_n)$
as $1\leq d_n\leq n$. Since
$\theta_{0,n}\in\Theta_n$ and $\widehat\theta_n^*$ maximizes $\ell_n^*$ over
$\Theta_n$, we have
$\ell_n(\widehat\theta_n^*)-\ell_n(\theta_{0,n})
\geq\Delta_n(\widehat\theta_n^*)-\Delta_n(\theta_{0,n})\geq-\kappa_n$. Thus,
by Lemma~\ref{app:B:lem:localization},
$\|\widehat\theta_n^*-\theta_{0,n}\|=\Op(d_n^{-1/4}\varphi_n)$, which is
part~\ref{thm:lmile:a} as $d_n=n^{1-\alpha}$, and $\widehat\theta_n^*\in\Nn$
w.p.a.1. As $\ell_n^*$ is twice continuously differentiable, by the implicit function
theorem at the mode, and $\Nn\subset\operatorname{int}\Theta_n$ once
$d_n^{-1/8}<r_\Theta$, as shown at the start of the proof of
Theorem~\ref{thm:mile} under Assumption~\ref{assu:design} alone,
$\nabla_\theta\ell_n^*(\widehat\theta_n^*)=0$ w.p.a.1.

Let Assumption~\ref{assu:node} hold as well and fix $0\leq\alpha<1$. By
Lemma~\ref{app:C:lem:information}\ref{app:C:lem:information:a},
Lemma~\ref{app:D:lem:laplace-hessian} with $P(\En(L))\to1$ and
$d_n^{-1}\varphi_n\to0$, and the triangle inequality,
\begin{equation}
 \sup_{\theta\in\Nn}\|R_n^{-1}[-\nabla_\theta^2\ell_n^*(\theta)]R_n^{-1}-Q_0\|=\op(1).
 \label{app:D:eq:laplace-hessian}
\end{equation}
As $\widehat\theta_n^*\in\Nn$ w.p.a.1,
$G_n=R_n^{-1}[-\nabla_\theta^2\ell_n^*(\widehat\theta_n^*)]R_n^{-1}\pto Q_0$.
As $Q_0\succ0$, w.p.a.1 $G_n$ and hence $\widehat V_n^*$ are positive
definite, and $R_n\widehat V_n^*R_n=G_n^{-1}\pto Q_0^{-1}$, which proves
part~\ref{thm:lmile:b}.

By the proof of Theorem~\ref{thm:mile}, the MILE also lies in $\Nn$ and
satisfies $\nabla_\theta\ell_n(\widehat\theta_n)=0$ w.p.a.1. When both
estimators lie in $\Nn$ and satisfy their first-order conditions,
$\nabla_\theta\ell_n^*=\nabla_\theta\ell_n-\nabla_\theta\Delta_n$ gives
$\nabla_\theta\ell_n(\widehat\theta_n^*)-\nabla_\theta\ell_n(\widehat\theta_n)
=\nabla_\theta\Delta_n(\widehat\theta_n^*)$, and the segment between the two
estimators lies in the convex set $\Nn$. Integrating
$\nabla_\theta^2\ell_n$ along it shows that, for every fixed $0\leq\alpha<1$ w.p.a.1,
\begin{equation}
 R_n(\widehat\theta_n^*-\widehat\theta_n)
 =-\bar J_n^{-1}R_n^{-1}\nabla_\theta\Delta_n(\widehat\theta_n^*),
 \label{app:D:eq:difference}
\end{equation}
where
$\bar J_n=\int_0^1R_n^{-1}\{-\nabla_\theta^2\ell_n(\widehat\theta_n
+s(\widehat\theta_n^*-\widehat\theta_n))\}R_n^{-1}\,ds$ is $Q_0+\op(1)$ by
\eqref{app:C:eq:hessian-uniform}, hence invertible w.p.a.1. On $\En(L)$,
Lemma~\ref{app:A:lem:posterior}\ref{app:A:lem:posterior:d} bounds the
$\gamma\beta$ block $(nd_n)^{-1/2}n^{-1/2}\nabla_{\gamma\beta'}^2\ell_n$ of
$R_n^{-1}\nabla_\theta^2\ell_nR_n^{-1}$ by $Cd_n^{-1/2}\varphi_n$ uniformly
over $\Theta_n$, so the $\gamma\beta$ block $\bar J_{n,\gamma\beta}$ of
$\bar J_n$ is $\Op(d_n^{-1/2}\varphi_n)$. As $Q_0$ is block diagonal, the
partitioned inverse formula shows that the $\gamma\gamma$ block of
$\bar J_n^{-1}$ is $Q_w^{-1}+\op(1)$ and that its $\gamma\beta$ block,
$-(\bar J_n^{-1})_{\gamma\gamma}\bar J_{n,\gamma\beta}\bar J_{n,\beta\beta}^{-1}$,
is $\Op(d_n^{-1/2}\varphi_n)$. By
Proposition~\ref{app:D:prop:laplace-bounds}\ref{app:D:prop:laplace-bounds:b}
and Lemma~\ref{app:A:lem:completion}\ref{app:A:lem:completion:a}, the dyadic and
node blocks of $R_n^{-1}\nabla_\theta\Delta_n(\widehat\theta_n^*)$ are
$\Op((nd_n)^{-1/2}(1+nd_n^{-2})\varphi_n)
=\Op((n^{\alpha/2-1}+n^{5\alpha/2-2})\varphi_n)$ and
$\Op(n^{1/2}d_n^{-2}\varphi_n)=\Op(n^{2\alpha-3/2}\varphi_n)$. As $d_n^{-1/2}n^{2\alpha-3/2}=n^{5\alpha/2-2}$, the $\gamma$ block of
\eqref{app:D:eq:difference} gives
\[
 (n^2\rho_n)^{1/2}(\widehat\gamma_n^*-\widehat\gamma_n)
 =\Op\big((n^{\alpha/2-1}+n^{5\alpha/2-2})\varphi_n\big),
\]
which is $\op(1)$ for $0\leq\alpha<4/5$, while the whole of
\eqref{app:D:eq:difference} is
$\Op((n^{\alpha/2-1}+n^{5\alpha/2-2}+n^{2\alpha-3/2})\varphi_n)$, which is
$\op(1)$ for $0\leq\alpha<3/4$ and $\Op(n^{2\alpha-3/2}\varphi_n)$ for
$3/4\leq\alpha<1$. By Theorem~\ref{thm:mile},
$R_n(\widehat\theta_n-\theta_{0,n})\dto N(0,Q_0^{-1})$, whose $\gamma$ block
is $N(0,Q_w^{-1})$ as $Q_0$ is block diagonal, so Slutsky's lemma proves the
first claims of parts~\ref{thm:lmile:c} and~\ref{thm:lmile:d}.

For the studentized limits, $H_n=-\nabla_\theta^2\ell_n^*(\widehat\theta_n^*)$
is positive definite w.p.a.1, and then $(\widehat V_n^*)^{-1/2}=H_n^{1/2}$. In
part~\ref{thm:lmile:c}, $(n^2\rho_n)\widehat V_{n,\gamma\gamma}^*$ is the
$\gamma\gamma$ block of $R_n\widehat V_n^*R_n$, which tends to $Q_w^{-1}$ by
part~\ref{thm:lmile:b}, so
\[
 (\widehat V_{n,\gamma\gamma}^*)^{-1/2}(\widehat\gamma_n^*-\gamma_0)
 =[(n^2\rho_n)\widehat V_{n,\gamma\gamma}^*]^{-1/2}(n^2\rho_n)^{1/2}(\widehat\gamma_n^*-\gamma_0)
 \dto N(0,I_{d_W}).
\]
In part~\ref{thm:lmile:d}, let $T_n=H_n^{1/2}R_n^{-1}$, so
that $T_n'T_n=R_n^{-1}H_nR_n^{-1}\pto Q_0$ by part~\ref{thm:lmile:b} and
$\|T_n\|=\Op(1)$. As $H_n^{1/2}$ is symmetric and positive definite and
$R_n=\diag((nd_n)^{1/2}I_{d_W},n^{1/2}I_{2(d_X+1)})$, the diagonal blocks
$T_{n,\gamma\gamma}$ and $T_{n,\beta\beta}$ of $T_n$ are symmetric and positive
definite, and its $\beta\gamma$ block is $d_n^{-1/2}T_{n,\gamma\beta}'$, where
its $\gamma\beta$ block satisfies $\|T_{n,\gamma\beta}\|\leq\|T_n\|=\Op(1)$. As
$d_n\to\infty$, the blocks
$T_{n,\gamma\gamma}^2+d_n^{-1}T_{n,\gamma\beta}T_{n,\gamma\beta}'$,
$T_{n,\gamma\gamma}T_{n,\gamma\beta}+d_n^{-1/2}T_{n,\gamma\beta}T_{n,\beta\beta}$,
and $T_{n,\gamma\beta}'T_{n,\gamma\beta}+T_{n,\beta\beta}^2$ of $T_n'T_n$ give
$T_{n,\gamma\gamma}^2\pto Q_w$, so that $T_{n,\gamma\gamma}\pto Q_w^{1/2}$ by
continuity of the positive semidefinite square root, then
$T_{n,\gamma\gamma}T_{n,\gamma\beta}\pto0$, so that $T_{n,\gamma\beta}\pto0$,
and then $T_{n,\beta\beta}^2\pto\diag(Q_{z\sigma},2Q_z)$, so that
$T_{n,\beta\beta}\pto\diag(Q_{z\sigma},2Q_z)^{1/2}$. Thus $T_n\pto Q_0^{1/2}$,
and for $0\leq\alpha<3/4$ Slutsky's lemma gives
\[
 (\widehat V_n^*)^{-1/2}(\widehat\theta_n^*-\theta_{0,n})
 =T_nR_n(\widehat\theta_n^*-\theta_{0,n})\dto Q_0^{1/2}N(0,Q_0^{-1})
 =N(0,I_{d_W+2(d_X+1)}).\qedhere
\]
\end{proof}

\subsection{Sharpness: proof of Theorem~\ref{thm:lmile}\ref{thm:lmile:e}}\label{app:D:sharpness}

\begin{lem}[A three-point design]\label{app:D:lem:signed}
Let $d_X=d_W=1$, let $n\to\infty$ through the multiples of three, and let $X_i\in\{-1,0,1\}$ with
$n/3$ nodes at each value, $W_{ij}=(X_i-X_j)^2$, $\delta_0\neq0$, and $\gamma_0=\mu_0=\tau_0=\zeta_0=0$, with
$\theta_{0,n}\in\operatorname{int}\Theta_n$. Let $X$ be uniform on $\{-1,0,1\}$ and independent of
$A\sim N(0,1)$, and let ${T=\mathrm e^{\delta_0X+A}}$, $z=(1/2,X)'$, ${\bar m=E[TX]/ET}$,
${c(x)=(x-\bar m)^2}$, ${\Gamma=E[c(X)z']}$, ${\bm v=E[zT^{-2}]/(ET)^2}$, and
${w_\gamma=E[c(X)T^{-2}]/(ET)^2}$. In this design the following hold.
\begin{enumerate}
\item\label{app:D:lem:signed:a} For $0<\alpha<1$, Assumptions \ref{assu:design} and
\ref{assu:node} hold with ${Q_w=2\{E[Tc(X)]\}^2}$ and $Q_z=Q_{z\sigma}=\diag(1/4,2/3)$. Thus
$Q_0=\diag(Q_w,1/4,2/3,1/2,4/3)$.
\item\label{app:D:lem:signed:b} For $3/4\leq\alpha<1$,
$(d_n^2/n)\nabla_\lambda\Delta_n(\theta_{0,n})\pto-\bm v/12$ and
$(d_n^2/n)\nabla_\varsigma\Delta_n(\theta_{0,n})\pto13\bm v/12$.
\item\label{app:D:lem:signed:c} For $4/5\leq\alpha<1$,
$(d_n^2/n)\nabla_\gamma\Delta_n(\theta_{0,n})\pto-w_\gamma/12$.
\item\label{app:D:lem:signed:d} For $0<\alpha<1$,
$\sup_{\theta\in\Nn}\|n^{-1}[-\nabla^2_{\gamma\beta'}\ell_n^*(\theta)]-(\Gamma,\bm 0)\|\pto0$,
where $\bm 0=(0,0)$.
\end{enumerate}
\end{lem}

Part~\ref{app:D:lem:signed:a} verifies the assumptions, so the MILE is
centered by Theorem~\ref{thm:mile}. Parts~\ref{app:D:lem:signed:b}
and~\ref{app:D:lem:signed:c} give the limits of the scores of the Laplace error
at the truth, and part~\ref{app:D:lem:signed:d} the limit of the cross
information. The proof is in Section~\extref{sm:SD}.

\begin{proof}[Proof of Theorem~\ref{thm:lmile}\ref{thm:lmile:e}]
The design of Lemma~\ref{app:D:lem:signed} satisfies
Assumptions~\ref{assu:design} and~\ref{assu:node} by its
part~\ref{app:D:lem:signed:a}. We show that in this design, for a vector
$\bm b_0\neq\bm0$ and a number $b_\gamma>0$ given below,
\[
\begin{gathered}
R_{n}(\widehat{\theta}^{*}_{n}-\theta_{0,n})\dto N(\bm b_0,Q^{-1}_{0})
\text{ at }\alpha=3/4\quad\text{and}\\
(n^{2}\rho_{n})^{1/2}(\widehat{\gamma}^{*}_{n}-\gamma_{0})\dto N(b_\gamma,Q^{-1}_{w})
\text{ at }\alpha=4/5,
\end{gathered}
\]
while $\|R_{n}(\widehat{\theta}^{*}_{n}-\theta_{0,n})\|$ diverges in
probability for $3/4<\alpha<1$ and
$(n^{2}\rho_{n})^{1/2}|\widehat{\gamma}^{*}_{n}-\gamma_{0}|$ for
$4/5<\alpha<1$. Hence the first limit in part~\ref{thm:lmile:d} fails for
$\alpha\geq3/4$ and that in part~\ref{thm:lmile:c} for $\alpha\geq4/5$.

Fix $3/4\leq\alpha<1$. By
Lemma~\ref{app:D:lem:signed}\ref{app:D:lem:signed:a} and
Section~\ref{app:D:proof-lmile}, $\widehat\theta_n^*\in\Nn$ and
$\nabla_\theta\ell_n^*(\widehat\theta_n^*)=0$ w.p.a.1 and
\eqref{app:D:eq:laplace-hessian} holds, so Lemma~\ref{app:C:lem:linearization}
with $\ell_n^\circ=\ell_n^*$ and
$\nabla_\theta\ell_n^*=\nabla_\theta\ell_n-\nabla_\theta\Delta_n$ gives, w.p.a.1,
\begin{equation}
 R_n(\widehat\theta_n^*-\theta_{0,n})
 =J_n^{*-1}R_n^{-1}\nabla_\theta\ell_n(\theta_{0,n})
  -J_n^{*-1}R_n^{-1}\nabla_\theta\Delta_n(\theta_{0,n}),
 \label{app:D:eq:laplace-linearization}
\end{equation}
where
$J_n^*=\int_0^1R_n^{-1}\{-\nabla_\theta^2\ell_n^*(\theta_{0,n}
+s(\widehat\theta_n^*-\theta_{0,n}))\}R_n^{-1}\,ds=Q_0+\op(1)$. By
Proposition~\ref{app:C:prop:score}, the first term tends in distribution to
$N(0,Q_0^{-1})$, whose $\gamma$ coordinate is $N(0,Q_w^{-1})$.

For the joint claim, let
$\bm b_0=(0,(Q_z^{-1}\bm v)'/12,-13(Q_z^{-1}\bm v)'/24)'$, nonzero as
$Q_z^{-1}\bm v=(4v_1,3v_2/2)'$ and $v_1>0$. On the node blocks
$n^{3/2-2\alpha}R_n^{-1}=(d_n^2/n)\bm I$, and
$n^{3/2-2\alpha}(nd_n)^{-1/2}(1+nd_n^{-2})\varphi_n
=(n^{(1-3\alpha)/2}+n^{(\alpha-1)/2})\varphi_n\to0$, so
Lemma~\ref{app:D:lem:signed}\ref{app:D:lem:signed:b} and
Proposition~\ref{app:D:prop:laplace-bounds}\ref{app:D:prop:laplace-bounds:b} give
\[
 n^{3/2-2\alpha}R_n^{-1}\nabla_\theta\Delta_n(\theta_{0,n})
 \pto(0,-\bm v'/12,13\bm v'/12)'=-Q_0\bm b_0.
\]
As $J_n^{*-1}\pto Q_0^{-1}$, the last term
$\bm b_n=-J_n^{*-1}R_n^{-1}\nabla_\theta\Delta_n(\theta_{0,n})$ of
\eqref{app:D:eq:laplace-linearization} satisfies
$n^{3/2-2\alpha}\bm b_n\pto\bm b_0$. At $\alpha=3/4$ this gives
$N(\bm b_0,Q_0^{-1})$. For $3/4<\alpha<1$ the first term
is $\Op(1)$, so
$n^{3/2-2\alpha}R_n(\widehat\theta_n^*-\theta_{0,n})\pto\bm b_0\neq\bm0$ and
$\|R_n(\widehat\theta_n^*-\theta_{0,n})\|$ diverges in probability.

For the homophily claim, fix $4/5\leq\alpha<1$. As the node blocks of
$\bm b_n$ now diverge, we need the
$\gamma\beta$ block $J_{n,\gamma\beta}^*$ of $J_n^*$ at its exact order
$d_n^{-1/2}$. The $\gamma\beta$
block of $R_n^{-1}[-\nabla_\theta^2\ell_n^*]R_n^{-1}$ is
$d_n^{-1/2}n^{-1}[-\nabla_{\gamma\beta'}^2\ell_n^*]$, and the segment from
$\theta_{0,n}$ to $\widehat\theta_n^*$ lies in the convex set $\Nn$ when
$\widehat\theta_n^*$ does, so
Lemma~\ref{app:D:lem:signed}\ref{app:D:lem:signed:d} gives
$d_n^{1/2}J_{n,\gamma\beta}^*\pto(\Gamma,\bm0)$. Write
$\bm b_n=(b_{n,\gamma},\bm b_{n,\beta}')'$. As
$n^{2-5\alpha/2}(nd_n)^{-1/2}=d_n^2/n$ and
$n^{2-5\alpha/2}=d_n^{1/2}n^{3/2-2\alpha}$, the $\gamma$ row of
$J_n^*\bm b_n=-R_n^{-1}\nabla_\theta\Delta_n(\theta_{0,n})$ gives, w.p.a.1,
\[
 n^{2-5\alpha/2}J_{n,\gamma\gamma}^*b_{n,\gamma}
 =-\frac{d_n^2}{n}\nabla_\gamma\Delta_n(\theta_{0,n})
  -[d_n^{1/2}J_{n,\gamma\beta}^*]\,n^{3/2-2\alpha}\bm b_{n,\beta}
 \pto\frac{w_\gamma-\Gamma Q_z^{-1}\bm v}{12},
\]
by Lemma~\ref{app:D:lem:signed}\ref{app:D:lem:signed:c} and the limit of
$n^{3/2-2\alpha}\bm b_n$, whose scale part meets the zero block of $(\Gamma,\bm0)$. As
$J_{n,\gamma\gamma}^*\pto Q_w>0$, we have
${n^{2-5\alpha/2}b_{n,\gamma}\pto b_\gamma}$ with
${b_\gamma=(w_\gamma-\Gamma Q_z^{-1}\bm v)/(12Q_w)}$. This number is positive. As
$Q_z=E[zz']$, $EX=EX^3=0$, and $EX^2=2/3$, the linear projection $\Gamma Q_z^{-1}z$ of $c(X)$
on $z$ leaves the residual $X^2-2/3$, so
${(ET)^2(w_\gamma-\Gamma Q_z^{-1}\bm v)}=E[(X^2-2/3)T^{-2}]
=E[\mathrm e^{-2A}](\mathrm e^{\delta_0}-\mathrm e^{-\delta_0})^2/9>0$.
By \eqref{app:D:eq:laplace-linearization},
$(n^2\rho_n)^{1/2}(\widehat\gamma_n^*-\gamma_0)$ is thus a term that tends in
distribution to $N(0,Q_w^{-1})$ plus $n^{5\alpha/2-2}\{b_\gamma+\op(1)\}$, which
gives the limit $N(b_\gamma,Q_w^{-1})$ at $\alpha=4/5$ and divergence in
probability for $4/5<\alpha<1$.
\end{proof}

\subsection{Proof of Corollary~\ref{cor:efficiency}}\label{app:D:efficiency}

\begin{proof}[Proof of Corollary~\ref{cor:efficiency}]
Let $\mathcal Z_n=R_n^{-1}\nabla_\theta\ell_n(\theta_{0,n})$ and
$\theta_h=\theta_{0,n}+R_n^{-1}h$. As the law of the covariates does not
depend on $\theta$, the log-likelihood ratio of $\theta_h$ to $\theta_{0,n}$
is $\ell_n(\theta_h)-\ell_n(\theta_{0,n})$. Fix $M>0$. For $\|h\|\leq M$ and large $n$,
$\|R_n^{-1}h\|\leq Mn^{-1/2}<d_n^{-1/8}$, so the segment from $\theta_{0,n}$
to $\theta_h$ lies in $\Nn$ by Section~\ref{app:C:proof-mile}. By Taylor's formula with integral remainder and
\eqref{app:C:eq:hessian-uniform}, this ratio is
${h'\mathcal Z_n-\frac12h'Q_0h+\op(1)}$ uniformly over $\|h\|\leq M$, and
$\mathcal Z_n\dto N(0,Q_0)$ by Proposition~\ref{app:C:prop:score}. This is
local asymptotic normality. By Section~\ref{app:C:proof-mile} and
Proposition~\ref{app:C:prop:score},
$R_n(\widehat\theta_n-\theta_{0,n})=Q_0^{-1}\mathcal Z_n+\op(1)$. Le Cam's
first and third lemmas \citep[Section~3.10]{VanDerVaartWellner1996} then make
the laws under $\theta_h$ contiguous to those under $\theta_{0,n}$ and give
$R_n(\widehat\theta_n-\theta_h)\dto N(0,Q_0^{-1})$ under $\theta_h$ for every
$h$. By contiguity, the bounds after \eqref{app:D:eq:difference} hold under
$\theta_h$ as well. Hence the LMILE has the same limit when ${\alpha<3/4}$, and
its $\gamma$ block has the limit $N(0,Q_w^{-1})$, the $\gamma$ block of
$N(0,Q_0^{-1})$, when $\alpha<4/5$.
\end{proof}

\label{refs:start}
\bibliographystyle{econ-econometrica-nolinks}
\bibliography{refs_20261028}

\onlineappendix
\phantomsection\pdfbookmark[0]{Online Appendix}{oa}

\title{\Large Online Appendix to\\ ``Laplace Approximation for Sparse Network
Formation \\ with Correlated Random Effects''}
\author{Wayne Yuan Gao\and Ming Li\and Yapeng Zheng\thanks{Gao: Department of Economics, University of Pennsylvania, \href{mailto:waynegao@upenn.edu}{waynegao@upenn.edu}. Li: Department of Economics and Risk Management Institute, National University of Singapore, \href{mailto:mli@nus.edu.sg}{mli@nus.edu.sg}. Zheng: Department of Economics, The Chinese University of Hong Kong, \href{mailto:yapengzheng@link.cuhk.edu.hk}{yapengzheng@link.cuhk.edu.hk}.}}
\date{}
{\hypersetup{linkcolor=black}\maketitle}

\section{Preliminary results}\label{sm:S0}

Sections \ref{sm:SA}, \ref{sm:SC}, and \ref{sm:SD}, which prove results of
Appendices~\extref{app:A}, \extref{app:C}, and~\extref{app:D}, keep the notation of Appendix~\extref{app:A}. Section~\ref{sm:SC} completes
bounds proved on $\En(L)$ by
Lemma~\extref{app:A:lem:completion}\extref{app:A:lem:completion:c}, and
Sections~\ref{sm:SC} and~\ref{sm:SD} bound the parts of posterior expectations
off a posterior cube by
Lemma~\extref{app:A:lem:posterior}\extref{app:A:lem:posterior:b}.

Throughout this section $\mu\propto \mathrm e^{-V}$ on $\R^n$ with $V\in C^2$ and
$\nabla^2V\succeq c\bm I_n$ for some $c>0$, so $\mu$ has Gaussian tails and
functions of at most exponential growth have all $\mu$-moments. Write $C^1_{\exp}$ for the class of $g\in C^1$ with
$|g(x)|+\|\nabla g(x)\|\le C_g\mathrm e^{c_g\|x\|}$. For $f\in C^1_{\exp}$, the
Brascamp--Lieb (BL) inequality \citep[Theorem~4.1]{OA:BrascampLieb1976} provides the
variance bound
\begin{equation}
 \Var_\mu(f)\le E_\mu[\nabla f'(\nabla^2V)^{-1}\nabla f]
 \le c^{-1}E_\mu\|\nabla f\|^2.
 \label{sm:S0:eq:BL}
\end{equation}
Its first inequality also holds for
$\mu|_{\mathcal C}(\cdot)=\mu(\cdot\cap\mathcal C)/\mu(\mathcal C)$ with
$\mathcal C=\prod_i[-r_i,r_i]$, $r_i>0$, since \eqref{sm:S0:eq:BL}
applies to $V_m=V+m\sum_i(|x_i|-r_i)_+^4\in C^2$, whose Hessian dominates
$\nabla^2V$, and dominated convergence passes it to $\mu|_{\mathcal C}$ as
$m\to\infty$. If also $\nabla V$ has at most exponential growth, every
vector field $\bm w$ with components in $C^1_{\exp}$ satisfies
\begin{equation}
 E_\mu[\bm w'\nabla V]=E_\mu[\operatorname{div}\bm w],
 \qquad\text{in particular}\qquad
 E_\mu[F\,\partial_kV]=E_\mu[\partial_kF],
 \label{sm:S0:eq:ibp}
\end{equation}
where $\operatorname{div}\bm w=\sum_i\partial_iw_i$, both sides are finite,
and boundary terms vanish by the Gaussian tails.

\begin{lem}[Variance sandwich]\label{sm:S0:lem:sandwich}
Let $\mu\propto \mathrm e^{-V}$ with $V\in C^2$, $\nabla^2V\succeq c\bm I_n$
for some $c>0$, and $\|\nabla V\|+\|\nabla^2V\|$ of at most exponential
growth, and $f\in C^1_{\exp}$. Then
\[
 (E_\mu\nabla f)'(E_\mu\nabla^2V)^{-1}(E_\mu\nabla f)
 \le\Var_\mu(f)
 \le E_\mu[\nabla f'(\nabla^2V)^{-1}\nabla f].
\]
\end{lem}

\begin{proof}
The upper bound is \eqref{sm:S0:eq:BL}, and the lower bound extends the
Gaussian bound of \citet{OA:Cacoullos1982} to strongly log-concave measures.
Identity \eqref{sm:S0:eq:ibp} with $F\in\{1,f,\partial_lV\}$ yields
$E_\mu\nabla V=0$, $\Cov_\mu(f,\nabla V)=E_\mu\nabla f$, and
$\Var_\mu(\nabla V)=E_\mu\nabla^2V\succeq c\bm I_n$, all finite. With
$\bm c=(E_\mu\nabla^2V)^{-1}E_\mu\nabla f$, the Cauchy--Schwarz (CS)
inequality $\Cov_\mu(f,\bm c'\nabla V)^2\le\Var_\mu(f)\Var_\mu(\bm c'\nabla V)$
reads $Q^2\le\Var_\mu(f)\,Q$ for the lower bound $Q$ of the lemma.
\end{proof}

\begin{lem}[Poincar\'e moments, cf.\ \citealp{OA:AidaStroock1994}]
\label{sm:S0:lem:poincare-moments}
If $\Var_\mu(g)\le\kappa E_\mu\|\nabla g\|^2$ for all $g\in C^1_{\exp}$, then
$E_\mu|f-E_\mu f|^{2p}\le(2pG_f)^{2p}\kappa^p$ for all integers $p\ge1$ and
$f\in C^1_{\exp}$ with $\|\nabla f\|\le G_f$.
\end{lem}

\begin{proof}
Let $h=f-E_\mu f$ and $m_{2p}=E_\mu h^{2p}$, so $m_2\le\kappa G_f^2$. For
$p\ge2$, by the Poincar\'e inequality for $h^p$ and H\"older's inequality,
$m_{2p}\le\kappa p^2G_f^2m_{2p-2}+m_{2p-2}^{p/(p-1)}$. Under the
induction hypothesis $m_{2p-2}\le[2(p-1)G_f]^{2p-2}\kappa^{p-1}$ the two
terms divided by $(2pG_f)^{2p}\kappa^p$ are at most $1/4$ and $\mathrm e^{-2}$.
As $2$ and $\kappa$ are free of $p$, $p$ may grow with $n$.
\end{proof}

\begin{lem}[Poincar\'e inequality under a Lyapunov condition]
\label{sm:S0:lem:lyapunov-poincare}
Let $\bm S=\diag(\sigma_i)\succ0$ and
$\mathcal Kg=\sum_i\sigma_i^{-2}(\partial_i^2g-\partial_iV\,\partial_ig)$.
If a Borel set $\mathcal C$ with $\mu(\mathcal C)>0$ satisfies
$\Var_{\mu|_{\mathcal C}}(g)\le\kappa E_{\mu|_{\mathcal C}}\|\bm S^{-1}\nabla g\|^2$
for $g\in C^1_{\exp}$, as $\{x:\|\bm Sx\|_\infty\le r\}$ does by the
restricted \eqref{sm:S0:eq:BL} if
$\bm S^{-1}\nabla^2V\bm S^{-1}\succeq\kappa^{-1}\bm I_n$ there, and
$\mathcal H\in C^2$, $\mathcal H\ge1$, and $\mathcal K\mathcal H\le-\vartheta
\mathcal H+b1_{\mathcal C}$ with $\vartheta>0$, $b\ge0$, then
$\Var_\mu(f)\le\vartheta^{-1}(1+b\kappa)E_\mu\|\bm S^{-1}\nabla f\|^2$ for
$f\in C^1_{\exp}$.
\end{lem}

\begin{proof}
The argument is that of Theorem~1.4 of \citet{OA:BakryEtAl2008}, with
$\mathcal C$ in place of their ball, after $v=\bm Sx$
($\bm v=\bm S(\bm a-\widehat{\bm A})$ for the posterior). As
$\nabla_v=\bm S^{-1}\nabla_x$, this turns $\mathcal K$ into
$\Delta-\nabla V'\nabla$, $\|\bm S^{-1}\nabla g\|$ into $\|\nabla g\|$,
and the cube into $[-r,r]^n$, so let ${\bm S=\bm I_n}$. For
compactly supported $g\in C^1$, integration by parts and the inequality
$2xy-y^2\le x^2$ imply
\[
 \int g^2(-\mathcal K\mathcal H/\mathcal H)\,d\mu
 =\int(2g\mathcal H^{-1}\nabla g'\nabla\mathcal H
 -g^2\mathcal H^{-2}\|\nabla\mathcal H\|^2)\,d\mu
 \le\int\|\nabla g\|^2d\mu.
\]
Take $g=\chi_Rh$, $h=f-E_{\mu|_{\mathcal C}}f$, with cutoffs
$\chi_R\uparrow1$ vanishing for $\|x\|\ge2R$, $\|\nabla\chi_R\|\lesssim1/R$.
Add $b\int_{\mathcal C}g^2d\mu$ to both sides and let $R\to\infty$ by
monotone convergence on the left, where
$-\mathcal K\mathcal H/\mathcal H+b1_{\mathcal C}\ge\vartheta$ as $\mathcal H\ge1$,
and by $h,\|\nabla f\|\in L^2(\mu)$ on the right. The hypothesis on
$\mathcal C$ bounds
$\int_{\mathcal C}h^2d\mu=\mu(\mathcal C)\Var_{\mu|_{\mathcal C}}(f)$ by
$\kappa\int_{\mathcal C}\|\nabla f\|^2d\mu$, so
\[
 \vartheta\Var_\mu(f)\le\vartheta\int h^2d\mu
 \le\int\|\nabla f\|^2d\mu+b\int_{\mathcal C}h^2d\mu
 \le(1+b\kappa)\int\|\nabla f\|^2d\mu.\qedhere
\]
\end{proof}

\section{Proof of Lemma~\extref{app:A:lem:posterior}}\label{sm:SA}

\subsection{Inverse bounds}\label{sm:SA:inverse}

Write $\omega(v)=\Lambda(v)[1-\Lambda(v)]$. As $\Lambda'=\omega$ and
$|\omega'|\le\omega$, the logistic comparison of Appendix~\extref{app:A:notation}
gives
$|\omega(u+v)-\omega(u)|+|\Lambda(u+v)-\Lambda(u)|\le2\mathrm e^{|v|}\omega(u)|v|$
for all $u,v\in\R$.

\begin{lem}[Inverse bounds]\label{sm:S1:lem:inverse}
Let Assumption \extref{assu:design} hold and fix $0\le\alpha<1$. Let
$\bm\Omega=\diag(\omega_{ij})$ have entries in
$[\rho_n\varphi_n^{-1},\rho_n\varphi_n]$, put $\bm K=\bm B'\bm\Omega\bm B$,
$\bm M=\bm I_N-\bm B\bm K^{-1}\bm B'\bm\Omega$, and
$\bm K_\Delta=\bm K+\bm\Delta$ for a diagonal $\bm\Delta$ with
$0\le\Delta_{ii}\le C_\Delta$, such as $\bm S^{-2}$. For large $n$, with
constants depending only on $C_\Delta$, Assumption
\extref{assu:design}, and, in part~\ref{sm:S1:lem:inverse:d}, the Lipschitz
constant and the bound on the diameter of $\mathcal C$, the following hold.
\begin{enumerate}
\item\label{sm:S1:lem:inverse:a} Let $\mu$ and $\mu_\Delta$ be the largest absolute values of the
off-diagonal entries of $\bm K^{-1}$ and $\bm K_\Delta^{-1}$. Then
$\mu+\mu_\Delta\lesssim\epsilon_n/n$, and the diagonal entries of
$\bm K^{-1}$ and $\bm K_\Delta^{-1}$ are $O(\epsilon_n)$.
\item\label{sm:S1:lem:inverse:b} The norms $\|\cdot\|_\infty$ and $\|\cdot\|$ of $\bm K^{-1}$,
$\bm K_\Delta^{-1}$, and $\bm S^{-1}\bm K_\Delta^{-1}\bm S^{-1}$ are at most
$C\epsilon_n$.
\item\label{sm:S1:lem:inverse:c} For every array $\bm V=\{V_{ij}\}_{i<j}$ with
$\max_{i<j}\|V_{ij}\|\le C_V$, every row of
$\bm K^{-1}\bm B'\bm\Omega\bm V$, of $\bm K_\Delta^{-1}\bm B'\bm\Omega\bm V$,
and of $\bm M\bm V$ has norm at most $CC_V\varphi_n$.
\item\label{sm:S1:lem:inverse:d} On a convex $\mathcal C\subset\R^n$ of bounded
$\ell_\infty$-diameter on which the indices $\eta_{ij}(\bm x)$ are
$C$-Lipschitz in $\|\cdot\|_\infty$ and the weights
$\omega_{ij}(\bm x)=\omega(\eta_{ij}(\bm x))$ lie in
$[\rho_n\varphi_n^{-1},\rho_n\varphi_n]$, the matrices
$\bm K(\bm x)=\bm B'\bm\Omega(\bm x)\bm B$ and
$\bm H(\bm x)=\bm S\bm K(\bm x)\bm S+\bm I_n$ satisfy
$\|\bm K(\bm x)-\bm K(\bm x')\|_\infty+\|\bm H(\bm x)-\bm H(\bm x')\|_\infty
\lesssim d_n\varphi_n\|\bm x-\bm x'\|_\infty$
for $\bm x,\bm x'\in\mathcal C$.
\end{enumerate}
\end{lem}

\begin{proof}
For parts~\ref{sm:S1:lem:inverse:a} and \ref{sm:S1:lem:inverse:b}, $\bm K$ is symmetric with off-diagonal entries
$K_{ij}=\omega_{ij}\in[m,M]$, where $m=\rho_n\varphi_n^{-1}$ and $M=\rho_n\varphi_n$, and its diagonal
entries are the row sums $K_{ii}=\sum_{j\ne i}K_{ij}\ge(n-1)m$, as
$\bm K=\sum_{i<j}\omega_{ij}(\bm\iota_i+\bm\iota_j)(\bm\iota_i+\bm\iota_j)'$. For every such matrix and $n\ge3$,
Proposition~1 of \citet{OA:YanZhaoQin2015} gives
\[
 \|\bm K^{-1}-\diag(\bm K)^{-1}\|_{\max}
 \le\frac{M\{nM+(n-2)m\}}{2m^3(n-2)(n-1)^2}+\frac1{2m(n-1)^2}
  +\frac1{mn(n-1)}
 \le\frac{8M^2}{m^3n^2},
\]
where the last step uses $m\le M$ and $n\ge3$, and $M^2/(m^3n^2)=\varphi_n^5/(n^2\rho_n)$ is
$\epsilon_n/n$. With $1/K_{ii}\le\varphi_n/[(n-1)\rho_n]\lesssim\epsilon_n$, this gives
$\mu\lesssim\epsilon_n/n$, $|[\bm K^{-1}]_{ii}|\lesssim\epsilon_n$, and
$\|\bm K^{-1}\|_\infty\lesssim\epsilon_n$. The resolvent
identity $\bm K_\Delta^{-1}=\bm K^{-1}-\bm K^{-1}\bm\Delta\bm K_\Delta^{-1}$
implies
$\|\bm K_\Delta^{-1}\|_\infty\le\|\bm K^{-1}\|_\infty(1+C_\Delta\|\bm K_\Delta^{-1}\|_\infty)$,
so $\|\bm K_\Delta^{-1}\|_\infty\le2\|\bm K^{-1}\|_\infty\lesssim\epsilon_n$ once
$C_\Delta\|\bm K^{-1}\|_\infty\le1/2$, which bounds the diagonal of
$\bm K_\Delta^{-1}$. For $i\ne j$, the $(i,j)$ entry of the identity reads
\[
 [\bm K_\Delta^{-1}]_{ij}
 =[\bm K^{-1}]_{ij}\big(1-\Delta_{jj}[\bm K_\Delta^{-1}]_{jj}\big)
  -\sum\nolimits_{l\ne j}[\bm K^{-1}]_{il}\Delta_{ll}[\bm K_\Delta^{-1}]_{lj},
\]
where $\Delta_{jj}|[\bm K_\Delta^{-1}]_{jj}|\le2C_\Delta\|\bm K^{-1}\|_\infty\le1$
and the sum is at most $C_\Delta\|\bm K^{-1}\|_\infty\mu_\Delta\le\mu_\Delta/2$.
Hence $\mu_\Delta\le2\mu+\mu_\Delta/2$, that is,
$\mu_\Delta\le4\mu\lesssim\epsilon_n/n$. Part~\ref{sm:S1:lem:inverse:b} follows from
$\|\cdot\|\le\|\cdot\|_\infty$ for symmetric matrices and bounded scales.

Part~\ref{sm:S1:lem:inverse:c}. Every row of $\bm B'\bm\Omega\bm V$ has norm at most
$C_V\sum_{j\ne l}\omega_{lj}\le C_Vd_n\varphi_n$, so part~\ref{sm:S1:lem:inverse:a} bounds the
rows of $\bm K^{-1}\bm B'\bm\Omega\bm V$ and
$\bm K_\Delta^{-1}\bm B'\bm\Omega\bm V$ by
$(\epsilon_n+n\epsilon_n/n)C_Vd_n\varphi_n\lesssim C_V\varphi_n$, and
$(\bm M\bm V)_{ij}=V_{ij}-(\bm K^{-1}\bm B'\bm\Omega\bm V)_{i\cdot}
-(\bm K^{-1}\bm B'\bm\Omega\bm V)_{j\cdot}$.

Part~\ref{sm:S1:lem:inverse:d}. Index differences on $\mathcal C$ are bounded, so by the logistic
comparison,
$|\omega_{ij}(\bm x)-\omega_{ij}(\bm x')|\lesssim\rho_n\varphi_n\|\bm x-\bm x'\|_\infty$,
and summing over $j\ne i$ bounds the rows of
$\bm K(\bm x)-\bm K(\bm x')$, whose diagonal entries are sums of its
off-diagonal ones. The bound for $\bm H$ follows from the scale range.
\end{proof}

\subsection{Degree matching}\label{sm:SA:degree}

For an array $\bm\xi=\{\xi_{ij}\}_{i<j}$ put
$p_{ij}(\bm t)=\Lambda(\eta_{0,ij}+\xi_{ij}+t_i+t_j)$ and consider the
degree-matching system
$\sum_{j\ne i}p_{ij}(\bm t)=\sum_{j\ne i}p_{0,ij}$, $i=1,\ldots,n$. At
$\bm\xi=\bm W(\gamma-\gamma_0)$ its solution is the shift $\bm t(\gamma)$ of
Appendix~\extref{app:A:regularity}, and
$C_\xi=C_W\sup_{\gamma\in\Theta_\gamma}r_\gamma$ bounds
$\|\bm W(\gamma-\gamma_0)\|_\infty$.

\begin{lem}[Degree matching]\label{sm:S2:lem:degree}
Let Assumption \extref{assu:design} hold and fix $0\le\alpha<1$ and $L>0$.
\begin{enumerate}
\item\label{sm:S2:lem:degree:a} For $n\ge3$ and every $\bm\xi$ the system has a unique solution,
$\gamma\mapsto\bm t(\gamma)$ is continuous, and $\bm t(\gamma_0)=0$. On
$\En(L)$, for each fixed $\nu>0$ and large $n$,
$\|\bm t(\gamma)\|_\infty\le\varphi_nr_\gamma$ whenever
$r_\gamma\le n^{-\nu}$.
\item\label{sm:S2:lem:degree:b} If $0<\alpha<1$, then
$\sup_{\gamma\in\Theta_\gamma}\|\bm t(\gamma)\|_\infty\lesssim1$ on $\En(L)$ for
large $n$.
\item\label{sm:S2:lem:degree:c} If $\alpha=0$, then on $\En(L)$ and for large $n$,
$\sup_{\gamma\in\Theta_\gamma}\|\bm t(\gamma)\|_\infty\lesssim\sqrt{\log n}$, so
that $\mathrm e^{\|\bm t(\gamma)\|_\infty}\le\varphi_n$, and
$\sup_{\gamma\in\Theta_\gamma}\max_{i\in J_u}|t_i(\gamma)|\le C_u$ for every
fixed integer $u\ge1$ and $n\ge n_0(u)$.
\end{enumerate}
\end{lem}

\begin{proof} Part~\ref{sm:S2:lem:degree:a}. The function
$Q(\bm t)=\sum_{i<j}\mathrm b(\eta_{0,ij}+\xi_{ij}+t_i+t_j)
-\sum_it_i\sum_{j\ne i}p_{0,ij}$ has the system as its stationary equations
and Hessian $\bm B'\bm\Omega(\bm t)\bm B\succ0$ for $n\ge3$. As
$\sum_it_i\sum_{j\ne i}p_{0,ij}=\sum_{i<j}p_{0,ij}(t_i+t_j)$, each dyad adds
$\mathrm b(x+s)-ps$ to $Q$, with $x=\eta_{0,ij}+\xi_{ij}$, $s=t_i+t_j$, and
$p=p_{0,ij}$. This is at least $\min\{p,1-p\}|s|-|x|$ by
$\mathrm b(y)\ge\max\{y,0\}$. Since
$\|\bm B\bm t\|_1\ge\|\bm B\bm t\|\ge(n-2)^{1/2}\|\bm t\|$ by
$\bm B'\bm B=(n-2)\bm I_n+\bm 1\bm 1'$,
$Q(\bm t)\ge\min_{i<j}\min\{p_{0,ij},1-p_{0,ij}\}(n-2)^{1/2}\|\bm t\|
-\sum_{i<j}|\eta_{0,ij}+\xi_{ij}|$, so the strictly convex $Q$ is coercive and its unique minimizer is the
unique solution. The implicit function theorem with the nonsingular
Jacobian $\bm B'\bm\Omega(\bm t)\bm B$ makes $\gamma\mapsto\bm t(\gamma)$
continuous, and $\bm t=0$ solves the system at $\bm\xi=0$, so
${\bm t(\gamma_0)=0}$. For the local bound let $\bm\xi=\bm W(\gamma-\gamma_0)$
with $r_\gamma\le n^{-\nu}$, and let $\bm F(\bm t)$ be the difference
of the two sides of the system, with Jacobian
$\bm K(\bm t)=\bm B'\bm\Omega(\bm t)\bm B$. On $\{\|\bm A\|_\infty\le C_L\sqrt{\log n}\}$ the true weights lie
in $[\rho_n\varphi_n^{-1},\rho_n\varphi_n]$, so $\|\bm F(0)\|_\infty\lesssim d_n\varphi_n\|\bm\xi\|_\infty$ by the logistic comparison, $\beta_J=\|\bm K(0)^{-1}\|_\infty\lesssim\epsilon_n$ by Lemma
\ref{sm:S1:lem:inverse}\ref{sm:S1:lem:inverse:b},
and $r_*=\|\bm K(0)^{-1}\bm F(0)\|_\infty\lesssim\varphi_n\|\bm\xi\|_\infty=o(1)$.
If $r_*=0$, then $\bm F(0)=0$ and $\bm t(\gamma)=0$ by uniqueness.
Otherwise, on the open convex set $\{\|\bm t\|_\infty<3r_*\}$ the weights
stay in range and Lemma
\ref{sm:S1:lem:inverse}\ref{sm:S1:lem:inverse:d} provides a Lipschitz constant $L_J=Cd_n\varphi_n$
of the Jacobian in $\|\cdot\|_\infty$. As
$h=\beta_JL_Jr_*\lesssim\varphi_nn^{-\nu}$, $h<1/2$ for large $n$, and
the Newton--Kantorovich theorem, Theorem~12.6.2 of
\citet{OA:OrtegaRheinboldt1970}, applied in this norm,
places a zero, hence $\bm t(\gamma)$, in the closed ball of radius
$t^*=2r_*/(1+\sqrt{1-2h})\le2r_*<3r_*$ about the origin, which lies in that set.
Thus $\|\bm t(\gamma)\|_\infty\le2r_*\lesssim\varphi_n\|\bm\xi\|_\infty
\le C_W\varphi_nr_\gamma$.

Part~\ref{sm:S2:lem:degree:b}. Let $0<\alpha<1$ and fix $\psi_n=\mathrm e^{C\sqrt{\log n}}$ with
$d_{0,i}=\sum_{j\ne i}p_{0,ij}\in[d_n/\psi_n,d_n\psi_n]$ and
$\mathrm e^{\eta_{0,ij}+\xi_{ij}}\in[\rho_n/\psi_n,\rho_n\psi_n]$ on
$\{\|\bm A\|_\infty\le C_L\sqrt{\log n}\}$. Put
$s_i=\mathrm e^{t_i}$, $\Sigma_s=\sum_is_i$, $s_{\max}=s_{i^*}$ and
$s_{\min}=s_{i_*}$ with $i^*\ne i_*$, and $r_s=s_{\max}/s_{\min}$. Dyad $ij$
then has fitted odds
$\mathrm e^{\eta_{0,ij}+\xi_{ij}+t_i+t_j}=\mathrm e^{\eta_{0,ij}+\xi_{ij}}s_is_j$
in $[\rho_ns_is_j/\psi_n,\rho_n\psi_ns_is_j]$. We first show that all
fitted odds are $o(1)$. If
$\rho_ns_{\max}s_{\min}/\psi_n\ge1$, every link of $i^*$ has fitted
probability at least $1/2$, against $d_{0,i^*}\le d_n\psi_n=o(n)$. So the
product is below one, and $x/(1+x)\ge x/2$ on $[0,1]$ at $i^*$ implies
$(n-1)\rho_ns_{\max}s_{\min}/(2\psi_n)\le d_n\psi_n$, so
$s_{\max}s_{\min}\le4\psi_n^2$. At $i_*$, dropping the link to $i^*$ leads to
$d_n/(2\psi_n)\le d_{0,i_*}-1\le\rho_n\psi_ns_{\min}(\Sigma_s-s_{\max})$, so
$s_{\min}(\Sigma_s-s_{\max})\ge n/(2\psi_n^2)$. As the fitted odds at $i^*$
are at most $\rho_n\psi_ns_{\max}^2=\rho_n\psi_nr_ss_{\max}s_{\min}$, the
degree of $i^*$ satisfies
\[
 d_n\psi_n\ge(\rho_n/\psi_n)s_{\max}(\Sigma_s-s_{\max})/(1+\rho_n\psi_ns_{\max}^2)
 \ge d_nr_s/[2\psi_n^3(1+4\rho_n\psi_n^3r_s)],
\]
hence $r_s\le2\psi_n^4+8\rho_n\psi_n^7r_s$, so $r_s\le4\psi_n^4$,
$s_{\max}\le4\psi_n^3$, and all fitted odds are at most
$16\rho_n\psi_n^7=o(1)$. From here $\psi_n$ is absorbed into $\varphi_n$.
Put $x_i=\rho_n^{-1/2}\mathrm e^{q_{0,i}}=\exp(\mu_0/2+X_i'\delta_0+\sigma_{0,i}A_i)
\in[\varphi_n^{-1},\varphi_n]$, $y_i=x_is_i$, $S_x=\sum_ix_i$, and
$S_y=\sum_iy_i$. The true and fitted odds are
$\mathrm e^{W_{ij}'\gamma_0}\rho_nx_ix_j$ and $\mathrm e^{W_{ij}'\gamma}\rho_ny_iy_j$, both
$o(1)$, with $\mathrm e^{W_{ij}'\gamma}\in[c,C]$. Since $x/(1+x)\in[x/2,x]$ on
$[0,1]$ and $\max_ix_i/S_x\le\varphi_n^2/n$, the $i$th equation implies $cx_iS_x\le y_i(S_y-y_i)\lesssim x_iS_x$ for every
$i$. Summing yields $S_y^2-\sum_jy_j^2\asymp S_x^2$, so
$y_i(S_y-y_i)\lesssim\varphi_n^2n^{-1}(S_y^2-\sum_jy_j^2)$. If $y_i\ge S_y/2$
for some $i$, then $S_y-y_i\le y_i$ and
$S_y^2-\sum_jy_j^2=2y_i(S_y-y_i)+(S_y-y_i)^2-\sum_{j\ne i}y_j^2
\le3y_i(S_y-y_i)$, a contradiction for large $n$. Hence
$\max_iy_i<S_y/2$, $\sum_iy_i^2\le S_y^2/2$, and
$S_y-y_i\asymp S_y\asymp S_x$, and the two-sided bound implies
$c\le s_i=y_i/x_i\le C$.

Part~\ref{sm:S2:lem:degree:c}. Since $\alpha=0$, $z_i'\lambda_{0,n}$ is bounded and
$|q_{0,i}|+|A_i|+\|X_i\|\le C_1(1+|A_i|)$ for a fixed $C_1\ge1$. For
integers $u\ge1$ let $G(u)=\{i:|q_{0,i}|+|A_i|+\|X_i\|\le u\}$. A node
outside $G(u)$ has $|A_i|>u/C_1-1\ge v_u=\lfloor u/C_1\rfloor-1$, so
$G(u)^c\subset J_{v_u}^c$, and for integers
$\underline u=\lceil4C_1\rceil\le u\le\sqrt{\log n}$ the level $v_u$ is an
integer in $[u/(2C_1),\sqrt{\log n}]$. The count clause of $\En(L)$ at
$v_u$ yields, with $c=1/(2C_1^2)$,
\begin{equation}
 n-|G(u)|\le|J_{v_u}^c|\le2n\mathrm e^{-v_u^2/2}\le2n\mathrm e^{-cu^2/4}
 \quad\text{for all integers }\underline u\le u\le\sqrt{\log n}.
 \label{sm:S2:eq:good-node-count}
\end{equation}

The proof bounds $\bm t$ on the sets $G(u)$ by induction over $u$ up to
$\sqrt{\log n}$ and then on the other nodes. We use a transfer bound for $n\ge8$ and
$G\subset\{1,\ldots,n\}$. If $M_0,M_1,T\ge0$, $|G^c|\le n\mathrm e^{-M_0}/8$,
$\max_{j\in G}|t_j|\le T$, and a node $i$ has $|\eta_{0,ij}|\le M_0$ and
$|\eta_{0,ij}+\xi_{ij}|\le M_1$ for every $j\in G\setminus\{i\}$, then
$|t_i|\le M_0+M_1+T+\log4$. To see this, note that $n\ge8$ and $|G^c|\le n/8$ imply
$|G\setminus\{i\}|\ge3n/4$, and
$\min\{p_{0,ij},1-p_{0,ij}\}\ge\Lambda(-M_0)\ge \mathrm e^{-M_0}/2$ for these
$j$, so dropping the dyads outside $G$ from equation $i$ leads to
$\sum_{j\in G\setminus\{i\}}p_{ij}(\bm t)
\ge\sum_{j\in G\setminus\{i\}}p_{0,ij}-|G^c|\ge n\mathrm e^{-M_0}/4$, and likewise
for $1-p_{ij}(\bm t)$. As $p_{ij}(\bm t)\le \mathrm e^{M_1+T+t_i}$ and
$1-p_{ij}(\bm t)\le \mathrm e^{M_1+T-t_i}$ for these at most $n$ nodes, both
exponentials are at least $\mathrm e^{-M_0}/4$, as claimed.

With $\bar C=C_W\|\gamma_0\|+C_\xi+2$,
$|\eta_{0,ij}|+|\xi_{ij}|\le C_W\|\gamma_0\|+|q_{0,i}|+|q_{0,j}|+C_\xi
\le\bar C\max\{u,v\}$ for $i\in G(u)$ and $j\in G(v)$, $u,v\ge1$. Let
$\varkappa=c/(8\bar C)$. For every constant $C_v$ and integers
$\underline u\le v\le u\le\varkappa v^2$ with $v\ge5/\varkappa$ and
$u\le\sqrt{\log n}$,
\begin{equation}
 \max_{j\in G(v)}|t_j|\le C_vv
 \quad\Longrightarrow\quad
 \max_{i\in G(u)}|t_i|\le2\bar Cu+C_vv+\log4.
 \label{sm:S2:eq:inductive-step}
\end{equation}
Since $cv^2/4=2\bar C\varkappa v^2\ge2\bar Cu$ and
$\bar Cu\ge5/\varkappa\ge40$, \eqref{sm:S2:eq:good-node-count} implies
$|G(v)^c|\le2n\mathrm e^{-cv^2/4}\le n\mathrm e^{-\bar Cu}/8$, and the transfer bound applies
with $G=G(v)$, $M_0=M_1=\bar Cu$, $T=C_vv$.

The induction starts from an interior bound. For fixed $b\in(0,1]$ and
$C_\eta\ge1$ let $u_\dagger$ be a fixed integer with
$bu^2/4-C_\eta u\ge\log64$ for $u\ge u_\dagger$. If $n\ge8$, $u\ge u_\dagger$
is an integer, $|\eta_{0,ij}|\le C_\eta u$ for distinct $i,j\in G$, and
$|G^c|\le2n\mathrm e^{-bu^2/4}$, then $\max_{i\in G}|t_i|\le C(\underline p)$ for
$\underline p=\Lambda(-C_\eta u)$, a constant depending only on
$\underline p$ and $C_\xi$. To see this, note that
$p_{0,ij}=\Lambda(\eta_{0,ij})\in[\underline p,1-\underline p]$ for
distinct $i,j\in G$, and $\underline p\ge \mathrm e^{-C_\eta u}/2$ implies
$|G^c|\le2n\mathrm e^{-C_\eta u}/64\le\underline pn/16$. Multiplying the $i$th
equation by $t_i$ and summing over $i$, we obtain
\begin{equation}
 \sum\nolimits_{i<j}(t_i+t_j)[p_{ij}(\bm t)-p_{0,ij}]=0.
 \label{sm:S2:eq:energy}
\end{equation}
As $p_{ij}(\bm t)-p_{0,ij}$ has the sign of $\xi_{ij}+t_i+t_j$, a
negative summand has $|t_i+t_j|\le|\xi_{ij}|\le C_\xi$, so every summand is
at least $-C_\xi$. Distinct $i,j\in G$ have
$|\eta_{0,ij}|\le C_\eta u=C_p=\log((1-\underline p)/\underline p)$, and with
$R_0=C_p+C_\xi+\log(2/\underline p)$, $t_i+t_j\ge R_0$ implies
$p_{ij}(\bm t)\ge2/(2+\underline p)$ and
$p_{ij}(\bm t)-p_{0,ij}\ge\underline p/2$, symmetrically below $-R_0$. Summands
within $G$ are at least
$\underline p|t_i+t_j|/2-C_\xi-\underline pR_0/2$ and the others at least
$-C_\xi$. As the $N\le n^2/2$ summands add up to zero by
\eqref{sm:S2:eq:energy}, it follows that
$\sum_{i<j\in G}|t_i+t_j|\le(C_\xi/\underline p+R_0/2)n^2$. As
$2t_i=(t_i+t_j)+(t_i+t_k)-(t_j+t_k)$, summing
$2|t_i|\le|t_i+t_j|+|t_i+t_k|+|t_j+t_k|$ over pairs
$\{j,k\}\subset G\setminus\{i\}$ and $i\in G$, which counts each pair of $G$
exactly $3(m-2)$ times, we obtain
$(m-1)(m-2)\sum_{i\in G}|t_i|\le3(m-2)\sum_{i<j\in G}|t_i+t_j|$ with
$m=|G|\ge n/2+1$, so $\sum_{i\in G}|t_i|\le C_tn$ with
$C_t=6C_\xi/\underline p+3R_0$.
By Markov's inequality $G'=\{i\in G:|t_i|\le\bar t\}$ with
$\bar t=16C_t/\underline p$ has
${|G'^c|\le|G^c|+C_tn/\bar t\le\underline pn/8\le n\mathrm e^{-C_p}/8}$, and the
transfer bound with $G'$, $M_0=C_p$, $M_1=C_p+C_\xi$, $T=\bar t$ implies
$|t_i|\le2C_p+C_\xi+\bar t+\log4$ for every $i\in G$. As
$\underline p=\Lambda(-C_\eta u)$, this constant grows exponentially in $u$, so
the interior bound is applied only at fixed levels.

To start, fix an integer
$u_0\ge\max\{\underline u,5/\varkappa,u_\dagger\}$, with $u_\dagger$ for
$b=c$ and $C_\eta=\bar C$. Distinct $i,j\in G(u_0)$ have
$|\eta_{0,ij}|\le\bar Cu_0$, so \eqref{sm:S2:eq:good-node-count} and the
interior bound imply $\max_{i\in G(u_0)}|t_i|\le C_{u_0}u_0$ with fixed
$C_{u_0}=C(\Lambda(-\bar Cu_0))/u_0$. Let $U=\lfloor\sqrt{\log n}\rfloor$
and $u_{k+1}=2u_k$ while $2u_k\le U$, with a final step to $U$ if needed. As
$u_k\ge5/\varkappa$, each step has $u_k\le u_{k+1}\le2u_k\le\varkappa u_k^2$,
and by \eqref{sm:S2:eq:inductive-step} with $v=u_k$ and $u=u_{k+1}$,
$\max_{i\in G(u_{k+1})}|t_i|\le C_{u_{k+1}}u_{k+1}$ with
$C_{u_{k+1}}=2\bar C+(C_{u_k}u_k+\log4)/u_{k+1}$, at most
$2\bar C+1+C_{u_k}/2$ at a doubling step and $2\bar C+1+C_{u_k}$ at the
final one. So all $C_{u_k}$ are below a fixed $C_\infty$ and
$\max_{i\in G(U)}|t_i|\le C_\infty\sqrt{\log n}$.

On $\{\|\bm A\|_\infty\le C_L\sqrt{\log n}\}$,
$|\eta_{0,ij}|+|\xi_{ij}|\lesssim\sqrt{\log n}$, and
\eqref{sm:S2:eq:good-node-count} at $U\ge\sqrt{\log n}-1$ yields
$|G(U)^c|\le2n^{1-c/4+o(1)}\le n\mathrm e^{-C\sqrt{\log n}}/8$. For
$i\notin G(U)$, the transfer bound with $G=G(U)$ and
$M_0=M_1=T=C\sqrt{\log n}$, $C\ge C_\infty$, implies
$|t_i|\le3C\sqrt{\log n}+\log4$, so $\|\bm t(\gamma)\|_\infty\lesssim\sqrt{\log n}$.
For the cores, $|\eta_{0,ij}|\le C_\eta u$ on $J_u$ with
$C_\eta=C_W\|\gamma_0\|+4C_1$ and $|J_u^c|\le2n\mathrm e^{-u^2/2}\le2n\mathrm e^{-u^2/4}$
by the count clause, so by the interior bound with $b=1$,
$\max_{i\in J_u}|t_i|\le C(\Lambda(-C_\eta u))$ for fixed integers
$u\ge u_\dagger$, and the inclusion $J_u\subset J_{u_\dagger}$ extends the bound to
every smaller level $u$.
\end{proof}

\subsection{The Lyapunov drift}\label{sm:SA:drift}

Fix $\theta\in\Theta_n$, put $\bm U=\bm a-\widehat{\bm A}(\theta)$ and
$\delta_{ij}=\sigma_iU_i+\sigma_jU_j$, so that
$\eta_{ij}=\widehat\eta_{ij}+\delta_{ij}$ and $\bm q-\widehat{\bm q}=\bm S\bm U$.
The mode equation
$\sigma_i\sum_{j\ne i}[Y_{ij}-\Lambda(\widehat\eta_{ij})]=\widehat A_i$ gives
$\widehat{\bm A}'\bm U=\sum_{i<j}[Y_{ij}-\Lambda(\widehat\eta_{ij})]\delta_{ij}$,
so in $\bm U$ the posterior $\pi_\theta$ has density proportional to
$\mathrm e^{-V(\bm U)}$ with the centered posterior potential, the negative log
posterior density up to an additive constant,
\begin{equation}
 V(\bm U)=\tfrac12\|\bm U\|^2+\sum_{i<j}\big[\mathrm b(\widehat\eta_{ij}+\delta_{ij})
  -\mathrm b(\widehat\eta_{ij})-\Lambda(\widehat\eta_{ij})\delta_{ij}\big],
 \label{sm:S3:eq:bregman}
\end{equation}
which by convexity of $\mathrm b$ satisfies $V\ge\|\bm U\|^2/2$, $\nabla V(0)=0$,
$\nabla^2V=\bm I_n+\bm S\bm B'\bm\Omega\bm B\bm S$ with $\bm\Omega$ at
$\bm a$, and
\begin{equation}
 \partial_{U_i}V=U_i+\sigma_i\sum_{j\ne i}
  [\Lambda(\widehat\eta_{ij}+\delta_{ij})-\Lambda(\widehat\eta_{ij})].
 \label{sm:S3:eq:partial-v}
\end{equation}
In $\bm U$ the cube $\mathcal C_{r}(\theta)$ is
$\mathcal C_r=\{\bm U:\|\bm S\bm U\|_\infty\le r\}$. For fixed $r>0$ fix
$C_\Phi=25/r$, so that $r/4-C_\Phi^{-1}>0$ and
$\mathrm e^{-C_\Phi(\log n)r/8}\le n^{-3}$, and a smooth convex
nondecreasing function $\mathrm h$ on $[0,\infty)$ with $\mathrm h=0$ on
$[0,r/4]$, $0\le\mathrm h'\le1$, and $\mathrm h'=1$ on $[r/2,\infty)$. With
$\mathrm h_i=\mathrm h(\sigma_i|U_i|)$, $\mathrm h_i'=\mathrm h'(\sigma_i|U_i|)$,
and $s_i=\operatorname{sign}(U_i)$, the soft maximum, its weights
$\Phi_i(\bm U)=\mathrm e^{C_\Phi(\log n)\mathrm h_i}/\sum_k\mathrm e^{C_\Phi(\log n)\mathrm h_k}$,
the dyad weights, and the drift sum are
\begin{align*}
 \Phi(\bm U)&=\frac{1}{C_\Phi\log n}\log\Big(\frac1n\sum_{i=1}^n
   \mathrm e^{C_\Phi(\log n)\mathrm h_i}\Big),\qquad
 \Phi_{kj}=\Phi_k\mathrm h_k's_k+\Phi_j\mathrm h_j's_j\qquad\text{and}\\
 \mathcal Q(\bm U)&=\sum_{1\le k<j\le n}\Phi_{kj}
   [\Lambda(\widehat\eta_{kj}+\delta_{kj})-\Lambda(\widehat\eta_{kj})].
\end{align*}
Thus $\Phi_i>0$, $\sum_i\Phi_i=1$,
$\max\{0,\max_i\mathrm h_i-C_\Phi^{-1}\}\le\Phi\le\max_i\mathrm h_i$ because
$\mathrm h\ge0$, and $\Phi$ is
smooth as $\mathrm h$ vanishes near zero. The proof of Lemma
\extref{app:A:lem:posterior} below derives parts~\extref{app:A:lem:posterior:b}
and~\extref{app:A:lem:posterior:c} from the Lyapunov function
$\mathrm e^{c\Phi}$, whose drift is controlled by $\mathcal Q$. Since the
weights in $\bm\Omega$ vanish as $|\delta_{ij}|\to\infty$, $\bm I_n$ is the best
lower bound on $\nabla^2V$ over $\R^n$. With this bound alone,
\eqref{sm:S0:eq:BL} gives only $\Var_\theta(f)\le E_\theta\|\nabla_af\|^2$,
without the factor $d_n^{-1}\varphi_n$ of part~\extref{app:A:lem:posterior:c}.

\begin{lem}[Lyapunov drift]\label{sm:S3:lem:drift}
Let Assumption \extref{assu:design} hold and fix $0\le\alpha<1$ and
$L>0$, with $r$, $\mathrm h$, and $\Phi_{kj}$ as above. For all
sufficiently large $n$ and some constant $c>0$ that depends only on $r$, on $\En(L)$, $\mathcal Q(\bm U)\ge0$ for
$\bm U\in\R^n$ and
$\mathcal Q(\bm U)\ge c\,n\rho_n\varphi_n^{-1}(\log n)^{-1}$ for
$\bm U\in\mathcal C_{3r/4}^c$.
\end{lem}

\begin{proof}
The proof uses only $\widehat\omega_{ij}\ge\rho_n\varphi_n^{-1}$ from Lemma
\extref{app:A:lem:posterior}\extref{app:A:lem:posterior:a}, which is proved below without this lemma.
Integrating $\omega$ over $[u,u+t]$ with the logistic comparison shows that
$\operatorname{sign}(t)[\Lambda(u+t)-\Lambda(u)]\ge\omega(u)(1-\mathrm e^{-|t|})$
for all $u,t\in\R$. The products $\Phi_{kj}\delta_{kj}$ are nonnegative
because $\Phi_k\mathrm h_k'$ is proportional to $\mathrm w(\sigma_k|U_k|)$ with
$\mathrm w(y)=\mathrm e^{C_\Phi(\log n)\mathrm h(y)}\mathrm h'(y)$, which is
nondecreasing since $\mathrm h$ is nondecreasing and convex. If $s_k=s_j$, all terms of
$\Phi_{kj}$ and $\delta_{kj}$ have the sign $s_k$. Otherwise the node with
the larger $\sigma_l|U_l|$ carries a weight at least as large, and $\Phi_{kj}$ and
$\delta_{kj}$ have its sign or vanish. Each summand is therefore
$|\Phi_{kj}|\operatorname{sign}(\delta_{kj})[\Lambda(\widehat\eta_{kj}+\delta_{kj})-\Lambda(\widehat\eta_{kj})]
\ge\rho_n\varphi_n^{-1}|\Phi_{kj}|(1-\mathrm e^{-|\delta_{kj}|})$, which
proves the first claim and implies $\mathcal Q\ge\rho_n\varphi_n^{-1}\Gamma_1$ with
$\Gamma_1=\sum_{k<j}|\Phi_{kj}|(1-\mathrm e^{-|\delta_{kj}|})$. It remains
to show $\Gamma_1\gtrsim n/\log n$ off $\mathcal C_{3r/4}$. It suffices to
find nodes $k$ of total weight bounded below, each with order $n$ partners
$j$ such that $|\Phi_{kj}|\ge\Phi_k/2$ and $|\delta_{kj}|\gtrsim(\log n)^{-1}$,
as a dyad is then counted at most twice.

Let $\bm U\notin\mathcal C_{3r/4}$, so that $m_U=\|\bm S\bm U\|_\infty>3r/4$,
and let $\mathcal T=\{k:\sigma_k|U_k|>m_U-r/4\}$. Every
$k\in\mathcal T$ has $\sigma_k|U_k|>r/2$ and $\mathrm h_k'=1$, and
$|\Phi_{kj}|\ge\Phi_k\mathrm h_k'-\Phi_j\mathrm h_j'$ for every pair. If
$\sigma_k|U_k|\ge\max\{\sigma_j|U_j|+r/8,\,5r/8\}$, then
$\mathrm h_k-\mathrm h_j\ge\sigma_k|U_k|-\max\{\sigma_j|U_j|,\,r/2\}\ge r/8$,
and as $C_\Phi>24/r$,
$\Phi_j=\Phi_k\exp(-C_\Phi(\log n)(\mathrm h_k-\mathrm h_j))\le n^{-3}\Phi_k$.
This applies to a node $k$ attaining $m_U$ and every $j\notin\mathcal T$, as
$m_U\ge\sigma_j|U_j|+r/4$ and $m_U>3r/4$, so
that $\sum_{j\notin\mathcal T}\Phi_j\le n^{-2}$. Let $\mathcal M$ be the one of
$\mathcal S_\pm=\{k\in\mathcal T:\pm U_k>0\}$ with the larger total
weight ($\mathcal S_+$ in a tie), so that the nodes of $\mathcal M$ share
one sign and $\sum_{k\in\mathcal M}\Phi_k\ge(1-n^{-2})/2\ge2/5$. We
distinguish two cases.

If $|\mathcal M|\ge n/16$, distinct
$k,j\in\mathcal M$ share a sign, so that $|\delta_{kj}|>r$,
$|\Phi_{kj}|=\Phi_k+\Phi_j$, and
$\Gamma_1\ge(1-\mathrm e^{-r})(|\mathcal M|-1)\sum_{k\in\mathcal M}\Phi_k\gtrsim n$.

Otherwise $|\mathcal M|<n/16$. The set
$\mathcal M'=\{k\in\mathcal M:\Phi_k\ge1/(5|\mathcal M|)\}$ carries weight
at least $2/5-1/5=1/5$. For $k\in\mathcal M'$, fewer than
$2/\Phi_k\le10|\mathcal M|<5n/8$ nodes have $\Phi_j>\Phi_k/2$, so
$\mathcal I_k=\{j:\Phi_j\le\Phi_k/2\}$ has $|\mathcal I_k|>3n/8$, and a
pair $\{k,j\}$ with $k\in\mathcal M'$ and $j\in\mathcal I_k$ is counted
once, because $k\notin\mathcal I_k$, and $j\in\mathcal I_k$ with
$k\in\mathcal I_j$ would imply $\Phi_k\le\Phi_k/4$. Such a pair has
$|\Phi_{kj}|\ge\Phi_k-\Phi_j\ge\Phi_k/2$. If $s_k=s_j$, then
$|\delta_{kj}|>r/2$. If $s_k\ne s_j$, then $\Phi_j/\Phi_k\le1/2$ implies
$\mathrm h_k-\mathrm h_j\ge\log2/(C_\Phi\log n)$, and as $\mathrm h$ is
$1$-Lipschitz,
$|\delta_{kj}|=|\sigma_k|U_k|-\sigma_j|U_j||\ge\mathrm h_k-\mathrm h_j\ge\log2/(C_\Phi\log n)$.
With $1-\mathrm e^{-x}\ge x/2$ on $[0,1]$, for all large $n$,
$\Gamma_1\ge[\log2/(2C_\Phi\log n)]\sum_{k\in\mathcal M'}|\mathcal I_k|\Phi_k/2
\ge[3\log2/(160C_\Phi)]\,n/\log n$. In both cases the constant depends only
on $r$, as $C_\Phi=25/r$.
\end{proof}

\begin{proof}[Proof of Lemma \extref{app:A:lem:posterior}]
Fix $L>0$ and $r>0$. For the rate of $\En(L)$, on
$\{\|\bm A\|_\infty\le C_L\sqrt{\log n}\}$ the bounded design and the intercept
$\mu_0-\alpha\log n$ put $\mathrm e^{\eta_{0,ij}}$ and $\omega_{0,ij}$ in
$[\rho_n/\varphi_n',\rho_n\varphi_n']$ for a fixed factor $\varphi_n'$, and
$P(\|\bm A\|_\infty>C_L\sqrt{\log n}\mid\bm X)\le2n^{1-C_L^2/2}\le n^{-L}$
for $C_L^2\ge2L+4$. Given $\bm X$, $|J_u^c|$ is a sum of independent
indicators with means at most $\mathrm e^{-u^2/2}$ by the Mills ratio, as
$u\ge1$. At level $u$ the clause fails only if $|J_u^c|$ exceeds its mean by
more than $n\mathrm e^{-u^2/2}\ge n^{1/2}$, which also bounds its variance.
Bernstein's inequality
\citep[Theorem~2.8.4]{OA:Vershynin2018} and a union bound over $u$ therefore bound the
failure probability of the count clause by $2\sqrt{\log n}\,\mathrm e^{-3n^{1/2}/8}$. Given
$(\bm A,\bm X)$ with $\|\bm A\|_\infty\le C_L\sqrt{\log n}$, the degree error of node $i$ is a
sum of $n-1$ independent centered terms bounded by one with variance at most
$d_n\varphi_n'$. Bernstein's inequality for bounded summands
\citep[Theorem~2.8.4]{OA:Vershynin2018} at $t=\sqrt{d_n}\varphi_n\le3d_n\varphi_n'$
and a union bound over $i$ yield
$P(\|\bm B'(\bm Y-\bm p_0)\|_\infty>\sqrt{d_n}\varphi_n\mid\bm A,\bm X)
\le2n\exp(-\varphi_n^2/(4\varphi_n'))$,
which is $o(n^{-L})$ once the constant in $\varphi_n$ exceeds that in
$\varphi_n'$. Hence $P(\En(L)^c\mid\bm X)\le C_Ln^{-L}$.

For the anchor and the mode in part~\extref{app:A:lem:posterior:a}, Lemma \ref{sm:S2:lem:degree}\ref{sm:S2:lem:degree:a}
provides the unique shift $\bm t(\gamma)$, and $\bm t(\gamma_0)=0$ because at
$\gamma_0$ the zero shift solves the degree-matching equations. On
$\En(L)$, Lemma \ref{sm:S2:lem:degree}\ref{sm:S2:lem:degree:b} for $\alpha>0$ and~\ref{sm:S2:lem:degree:c} for
$\alpha=0$ imply
$\sup_{\gamma}\mathrm e^{\|\bm t(\gamma)\|_\infty}\le\varphi_n$ and
$\sup_{\gamma}\max_{i\in J_u}|t_i(\gamma)|\le C_u$ for every fixed integer
$u\ge1$. The anchor
$a_i^\circ=(q_{0,i}+t_i-z_i'\lambda_n)/\sigma_i$ has
$\eta_{ij}(\bm a^\circ;\theta)=\eta_{0,ij}+W_{ij}'(\gamma-\gamma_0)+t_i+t_j$,
so the logistic comparison puts its weights in
$[\rho_n\varphi_n^{-1},\rho_n\varphi_n]$, and as the intercept drift
$-\alpha\log n$ cancels in $\lambda_{0,n}-\lambda_n$,
$a_i^\circ=[z_i'(\lambda_{0,n}-\lambda_n)+\sigma_{0,i}A_i+t_i]/\sigma_i$
satisfies $\|\bm a^\circ\|_\infty=O(\sqrt{\log n})$. The posterior score
$\bm F(\bm a)=\nabla_ah_n(\bm a;\theta)=\bm S\bm B'(\bm Y-\bm p)-\bm a$ has
Jacobian $-\bm H(\bm a)=-\bm S[\bm K(\bm a)+\bm S^{-2}]\bm S$, and degree
matching $\bm B'\bm p(\bm a^\circ)=\bm B'\bm p_0$ implies
$\bm F(\bm a^\circ)=\bm S\bm B'(\bm Y-\bm p_0)-\bm a^\circ$. By Lemma
\ref{sm:S1:lem:inverse}\ref{sm:S1:lem:inverse:b} for $(\bm K+\bm S^{-2})^{-1}$,
$\beta_J=\|\bm H(\bm a^\circ)^{-1}\|_\infty=O(\epsilon_n)$, and by the
degree-error clause,
$r_*=\|\bm H(\bm a^\circ)^{-1}\bm F(\bm a^\circ)\|_\infty
 \le\beta_J(C\sqrt{d_n}\varphi_n+\|\bm a^\circ\|_\infty)=O(d_n^{-1/2}\varphi_n)$.
If $r_*=0$, then $\bm F(\bm a^\circ)=0$ and $\bm a^\circ$ is the mode.
Otherwise, on the sup-norm ball of radius $3r_*$ about $\bm a^\circ$ the indices move
by $o(1)$, so the weight range persists and Lemma
\ref{sm:S1:lem:inverse}\ref{sm:S1:lem:inverse:d} makes $\bm H$ Lipschitz in $\|\cdot\|_\infty$
with $L_J=O(d_n\varphi_n)$. As
$2\beta_JL_Jr_*=O(d_n^{-1/2}\varphi_n)=o(1)$ and the closed ball of radius
$2r_*$ about $\bm a^\circ$ lies in that ball, the Newton--Kantorovich theorem
\citep[Theorem~12.6.2]{OA:OrtegaRheinboldt1970} in the norm $\|\cdot\|_\infty$ provides a zero of
$\bm F$ within $2r_*$ of
$\bm a^\circ$, which is the unique mode because
$-\nabla_a^2h_n\succeq\bm I_n$. Hence
$\|\widehat{\bm A}\|_\infty=O(\sqrt{\log n})$ and
$\|\widehat{\bm q}-\bm q_0-\bm t\|_\infty=\|\bm S(\widehat{\bm A}-\bm a^\circ)\|_\infty=O(d_n^{-1/2}\varphi_n)$,
the $o(1)$ index change transfers the anchor weight range to
$\widehat\omega_{ij}$, and
$\widehat p_{ij}\le\mathrm e^{\widehat\eta_{ij}}\le\varphi_n^2\mathrm e^{\eta_{0,ij}+C}\le\rho_n\varphi_n$.
If $r_\gamma\le n^{-\nu}$, then $\|\bm t\|_\infty\le\varphi_nr_\gamma$ by
Lemma \ref{sm:S2:lem:degree}\ref{sm:S2:lem:degree:a}, so
$e_n=\max_{i<j}|\widehat\eta_{ij}-\eta_{0,ij}|
 \le C_Wr_\gamma+2\|\bm t\|_\infty+C\|\widehat{\bm A}-\bm a^\circ\|_\infty$
is $O(\varphi_n(r_\gamma+d_n^{-1/2}))=o(1)$, and by the comparison,
$|\widehat\omega_{ij}/\omega_{0,ij}-1|\le\mathrm e^{e_n}-1\le2e_n$.
On $\Nn$, where $\|\theta-\theta_{0,n}\|\le d_n^{-1/8}\le n^{-(1-\alpha)/16}$,
this applies with $\nu=(1-\alpha)/16$ and gives
$\|\bm t\|_\infty\le\varphi_nd_n^{-1/8}$, and in
$a_i^\circ-A_i=[z_i'(\lambda_{0,n}-\lambda_n)+(\sigma_{0,i}-\sigma_i)A_i+t_i]/\sigma_i$
the first two terms are $O(d_n^{-1/8}\sqrt{\log n})$ because
$|\sigma_{0,i}-\sigma_i|\lesssim\|\varsigma-\varsigma_0\|$. With
$\|\widehat{\bm A}-\bm a^\circ\|_\infty=O(d_n^{-1/2}\varphi_n)$ from the mode
bound, it follows that
$\sup_{\Nn}\|\widehat{\bm A}(\theta)-\bm A\|_\infty=O(d_n^{-1/8}\varphi_n)$.

For the tails in part~\extref{app:A:lem:posterior:b}, let
$\mathcal Kf=\sum_i\sigma_i^{-2}(\partial^2_{U_i}f-\partial_{U_i}V\,\partial_{U_i}f)$
and $\mathcal H_c=\mathrm e^{c\Phi}\ge1$ for $0<c\le C_1\log n$. Since
$\partial_{U_i}\Phi=\sigma_i\Phi_i\mathrm h_i's_i$ and
$\sigma_i^{-2}\partial^2_{U_i}\Phi=C_\Phi(\log n)\Phi_i(1-\Phi_i)(\mathrm h_i')^2
+\Phi_i\mathrm h_i''$,
$\sum_i\sigma_i^{-2}(\partial_{U_i}\Phi)^2\le1$ and
$\sum_i\sigma_i^{-2}\partial^2_{U_i}\Phi\le C_\Phi\log n+\|\mathrm h''\|_\infty$.
In \eqref{sm:S3:eq:partial-v} the term $U_i$ contributes
$\sigma_i^{-1}|U_i|\Phi_i\mathrm h_i'\ge0$ and the other terms regroup by
dyads, so
$\sum_i\sigma_i^{-2}\partial_{U_i}V\,\partial_{U_i}\Phi\ge\mathcal Q(\bm U)$.
The chain rule
$\mathcal K\mathcal H_c/\mathcal H_c
 =c\sum_i\sigma_i^{-2}(\partial^2_{U_i}\Phi-\partial_{U_i}V\partial_{U_i}\Phi)
 +c^2\sum_i\sigma_i^{-2}(\partial_{U_i}\Phi)^2$ and these bounds give
$\mathcal K\mathcal H_c/\mathcal H_c\le c\{C_\Phi\log n+\|\mathrm h''\|_\infty
+c-\mathcal Q(\bm U)\}$. With $c\le C_1\log n$,
Lemma \ref{sm:S3:lem:drift} and $d_n\varphi_n^{-1}(\log n)^{-2}\to\infty$
imply, for a constant $c_1>0$ and all large $n$,
\begin{equation}
 \mathcal K\mathcal H_c\le-c_1c\,d_n\varphi_n^{-1}(\log n)^{-1}\mathcal H_c
 \ \text{ on }\mathcal C_{3r/4}^c
 \quad\text{and}\quad
 \mathcal K\mathcal H_c\le c(C\log n+c)\,\mathcal H_c
 \ \text{ on }\mathcal C_{3r/4}.
 \label{sm:SA:eq:drift}
\end{equation}
As $\mathcal H_c$ and its derivatives grow at most exponentially,
\eqref{sm:S0:eq:ibp} with $\bm w=\bm S^{-2}\nabla\mathcal H_c$ implies
$E_\theta\mathcal K\mathcal H_c=0$. Splitting it over $\mathcal C_{3r/4}$
and its complement and using \eqref{sm:SA:eq:drift}, we obtain
$c_1d_n\varphi_n^{-1}(\log n)^{-1}E_\theta[\mathcal H_c1_{\mathcal C_{3r/4}^c}]
\le(C\log n+c)\sup_{\mathcal C_{3r/4}}\mathcal H_c$. As the ratio
$O((\log n)^2\varphi_n/d_n)$ of the two rates is $o(1)$,
$E_\theta\mathcal H_c\le2\sup_{\mathcal C_{3r/4}}\mathcal H_c$. Since
$\mathrm h(r)-\mathrm h(3r/4)=r/4$,
$\inf_{\mathcal C_r^c}\Phi-\sup_{\mathcal C_{3r/4}}\Phi\ge r/4-C_\Phi^{-1}>0$,
and by Markov's inequality with $c=C_1\log n$,
$\pi_\theta(\mathcal C_r^c)\le2n^{-C_1(r/4-C_\Phi^{-1})}$, of any
polynomial order for $C_1$ large. For the moments, $V-\|\bm U\|^2/2$ is
convex with zero gradient at the origin, so $\bm U'\nabla V\ge\|\bm U\|^2$,
and \eqref{sm:S0:eq:ibp} with $\bm w=\|\bm U\|^{2m-2}\bm U$, for which
$\bm w'\nabla V\ge\|\bm U\|^{2m}$ and
$\operatorname{div}\bm w=(n+2m-2)\|\bm U\|^{2m-2}$, implies
$E_\theta\|\bm U\|^{2m}\le(n+2m-2)E_\theta\|\bm U\|^{2m-2}$, hence
$E_\theta(1+\|\bm U\|^k)^2\le C_kn^k$. By the CS inequality with
$\pi_\theta(\mathcal C_r^c)=O(n^{-2M-k})$,
$E_\theta[(1+\|\bm U\|^k)1_{\mathcal C_r^c}]=O(n^{-M})$, which is part~\extref{app:A:lem:posterior:b},
and its second statement follows with $M+m$ in place of $M$.

For the Poincar\'e constant in part~\extref{app:A:lem:posterior:c}, \eqref{sm:SA:eq:drift} with $c=1$
reads $\mathcal K\mathcal H\le-\vartheta\mathcal H+b1_{\mathcal C_{3r/4}}$
for $\mathcal H=\mathrm e^\Phi$, $\vartheta=c_1d_n\varphi_n^{-1}(\log n)^{-1}$,
and $b=(\vartheta+C\log n+1)\sup_{\mathcal C_{3r/4}}\mathcal H=O(\vartheta)$,
as $\sup_{\mathcal C_{3r/4}}\mathcal H\le\mathrm e^{r/2}$ and
$\vartheta/\log n\to\infty$. On $\mathcal C_{3r/4}$ the indices are within
$3r/2$ of $\widehat\eta_{ij}$, so the comparison, part~\extref{app:A:lem:posterior:a}, and
$\bm B'\bm B=(n-2)\bm I_n+\bm 1\bm 1'$ imply
$\bm S^{-1}\nabla^2V\bm S^{-1}\succeq\mathrm e^{-3r/2}\rho_n\varphi_n^{-1}\bm B'\bm B\succeq\kappa^{-1}\bm I_n$
with $\kappa=Cd_n^{-1}\varphi_n$, the local hypothesis of Lemma
\ref{sm:S0:lem:lyapunov-poincare}. By that lemma and
$\vartheta^{-1}(1+b\kappa)=O(\vartheta^{-1}+\kappa)$,
$\Var_\theta(f)\le\vartheta^{-1}(1+b\kappa)E_\theta\|\bm S^{-1}\nabla_Uf\|^2
 \lesssim d_n^{-1}\varphi_nE_\theta\|\nabla_af\|^2$
for every $f$ in the class of part~\extref{app:A:lem:posterior:c}, whose envelope
$C_f\mathrm e^{c_f\|\widehat{\bm A}\|_\infty}\mathrm e^{c_f\|\bm U\|}$ is of
exponential growth in $\bm U$.

For the mean--mode bound in part~\extref{app:A:lem:posterior:d}, \eqref{sm:S0:eq:ibp} with
$\bm w=\bm\iota_i$ implies $E_\theta\nabla V=0$, which by
\eqref{sm:S3:eq:partial-v} reads
$\bm S^{-2}(E_\theta\bm q-\widehat{\bm q})+\bm B'E_\theta(\bm p-\widehat{\bm p})=0$.
Put $\bm\delta^d=\bm B(E_\theta\bm q-\widehat{\bm q})$, so that
$E_\theta\eta_{ij}=\widehat\eta_{ij}+\delta^d_{ij}$, and
$R_{ij}=\Lambda(\eta_{ij})-\Lambda(E_\theta\eta_{ij})-\omega(E_\theta\eta_{ij})(\eta_{ij}-E_\theta\eta_{ij})$.
Then
$E_\theta(p_{ij}-\widehat p_{ij})=\bar\omega_{ij}\delta^d_{ij}+E_\theta R_{ij}$
with $\bar\omega_{ij}=\int_0^1\omega(\widehat\eta_{ij}+s\delta^d_{ij})\,ds$,
and therefore
$E_\theta\bm q-\widehat{\bm q}=-(\bar{\bm K}+\bm S^{-2})^{-1}\bm B'E_\theta\bm R$
with $\bar{\bm K}=\bm B'\diag(\bar\omega_{ij})\bm B$.
By part~\extref{app:A:lem:posterior:b}, $\|E_\theta\bm q-\widehat{\bm q}\|_\infty\lesssim1$, so
$\bar\omega_{ij}\in[\rho_n\varphi_n^{-1},\rho_n\varphi_n]$. On
$\mathcal C_r$, where $\eta_{ij}$ and $E_\theta\eta_{ij}$ are within $O(1)$ of
$\widehat\eta_{ij}$, $R_{ij}=\kappa_3(\xi_{ij})(\eta_{ij}-E_\theta\eta_{ij})^2/2$
for some $\xi_{ij}$ between them, so $|\kappa_3|\le\omega$ and the comparison imply
$|R_{ij}|\lesssim\rho_n\varphi_n(\eta_{ij}-E_\theta\eta_{ij})^2$, with
$E_\theta(\eta_{ij}-E_\theta\eta_{ij})^2\le2\Var_\theta(q_i)+2\Var_\theta(q_j)\lesssim\epsilon_n$
by part~\extref{app:A:lem:posterior:c}, and off $\mathcal C_r$ the remainder is polynomial in
$\|\bm U\|$. Part~\extref{app:A:lem:posterior:b} then yields
$\max_{i<j}|E_\theta R_{ij}|=O(\rho_n\varphi_n\epsilon_n)=O(n^{-1}\varphi_n)$,
so $\|\bm B'E_\theta\bm R\|_\infty=O(\varphi_n)$, and the row sums
$O(\epsilon_n)$ of $(\bar{\bm K}+\bm S^{-2})^{-1}$ from Lemma
\ref{sm:S1:lem:inverse}\ref{sm:S1:lem:inverse:b} imply
$\|E_\theta\bm q-\widehat{\bm q}\|_\infty=O(d_n^{-1}\varphi_n)$.

For the maximum moments, fix an integer $k\ge1$ and a sequence
$\varpi_n=Cd_n^{-1}\varphi_n$, with $C$ and the constant of $\varphi_n$
fixed for the given $L$ and $r$, that bounds $\max_i\sigma_i^2$ times the
Poincar\'e constant of part~\extref{app:A:lem:posterior:c}. The argument for
part~\extref{app:A:lem:posterior:c} gives its inequality for every
$g\in C^1_{\exp}$ in $\bm U$, with a constant free of $g$, which is the
hypothesis of Lemma~\ref{sm:S0:lem:poincare-moments}. By that lemma with
$f=q_i$, $\|\nabla_af\|=\sigma_i$, and $p_n=\lceil\log n\rceil$,
$E_\theta|q_i-E_\theta q_i|^{2p_n}\le(2p_n)^{2p_n}\varpi_n^{p_n}$. As
$k\le\log n\le2p_n$ for large $n$, bounding the maximum by the sum and applying
Jensen's inequality to ${x\mapsto x^{k/(2p_n)}}$, we obtain
\[
 E_\theta\max_i|q_i-E_\theta q_i|^k
 \le\Big(\sum_iE_\theta|q_i-E_\theta q_i|^{2p_n}\Big)^{k/(2p_n)}
 \le n^{k/(2p_n)}(2p_n)^k\varpi_n^{k/2}\le(4\mathrm e^{1/2}\log n)^k\varpi_n^{k/2},
\]
and $|x+y|^k\le2^{k-1}(|x|^k+|y|^k)$ with
$\|E_\theta\bm q-\widehat{\bm q}\|_\infty=O(d_n^{-1}\varphi_n)$
implies $E_\theta\max_i|q_i-\widehat q_i|^k\le(C\log n)^k\epsilon_n^{k/2}$,
as for fixed $k$ the generic $\epsilon_n^{k/2}$ absorbs both terms.

For the score variances, fix unit vectors $v\in\R^{d_W}$ and
$w=(w_1',w_2')'\in\R^{2(d_X+1)}$. By \exteqref{app:A:eq:node-derivatives},
$f=v'\bm W'(\bm Y-\bm p)$ has
$\partial_{q_i}f=-\sum_{j\ne i}\omega_{ij}W_{ij}'v$, and on $\mathcal C_r$
the comparison bounds $\omega_{ij}$ by $\mathrm e^{2r}\widehat\omega_{ij}\lesssim\rho_n\varphi_n$,
so $\|\nabla_qf\|^2\lesssim nd_n^2\varphi_n$ there and $\|\nabla_qf\|^2\lesssim n^3$
everywhere. The node score
$g=w_1'\bm Z'\bm S^{-1}\bm a+\sum_iw_2'z_i(a_i^2-1)$ has
$\partial_{q_i}g=\sigma_i^{-2}z_i'w_1+2\sigma_i^{-1}a_iz_i'w_2$, so
$\|\nabla_qg\|^2\lesssim n+\|\bm a\|^2$, which is $O(n\log n)$ on $\mathcal C_r$
and polynomial in $\|\bm U\|$ everywhere. Both $f$ and $g$ lie in the class of
part~\extref{app:A:lem:posterior:c}, and $\nabla_af=\bm S\nabla_qf$ with bounded
scales, so part~\extref{app:A:lem:posterior:c}, with
part~\extref{app:A:lem:posterior:b} for the expectations of these squared
gradients off $\mathcal C_r$, yields
$\Var_\theta(v'\nabla_\gamma\widetilde h_n)\lesssim nd_n\varphi_n$ and
$\Var_\theta(w'\nabla_\beta\widetilde h_n)\lesssim(n/d_n)\varphi_n$. The mixed
complete-data derivatives in \exteqref{app:A:eq:node-derivatives} vanish, so
by Louis's identity \exteqref{app:A:eq:louis},
$\nabla^2_{\gamma\beta'}\ell_n(\theta)=\Cov_\theta(\nabla_\gamma\widetilde h_n,\nabla_\beta\widetilde h_n)$,
and the CS inequality bounds $|v'\nabla^2_{\gamma\beta'}\ell_n(\theta)w|$ by
$[Cnd_n\varphi_n\cdot C(n/d_n)\varphi_n]^{1/2}=Cn\varphi_n$, which
completes part~\extref{app:A:lem:posterior:d}.

For the crude bounds in part~\extref{app:A:lem:posterior:e}, take any network and $\theta\in\Theta_n$
under the model prior. As $-\nabla^2_ah_n=\bm I_n+\bm S\bm K\bm S\succeq\bm I_n$,
$\Var_\theta(f)\le E_\theta\|\nabla_af\|^2$ by
\eqref{sm:S0:eq:BL}, so $\Var_\theta(a_i)\le1$. By integration by parts
\eqref{sm:S0:eq:ibp}, $E_\theta\nabla_ah_n=0$, so
$|E_\theta a_i|=\sigma_i|E_\theta\sum_{j\ne i}(Y_{ij}-p_{ij})|\lesssim n$ and
$E_\theta a_i^2\lesssim n^2$. Edge residuals are bounded by one, so
$|v'\nabla_\gamma\widetilde h_n|\le C_WN\lesssim n^2$, and
$\partial_{a_i}(w'\nabla_\beta\widetilde h_n)=\sigma_i^{-1}z_i'w_1+2a_iz_i'w_2$
implies
$\Var_\theta(w'\nabla_\beta\widetilde h_n)\lesssim E_\theta(n+\|\bm a\|^2)\lesssim n^3$.
\end{proof}

\section{Proofs of Lemmas~\extref{app:C:lem:projection} and~\extref{app:C:lem:information}}\label{sm:SC}

\begin{proof}[Proof of Lemma \extref{app:C:lem:projection}]
Here $\omega_{ij}$ and $\kappa_{r,ij}$ are taken at $(\bm a;\theta_{0,n})$.
Since $|\eta_{ij}-\mu_{0,n}|\lesssim1+\|\bm a\|_\infty$,
$|(\log\omega)'|\le1$, and $\omega(\mu_{0,n})\asymp\rho_n$, every
weight is within the factor $\mathrm e^{C(1+\|\bm a\|_\infty)}$ of $\rho_n$, hence in
$[\rho_n\varphi_n^{-1},\rho_n\varphi_n]$ when
$\|\bm a\|_\infty\le C_1\sqrt{\log n}$, where Lemma~\ref{sm:S1:lem:inverse}\ref{sm:S1:lem:inverse:a}
and \ref{sm:S1:lem:inverse:c} imply $|[\bm K^{-1}]_{ii}|=O(\epsilon_n)$, $|[\bm K^{-1}]_{ij}|=O(\epsilon_n/n)$
for $i\ne j$, and rows of $\bm K^{-1}\bm B'\bm\Omega\bm W$ of norm
$O(\varphi_n)$. With $(\bm M\bm W)_{ij}=W_{ij}-\bm\Xi_{i:}'-\bm\Xi_{j:}'$ this
is part~\extref{app:C:lem:projection:a}. The entrywise bounds also give the row bound
$\|(\bm K^{-1}\bm R)_{i:}\|\lesssim\epsilon_n\|\bm R_{i:}\|
+\epsilon_nn^{-1}\sum_{r\ne i}\|\bm R_{r:}\|$ for every matrix $\bm R$ with $n$ rows.

For part~\extref{app:C:lem:projection:b}, as \citet{OA:LiShiZheng2025} do for their profiling weights
in dense networks, differentiating $\bm K\bm\Xi=\bm B'\bm\Omega\bm W$ in $a_k$
yields $\bm K\,\partial_{a_k}\bm\Xi=\bm B'(\partial_{a_k}\bm\Omega)\bm M\bm W$
with $\partial_{a_k}\omega_{ij}=\sigma_{0,k}\kappa_{3,ij}{1\{k\in\{i,j\}\}}$,
whose right side has row $k$ of norm $O(n\rho_n\varphi_n)$ and other rows of
norm $O(\rho_n\varphi_n)$ by $|\kappa_3|\le\omega$ and part~\extref{app:C:lem:projection:a}, as its row $r$
is $\sum_{j\ne r}(\partial_{a_k}\omega_{rj})(\bm M\bm W)_{rj}'$, where the indicator leaves only
$j=k$ for $r\ne k$. By the
row bound and $\epsilon_nn\rho_n=\varphi_n$, row $k$ of $\partial_{a_k}\bm\Xi$ has norm
$O(\epsilon_nn\rho_n\varphi_n)=O(\varphi_n)$ and the other rows have norm
$O(\epsilon_n\rho_n\varphi_n)=O(\varphi_n/n)$, which proves~\extref{app:C:lem:projection:b}. 

For part~\extref{app:C:lem:projection:c}, differentiating
$\bm K\,\partial_{a_i}\bm\Xi=\bm B'(\partial_{a_i}\bm\Omega)\bm M\bm W$ in $a_l$, with
$\partial_{a_l}(\bm M\bm W)=-\bm B\,\partial_{a_l}\bm\Xi$ and
$\bm B'(\partial_{a_i}\bm\Omega)\bm B=\partial_{a_i}\bm K$, gives
$\partial_{a_l}\partial_{a_i}\bm\Xi=\bm K^{-1}\bm R_{li}$ with
\[
 \bm R_{li}=\bm B'(\partial_{a_l}\partial_{a_i}\bm\Omega)\bm M\bm W
 -(\partial_{a_l}\bm K)\,\partial_{a_i}\bm\Xi-(\partial_{a_i}\bm K)\,\partial_{a_l}\bm\Xi,
\]
where $\partial_{a_l}\partial_{a_i}\bm\Omega$ lives on the dyads containing
$i$ and $l$ and $\partial_{a_l}\bm K$ on the diagonal and on row and column
$l$, with the entry $O(n\rho_n\varphi_n)$ at $(l,l)$ and $O(\rho_n\varphi_n)$
elsewhere. With $|\kappa_4|\lesssim\omega$, \extref{app:C:lem:projection:a} and~\extref{app:C:lem:projection:b}, row $r$ of $\bm R_{li}$
is $O(\rho_n\varphi_n)[1\{r\in\{i,l\}\}+n^{-1}]$ for $i\ne l$ and
$O(\rho_n\varphi_n)[n1\{r=l\}+1]$ for $i=l$. For $i\ne l$, for instance, row
$r\notin\{i,l\}$ of $(\partial_{a_l}\bm K)\,\partial_{a_i}\bm\Xi$ is
$(\partial_{a_l}\bm K)_{rr}(\partial_{a_i}\bm\Xi)_{r:}
+(\partial_{a_l}\bm K)_{rl}(\partial_{a_i}\bm\Xi)_{l:}=O(\rho_n\varphi_n/n)$,
and in its row $l$ the entry $O(n\rho_n\varphi_n)$ at $(l,l)$ multiplies
$(\partial_{a_i}\bm\Xi)_{l:}=O(\varphi_n/n)$. The row bound then makes
row $i$ of $\partial_{a_l}\partial_{a_i}\bm\Xi$ of norm $O(\varphi_n/n)$ for
$i\ne l$ and $O(\varphi_n)$ for $i=l$. Summing these rows with the bounded
factors $\sigma_{0,i}^{-1}$ of
$[\operatorname{div}(\bm S_0^{-1}\bm\Xi)]_m=\sum_i\sigma_{0,i}^{-1}\partial_{a_i}\Xi_{im}$
proves~\extref{app:C:lem:projection:c}. For the envelope bound,
$\bm K\succeq(\min_{i<j}\omega_{ij})\bm B'\bm B
\succeq(n-2)(\min_{i<j}\omega_{ij})\bm I_n$, the weight-ratio bound
$\mathrm e^{C(1+\|\bm a\|_\infty)}$, and $|\kappa_3|+|\kappa_4|\lesssim\omega$ bound the
solutions of the three linear systems above by $n^C$ times the first, second, and
third powers of that ratio bound, with $C$ free of $C_1$.

For part~\extref{app:C:lem:projection:d}, parts~\extref{app:C:lem:projection:a}
and~\extref{app:C:lem:projection:b} with $C_1=C_L$ bound the sum by
$O(n\varphi_n)$ on $\En(L)$, where $\|\bm A\|_\infty\le C_L\sqrt{\log n}$, and
the envelope bound with the moment bound of
Lemma~\extref{app:A:lem:completion}\extref{app:A:lem:completion:c} makes its
conditional second moment polynomial in $n$, so the second bound of
Lemma~\extref{app:A:lem:completion}\extref{app:A:lem:completion:c}
proves~\extref{app:C:lem:projection:d}.
\end{proof}

\begin{proof}[Proof of Lemma \extref{app:C:lem:information}]
Part~\extref{app:C:lem:information:a}. Work on $\En(L)$, where Lemma
\ref{sm:S1:lem:inverse} applies at the mode, and let
$\widehat{\bm\Xi}=\widehat{\bm K}^{-1}\bm B'\widehat{\bm\Omega}\bm W$. For large $n$,
$r_\gamma(\theta)\le d_n^{-1/8}\le n^{-(1-\alpha)/16}$ on $\Nn$. Thus
Lemma~\extref{app:A:lem:posterior}\extref{app:A:lem:posterior:a} shows
\[
 \delta_n=\sup_{\theta\in\Nn}\max_{i<j}
 \Big|\frac{\widehat\omega_{ij}(\theta)}{\omega_{0,ij}}-1\Big|
 \lesssim\varphi_nd_n^{-1/8}
 \quad\text{and}\quad
 \sup_{\theta\in\Nn}\|\widehat{\bm A}(\theta)-\bm A\|_\infty
 \lesssim\varphi_nd_n^{-1/8}.
\] 

For the dyadic block, let $\widehat G=\bm W'\widehat{\bm\Omega}\widehat{\bm M}\bm W$
and $G_0=\bm W'\bm\Omega_0\bm M_0\bm W$. By \exteqref{app:C:eq:profile-hessian},
$\bar H_{\gamma\gamma'}-\widehat G=\bm W'\widehat{\bm\Omega}\bm B(\widehat{\bm K}^{-1}-\widetilde{\bm D})\bm B'\widehat{\bm\Omega}\bm W$
with $\bm B'\widehat{\bm\Omega}\bm W=\widehat{\bm K}\widehat{\bm\Xi}$. As
$\widehat{\bm K}=\widetilde{\bm D}^{-1}-\bm S^{-2}$ and
$\bm 0\preceq\widetilde{\bm D}\preceq\bm S^2$,
\[
 \bm 0\preceq\bar H_{\gamma\gamma'}-\widehat G
 =\widehat{\bm\Xi}'(\widehat{\bm K}-\widehat{\bm K}\widetilde{\bm D}\widehat{\bm K})\widehat{\bm\Xi}
 =\widehat{\bm\Xi}'(\bm S^{-2}-\bm S^{-2}\widetilde{\bm D}\bm S^{-2})\widehat{\bm\Xi}
 \preceq\widehat{\bm\Xi}'\bm S^{-2}\widehat{\bm\Xi}.
\]
Hence, as the rows of $\widehat{\bm\Xi}$ have norm $O(\varphi_n)$ by Lemma
\ref{sm:S1:lem:inverse}\ref{sm:S1:lem:inverse:c},
$\|\bar H_{\gamma\gamma'}-\widehat G\|\lesssim\|\widehat{\bm\Xi}\|_F^2\lesssim n\varphi_n$.
For $v\in\R^{d_W}$ and $c\in\R^n$, let $u_{ij}=W_{ij}'v-c_i-c_j$. By
\exteqref{app:B:eq:weighted-minimum} and
$|\widehat\omega_{ij}-\omega_{0,ij}|\le\delta_n\omega_{0,ij}$,
\begin{align*}
 |v'(\widehat G-G_0)v|
 &=\Big|\min_c\sum\nolimits_{i<j}\widehat\omega_{ij}u_{ij}^2
  -\min_c\sum\nolimits_{i<j}\omega_{0,ij}u_{ij}^2\Big|\\
 &\le\delta_n\min_c\sum\nolimits_{i<j}\omega_{0,ij}u_{ij}^2=\delta_nv'G_0v.
\end{align*}
As $\|G_0\|=\Op(nd_n)$ by
Assumption~\extref{assu:design}\extref{enu:dyadic-gram-matrix},
\[
 \sup_{\Nn}\|(nd_n)^{-1}\bar H_{\gamma\gamma'}-Q_w\|
 \le\frac{\delta_n\|G_0\|}{nd_n}+Cd_n^{-1}\varphi_n
  +\|(nd_n)^{-1}G_0-Q_w\|=\op(1).
\]

For the node blocks, the bounded design and
$\|\varsigma-\varsigma_0\|\le d_n^{-1/8}$ give
$|\sigma_i^{-1}-\sigma_{0,i}^{-1}|+|\sigma_i^{-2}-\sigma_{0,i}^{-2}|\lesssim d_n^{-1/8}$,
and $\|\bm A\|_\infty+\|\widehat{\bm A}\|_\infty\lesssim(\log n)^{1/2}$ by the
definition of $\En(L)$ and Lemma
\extref{app:A:lem:posterior}\extref{app:A:lem:posterior:a}. By Lemma
\ref{sm:S1:lem:inverse}\ref{sm:S1:lem:inverse:b} for $\widehat{\bm D}$, the
Schur terms of \exteqref{app:C:eq:profile-hessian} satisfy
\begin{align*}
 &\|\bm Z'\bm S^{-1}\widehat{\bm D}\bm S^{-1}\bm Z\|
 +4|\widehat{\bm A}'\bm Z_k^d\widehat{\bm D}\bm Z_l^d\widehat{\bm A}|
 +2\|\bm Z'\bm S^{-1}\widehat{\bm D}\bm Z_k^d\widehat{\bm A}\|\\
 \lesssim\  &\|\widehat{\bm D}\|(\|\bm Z\|+\|\widehat{\bm A}\|)^2
 \lesssim n\epsilon_n\varphi_n.
\end{align*}
Thus, by the bound on $\widehat{\bm A}-\bm A$, uniformly over $\Nn$,
\[
 \|\bar H_{\lambda\lambda'}-\bm Z'\bm S_0^{-2}\bm Z\|
 +\Big|\bar H_{\varsigma_k\varsigma_l}-2\sum\nolimits_iz_{ik}z_{il}A_i^2\Big|
 +\|\bar H_{\lambda\varsigma_k}-2\bm Z'\bm Z_k^d\bm S_0^{-1}\bm A\|
 \lesssim n\varphi_nd_n^{-1/8}.
\]
Given $\bm X$, the centered sums $\sum_iz_iz_i'(A_i^2-1)$ and
$\bm Z'\bm Z_k^d\bm S_0^{-1}\bm A$ have independent summands with bounded
variances, so they are $\Op(n^{1/2})$ by Chebyshev's inequality. By
Assumptions~\extref{assu:node} and~\extref{assu:design}\extref{enu:design}, the
three blocks divided by $n$ converge to $Q_{z\sigma}$, $2Q_z$, and $0$
uniformly over $\Nn$.

For the cross blocks, $\bm S\widehat{\bm D}=\widetilde{\bm D}\bm S^{-1}$ gives
$\bar H_{\gamma\lambda'}=(\bm W'\widehat{\bm\Omega}\bm B)(\widetilde{\bm D}\bm S^{-2}\bm Z)$
and
$\bar H_{\gamma\varsigma_k}=(\bm W'\widehat{\bm\Omega}\bm B)
(2\widetilde{\bm D}\bm S^{-1}\bm Z_k^d\widehat{\bm A})$, where, by the weight range
and by Lemma \ref{sm:S1:lem:inverse}\ref{sm:S1:lem:inverse:b} for
$\widetilde{\bm D}$,
\begin{gather*}
 \|\bm W'\widehat{\bm\Omega}\bm B\|_{\max}
 \lesssim\max\nolimits_i\sum\nolimits_{j\ne i}\widehat\omega_{ij}\lesssim d_n\varphi_n
 \quad\text{and}\\
 \|\widetilde{\bm D}\bm S^{-2}\bm Z\|_{\max}
 +\|2\widetilde{\bm D}\bm S^{-1}\bm Z_k^d\widehat{\bm A}\|_{\max}
 \lesssim\|\widetilde{\bm D}\|_\infty(1+\|\widehat{\bm A}\|_\infty)
 \lesssim\epsilon_n\varphi_n.
\end{gather*}
Summing over the $n$ nodes,
\[
 \|\bar H_{\gamma\lambda'}\|_{\max}+\|\bar H_{\gamma\varsigma'}\|_{\max}
 \lesssim n\,d_n\varphi_n\,\epsilon_n\varphi_n\lesssim n\varphi_n=o(nd_n^{1/2}).
\]
Collecting these blocks, on $\En(L)$,
\[
 \sup_{\theta\in\Nn}\|R_n^{-1}\bar H_n(\theta)R_n^{-1}-Q_0\|
 \lesssim\Big[\frac{\delta_n\|G_0\|}{nd_n}+\varphi_nd_n^{-1/8}
  +d_n^{-1/2}\varphi_n\Big]+\op(1)=\op(1),
\]
where the $\op(1)$ term is free of $\theta$, which proves
part~\extref{app:C:lem:information:a}.

Part~\extref{app:C:lem:information:b}. Work on $\En(L)$ and fix $r>0$. Let
$\mathcal C_r=\mathcal C_r(\theta)$, $h=\|\bm q-\widehat{\bm q}(\theta)\|_\infty$,
$\widetilde{\bm D}(\bm q)=[\bm K(\bm q)+\bm S^{-2}]^{-1}$,
$\overline{\bm K}=E_\theta\bm K(\bm q)$, and
$\overline{\bm D}=(\overline{\bm K}+\bm S^{-2})^{-1}$, so that
$\widetilde{\bm D}=\widetilde{\bm D}(\widehat{\bm q})$. For a unit vector
$u\in\R^{d_W}$, let $f_u=u'\bm W'(\bm Y-\bm p)$,
$\bm g_u(\bm q)=-\nabla_qf_u=\bm B'\bm\Omega(\bm q)\bm Wu$,
$\widehat{\bm g}_u=\bm B'\widehat{\bm\Omega}\bm Wu$, and
$\overline{\bm g}_u=E_\theta\bm g_u(\bm q)$.

On $\mathcal C_r$, the logistic comparison gives
$\mathrm e^{-2h}\widehat\omega_{ij}\le\omega_{ij}(\bm q)\le \mathrm e^{2h}\widehat\omega_{ij}$
and $|\omega_{ij}(\bm q)-\widehat\omega_{ij}|\lesssim\rho_n\varphi_nh$. Hence
$\mathrm e^{-2h}\widehat{\bm K}\preceq\bm K(\bm q)\preceq \mathrm e^{2h}\widehat{\bm K}$
and, adding $\bm S^{-2}$ and inverting,
$\mathrm e^{-2h}\widetilde{\bm D}\preceq\widetilde{\bm D}(\bm q)\preceq \mathrm e^{2h}\widetilde{\bm D}$.
With $\mathrm e^{2h}-1\lesssim h$, $\lambda_{\min}(\bm B'\bm B)=n-2$, $\|\bm B\|^2\le2n$,
and bounded $W_{ij}$,
\begin{align}
 &\|\widetilde{\bm D}(\bm q)\|+\|\widetilde{\bm D}\|\lesssim d_n^{-1}\varphi_n,
 \quad
 \|\widetilde{\bm D}(\bm q)-\widetilde{\bm D}\|\lesssim d_n^{-1}\varphi_nh,
 \quad
 \|\bm K(\bm q)-\widehat{\bm K}\|\lesssim d_n\varphi_nh,
 \notag\\
 &\|\bm g_u(\bm q)\|+\|\widehat{\bm g}_u\|\lesssim n^{1/2}d_n\varphi_n,
 \qquad
 \|\bm g_u(\bm q)-\widehat{\bm g}_u\|\lesssim n^{1/2}d_n\varphi_nh,
 \quad\text{and}\notag\\
 &|u'\bm W'[\bm\Omega(\bm q)-\widehat{\bm\Omega}]\bm Wu|
 \lesssim nd_n\varphi_nh\text{ uniformly in $u$ and on $\mathcal{C}_r$}.
 \label{sm:SC:eq:cube-perturbation}
\end{align}
For every configuration and every $\bm q$, $\omega_{ij}\le1/4$, $\|\bm K(\bm q)\|\le n/2$, and
$\widetilde{\bm D}(\bm q)\preceq\bm S^2$, so
$\|\bm K(\bm q)-\widehat{\bm K}\|$, $\|\bm g_u(\bm q)-\widehat{\bm g}_u\|$,
$u'\bm W'[\bm\Omega(\bm q)-\widehat{\bm\Omega}]\bm Wu$, and
$\bm g_u(\bm q)'\widetilde{\bm D}(\bm q)\bm g_u(\bm q)
-\widehat{\bm g}_u'\widetilde{\bm D}\widehat{\bm g}_u$ are $O(n^3)$ uniformly in
$\theta$ and $u$. By Lemma~\extref{app:A:lem:posterior}\extref{app:A:lem:posterior:b},
their posterior means can therefore be computed on $\mathcal C_r$, using
\eqref{sm:SC:eq:cube-perturbation} with
$E_\theta h\lesssim(\log n)\epsilon_n^{1/2}\lesssim d_n^{-1/2}\varphi_n$ by
Lemma~\extref{app:A:lem:posterior}\extref{app:A:lem:posterior:d}.

For the dyadic block, by \exteqref{app:A:eq:louis},
\exteqref{app:A:eq:node-derivatives}, and \exteqref{app:C:eq:profile-hessian},
for every unit vector $u$,
\begin{equation}
 u'[-\nabla^2_{\gamma\gamma'}\ell_n(\theta)-\bar H_{\gamma\gamma'}]u
 =E_\theta\big[u'\bm W'[\bm\Omega(\bm q)-\widehat{\bm\Omega}]\bm Wu\big]
  -\big[\Var_\theta(f_u)
   -\widehat{\bm g}_u'\widetilde{\bm D}\widehat{\bm g}_u\big],
 \label{sm:SC:eq:gamma-difference}
\end{equation}
where the first term is $O(nd_n^{1/2}\varphi_n^2)$ by the last bound in
\eqref{sm:SC:eq:cube-perturbation}. Here $\widehat{\bm g}_u'\widetilde{\bm D}\widehat{\bm g}_u$
is the variance of $f_u$ linearized at $\widehat{\bm q}$ under the Gaussian approximation
$N(\widehat{\bm q},\widetilde{\bm D})$ of $\pi_\theta$. In $\bm q$ coordinates, $\pi_\theta$ has
potential $-\widetilde h_n$, with gradient
$\bm B'(\bm p-\bm Y)+\bm S^{-2}(\bm q-\bm Z\lambda_n)$ of linear growth and
Hessian $c\bm I_n\preceq\bm K(\bm q)+\bm S^{-2}\preceq Cn\bm I_n$, and $f_u$
is bounded with gradient $-\bm g_u(\bm q)$. Thus, by Lemma~\ref{sm:S0:lem:sandwich},
\[
 \overline{\bm g}_u'\overline{\bm D}\,\overline{\bm g}_u
 \le\Var_\theta(f_u)
 \le E_\theta[\bm g_u(\bm q)'\widetilde{\bm D}(\bm q)\bm g_u(\bm q)].
\]
Write $\bm g=\bm g_u(\bm q)$, $\widehat{\bm g}=\widehat{\bm g}_u$, and
$\overline{\bm g}=\overline{\bm g}_u$. For the upper end,
\eqref{sm:SC:eq:cube-perturbation} gives, on $\mathcal C_r$,
\[
 |\bm g'\widetilde{\bm D}(\bm q)\bm g-\widehat{\bm g}'\widetilde{\bm D}\widehat{\bm g}|
 \le\|\bm g-\widehat{\bm g}\|\|\widetilde{\bm D}(\bm q)\|\|\bm g+\widehat{\bm g}\|
  +\|\widehat{\bm g}\|^2\|\widetilde{\bm D}(\bm q)-\widetilde{\bm D}\|
 \lesssim nd_n\varphi_n^3h,
\]
so $|E_\theta[\bm g'\widetilde{\bm D}(\bm q)\bm g]
-\widehat{\bm g}'\widetilde{\bm D}\widehat{\bm g}|\lesssim nd_n^{1/2}\varphi_n^4$.
For the lower end, averaging \eqref{sm:SC:eq:cube-perturbation} gives
$\|\overline{\bm g}-\widehat{\bm g}\|\lesssim n^{1/2}d_n^{1/2}\varphi_n^2$ and
$\|\overline{\bm K}-\widehat{\bm K}\|\lesssim d_n^{1/2}\varphi_n^2$, and
$\|\overline{\bm D}\|\lesssim d_n^{-1}\varphi_n$, as
$\overline{\bm K}\succeq E_\theta[\bm K(\bm q)1_{\mathcal C_r}]
\succeq cd_n\varphi_n^{-1}\bm I_n$ by $\bm K(\bm q)\succeq\bm 0$,
$\bm K(\bm q)\succeq cd_n\varphi_n^{-1}\bm I_n$ on $\mathcal C_r$, and
$\pi_\theta(\mathcal C_r)\ge1/2$ by
Lemma~\extref{app:A:lem:posterior}\extref{app:A:lem:posterior:b}. Hence
\begin{align*}
 \|\overline{\bm D}-\widetilde{\bm D}\|
 &=\|\overline{\bm D}(\widehat{\bm K}-\overline{\bm K})\widetilde{\bm D}\|
 \lesssim d_n^{-3/2}\varphi_n^4\text{ and }\\
 |\overline{\bm g}'\overline{\bm D}\,\overline{\bm g}
  -\widehat{\bm g}'\widetilde{\bm D}\widehat{\bm g}|
 &\le\|\overline{\bm g}-\widehat{\bm g}\|\|\overline{\bm D}\|
  \|\overline{\bm g}+\widehat{\bm g}\|
  +\|\widehat{\bm g}\|^2\|\overline{\bm D}-\widetilde{\bm D}\|
 \lesssim nd_n^{1/2}\varphi_n^6.
\end{align*}
So $|\Var_\theta(f_u)-\widehat{\bm g}'\widetilde{\bm D}\widehat{\bm g}|
\lesssim nd_n^{1/2}\varphi_n^6$, and \eqref{sm:SC:eq:gamma-difference} gives
$\|-\nabla^2_{\gamma\gamma'}\ell_n(\theta)-\bar H_{\gamma\gamma'}\|
\lesssim nd_n^{1/2}\varphi_n^6$.

For the node blocks, \exteqref{app:A:eq:louis},
\exteqref{app:A:eq:node-derivatives}, and \exteqref{app:C:eq:profile-hessian} imply
\[
 -\nabla^2_{\beta\beta'}\ell_n-\bar H_{\beta\beta'}
 =-\Var_\theta(\nabla_\beta\widetilde h_n)+\bm T_1+\bm T_2,
\]
where $\bm T_2$ collects the Schur terms of
\exteqref{app:C:eq:profile-hessian} and $\bm T_1$ has the mean--mode entries
$2\sum_iz_{ik}z_{il}(E_\theta a_i^2-\widehat A_i^2)$ in the
$\varsigma\varsigma'$ block, the columns
$2\bm Z'\bm Z_k^d\bm S^{-1}(E_\theta\bm a-\widehat{\bm A})$ in the
$\lambda\varsigma'$ block and their transposes, and zeros elsewhere. By
Lemma~\extref{app:A:lem:posterior}\extref{app:A:lem:posterior:d},
$\|\Var_\theta(\nabla_\beta\widetilde h_n)\|\lesssim(n/d_n)\varphi_n$ and, as
$\bm a-\widehat{\bm A}=\bm S^{-1}(\bm q-\widehat{\bm q})$,
$\|E_\theta\bm a-\widehat{\bm A}\|_\infty\lesssim d_n^{-1}\varphi_n$ and
$\max_iE_\theta(a_i-\widehat A_i)^2\lesssim\epsilon_n\varphi_n$, we have
\[
 |E_\theta a_i^2-\widehat A_i^2|
 \le2|\widehat A_i||E_\theta a_i-\widehat A_i|+E_\theta(a_i-\widehat A_i)^2
 \lesssim\epsilon_n\varphi_n\text{ and }\|\bm T_1\|\lesssim n\epsilon_n\varphi_n.
\]
The Schur-term and cross-block bounds in the proof of
part~\extref{app:C:lem:information:a} use only Lemma~\ref{sm:S1:lem:inverse}, the weight range,
the bounded design, and $\|\widehat{\bm A}\|_\infty\lesssim\sqrt{\log n}$, so they hold over
$\Theta_n$. They give
$\|\bm T_2\|\lesssim n\epsilon_n\varphi_n$ and, with
Lemma~\extref{app:A:lem:posterior}\extref{app:A:lem:posterior:d},
$\|\nabla^2_{\gamma\beta'}\ell_n\|+\|\bar H_{\gamma\beta'}\|\lesssim n\varphi_n$.
Normalizing the three blocks by $R_n$ shows that, on $\En(L)$,
\[
 \sup_{\theta\in\Theta_n}
 \|R_n^{-1}[-\nabla_\theta^2\ell_n(\theta)-\bar H_n(\theta)]R_n^{-1}\|
 \lesssim(d_n^{-1/2}\varphi_n^6+d_n^{-1}\varphi_n^2+d_n^{-1/2}\varphi_n)\to0,
\]
which proves part~\extref{app:C:lem:information:b}, as $\Nn\subset\Theta_n$.
\end{proof}

\section{Proofs for Appendix~\extref{app:D}}\label{sm:SD}

\subsection{Posterior moment expansion}\label{sm:SD:moments}

Fix $\theta\in\Theta_n$ and evaluate hats at the mode $\widehat{\bm A}(\theta)$.
As in
Appendix~\extref{app:D:laplace-score}, $\bm x=\bm q-\widehat{\bm q}=\bm S(\bm a-\widehat{\bm A})$ and
$\bm m=E_\theta\bm x$. Let $\dyE,\dyF,\dyG,\dyH$ denote dyads. For $\dyE=\{i,j\}$, let $\delta_{\dyE}=x_i+x_j$, $m_{\dyE}=m_i+m_j$,
$\bar\delta_{\dyE}=\delta_{\dyE}-m_{\dyE}$, and
$\psi_{\dyE}(t)=\mathrm b(\widehat\eta_{\dyE}+t)-\mathrm b(\widehat\eta_{\dyE})
-\widehat p_{\dyE}t-\tfrac12\widehat\omega_{\dyE}t^2$, so that
$p_{\dyE}=\widehat p_{\dyE}+\widehat\omega_{\dyE}\delta_{\dyE}+\psi_{\dyE}^{(1)}(\delta_{\dyE})$ and
$E_\theta\psi_{\dyE}^{(1)}(\delta_{\dyE})=\mathfrak r_{\dyE}+\tfrac12\widehat\kappa_{3,\dyE}\widetilde d_{\dyE}$ by
\exteqref{app:D:eq:residual}. On $\En(L)$, where Lemma~\extref{app:A:lem:posterior}\extref{app:A:lem:posterior:a} puts the weights
$\widehat\omega_{ij}$ in $[\rho_n\varphi_n^{-1},\rho_n\varphi_n]$,
Lemma~\ref{sm:S1:lem:inverse} applies to $\widehat{\bm K}$, $\widetilde{\bm D}$, and
$\widehat{\bm D}=\bm S^{-1}\widetilde{\bm D}\bm S^{-1}$. For
$\dyF=\{k,l\}$ write $\widehat\omega_{\dyF}=\widehat\omega_{kl}$,
$\widetilde d_{\dyE,\dyF}=\bm\iota_{ij}'\widetilde{\bm D}\bm\iota_{kl}$,
$\widetilde d_{\dyE}=\widetilde d_{\dyE,\dyE}$, and
$g_{i,\dyF}=\bm\iota_i'\widetilde{\bm D}\bm\iota_{\dyF}$, so
that $\widetilde d_{\dyE,\dyF}=g_{i,\dyF}+g_{j,\dyF}$. Then
\begin{align}
 |\widetilde D_{ij}|&\lesssim\epsilon_n\big(1\{i=j\}+n^{-1}\big),\qquad
 |\widetilde d_{\dyE,\dyF}|\lesssim\epsilon_n\big(1\{\dyE\cap\dyF\ne\emptyset\}+n^{-1}\big),\notag\\
 |g_{i,\dyF}|&\lesssim\epsilon_n\big(1\{i\in\dyF\}+n^{-1}\big),\qquad
 \sum\nolimits_{\dyF}\widehat\omega_{\dyF}\big(|g_{i,\dyF}|+|\widetilde d_{\dyE,\dyF}|\big)
 \lesssim\varphi_n,\quad\text{and}\notag\\
 \sum\nolimits_{\dyF}\widehat\omega_{\dyF}g_{i,\dyF}^2&\le\widetilde D_{ii}\lesssim\epsilon_n,
 \qquad
 \sum\nolimits_{\dyF}\widehat\omega_{\dyF}\widetilde d_{\dyE,\dyF}^{\,2}\le\widetilde d_{\dyE}\lesssim\epsilon_n.
 \label{sm:S1:eq:contractions}
\end{align}
The entries
follow from Lemma \ref{sm:S1:lem:inverse}\ref{sm:S1:lem:inverse:a}, and the absolute sums from
$|\widetilde d_{\dyE,\dyF}|\le|g_{i,\dyF}|+|g_{j,\dyF}|$ and
$\sum_{\dyF}\widehat\omega_{\dyF}|g_{i,\dyF}|
\le\sum_k|\widetilde D_{ik}|\sum_{l\ne k}\widehat\omega_{kl}
\le\|\widetilde{\bm D}\|_\infty\max_k\sum_{l\ne k}\widehat\omega_{kl}
\lesssim\epsilon_nd_n\varphi_n$. Since
$\widehat{\bm K}=\sum_{\dyF}\widehat\omega_{\dyF}\bm\iota_{\dyF}\bm\iota_{\dyF}'$, the squared
sums are the quadratic forms of
$\widetilde{\bm D}\widehat{\bm K}\widetilde{\bm D}
=\widetilde{\bm D}-\widetilde{\bm D}\bm S^{-2}\widetilde{\bm D}\preceq\widetilde{\bm D}$
at $\bm\iota_i$ and $\bm\iota_{\dyE}$.

Lemma
\extref{app:A:lem:posterior}\extref{app:A:lem:posterior:d} yields $\|\bm m\|_\infty\lesssim\epsilon_n\varphi_n$
and
$\max_iE_\theta|x_i|^k+\max_{\dyE}(E_\theta|\delta_{\dyE}|^k+E_\theta|\bar\delta_{\dyE}|^k)\lesssim\epsilon_n^{k/2}\varphi_n$
for every fixed integer $k\geq1$. As $\kappa_k=\omega P_k(\Lambda)$ with
$P_2=1$ and $P_{k+1}=(1-2p)P_k+p(1-p)P_k'$, the logistic comparison implies $|\kappa_k(\widehat\eta_{\dyF}+t)|\leq C_k\widehat\omega_{\dyF}$ for $k\leq7$ and
$|t|\leq2r$, where $r>0$ is the fixed radius of the posterior cube $\mathcal C_r(\theta)$.

In the coordinates $\bm x=\bm S\bm U$, the potential \eqref{sm:S3:eq:bregman} becomes
$V(\bm x)=\tfrac12\bm x'\widetilde{\bm D}^{-1}\bm x+\sum_{\dyE}\psi_{\dyE}(\delta_{\dyE})$,
as $\|\bm U\|^2=\bm x'\bm S^{-2}\bm x$, the bracket of \eqref{sm:S3:eq:bregman} for $\dyE$
is $\psi_{\dyE}(\delta_{\dyE})+\tfrac12\widehat\omega_{\dyE}\delta_{\dyE}^2$, and
$\sum_{\dyE}\widehat\omega_{\dyE}\delta_{\dyE}^2=\bm x'\widehat{\bm K}\bm x$. It satisfies
$V(\bm x)\gtrsim\|\bm x\|^2$ because $\mathrm b$ is convex and
$\bm S^{-2}\succeq c\bm I_n$, and it has gradient
$\widetilde{\bm D}^{-1}\bm x+\sum_{\dyF}\bm\iota_{\dyF}\psi_{\dyF}^{(1)}(\delta_{\dyF})$ and Hessian
$\bm S^{-2}+\bm B'\bm\Omega\bm B\succeq\bm S^{-2}$, where $\bm\Omega$ is formed at the
integration variable. For
continuously differentiable $F$ such that $F$ and $\nabla F$ have
polynomial growth, the identity \eqref{sm:S0:eq:ibp} multiplied by
$\widetilde{\bm D}$ yields
$E_\theta[F\bm x]=\widetilde{\bm D}E_\theta\nabla F-\sum_{\dyF}\widetilde{\bm D}\bm\iota_{\dyF}E_\theta[F\psi_{\dyF}^{(1)}(\delta_{\dyF})]$.
Its centered form and the case $F=1$ are
\begin{align}
 E_\theta[(\bm x-\bm m)F]
 &=\widetilde{\bm D}E_\theta\nabla F
  -\sum\nolimits_{\dyF}\widetilde{\bm D}\bm\iota_{\dyF}\Cov_\theta(F,\psi_{\dyF}^{(1)}(\delta_{\dyF}))
  \quad\text{and}\notag\\
 \bm m&=-\sum\nolimits_{\dyF}\widetilde{\bm D}\bm\iota_{\dyF}E_\theta\psi_{\dyF}^{(1)}(\delta_{\dyF})
 =-\widetilde{\bm D}\bm B'\big(\bm{\mathfrak r}
  +\tfrac12\widehat{\bm\kappa}_3\circ\widetilde{\bm d}\big).
 \label{sm:S5:eq:ibp}
\end{align}
If $V$ had no terms $\psi_{\dyE}$, the posterior law of $\bm x$ would be its Laplace
approximation $N(0,\widetilde{\bm D})$, and \eqref{sm:S5:eq:ibp} would reduce to
$\bm m=\bm 0$ and Gaussian integration by parts,
$E_\theta[F\bm x]=\widetilde{\bm D}E_\theta\nabla F$.
For fixed $3\leq M\leq6$, $\nu\in\{1,2\}$, and
$|F(\bm x)|\lesssim n^{k_1}(1+\|\bm x\|^{k_2})$ with fixed $k_1,k_2$, the
following Taylor expansion holds on $\En(L)$, uniformly
over $\Theta_n$ and dyads,
\begin{equation}
 E_\theta[F\psi_{\dyF}^{(\nu)}(\delta_{\dyF})]
 =\sum\nolimits_{r=3}^M\tfrac{\widehat\kappa_{r,\dyF}}{(r-\nu)!}E_\theta[F\delta_{\dyF}^{r-\nu}]
 +O\big(\widehat\omega_{\dyF}\|F\|_2\|\delta_{\dyF}\|_{2(M+1-\nu)}^{M+1-\nu}\big)+O(n^{-8}),
 \label{sm:S5:eq:taylor}
\end{equation}
and likewise with $\Cov_\theta(F,\cdot\,)$ in place of $E_\theta[F\,\cdot\,]$, while the
Taylor remainder
$R_{\dyF}=\psi_{\dyF}^{(\nu)}(\delta_{\dyF})-\sum_{r=3}^M\widehat\kappa_{r,\dyF}\delta_{\dyF}^{r-\nu}/(r-\nu)!$
satisfies
$\|R_{\dyF}\|_2\lesssim\widehat\omega_{\dyF}\|\delta_{\dyF}\|_{2(M+1-\nu)}^{M+1-\nu}+n^{-8}$. On
$\mathcal C_r(\theta)$ this is Taylor's theorem with
$|\kappa_{M+1}|\lesssim\widehat\omega_{\dyF}$ and the CS inequality, and off
$\mathcal C_r(\theta)$ the integrands have polynomial growth, as
$|\psi_{\dyF}^{(1)}(t)|\leq1+\widehat\omega_{\dyF}|t|$ and
$|\psi_{\dyF}^{(2)}(t)|\leq\tfrac14+\widehat\omega_{\dyF}$, so that part is $O(n^{-8})$ by
Lemma~\extref{app:A:lem:posterior}\extref{app:A:lem:posterior:b}. The tail stays
explicit because $\|F\|_2$ has no lower bound. It is absorbed into each bound
derived from \eqref{sm:S5:eq:taylor} below, which is $\widehat\omega_{\dyF}$ or
$\widehat\omega_{\dyF}\widehat\omega_{\dyG}$ times $\epsilon_n^k$, $k\leq4$, and a power of
$\varphi_n$, hence at least $n^{-7}$ for large $n$, as
$\widehat\omega_{\dyF}\geq\rho_n\varphi_n^{-1}\geq n^{-1}\varphi_n^{-1}$ and
$\epsilon_n\geq n^{-1}$.

The expansions below are stated through the node contractions
\begin{gather*}
 \chi_{1,i}=\sum\nolimits_{\dyF}g_{i,\dyF}^2\big(\widehat\kappa_{3,\dyF}m_{\dyF}
  +\tfrac12\widehat\kappa_{4,\dyF}\widetilde d_{\dyF}\big),\qquad
 \chi_{2,i}=\sum\nolimits_{\dyF}g_{i,\dyF}^3\widehat\kappa_{3,\dyF},\quad\text{and}\\
 \chi_{3,i}=\sum\nolimits_{\dyF,\dyG}g_{i,\dyF}g_{i,\dyG}\widehat\kappa_{3,\dyF}
  \widehat\kappa_{3,\dyG}\widetilde d_{\dyF,\dyG}^{\,2}
\end{gather*}
and the dyad contractions $\chi_{1,\dyE}$, $\chi_{2,\dyE}$, and $\chi_{3,\dyE}$, defined
in the same way with $\widetilde d_{\dyE,\dyF}$ and $\widetilde d_{\dyE,\dyG}$ in place of
$g_{i,\dyF}$ and $g_{i,\dyG}$.

\begin{lem}[Posterior moment expansion]\label{sm:S5:lem:moments}
Let Assumption \extref{assu:design} hold and fix $0\leq\alpha<1$ and
$L>0$. On $\En(L)$, uniformly over $\Theta_n$, the following hold.
\begin{enumerate}
\item\label{sm:S5:lem:moments:a} $E_\theta\mathrm e^{c|x_i|}\lesssim1$ for every fixed
$c>0$, and $\Var_\theta(x_i)-\widetilde D_{ii}$ and $E_\theta x_i^3$ are
$O(\epsilon_n^2\varphi_n)$.
\item\label{sm:S5:lem:moments:b} $\Var_\theta(x_i)=\widetilde D_{ii}-\chi_{1,i}
+\tfrac12\chi_{3,i}+O(\epsilon_n^3\varphi_n)$.
\item\label{sm:S5:lem:moments:c}
$|\mathfrak r_{\dyE}|\lesssim\widehat\omega_{\dyE}\epsilon_n^2\varphi_n$ and
\[
 \mathfrak r_{\dyE}=\widehat\kappa_{3,\dyE}\big(\tfrac12m_{\dyE}^2-\tfrac12\chi_{1,\dyE}
  +\tfrac14\chi_{3,\dyE}\big)
 +\widehat\kappa_{4,\dyE}\big(\tfrac12\widetilde d_{\dyE}m_{\dyE}-\tfrac16\chi_{2,\dyE}\big)
 +\tfrac18\widehat\kappa_{5,\dyE}\widetilde d_{\dyE}^{\,2}
 +O(\widehat\omega_{\dyE}\epsilon_n^3\varphi_n).
\]
\end{enumerate}
\end{lem}

\begin{proof}
Part~\ref{sm:S5:lem:moments:a}. For fixed $c\in\R$, the probability measure with
density proportional to $\mathrm e^{cx_i}$ times the posterior density has potential
$V-cx_i$, whose Hessian dominates $\bm S^{-2}$. By \eqref{sm:S0:eq:BL}, the
variance of $x_i$ under this measure, which is the second derivative of
$\log E_\theta\mathrm e^{cx_i}$ in $c$, is at most $\sigma_i^2$. As this function
vanishes at $c=0$ with derivative $m_i$ there, it is at most
$cm_i+\sigma_i^2c^2/2$, so
$E_\theta\mathrm e^{c|x_i|}\leq2\mathrm e^{c|m_i|+\sigma_i^2c^2/2}\lesssim1$.

The rest of the proof bounds and then expands two exact consequences of
\eqref{sm:S5:eq:ibp}, the identity \eqref{sm:S5:eq:variance-exact} and a recursion for
products of the $\bar\delta_{\dyE}$. Multiplying \eqref{sm:S5:eq:ibp} by $\bm\iota_{\dyE}'$, where
$\bm\iota_{\dyE}'(\bm x-\bm m)=\bar\delta_{\dyE}$, yields
$\Cov_\theta(\delta_{\dyE},F)=\bm\iota_{\dyE}'\widetilde{\bm D}E_\theta\nabla F-\sum_{\dyG}\widetilde d_{\dyE,\dyG}\Cov_\theta(F,\psi_{\dyG}^{(1)})$
with $\psi_{\dyG}^{(1)}=\psi_{\dyG}^{(1)}(\delta_{\dyG})$. With $F=\bar\delta_{\dyF}$,
$\Cov_\theta(\delta_{\dyE},\delta_{\dyF})-\widetilde d_{\dyE,\dyF}=-\sum_{\dyG}\widetilde d_{\dyE,\dyG}\Cov_\theta(\delta_{\dyF},\psi_{\dyG}^{(1)})$. With $\dyF$ for $\dyE$ and $F=\psi_{\dyG}^{(1)}$, whose gradient is $\psi_{\dyG}^{(2)}(\delta_{\dyG})\bm\iota_{\dyG}$, we have
$\Cov_\theta(\delta_{\dyF},\psi_{\dyG}^{(1)})=\widetilde d_{\dyF,\dyG}E_\theta\psi_{\dyG}^{(2)}-\sum\nolimits_{\dyH}\widetilde d_{\dyF,\dyH}\Cov_\theta(\psi_{\dyG}^{(1)},\psi_{\dyH}^{(1)})$.
Substituting the second into the first,
\begin{equation}
 \Cov_\theta(\delta_{\dyE},\delta_{\dyF})-\widetilde d_{\dyE,\dyF}
 =-\sum\nolimits_{\dyG}\widetilde d_{\dyE,\dyG}\widetilde d_{\dyF,\dyG}E_\theta\psi_{\dyG}^{(2)}
 +\sum\nolimits_{\dyG,\dyH}\widetilde d_{\dyE,\dyG}\widetilde d_{\dyF,\dyH}\Cov_\theta(\psi_{\dyG}^{(1)},\psi_{\dyH}^{(1)}),
 \label{sm:S5:eq:variance-exact}
\end{equation}
and the same two steps, applied to $\bm\iota_i'$ times \eqref{sm:S5:eq:ibp} with
$F=x_i-m_i$ and then $F=\psi_{\dyG}^{(1)}$, give its node analogue
$\Var_\theta(x_i)-\widetilde D_{ii}
=-\sum_{\dyG}g_{i,\dyG}^2E_\theta\psi_{\dyG}^{(2)}
+\sum_{\dyG,\dyH}g_{i,\dyG}g_{i,\dyH}\Cov_\theta(\psi_{\dyG}^{(1)},\psi_{\dyH}^{(1)})$. Since $|\psi_{\dyG}^{(1)}(t)|\lesssim\widehat\omega_{\dyG}t^2$ on $\mathcal C_r(\theta)$, the
moment bounds imply
$\|\psi_{\dyG}^{(1)}\|_2\lesssim\widehat\omega_{\dyG}\epsilon_n\varphi_n$, and
\eqref{sm:S5:eq:taylor} with $M=3$ and $\nu=2$ gives
$|E_\theta\psi_{\dyG}^{(2)}|\lesssim\widehat\omega_{\dyG}\epsilon_n\varphi_n$, so
$|\Cov_\theta(\psi_{\dyG}^{(1)},\psi_{\dyH}^{(1)})|\lesssim\widehat\omega_{\dyG}\widehat\omega_{\dyH}\epsilon_n^2\varphi_n$.
With $|\widetilde d_{\dyE,\dyG}|+|g_{i,\dyG}|\lesssim\epsilon_n$ and the absolute
contractions, the right sides of \eqref{sm:S5:eq:variance-exact} and of its node
analogue are $O(\epsilon_n^2\varphi_n)$. For instance,
$|\sum_{\dyG}\widetilde d_{\dyE,\dyG}\widetilde d_{\dyF,\dyG}E_\theta\psi_{\dyG}^{(2)}|
\lesssim\epsilon_n\sum_{\dyG}|\widetilde d_{\dyF,\dyG}|\widehat\omega_{\dyG}\epsilon_n\varphi_n
\lesssim\epsilon_n^2\varphi_n$.

The dyad identity with $\dyE=\dyE_1$ and
$F=\Pi_s=\bar\delta_{\dyE_2}\cdots\bar\delta_{\dyE_s}$ yields the recursion
\[
 E_\theta[\bar\delta_{\dyE_1}\Pi_s]
 =\sum\nolimits_{k=2}^s\widetilde d_{\dyE_1,\dyE_k}
  E_\theta\big[\prod\nolimits_{l\neq1,k}\bar\delta_{\dyE_l}\big]
 -\sum\nolimits_{\dyF}\widetilde d_{\dyE_1,\dyF}\Cov_\theta(\Pi_s,\psi_{\dyF}^{(1)}),
\]
where $|\Cov_\theta(\Pi_s,\psi_{\dyF}^{(1)})|\leq\|\Pi_s\|_2\|\psi_{\dyF}^{(1)}\|_2
\lesssim\widehat\omega_{\dyF}\epsilon_n^{(s+1)/2}\varphi_n$ by H\"older's inequality.
Without the last sum, the recursion would yield Isserlis' theorem for Gaussian moments,
by which all odd moments vanish.
As $E_\theta\bar\delta_{\dyE}=0$, $|\widetilde d_{\dyE,\dyF}|\lesssim\epsilon_n$, and
$\sum_{\dyF}\widehat\omega_{\dyF}|\widetilde d_{\dyE,\dyF}|\lesssim\varphi_n$, the cases $s=3,5$
give $E_\theta[\bar\delta_{\dyE_1}\bar\delta_{\dyE_2}\bar\delta_{\dyE_3}]=O(\epsilon_n^2\varphi_n)$
and $E_\theta[\bar\delta_{\dyE_1}\cdots\bar\delta_{\dyE_5}]
=O(\epsilon_n)O(\epsilon_n^2\varphi_n)+O(\epsilon_n^3\varphi_n)=O(\epsilon_n^3\varphi_n)$.
For distinct nodes $i,j,k$, $2(x_i-m_i)=\bar\delta_{ij}+\bar\delta_{ik}-\bar\delta_{jk}$, so the
case $s=3$ also gives $E_\theta(x_i-m_i)^3=O(\epsilon_n^2\varphi_n)$, and
$E_\theta x_i^3=E_\theta(x_i-m_i)^3+3m_i\Var_\theta(x_i)+m_i^3=O(\epsilon_n^2\varphi_n)$,
which completes part~\ref{sm:S5:lem:moments:a}.

For parts~\ref{sm:S5:lem:moments:b} and~\ref{sm:S5:lem:moments:c}, take $s=4$.
H\"older's inequality then bounds the last sum of the recursion only by
$O(\epsilon_n^{5/2}\varphi_n)$. To reach $O(\epsilon_n^3\varphi_n)$, write
$\psi_{\dyF}^{(1)}=\tfrac12\widehat\kappa_{3,\dyF}\delta_{\dyF}^2+\tfrac16\widehat\kappa_{4,\dyF}\delta_{\dyF}^3+R_{\dyF}$,
where $\|R_{\dyF}\|_2\lesssim\widehat\omega_{\dyF}\epsilon_n^2\varphi_n$ by the
bound on $R_{\dyF}$ after \eqref{sm:S5:eq:taylor} with $M=4$ and $\nu=1$. With $\delta_{\dyF}=\bar\delta_{\dyF}+m_{\dyF}$, the
cases $s=3,5$ and the moment bounds imply
\begin{align*}
 |\Cov_\theta(\Pi_4,\psi_{\dyF}^{(1)})|
 &\lesssim\widehat\omega_{\dyF}\big(|E_\theta[\Pi_4\bar\delta_{\dyF}^2]|
  +|E_\theta\Pi_4|E_\theta\bar\delta_{\dyF}^2+|m_{\dyF}||E_\theta[\Pi_4\bar\delta_{\dyF}]|\big)\\*
 &\quad+\|\Pi_4\|_2\big(\widehat\omega_{\dyF}\|\delta_{\dyF}\|_6^3+\|R_{\dyF}\|_2\big)\\*
 &\lesssim\widehat\omega_{\dyF}(\epsilon_n^3+\epsilon_n^2\cdot\epsilon_n
  +\epsilon_n\cdot\epsilon_n^2+\epsilon_n^{3/2}\cdot\epsilon_n^{3/2})\varphi_n
 \lesssim\widehat\omega_{\dyF}\epsilon_n^3\varphi_n.
\end{align*}
As $E_\theta[\bar\delta_{\dyE}\bar\delta_{\dyF}]=\widetilde d_{\dyE,\dyF}+O(\epsilon_n^2\varphi_n)$,
\[
 E_\theta[\bar\delta_{\dyE_1}\cdots\bar\delta_{\dyE_4}]
 =\widetilde d_{\dyE_1,\dyE_2}\widetilde d_{\dyE_3,\dyE_4}+\widetilde d_{\dyE_1,\dyE_3}\widetilde d_{\dyE_2,\dyE_4}
 +\widetilde d_{\dyE_1,\dyE_4}\widetilde d_{\dyE_2,\dyE_3}+O(\epsilon_n^3\varphi_n).
\]
With $\delta_{\dyE}=\bar\delta_{\dyE}+m_{\dyE}$, $\|\bm m\|_\infty\lesssim\epsilon_n\varphi_n$, and
$\Var_\theta(\delta_{\dyE})=\widetilde d_{\dyE}+O(\epsilon_n^2\varphi_n)$, the moments are
\begin{align*}
E_\theta\delta_{\dyE}^3&=E_\theta\bar\delta_{\dyE}^3+3m_{\dyE}\Var_\theta(\delta_{\dyE})+m_{\dyE}^3
 =O(\epsilon_n^2\varphi_n),\quad E_\theta\delta_{\dyE}^5=E_\theta\bar\delta_{\dyE}^5+O(|m_{\dyE}|\epsilon_n^2\varphi_n)=O(\epsilon_n^3\varphi_n),\\
E_\theta\delta_{\dyE}^4&=E_\theta\bar\delta_{\dyE}^4+4m_{\dyE}E_\theta\bar\delta_{\dyE}^3
 +6m_{\dyE}^2\Var_\theta(\delta_{\dyE})+m_{\dyE}^4=3\widetilde d_{\dyE}^{\,2}+O(\epsilon_n^3\varphi_n),\quad\text{and}\quad E_\theta\delta_{\dyE}^6\lesssim\epsilon_n^3\varphi_n.
\end{align*}
The case $s=4$ at
$(\dyE,\dyE,\dyF,\dyF)$ and the case $s=5$ show the power covariances
\begin{align*}
 \Cov_\theta(\bar\delta_{\dyE}^2,\bar\delta_{\dyF}^2)
 &=E_\theta[\bar\delta_{\dyE}^2\bar\delta_{\dyF}^2]-E_\theta\bar\delta_{\dyE}^2\,E_\theta\bar\delta_{\dyF}^2
 =2\widetilde d_{\dyE,\dyF}^{\,2}+O(\epsilon_n^3\varphi_n)\text{ and }\\
 \Cov_\theta(\bar\delta_{\dyE}^2,\bar\delta_{\dyF}^3)
 &=E_\theta[\bar\delta_{\dyE}^2\bar\delta_{\dyF}^3]-E_\theta\bar\delta_{\dyE}^2\,E_\theta\bar\delta_{\dyF}^3
 =O(\epsilon_n^3\varphi_n),
\end{align*}
which also hold with $\delta_{\dyE}$ for $\bar\delta_{\dyE}$ or $\delta_{\dyF}$ for
$\bar\delta_{\dyF}$, as $\delta_{\dyE}^2-\bar\delta_{\dyE}^2=m_{\dyE}(2\bar\delta_{\dyE}+m_{\dyE})$ and
$\delta_{\dyF}^3-\bar\delta_{\dyF}^3=m_{\dyF}(3\bar\delta_{\dyF}^2+3m_{\dyF}\bar\delta_{\dyF}+m_{\dyF}^2)$.

Part~\ref{sm:S5:lem:moments:b}. By the bounds above and
\eqref{sm:S5:eq:taylor} with $M=4$ and $\nu=1$,
\[
 E_\theta\psi_{\dyF}^{(1)}-\tfrac12\widehat\kappa_{3,\dyF}\widetilde d_{\dyF}
 =\tfrac12\widehat\kappa_{3,\dyF}\big[\Var_\theta(\delta_{\dyF})-\widetilde d_{\dyF}+m_{\dyF}^2\big]
 +\tfrac16\widehat\kappa_{4,\dyF}E_\theta\delta_{\dyF}^3
 +O(\widehat\omega_{\dyF}\|\delta_{\dyF}\|_8^4+n^{-8})
 =O(\widehat\omega_{\dyF}\epsilon_n^2\varphi_n),
\]
which, by $E_\theta\psi_{\dyE}^{(1)}=\mathfrak r_{\dyE}+\tfrac12\widehat\kappa_{3,\dyE}\widetilde d_{\dyE}$,
is the first claim of part~\ref{sm:S5:lem:moments:c}. The recursion with
$\dyE_1=\dyE_2=\dyE_3=\dyE$, the expansion of $\psi_{\dyF}^{(1)}$, the power covariances,
$|\Cov_\theta(\bar\delta_{\dyE}^2,R_{\dyF})|\leq\|\bar\delta_{\dyE}\|_4^2\|R_{\dyF}\|_2
\lesssim\widehat\omega_{\dyF}\epsilon_n^3\varphi_n$, and the absolute contraction show
\begin{align*}
 E_\theta\bar\delta_{\dyE}^3
 &=-\sum\nolimits_{\dyF}\widetilde d_{\dyE,\dyF}\big[\tfrac12\widehat\kappa_{3,\dyF}\Cov_\theta(\bar\delta_{\dyE}^2,\delta_{\dyF}^2)
  +\tfrac16\widehat\kappa_{4,\dyF}\Cov_\theta(\bar\delta_{\dyE}^2,\delta_{\dyF}^3)
  +\Cov_\theta(\bar\delta_{\dyE}^2,R_{\dyF})\big]\\
 &=-\chi_{2,\dyE}+O(\epsilon_n^3\varphi_n),
\end{align*}
so $E_\theta\delta_{\dyE}^3=E_\theta\bar\delta_{\dyE}^3+3m_{\dyE}\Var_\theta(\delta_{\dyE})+m_{\dyE}^3
=3m_{\dyE}\widetilde d_{\dyE}-\chi_{2,\dyE}+O(\epsilon_n^3\varphi_n)$.
For the variances, \eqref{sm:S5:eq:taylor} with $M=5$ and $\nu=2$, the
expansion of $\psi_{\dyF}^{(1)}$, the power covariances,
${|\Cov_\theta(\delta_{\dyF}^3,\delta_{\dyG}^3)|\leq\|\delta_{\dyF}\|_6^3\|\delta_{\dyG}\|_6^3}$, and
the CS inequality for the terms with $R_{\dyF}$ or $R_{\dyG}$ give
\begin{align*}
 E_\theta\psi_{\dyF}^{(2)}
 &=\widehat\kappa_{3,\dyF}m_{\dyF}+\tfrac12\widehat\kappa_{4,\dyF}E_\theta\delta_{\dyF}^2
  +\tfrac16\widehat\kappa_{5,\dyF}E_\theta\delta_{\dyF}^3+O(\widehat\omega_{\dyF}\|\delta_{\dyF}\|_8^4)+O(n^{-8})\\
 &=\widehat\kappa_{3,\dyF}m_{\dyF}+\tfrac12\widehat\kappa_{4,\dyF}\widetilde d_{\dyF}
  +O(\widehat\omega_{\dyF}\epsilon_n^2\varphi_n)\text{ and }\\
 \Cov_\theta(\psi_{\dyF}^{(1)},\psi_{\dyG}^{(1)})
 &=\tfrac14\widehat\kappa_{3,\dyF}\widehat\kappa_{3,\dyG}\Cov_\theta(\delta_{\dyF}^2,\delta_{\dyG}^2)
  +O(\widehat\omega_{\dyF}\widehat\omega_{\dyG}\epsilon_n^3\varphi_n)\\
 &=\tfrac12\widehat\kappa_{3,\dyF}\widehat\kappa_{3,\dyG}\widetilde d_{\dyF,\dyG}^{\,2}
  +O(\widehat\omega_{\dyF}\widehat\omega_{\dyG}\epsilon_n^3\varphi_n).
\end{align*}
Substituting these into the node analogue of \eqref{sm:S5:eq:variance-exact} and
into \eqref{sm:S5:eq:variance-exact} at $\dyF=\dyE$ gives part~\ref{sm:S5:lem:moments:b}
and $\Var_\theta(\delta_{\dyE})=\widetilde d_{\dyE}-\chi_{1,\dyE}+\tfrac12\chi_{3,\dyE}
+O(\epsilon_n^3\varphi_n)$, as the squared contractions
$\sum_{\dyF}\widehat\omega_{\dyF}g_{i,\dyF}^2\leq\widetilde D_{ii}$ and
$\sum_{\dyF}\widehat\omega_{\dyF}\widetilde d_{\dyE,\dyF}^{\,2}\leq\widetilde d_{\dyE}$ and the
absolute contractions bound the remainders by $C\epsilon_n^3\varphi_n$.

Part~\ref{sm:S5:lem:moments:c}. By \eqref{sm:S5:eq:taylor} with $M=6$ and $\nu=1$, which uses
$|\kappa_7|\lesssim\widehat\omega_{\dyE}$ on $\mathcal C_r(\theta)$, and
$E_\theta\delta_{\dyE}^5=O(\epsilon_n^3\varphi_n)$,
\[
 \mathfrak r_{\dyE}=\tfrac12\widehat\kappa_{3,\dyE}\big[\Var_\theta(\delta_{\dyE})-\widetilde d_{\dyE}+m_{\dyE}^2\big]
 +\tfrac16\widehat\kappa_{4,\dyE}E_\theta\delta_{\dyE}^3+\tfrac1{24}\widehat\kappa_{5,\dyE}E_\theta\delta_{\dyE}^4
 +O(\widehat\omega_{\dyE}\epsilon_n^3\varphi_n),
\]
and substituting the expansions of $\Var_\theta(\delta_{\dyE})$ and
$E_\theta\delta_{\dyE}^3$ from the proof of part~\ref{sm:S5:lem:moments:b} and
$E_\theta\delta_{\dyE}^4=3\widetilde d_{\dyE}^{\,2}+O(\epsilon_n^3\varphi_n)$ yields the
second claim.
\end{proof}

\subsection{The leading residual}\label{sm:SD:residual}

\begin{lem}[Leading residual]\label{sm:S6:lem:residual}
Let Assumption \extref{assu:design} hold and fix $0\leq\alpha<1$ and
$L>0$. On $\En(L)$, uniformly over $\Theta_n$, the following hold.
\begin{enumerate}
\item\label{sm:S6:lem:residual:a}
$|\widehat\kappa_{r,\dyE}-\widehat\omega_{\dyE}|\lesssim\rho_n\varphi_n\widehat\omega_{\dyE}$
for $r=3,4,5$.
\item\label{sm:S6:lem:residual:b} $m_i=-\tfrac12\widetilde D_{ii}+\varrho_i$ with
$\max_i|\varrho_i|\lesssim\epsilon_n(\epsilon_n+\rho_n)\varphi_n$.
\item\label{sm:S6:lem:residual:c} The numbers
$\upsilon_i^{(3)}=\tfrac12m_i^2-\tfrac12\chi_{1,i}+\tfrac14\chi_{3,i}$,
$\upsilon_i^{(4)}=\tfrac12\widetilde D_{ii}m_i-\tfrac16\chi_{2,i}$, and
$\upsilon_i^{(5)}=\tfrac18\widetilde D_{ii}^{\,2}$ are $O(\epsilon_n^2\varphi_n)$, and
for $i<j$,
\[
 \mathfrak r_{ij}=\sum\nolimits_{r=3}^5\widehat\kappa_{r,ij}
  \big(\upsilon_i^{(r)}+\upsilon_j^{(r)}\big)+\mathfrak r_{ij}^\circ
 \quad\text{with}\quad
 |\mathfrak r_{ij}^\circ|\lesssim\widehat\omega_{ij}\epsilon_n^2(\rho_n+\epsilon_n)\varphi_n.
\]
\end{enumerate}
\end{lem}

By parts~\ref{sm:S6:lem:residual:a} and~\ref{sm:S6:lem:residual:c},
$\mathfrak r_{ij}=\widehat\omega_{ij}\sum_{r=3}^5(\upsilon_i^{(r)}+\upsilon_j^{(r)})
+O(\widehat\omega_{ij}\epsilon_n^2(\rho_n+\epsilon_n)\varphi_n)$. The first term drops out
of $\bm F'\bm{\mathfrak r}$ in \eqref{sm:S6:eq:score-split} below, and the second is
$\rho_n+\epsilon_n$ times the bound of Lemma~\ref{sm:S5:lem:moments}\ref{sm:S5:lem:moments:c}.

\begin{proof}
Part~\ref{sm:S6:lem:residual:a}. The polynomials
$P_r$ of Section~\ref{sm:SD:moments} are $P_3=1-2p$, $P_4=1-6p+6p^2$, and
$P_5=1-14p+36p^2-24p^3$, so $P_r(0)=1$ and
$P_3-2P_4+P_5=-4p(1-6p+6p^2)$. As
$\widehat\kappa_{r,ij}=\widehat\omega_{ij}P_r(\widehat p_{ij})$ with
$\widehat p_{ij}\in[0,1]$ and $\widehat p_{ij}\leq\rho_n\varphi_n$, it follows that
\begin{equation}
 |\widehat\kappa_{r,ij}-\widehat\omega_{ij}|
 +|\widehat\kappa_{3,ij}-2\widehat\kappa_{4,ij}+\widehat\kappa_{5,ij}|
 \lesssim\widehat\omega_{ij}\widehat p_{ij}\leq\rho_n\varphi_n\widehat\omega_{ij}
 \quad(r=3,4,5).
 \label{sm:S6:eq:sparse-cumulants}
\end{equation}

Part~\ref{sm:S6:lem:residual:b}. Let $\bm\tau=(\widetilde D_{11},\ldots,\widetilde D_{nn})'$
and $\widehat{\bm\omega}=(\widehat\omega_{kl})_{k<l}$. The mean identity of
\eqref{sm:S5:eq:ibp} reads
$\bm m=-\widetilde{\bm D}\bm B'\bm{\mathfrak r}
-\tfrac12\widetilde{\bm D}\bm B'(\widehat{\bm\omega}\circ\widetilde{\bm d})
-\tfrac12\widetilde{\bm D}\bm B'[(\widehat{\bm\kappa}_3-\widehat{\bm\omega})
\circ\widetilde{\bm d}]$. As
$\bm B'\{\widehat\omega_{kl}(c_k+c_l)\}_{k<l}=\widehat{\bm K}\bm c$ for
$\bm c\in\R^n$, $\widetilde d_{kl}=\widetilde D_{kk}+\widetilde D_{ll}+2\widetilde D_{kl}$
gives $\bm B'(\widehat{\bm\omega}\circ\widetilde{\bm d})
=\widehat{\bm K}\bm\tau+2\bm B'\{\widehat\omega_{kl}\widetilde D_{kl}\}_{k<l}$, and
$\widetilde{\bm D}\widehat{\bm K}=\bm I_n-\widetilde{\bm D}\bm S^{-2}$ then gives the
claimed form with
\[
 \varrho_i=\bm\iota_i'\big[\tfrac12\widetilde{\bm D}\bm S^{-2}\bm\tau
  -\widetilde{\bm D}\bm B'\{\widehat\omega_{kl}\widetilde D_{kl}\}_{k<l}
  -\tfrac12\widetilde{\bm D}\bm B'[(\widehat{\bm\kappa}_3-\widehat{\bm\omega})
   \circ\widetilde{\bm d}]
  -\widetilde{\bm D}\bm B'\bm{\mathfrak r}\big].
\]
By $|\bm\iota_i'\widetilde{\bm D}\bm B'\bm\nu|
\le\|\widetilde{\bm D}\|_\infty\max_k\sum_{l\ne k}|\nu_{kl}|$ for $\bm\nu\in\R^N$,
$\|\widetilde{\bm D}\|_\infty\lesssim\epsilon_n$,
$\sum_{l\neq k}\widehat\omega_{kl}\leq d_n\varphi_n$, part~\ref{sm:S6:lem:residual:a}, and
$|\mathfrak r_{kl}|\lesssim\widehat\omega_{kl}\epsilon_n^2\varphi_n$ by
Lemma \ref{sm:S5:lem:moments}\ref{sm:S5:lem:moments:c}, term by term,
$|\varrho_i|\lesssim\epsilon_n(\epsilon_n+d_n\varphi_n\tfrac{\epsilon_n}{n}
+d_n\varphi_n\rho_n\varphi_n\epsilon_n+d_n\varphi_n\epsilon_n^2\varphi_n)
\lesssim\epsilon_n(\epsilon_n+\rho_n)\varphi_n$ by $d_n/n=\rho_n$ and
$d_n\epsilon_n=\varphi_n$.

Part~\ref{sm:S6:lem:residual:c}. As $|\widehat\kappa_{r,\dyF}|\lesssim\widehat\omega_{\dyF}$,
$\|\bm m\|_\infty\lesssim\epsilon_n\varphi_n$, and
$|\widetilde d_{\dyF,\dyG}|+|g_{i,\dyF}|+\widetilde D_{ii}\lesssim\epsilon_n$,
\eqref{sm:S1:eq:contractions} gives
$\sum_k|\chi_{k,i}|\lesssim\epsilon_n\varphi_n\sum_{\dyF}\widehat\omega_{\dyF}g_{i,\dyF}^2
+\epsilon_n^2(\sum_{\dyF}\widehat\omega_{\dyF}|g_{i,\dyF}|)^2\lesssim\epsilon_n^2\varphi_n$,
so the $\upsilon_i^{(r)}$ are $O(\epsilon_n^2\varphi_n)$. Each $\upsilon_i^{(r)}$ is the
coefficient of $\widehat\kappa_{r,\dyE}$ in Lemma~\ref{sm:S5:lem:moments}\ref{sm:S5:lem:moments:c}
with $m_i$, $\widetilde D_{ii}$, and $g_{i,\cdot}$ in place of $m_{\dyE}$,
$\widetilde d_{\dyE}$, and $\widetilde d_{\dyE,\cdot}$. Fix $i<j$ and let
$\dyE=\{i,j\}$. By Lemma~\ref{sm:S5:lem:moments}\ref{sm:S5:lem:moments:c},
$\mathfrak r_{ij}=\mathfrak r_{ij}^{(2)}+O(\widehat\omega_{ij}\epsilon_n^3\varphi_n)$, where
$\mathfrak r_{ij}^{(2)}$ is the sum of the three explicit terms there. As
$m_{\dyE}=m_i+m_j$, $\widetilde d_{\dyE,\dyF}=g_{i,\dyF}+g_{j,\dyF}$, and
$\widetilde d_{\dyE}=\widetilde D_{ii}+\widetilde D_{jj}+2\widetilde D_{ij}$, we expand
$m_{\dyE}^2$, $\widetilde d_{\dyE}m_{\dyE}$, $\widetilde d_{\dyE}^{\,2}$, and the
powers and products of the $\widetilde d_{\dyE,\cdot}$ in $\chi_{k,\dyE}$, for instance
$\widetilde d_{\dyE,\dyF}^{\,3}=g_{i,\dyF}^3+g_{j,\dyF}^3+3g_{i,\dyF}g_{j,\dyF}\widetilde d_{\dyE,\dyF}$
and $\widetilde d_{\dyE}^{\,2}=\widetilde D_{ii}^{\,2}+\widetilde D_{jj}^{\,2}
+2\widetilde D_{ii}\widetilde D_{jj}+4\widetilde D_{ij}(\widetilde D_{ii}+\widetilde D_{jj}
+\widetilde D_{ij})$. Thus $\chi_{k,\dyE}-\chi_{k,i}-\chi_{k,j}$ is $2$, $3$, and $2$ times
the $k$th sum in $\mathrm{rem}_{ij}$, the last by symmetry in $\dyF,\dyG$.
Collecting the terms in $i$ or $j$ alone into
$\upsilon_i^{(r)}$ and $\upsilon_j^{(r)}$, those in $m_im_j$,
$\widetilde D_{ii}m_j+\widetilde D_{jj}m_i$, and $\widetilde D_{ii}\widetilde D_{jj}$
into $\mathfrak r_{ij}^\times$, and the rest into $\mathrm{rem}_{ij}$ shows
that $\mathfrak r_{ij}^{(2)}=\sum_{r=3}^5\widehat\kappa_{r,ij}(\upsilon_i^{(r)}+\upsilon_j^{(r)})
+\mathfrak r_{ij}^\times+\mathrm{rem}_{ij}$, where
\begin{align*}
 \mathfrak r_{ij}^\times={}&\widehat\kappa_{3,ij}m_im_j
  +\tfrac12\widehat\kappa_{4,ij}(\widetilde D_{ii}m_j+\widetilde D_{jj}m_i)
  +\tfrac14\widehat\kappa_{5,ij}\widetilde D_{ii}\widetilde D_{jj}
  \quad\text{and}\\
 \mathrm{rem}_{ij}={}&-\widehat\kappa_{3,ij}\sum\nolimits_{\dyF}g_{i,\dyF}g_{j,\dyF}
   \big(\widehat\kappa_{3,\dyF}m_{\dyF}+\tfrac12\widehat\kappa_{4,\dyF}\widetilde d_{\dyF}\big)
  -\tfrac12\widehat\kappa_{4,ij}\sum\nolimits_{\dyF}g_{i,\dyF}g_{j,\dyF}\widetilde d_{\dyE,\dyF}\widehat\kappa_{3,\dyF}\\
 &+\tfrac12\widehat\kappa_{3,ij}\sum\nolimits_{\dyF,\dyG}g_{i,\dyF}g_{j,\dyG}
   \widehat\kappa_{3,\dyF}\widehat\kappa_{3,\dyG}\widetilde d_{\dyF,\dyG}^{\,2}
  +\widehat\kappa_{4,ij}\widetilde D_{ij}m_{\dyE}
  +\tfrac12\widehat\kappa_{5,ij}\widetilde D_{ij}
   (\widetilde D_{ii}+\widetilde D_{jj}+\widetilde D_{ij}).
\end{align*}

For the remainder, let $|a_{\dyF}|\leq\widehat\omega_{\dyF}a_{\max}$. As
$|g_{i,\dyF}|\lesssim\epsilon_n(1\{i\in\dyF\}+n^{-1})$ and
$\widehat\omega_{\dyF}\le\rho_n\varphi_n$, the dyads with
$|\dyF\cap\{i,j\}|=2,1,0$ give
\[
 \sum\nolimits_{\dyF}|g_{i,\dyF}g_{j,\dyF}a_{\dyF}|
 \lesssim a_{\max}\big(\widehat\omega_{ij}\epsilon_n^2
  +2n\rho_n\varphi_n\tfrac{\epsilon_n^2}{n}
  +n^2\rho_n\varphi_n\tfrac{\epsilon_n^2}{n^2}\big)
 \lesssim\varphi_na_{\max}(\widehat\omega_{ij}\epsilon_n^2+n^{-1}\epsilon_n).
\]
In the double sum, split by $1\{i\in\dyF\}$ and $1\{j\in\dyG\}$. If $i\in\dyF$
and $j\in\dyG$, then $\dyF=\{i,l\}$ and $\dyG=\{j,l'\}$ meet for $O(n)$ pairs, with
$|\widetilde d_{\dyF,\dyG}|\lesssim\epsilon_n$, and otherwise
$|\widetilde d_{\dyF,\dyG}|\lesssim\epsilon_n/n$. In the other cases,
$\sum_{\dyG}\widehat\omega_{\dyG}\widetilde d_{\dyF,\dyG}^{\,2}\le\widetilde d_{\dyF}\lesssim\epsilon_n$.
Hence
\begin{align*}
 \sum\nolimits_{\dyF,\dyG}|g_{i,\dyF}g_{j,\dyG}|\widehat\omega_{\dyF}\widehat\omega_{\dyG}
  \widetilde d_{\dyF,\dyG}^{\,2}
 &\lesssim\epsilon_n^2\Big[\rho_n^2\varphi_n^2\big(n\epsilon_n^2+n^2\tfrac{\epsilon_n^2}{n^2}\big)
  +\tfrac2n\cdot n\rho_n\varphi_n\epsilon_n
  +\tfrac1{n^2}\cdot n^2\rho_n\varphi_n\epsilon_n\Big]\\
 &\lesssim\varphi_n(n\rho_n^2\epsilon_n^4+n^{-1}\epsilon_n^2).
\end{align*}
In $\mathrm{rem}_{ij}$, the first two terms are single sums with
$a_{\dyF}=\widehat\kappa_{3,\dyF}m_{\dyF}+\tfrac12\widehat\kappa_{4,\dyF}\widetilde d_{\dyF}$ and
$a_{\dyF}=\widetilde d_{\dyE,\dyF}\widehat\kappa_{3,\dyF}$, so $a_{\max}\lesssim\epsilon_n\varphi_n$,
the third is the double sum, and the last two are
$O(\widehat\omega_{ij}n^{-1}\epsilon_n^2\varphi_n)$ by
$|\widetilde D_{ij}|\lesssim\epsilon_n/n$. Thus, as $\widehat\omega_{ij}\le\rho_n\varphi_n$,
$n^{-1}\le\rho_n$, and $n\rho_n^2\epsilon_n^4=\rho_n\epsilon_n^3\varphi_n$,
\[
 |\mathrm{rem}_{ij}|\lesssim\widehat\omega_{ij}\varphi_n
 (\widehat\omega_{ij}\epsilon_n^3+n^{-1}\epsilon_n^2+n\rho_n^2\epsilon_n^4)
 \lesssim\widehat\omega_{ij}\rho_n\epsilon_n^2\varphi_n.
\]
Substituting
$m_im_j=\tfrac14\widetilde D_{ii}\widetilde D_{jj}
-\tfrac12(\widetilde D_{ii}\varrho_j+\widetilde D_{jj}\varrho_i)+\varrho_i\varrho_j$ and
$\widetilde D_{ii}m_j+\widetilde D_{jj}m_i
=-\widetilde D_{ii}\widetilde D_{jj}+\widetilde D_{ii}\varrho_j+\widetilde D_{jj}\varrho_i$
from part~\ref{sm:S6:lem:residual:b} into $\mathfrak r_{ij}^\times$ shows
\[
 \mathfrak r_{ij}^\times
 =\tfrac14\widetilde D_{ii}\widetilde D_{jj}
  (\widehat\kappa_{3,ij}-2\widehat\kappa_{4,ij}+\widehat\kappa_{5,ij})
 +\tfrac12(\widehat\kappa_{4,ij}-\widehat\kappa_{3,ij})
  (\widetilde D_{ii}\varrho_j+\widetilde D_{jj}\varrho_i)
 +\widehat\kappa_{3,ij}\varrho_i\varrho_j,
\]
and \eqref{sm:S6:eq:sparse-cumulants} and part~\ref{sm:S6:lem:residual:b}
bound the three terms by $C\widehat\omega_{ij}\varphi_n$ times
$\rho_n\epsilon_n^2$, $\rho_n\epsilon_n^2(\epsilon_n+\rho_n)$, and
$\epsilon_n^2(\epsilon_n+\rho_n)^2$, so
$|\mathfrak r_{ij}^\times|\lesssim\widehat\omega_{ij}\epsilon_n^2(\rho_n+\epsilon_n^2)\varphi_n$.
Hence $\mathfrak r_{ij}^\circ=(\mathfrak r_{ij}-\mathfrak r_{ij}^{(2)})+\mathfrak r_{ij}^\times
+\mathrm{rem}_{ij}$ satisfies the claimed bound.
\end{proof}

Let $\bm F=\widehat{\bm M}\bm W$ and
$\widehat{\bm\Xi}=\widehat{\bm K}^{-1}\bm B'\widehat{\bm\Omega}\bm W$, with rows
$F_{ij}'$ and $\widehat\Xi_i'$, so that $\bm W=\bm F+\bm B\widehat{\bm\Xi}$,
$\bm B'\widehat{\bm\Omega}\bm F=\bm0$, and, on $\En(L)$,
$\max_{i<j}\|F_{ij}\|+\max_i\|\widehat\Xi_i\|\lesssim\varphi_n$ by
Lemma~\ref{sm:S1:lem:inverse}\ref{sm:S1:lem:inverse:c}. As
$\widetilde{\bm D}\widehat{\bm K}=\bm I_n-\widetilde{\bm D}\bm S^{-2}$, the Jacobian
$\bm J_\gamma=\bm W-\bm B\widetilde{\bm D}\widehat{\bm K}\widehat{\bm\Xi}$ of
Proposition~\extref{app:D:prop:laplace-score} equals
$\bm F+\bm B\widetilde{\bm D}\bm S^{-2}\widehat{\bm\Xi}$, so that
\begin{equation}
 \nabla_\gamma\Delta_n
 =-\bm F'\bm{\mathfrak r}
  -\widehat{\bm\Xi}'\bm S^{-2}\widetilde{\bm D}\bm B'\bm{\mathfrak r}.
 \label{sm:S6:eq:score-split}
\end{equation}

\begin{proof}[Proof of Proposition \extref{app:D:prop:laplace-bounds}]
Part~\extref{app:D:prop:laplace-bounds:a}. On
$\En(L)$, the Jacobians of Proposition \extref{app:D:prop:laplace-score},
Lemma~\ref{sm:S1:lem:inverse}\ref{sm:S1:lem:inverse:b} and \ref{sm:S1:lem:inverse:c} with $\bm\Delta=\bm S^{-2}$, and
$\|\widehat{\bm A}\|_\infty\lesssim\sqrt{\log n}$ yield
$\|\bm J_\gamma\|_{\max}\lesssim\varphi_n$ and
$\|\bm J_\lambda\|_{\max}+\|\bm J_\varsigma\|_{\max}\lesssim\epsilon_n\varphi_n$.

Part~\extref{app:D:prop:laplace-bounds:b}. By Lemmas \ref{sm:S5:lem:moments}\ref{sm:S5:lem:moments:c} and \extref{app:A:lem:posterior}\extref{app:A:lem:posterior:a},
$|\mathfrak r_{\dyE}|\lesssim\widehat\omega_{\dyE}\epsilon_n^2\varphi_n$ and
$\sum_{\dyE}\widehat\omega_{\dyE}\leq nd_n\varphi_n$, so
$\sum_{\dyE}|\mathfrak r_{\dyE}|=O(nd_n\epsilon_n^2\varphi_n)=O(nd_n^{-1}\varphi_n)$
as $d_n\epsilon_n=\varphi_n$. The identities of Proposition
\extref{app:D:prop:laplace-score} and part~\extref{app:D:prop:laplace-bounds:a} then show that
$\|\bm J_\lambda'\bm{\mathfrak r}\|+\|\bm J_\varsigma'\bm{\mathfrak r}\|
=O(nd_n^{-2}\varphi_n)$, and in the scale identity
$(E_\theta a_i-\widehat A_i)^2=\sigma_i^{-2}m_i^2$ and
$\Var_\theta(a_i)-\widehat D_{ii}=\sigma_i^{-2}[\Var_\theta(x_i)-\widetilde D_{ii}]$ are
$O(\epsilon_n^2\varphi_n)$ by Lemmas \extref{app:A:lem:posterior}\extref{app:A:lem:posterior:d} and
\ref{sm:S5:lem:moments}\ref{sm:S5:lem:moments:a}, so the node sum is
$O(n\epsilon_n^2\varphi_n)=O(nd_n^{-2}\varphi_n)$. Hence
$\|\nabla_\beta\Delta_n\|\lesssim nd_n^{-2}\varphi_n$.

For the dyadic block, every $\bm c\in\R^n$ has
$\sum_{i<j}F_{ij}\widehat\omega_{ij}(c_i+c_j)=\bm F'\widehat{\bm\Omega}\bm B\bm c=\bm0$,
so Lemma~\ref{sm:S6:lem:residual}\ref{sm:S6:lem:residual:c} gives
\[
 \bm F'\bm{\mathfrak r}=\sum\nolimits_{i<j}F_{ij}\Big[\sum\nolimits_{r=3}^5
  (\widehat\kappa_{r,ij}-\widehat\omega_{ij})\big(\upsilon_i^{(r)}+\upsilon_j^{(r)}\big)
  +\mathfrak r_{ij}^\circ\Big].
\]
By parts~\ref{sm:S6:lem:residual:a} and~\ref{sm:S6:lem:residual:c} of that lemma, the
bracket is $O(\widehat\omega_{ij}\epsilon_n^2(\rho_n+\epsilon_n)\varphi_n)$, so
$\max_{i<j}\|F_{ij}\|\lesssim\varphi_n$ and
$\sum_{i<j}\widehat\omega_{ij}\leq nd_n\varphi_n$ give
$\|\bm F'\bm{\mathfrak r}\|\lesssim nd_n\epsilon_n^2(\rho_n+\epsilon_n)\varphi_n
=O((1+nd_n^{-2})\varphi_n)$, as $nd_n\rho_n\epsilon_n^2=\varphi_n^2$ and
$d_n\epsilon_n=\varphi_n$. In the last term of \eqref{sm:S6:eq:score-split},
$\|\widetilde{\bm D}\bm B'\bm{\mathfrak r}\|_\infty
\leq\|\widetilde{\bm D}\|_\infty\max_i\sum_{j\ne i}|\mathfrak r_{ij}|
\lesssim\epsilon_n\cdot d_n\epsilon_n^2\varphi_n$, so that term is
$O(nd_n\epsilon_n^3\varphi_n)=O(nd_n^{-2}\varphi_n)$. Hence
$\|\nabla_\gamma\Delta_n\|\lesssim(1+nd_n^{-2})\varphi_n$.
\end{proof}

\subsection{The Laplace information}\label{sm:SD:information}

\begin{proof}[Proof of Lemma~\extref{app:D:lem:laplace-hessian}]
Work on $\En(L)$,
where the bounds of Proposition
\extref{app:D:prop:laplace-bounds}\extref{app:D:prop:laplace-bounds:a} hold uniformly over $\Theta_n$. As the mode is smooth,
\exteqref{app:C:eq:profile-laplace} gives
$-\nabla_\theta^2\ell_n^*-\bar H_n=\tfrac12\nabla_\theta^2\log\det\widehat{\bm H}$,
and $\widehat{\bm H}=\bm S\bm L\bm S$ with
$\bm L=\widetilde{\bm D}^{-1}=\widehat{\bm K}+\bm S^{-2}$ gives
$\log\det\widehat{\bm H}=2\sum_iz_i'\varsigma+\log\det\bm L$. For
coordinates $\theta_k,\theta_l$, let $\bm J_k=\partial_{\theta_k}\widehat{\bm\eta}$,
$\bm J_{kl}=\partial_{\theta_l}\bm J_k$, $\bar J_k=\|\bm J_k\|_{\max}$,
$\bar J_{kl}=\|\bm J_{kl}\|_{\max}$, $\bm L_k=\partial_{\theta_k}\bm L$,
$\bm L_{kl}=\partial_{\theta_l}\bm L_k$, $\bm P_k=\partial_{\theta_k}\bm S^{-2}$,
and $\bm P_{kl}=\partial_{\theta_l}\bm P_k$. For scale coordinates,
$\bm P_k=-2\bm S^{-2}\bm Z_k^d$ and $\bm P_{kl}=4\bm S^{-2}\bm Z_k^d\bm Z_l^d$,
and otherwise they vanish. By Jacobi's formula,
\begin{align}
\partial_{\theta_k}\partial_{\theta_l}\log\det\widehat{\bm H}
 &=\tr(\widetilde{\bm D}\bm L_{kl})
   -\tr(\widetilde{\bm D}\bm L_k\widetilde{\bm D}\bm L_l),\notag\\
 \bm L_k&=\bm B'\diag(\widehat{\bm\kappa}_3\circ\bm J_k)\bm B+\bm P_k,
 \quad
 \partial_{\theta_l}\widetilde{\bm D}=-\widetilde{\bm D}\bm L_l\widetilde{\bm D},
 \quad\text{and}\notag\\
 \bm L_{kl}&=\bm B'\diag(\widehat{\bm\kappa}_4\circ\bm J_k\circ\bm J_l
   +\widehat{\bm\kappa}_3\circ\bm J_{kl})\bm B+\bm P_{kl}.
 \label{sm:SC:eq:trace}
\end{align}
For $\bm\nu\in\R^N$, let
$\bm\Gamma(\bm\nu)=\bm B'\diag(\bm\nu)\bm B=\sum_{\dyE}\nu_{\dyE}\bm\iota_{\dyE}\bm\iota_{\dyE}'$ and $\bm\Pi=\widetilde{\bm D}^{1/2}\widehat{\bm K}\widetilde{\bm D}^{1/2}$. We have
$\bm 0\preceq\bm\Pi\preceq\bm I_n$ by
$\widetilde{\bm D}^{-1}=\widehat{\bm K}+\bm S^{-2}$. If
$|\nu_{\dyE}|\le b\,\widehat\omega_{\dyE}$ and $|\nu'_{\dyE}|\le b'\widehat\omega_{\dyE}$,
then $\pm\bm\Gamma(\bm\nu)\preceq b\widehat{\bm K}$,
\begin{align*}
 |\tr(\widetilde{\bm D}\bm\Gamma(\bm\nu))|&\le b\tr\bm\Pi\le bn,\\
 |\tr(\widetilde{\bm D}\bm\Gamma(\bm\nu)\widetilde{\bm D}\bm\Gamma(\bm\nu'))|
 &=\Big|\sum\nolimits_{\dyE,\dyF}\widetilde d_{\dyE,\dyF}^{\,2}\nu_{\dyE}\nu'_{\dyF}\Big|
 \le bb'\tr\bm\Pi^2\le bb'n,\text{  and}\\
 |\tr(\widetilde{\bm D}\bm\Gamma(\bm\nu)\widetilde{\bm D}\bm P)|
 &=\Big|\sum\nolimits_{\dyE}\nu_{\dyE}\bm\iota_{\dyE}'\widetilde{\bm D}\bm P\widetilde{\bm D}\bm\iota_{\dyE}\Big|
 \le b\|\bm P\|\tr(\widetilde{\bm D}^{1/2}\bm\Pi\widetilde{\bm D}^{1/2})
 \le b\|\bm P\|\tr\widetilde{\bm D}.
\end{align*}
These use $\bm\Gamma(\widehat{\bm\omega})=\widehat{\bm K}$ and
$\widetilde d_{\dyE,\dyF}^{\,2}\ge0$.
In \eqref{sm:SC:eq:trace},
$|\widehat\kappa_{3,\dyE}|+|\widehat\kappa_{4,\dyE}|\lesssim\widehat\omega_{\dyE}$ gives
$b=C\bar J_k$ for $\bm L_k-\bm P_k$ and $b=C(\bar J_k\bar J_l+\bar J_{kl})$
for $\bm L_{kl}-\bm P_{kl}$, and $\|\widetilde{\bm D}\|\lesssim\epsilon_n$
(Lemma~\ref{sm:S1:lem:inverse}\ref{sm:S1:lem:inverse:b}) with
bounded $\bm P_k$ and $\bm P_{kl}$ gives
$\tr\widetilde{\bm D}+|\tr(\widetilde{\bm D}\bm P_{kl})|
+|\tr(\widetilde{\bm D}\bm P_k\widetilde{\bm D}\bm P_l)|\lesssim n\epsilon_n$.
Hence
\begin{equation}
 |\partial_{\theta_k}\partial_{\theta_l}\log\det\widehat{\bm H}|
 \lesssim n(\bar J_k\bar J_l+\bar J_{kl})
  +n\epsilon_n(\bar J_k+\bar J_l)+n\epsilon_n.
 \label{sm:SC:eq:logdet-bound}
\end{equation}

By Proposition \extref{app:D:prop:laplace-bounds}\extref{app:D:prop:laplace-bounds:a},
$\|\bm J_\gamma\|_{\max}=O(\varphi_n)$ and
$\|\bm J_\lambda\|_{\max}+\|\bm J_\varsigma\|_{\max}=O(\epsilon_n\varphi_n)$.
The mode derivatives
$\partial_\theta\widehat{\bm q}=\widetilde{\bm D}\widetilde h_{q\theta}$,
derived before \exteqref{app:C:eq:profile-hessian}, have entries $O(\varphi_n)$ by
$\|\widetilde{\bm D}\|_\infty\lesssim\epsilon_n$
(Lemma~\ref{sm:S1:lem:inverse}\ref{sm:S1:lem:inverse:b}) and
$\sum_{j\ne i}\widehat\omega_{ij}\lesssim d_n\varphi_n$, so, with
$\partial_\lambda\bm r=\partial_\lambda\widehat{\bm q}-\bm Z$ and bounded $\bm Z$,
$\bm r=\widehat{\bm q}-\bm Z\lambda_n=\bm S\widehat{\bm A}$ satisfies
$\|\bm r\|_\infty+\|\partial_{\theta_l}\bm r\|_\infty=O(\varphi_n)$.
Differentiating the mode equation
$\bm B'[\bm Y-\bm p(\bm W\gamma+\bm B\widehat{\bm q})]=\bm S^{-2}\bm r$ once and
twice, with $\bm J_{kl}=\bm B\,\partial_{\theta_k}\partial_{\theta_l}\bm r$, gives
\begin{align*}
 -\bm B'\widehat{\bm\Omega}\bm J_k
 &=\bm P_k\bm r+\bm S^{-2}\partial_{\theta_k}\bm r\text{ and}\\
 \bm J_{kl}
 &=-\bm B\widetilde{\bm D}[\bm B'(\widehat{\bm\kappa}_3\circ\bm J_k\circ\bm J_l)
  +\bm P_k\partial_{\theta_l}\bm r+\bm P_l\partial_{\theta_k}\bm r
  +\bm P_{kl}\bm r].
\end{align*}
By $\max_{\dyE}\sum_{\dyF}\widehat\omega_{\dyF}|\widetilde d_{\dyE,\dyF}|\lesssim\varphi_n$ from
\eqref{sm:S1:eq:contractions}, $\|\bm B\bm c\|_{\max}\le2\|\bm c\|_\infty$, and
$\|\widetilde{\bm D}\|_\infty\lesssim\epsilon_n$,
\[
 \bar J_{kl}\lesssim\varphi_n\bar J_k\bar J_l
  +\epsilon_n\varphi_n1\{\theta_k\text{ or }\theta_l\text{ is a scale coordinate}\},
\]
so $\bar J_{kl}$ is $O(\varphi_n)$, $O(\epsilon_n\varphi_n)$, and
$O(\epsilon_n^2\varphi_n)$ for $\gamma\gamma'$, $\gamma\lambda'$, and
$\lambda\lambda'$, and $O(\epsilon_n\varphi_n)$ when a scale coordinate
occurs. Substituting into \eqref{sm:SC:eq:logdet-bound} leaves $O(n\varphi_n)$
in the $\gamma\gamma'$ block of $\nabla_\theta^2\log\det\widehat{\bm H}$ and
$O(n\epsilon_n\varphi_n)$ in every other block, uniformly over $\Theta_n$, which
are the block bounds. With
$-\nabla_\theta^2\ell_n^*-\bar H_n=\tfrac12\nabla_\theta^2\log\det\widehat{\bm H}$, they
give the last claim, as
\[
 \|R_n^{-1}\nabla_\theta^2\log\det\widehat{\bm H}\,R_n^{-1}\|
 =O\Big(\frac{n\varphi_n}{nd_n}+\frac{n\epsilon_n\varphi_n}{nd_n^{1/2}}
  +\frac{n\epsilon_n\varphi_n}{n}\Big)
 =O(d_n^{-1}\varphi_n).\qedhere
\]
\end{proof}

\subsection{The three-point design}\label{sm:SD:three-point}

\begin{proof}[Proof of Lemma~\extref{app:D:lem:signed}]
In this design $\sigma_{0,i}=1$ and $\mathrm e^{\eta_{0,ij}}=\rho_nT_iT_j$ with
$T_i=\mathrm e^{\delta_0X_i+A_i}$, and $X$, $A$, $T$, $z$, $\bar m$, and $c$ are as in
the lemma. As each value of $X_i$ is taken
by $n/3$ nodes and the $A_i$ are independent $N(0,1)$ given $\bm X$, Chebyshev's
inequality gives $n^{-1}\sum_if(X_i,A_i)\pto Ef(X,A)$ whenever $Ef(X,A)^2<\infty$,
which we call the weak law.

Fix $0<\alpha<1$ and $L>0$. Part~\extref{app:D:lem:signed:a} is proved on the event
$\{\|\bm A\|_\infty\le C_L\sqrt{\log n}\}$, which holds with probability
approaching one (w.p.a.1) by the Gaussian tail bound, without Lemmas~\extref{app:A:lem:posterior}
and~\ref{sm:S1:lem:inverse}, which assume its conclusion. The other parts work on
$\En(L)$, which is contained in that event and holds w.p.a.1 by
Lemma~\extref{app:A:lem:posterior} once part~\extref{app:D:lem:signed:a} holds. On
that event, $T_i\in[\varphi_n^{-1},\varphi_n]$ and
$\omega_{0,ij}=\rho_nT_iT_j(1+\rho_nT_iT_j)^{-2}=\rho_nT_iT_j[1+O(\rho_n\varphi_n)]$. Let
$\varpi_n=(d_n^{-1/8}+\rho_n)\varphi_n$, generic like $\epsilon_n$, which tends to zero
as $\alpha>0$. On $\Nn$, $r_\gamma(\theta)\le d_n^{-1/8}=n^{-(1-\alpha)/8}$ and
$|\sigma_i-1|=|\mathrm e^{z_i'\varsigma}-1|\lesssim\|\varsigma-\varsigma_0\|\le d_n^{-1/8}$,
so the last claims of
Lemma~\extref{app:A:lem:posterior}\extref{app:A:lem:posterior:a} give, uniformly over
$\theta\in\Nn$, $\widehat\omega_{ij}=\rho_nT_iT_j[1+O(\varpi_n)]$ and
$\|\widehat{\bm A}-\bm A\|_\infty+\max_i|\sigma_i-1|\lesssim\varpi_n$. Let $\bm\Omega$ be diagonal with entries $\omega_{ij}=\rho_nT_iT_j(1+r_{ij})$, where
$\max_{i<j}|r_{ij}|\le r_n\to0$, as for $\bm\Omega_0$ with $r_n\lesssim\rho_n\varphi_n$
and for $\widehat{\bm\Omega}$ on $\Nn$ with $r_n\lesssim\varpi_n$, and let
$\bm K=\bm B'\bm\Omega\bm B$ and $\bm\Xi=\bm K^{-1}\bm B'\bm\Omega\bm W$. We show that
$\Xi_i$, the coefficient of node $i$ in the weighted regression of $\bm W$ on $\bm B$, is close
to $c(X_i)$. By Chebyshev's
inequality, $n^{-1}\sum_jT_j=ET+\Op(n^{-1/2})$ and
$\bar X=\sum_jT_jX_j/\sum_jT_j=\bar m+\Op(n^{-1/2})$, so, as $T_i/n\le\varphi_n/n$,
$K_{ii}=\rho_nT_i\sum_{j\ne i}T_j(1+r_{ij})=d_nT_i\,ET\,[1+\Op(r_n+n^{-1/2})]$
uniformly in $i$, and
$c_i=(X_i-\bar X)^2$ satisfies $W_{ij}-c_i-c_j=-2(X_i-\bar X)(X_j-\bar X)$ and
$\sum_jT_j(X_j-\bar X)=0$, so that $\sum_{j\ne i}T_j(X_j-\bar X)=-T_i(X_i-\bar X)$. Hence
\[
 [\bm B'\bm\Omega(\bm W-\bm B\bm c)]_i
 =2\rho_nT_i(X_i-\bar X)\Big[T_i(X_i-\bar X)-\sum\nolimits_{j\ne i}T_jr_{ij}(X_j-\bar X)\Big]
 =O\big(d_n\varphi_n(n^{-1}+r_n)\big),
\]
and $\bm\Xi-\bm c=\bm K^{-1}\bm B'\bm\Omega(\bm W-\bm B\bm c)$ with
$\|\bm K^{-1}\|_\infty\lesssim\epsilon_n$
(Lemma~\ref{sm:S1:lem:inverse}\ref{sm:S1:lem:inverse:b}) gives
$\max_i|\Xi_i-c_i|\lesssim(n^{-1}+r_n)\varphi_n$, so that
$\max_i|\Xi_i-c(X_i)|=\Op(r_n+n^{-1/2})\varphi_n$.

Part~\extref{app:D:lem:signed:a}. Assumption
\extref{assu:design}\extref{enu:parameter-space} is part of the design. As
$|X_i|\le1$, $|W_{ij}|\le4$, $\sigma_{0,i}=1$, and each value of $X_i$ is taken
$n/3$ times, $n^{-1}\sum_iz_iz_i'=n^{-1}\sum_i\sigma_{0,i}^{-2}z_iz_i'=\diag(1/4,2/3)$
exactly, which gives Assumptions \extref{assu:design}\extref{enu:design}
and~\extref{assu:node} with $Q_z=Q_{z\sigma}=\diag(1/4,2/3)$. The minimum in
\exteqref{app:B:eq:weighted-minimum} at $\bm\Omega_0$ is attained at
$\bm\Xi_0=\bm K_0^{-1}\bm B'\bm\Omega_0\bm W$, so
$\bm W'\bm\Omega_0\bm M_0\bm W
=\sum_{i<j}\omega_{0,ij}(W_{ij}-c_i-c_j)^2-(\bm c-\bm\Xi_0)'\bm K_0(\bm c-\bm\Xi_0)$. By the bound on $\omega_{0,ij}$ and the weak law, the sum is
\[
 [1+O(\rho_n\varphi_n)]2\rho_n\Big\{\Big[\sum_iT_i(X_i-\bar X)^2\Big]^2\!-\sum_iT_i^2(X_i-\bar X)^4\Big\}
 =2n^2\rho_n\{E[Tc(X)]\}^2+\op(n^2\rho_n).
\]
The quadratic form equals
$\bm h'\bm K_0^{-1}\bm h$ with $\bm h=\bm B'\bm\Omega_0(\bm W-\bm B\bm c)$. By the
bound on $\bm B'\bm\Omega(\bm W-\bm B\bm c)$ above with $r_n\lesssim\rho_n\varphi_n$,
$\|\bm h\|^2\le n\|\bm h\|_\infty^2\lesssim nd_n^2\rho_n^2\varphi_n$, and
$\bm K_0\succeq\rho_n\varphi_n^{-1}\bm B'\bm B\succeq(n-2)\rho_n\varphi_n^{-1}\bm I_n$
as $\bm B'\bm B=(n-2)\bm I_n+\bm 1\bm 1'$, so the quadratic form is
$O(nd_n\rho_n^2\varphi_n)=o(n^2\rho_n)$.
Hence $(n^2\rho_n)^{-1}\bm W'\bm\Omega_0\bm M_0\bm W\pto Q_w$, which is positive
as $T>0$ and $c(x)=0$ for at most one $x$. This is Assumption
\extref{assu:design}\extref{enu:dyadic-gram-matrix}, and
$Q_0=\diag(Q_w,Q_{z\sigma},2Q_z)$ is as stated.

Part~\extref{app:D:lem:signed:b}. Fix $3/4\le\alpha<1$ and work at
$\theta_{0,n}\in\Nn$, where $\bm S=\bm I_n$, so that
$\widehat{\bm D}=\widetilde{\bm D}=(\widehat{\bm K}+\bm I_n)^{-1}$ and
$\bm x=\bm a-\widehat{\bm A}$. With $\bm J_\lambda=\bm B\widetilde{\bm D}\bm Z$ and
$\bm J_{\varsigma_k}=2\bm B\widetilde{\bm D}\diag(\bm Z_k)\widehat{\bm A}$,
Proposition~\extref{app:D:prop:laplace-score} yields
$\nabla_\lambda\Delta_n=-\bm Z'\widetilde{\bm D}\bm B'\bm{\mathfrak r}$ and
$\partial_{\varsigma_k}\Delta_n=\sum_iz_{ik}[m_i^2+\Var_\theta(x_i)-\widetilde D_{ii}]
-2\sum_iz_{ik}\widehat A_i(\widetilde{\bm D}\bm B'\bm{\mathfrak r})_i$. As $\widetilde{\bm D}(\widehat{\bm K}+\bm I_n)=\bm I_n$, $|\widetilde D_{ik}|\lesssim\epsilon_n/n$
for $k\ne i$ (Lemma~\ref{sm:S1:lem:inverse}\ref{sm:S1:lem:inverse:a}), and
$\widehat K_{ii}\le d_n\varphi_n$,
$\widetilde D_{ii}(1+\widehat K_{ii})=1-\sum_{k\ne i}\widetilde D_{ik}\widehat\omega_{ik}
=1+O(n^{-1}\varphi_n^2)$, so $\widetilde D_{ii}\widehat K_{ii}=1-\widetilde D_{ii}+O(n^{-1}\varphi_n^2)
=1+O(\epsilon_n)$, and the bound on $K_{ii}$ above gives
$d_nT_i\,ET\,\widetilde D_{ii}=1+\op(1)$ uniformly in $i$.

Lemmas~\ref{sm:S6:lem:residual}\ref{sm:S6:lem:residual:c}
and~\ref{sm:S5:lem:moments}\ref{sm:S5:lem:moments:b} give the leading terms of
$\bm{\mathfrak r}$ and $\Var_\theta(x_i)-\widetilde D_{ii}$ through the node contractions
$\chi_{k,i}$ of Section~\ref{sm:SD:moments}. We next show that, uniformly in $i$, $\chi_{1,i}=O(\epsilon_n^2(\rho_n+\epsilon_n)\varphi_n)$
and $\chi_{2,i}$ and $\chi_{3,i}$ are $\widetilde D_{ii}^{\,2}+O(\epsilon_n^2(\rho_n+\epsilon_n)\varphi_n)$.
For $\chi_{1,i}$ and $\dyF=\{k,l\}$,
Lemma~\ref{sm:S6:lem:residual}\ref{sm:S6:lem:residual:b} gives
$m_{\dyF}+\tfrac12\widetilde d_{\dyF}=\varrho_k+\varrho_l+\widetilde D_{kl}$, so, by
Lemma~\ref{sm:S6:lem:residual}\ref{sm:S6:lem:residual:a},
$|\widetilde D_{kl}|\lesssim\epsilon_n/n$, and $n^{-1}\le\rho_n$,
\[
 \widehat\kappa_{3,\dyF}m_{\dyF}+\tfrac12\widehat\kappa_{4,\dyF}\widetilde d_{\dyF}
 =\widehat\omega_{\dyF}(\varrho_k+\varrho_l+\widetilde D_{kl})
 +(\widehat\kappa_{3,\dyF}-\widehat\omega_{\dyF})m_{\dyF}
 +\tfrac12(\widehat\kappa_{4,\dyF}-\widehat\omega_{\dyF})\widetilde d_{\dyF}
 =O(\widehat\omega_{\dyF}\epsilon_n(\epsilon_n+\rho_n)\varphi_n),
\]
and $\sum_{\dyF}\widehat\omega_{\dyF}g_{i,\dyF}^2\le\widetilde D_{ii}\lesssim\epsilon_n$
concludes. In $\chi_{2,i}$ and $\chi_{3,i}$, replacing $\widehat\kappa_{3,\dyF}$ by
$\widehat\omega_{\dyF}$ costs $O(\rho_n\epsilon_n^2\varphi_n)$ by
Lemma~\ref{sm:S6:lem:residual}\ref{sm:S6:lem:residual:a} and the absolute and squared
contractions. Dyads $\dyF=\{i,j\}$ have
$g_{i,\dyF}=\widetilde D_{ii}+\widetilde D_{ij}=\widetilde D_{ii}+O(\epsilon_n/n)$, and two distinct ones
$\dyF=\{i,j\}$ and $\dyG=\{i,l\}$ have
$\widetilde d_{\dyF,\dyG}=\widetilde D_{ii}+\widetilde D_{il}+\widetilde D_{ji}+\widetilde D_{jl}
=\widetilde D_{ii}+O(\epsilon_n/n)$, so they contribute
$\widetilde D_{ii}^{\,3}\widehat K_{ii}$ to $\chi_{2,i}$ and
$\widetilde D_{ii}^{\,4}(\widehat K_{ii}^2-\sum_j\widehat\omega_{ij}^2)$ to
$\chi_{3,i}$, up to $O(\rho_n\epsilon_n^2\varphi_n)$, and both equal
$\widetilde D_{ii}^{\,2}+O(\epsilon_n^3\varphi_n)$ by the expression for
$\widetilde D_{ii}\widehat K_{ii}$ and $\sum_j\widehat\omega_{ij}^2\leq\rho_nd_n\varphi_n^2$.
The pairs $\dyF=\dyG\ni i$ add
$O(\epsilon_n^4\sum_j\widehat\omega_{ij}^2)=O(\rho_n\epsilon_n^3\varphi_n)$. Every other
term has a factor $g_{i,\dyG}=O(\epsilon_n/n)$ with $i\notin\dyG$, so the
contractions bound these terms by $(C\epsilon_n/n)^3\sum_{\dyF}\widehat\omega_{\dyF}$ in
$\chi_{2,i}$ and by $C\epsilon_n(\epsilon_n/n)\widehat K_{ii}\max_{\dyF}\widetilde d_{\dyF}
+(C\epsilon_n/n)^2\sum_{\dyF}\widehat\omega_{\dyF}\widetilde d_{\dyF}$ in $\chi_{3,i}$, all
$O(\rho_n\epsilon_n^3\varphi_n)$.

With $m_i=-\tfrac12\widetilde D_{ii}+\varrho_i$, it follows that the numbers of
Lemma~\ref{sm:S6:lem:residual}\ref{sm:S6:lem:residual:c} are
$\upsilon_i^{(3)}=(\tfrac18+\tfrac14)\widetilde D_{ii}^{\,2}$,
$\upsilon_i^{(4)}=-(\tfrac14+\tfrac16)\widetilde D_{ii}^{\,2}$, and
$\upsilon_i^{(5)}=\tfrac18\widetilde D_{ii}^{\,2}$, and that
$\Var_\theta(x_i)-\widetilde D_{ii}=\tfrac12\widetilde D_{ii}^{\,2}$ by
Lemma~\ref{sm:S5:lem:moments}\ref{sm:S5:lem:moments:b}, all up to
$O(\epsilon_n^2(\rho_n+\epsilon_n)\varphi_n)$. So
$\upsilon_i=\sum_{r=3}^5\upsilon_i^{(r)}=\tfrac1{12}\widetilde D_{ii}^{\,2}$ and
$m_i^2+\Var_\theta(x_i)-\widetilde D_{ii}=\tfrac34\widetilde D_{ii}^{\,2}$ up to this order.
By parts~\ref{sm:S6:lem:residual:a} and~\ref{sm:S6:lem:residual:c} of
Lemma~\ref{sm:S6:lem:residual}, the array
$\mathfrak r_{ij}-\widehat\omega_{ij}(\upsilon_i+\upsilon_j)$ has entries
$O(\widehat\omega_{ij}\epsilon_n^2(\rho_n+\epsilon_n)\varphi_n)$. As
$\bm B'\{\widehat\omega_{ij}(\upsilon_i+\upsilon_j)\}_{i<j}=\widehat{\bm K}\bm\upsilon$,
$\widetilde{\bm D}\widehat{\bm K}=\bm I_n-\widetilde{\bm D}$,
$\|\widetilde{\bm D}\|_\infty\lesssim\epsilon_n$, and
$\sum_{j\ne i}\widehat\omega_{ij}\le d_n\varphi_n$, uniformly in $i$,
\begin{equation}
 (\widetilde{\bm D}\bm B'\bm{\mathfrak r})_i
 =\upsilon_i-(\widetilde{\bm D}\bm\upsilon)_i+O(\epsilon_n^2(\rho_n+\epsilon_n)\varphi_n)
 =\tfrac1{12}\widetilde D_{ii}^{\,2}+O(\epsilon_n^2(\rho_n+\epsilon_n)\varphi_n).
 \label{sm:SD:eq:node-residual}
\end{equation}
Substituting into the node scores, with bounded $z_i$ and
$\|\widehat{\bm A}\|_\infty\lesssim\sqrt{\log n}$, gives
\begin{align*}
 \nabla_\lambda\Delta_n
 &=-\tfrac1{12}\sum\nolimits_iz_i\widetilde D_{ii}^{\,2}+O(n\epsilon_n^2(\rho_n+\epsilon_n)\varphi_n)
 \quad\text{and}\\
 \nabla_\varsigma\Delta_n
 &=\sum\nolimits_iz_i\big(\tfrac34-\tfrac16\widehat A_i\big)\widetilde D_{ii}^{\,2}
 +O(n\epsilon_n^2(\rho_n+\epsilon_n)\varphi_n),
\end{align*}
where $(d_n^2/n)\,n\epsilon_n^2(\rho_n+\epsilon_n)\varphi_n=(\rho_n+\epsilon_n)\varphi_n^3\to0$.
As $\max_i|\widehat A_i-A_i|\lesssim\varpi_n$ on $\Nn$ and
$d_n^2\widetilde D_{ii}^{\,2}=(T_i\,ET)^{-2}(1+\op(1))$ uniformly in $i$, replacing
$d_n^2\widetilde D_{ii}^{\,2}$ by $(T_i\,ET)^{-2}$ and $\widehat A_i$ by $A_i$ changes
$n^{-1}\sum_iz_id_n^2\widetilde D_{ii}^{\,2}$ and
$n^{-1}\sum_iz_i\widehat A_id_n^2\widetilde D_{ii}^{\,2}$ by at most
$\op(1)\,n^{-1}\sum_i(1+|A_i|)T_i^{-2}=\op(1)$. As $E[T^{-4}(1+A^2)]<\infty$ and
$E[zAT^{-2}]=E[z\mathrm e^{-2\delta_0X}]E[A\mathrm e^{-2A}]=-2E[zT^{-2}]$ by Gaussian
integration by parts, the weak law gives
$(d_n^2/n)\sum_iz_i\widetilde D_{ii}^{\,2}\pto\bm v$ and
$(d_n^2/n)\sum_iz_i\widehat A_i\widetilde D_{ii}^{\,2}\pto-2\bm v$. Hence
$(d_n^2/n)\nabla_\lambda\Delta_n(\theta_{0,n})\pto-\bm v/12$ and
$(d_n^2/n)\nabla_\varsigma\Delta_n(\theta_{0,n})\pto(\tfrac34+\tfrac13)\bm v=13\bm v/12$.

Part~\extref{app:D:lem:signed:c}. Fix $4/5\le\alpha<1$ and work at
$\theta_{0,n}$, where \eqref{sm:S6:eq:score-split} reads
$\nabla_\gamma\Delta_n=-\bm F'\bm{\mathfrak r}-\widehat{\bm\Xi}'\widetilde{\bm D}\bm B'\bm{\mathfrak r}$.
By \eqref{sm:SD:eq:node-residual}, $|\widehat\Xi_i|\lesssim\varphi_n$,
$\max_i|\widehat\Xi_i-c(X_i)|=\op(1)$ by the bound on $\bm\Xi-\bm c$,
$d_n^2\widetilde D_{ii}^{\,2}=(T_i\,ET)^{-2}(1+\op(1))$, and the weak law with
$ET^{-4}<\infty$,
\[
 \frac{d_n^2}{n}\widehat{\bm\Xi}'\widetilde{\bm D}\bm B'\bm{\mathfrak r}
 =\frac1{12n}\sum\nolimits_i\widehat\Xi_id_n^2\widetilde D_{ii}^{\,2}
  +O\big((\rho_n+\epsilon_n)\varphi_n^3\big)
 \pto\frac{E[c(X)T^{-2}]}{12(ET)^2}=\frac{w_\gamma}{12}.
\]
It remains to show that $\|\bm F'\bm{\mathfrak r}\|=o(n/d_n^2)$, which the bound
$(1+nd_n^{-2})\varphi_n$ from the proof of
Proposition~\extref{app:D:prop:laplace-bounds} does not give. We split off exactly the part
$\widehat\omega_{ij}(b_i+b_j)$ of $\mathfrak r_{ij}$, which $\bm F'$ annihilates. For every $\theta$
and configuration let $G_i=\mathrm e^{x_i}$, $u_i=E_\theta G_i-1$,
$b_i=u_i-m_i-\tfrac12\widetilde D_{ii}$, and, for $i<j$,
$y_{ij}=G_iG_j-1=\mathrm e^{\delta_{ij}}-1$ and
$\xi_{ij}=\widetilde d_{ij}-E_\theta[y_{ij}^2/(1+\widehat p_{ij}y_{ij})]$. As
$\Lambda(\widehat\eta+t)-\widehat p=\widehat\omega y/(1+\widehat py)
=\widehat\omega y-\widehat\omega\widehat py^2/(1+\widehat py)$ with $y=\mathrm e^t-1$ and
$\widehat\omega-\widehat\kappa_3=2\widehat\omega\widehat p$, the definition
\exteqref{app:D:eq:residual} gives
$\mathfrak r_{ij}=\widehat\omega_{ij}[E_\theta y_{ij}-\widehat p_{ij}(\widetilde d_{ij}-\xi_{ij})
-m_{ij}-\tfrac12\widetilde d_{ij}+\widehat p_{ij}\widetilde d_{ij}]$, in which the terms in
$\widehat p_{ij}\widetilde d_{ij}$ cancel. Substituting
$E_\theta y_{ij}=u_i+u_j+u_iu_j+\Cov_\theta(G_i,G_j)$ and
$\widetilde d_{ij}=\widetilde D_{ii}+\widetilde D_{jj}+2\widetilde D_{ij}$ gives, exactly,
\[
 \mathfrak r_{ij}=\widehat\omega_{ij}\big[b_i+b_j+u_iu_j+\Cov_\theta(G_i,G_j)
  -\widetilde D_{ij}+\widehat p_{ij}\xi_{ij}\big].
\]
On $\En(L)$, Taylor's theorem with
$|\mathrm e^x-1-x-\tfrac12x^2-\tfrac16x^3|\le x^4\mathrm e^{|x|}$, the CS inequality,
$E_\theta x_i^8\lesssim\epsilon_n^4\varphi_n$ by
Lemma~\extref{app:A:lem:posterior}\extref{app:A:lem:posterior:d}, and
Lemma~\ref{sm:S5:lem:moments}\ref{sm:S5:lem:moments:a} give
$u_i=m_i+\tfrac12E_\theta x_i^2+\tfrac16E_\theta x_i^3+O(\epsilon_n^2\varphi_n)
=m_i+\tfrac12\widetilde D_{ii}+O(\epsilon_n^2\varphi_n)$, so
$\max_i|u_i|\lesssim\epsilon_n(\epsilon_n+\rho_n)\varphi_n$ by
Lemma~\ref{sm:S6:lem:residual}\ref{sm:S6:lem:residual:b}. As $y_{ij}>-1$ and
$\widehat p_{ij}\le\tfrac12$,
$0\le y_{ij}^2/(1+\widehat p_{ij}y_{ij})\le2y_{ij}^2\le2\delta_{ij}^2\mathrm e^{2|\delta_{ij}|}$,
so $|\xi_{ij}|\le|\widetilde d_{ij}|+2E_\theta[\delta_{ij}^2\mathrm e^{2|\delta_{ij}|}]
\lesssim\epsilon_n\varphi_n$ by the same lemmas. For a unit vector
$\bm s\in\R^n$, $\bm s'\bm G$ and its gradient $(s_i\sigma_iG_i)_i$ in $\bm a$ are at most
$n\mathrm e^{C\|\bm a\|_\infty}$ in norm, as $\|\widehat{\bm A}\|_\infty\lesssim\sqrt{\log n}$,
so Lemma~\extref{app:A:lem:posterior}\extref{app:A:lem:posterior:c} and
Lemma~\ref{sm:S5:lem:moments}\ref{sm:S5:lem:moments:a} give
$\bm s'\Var_\theta(\bm G)\bm s\lesssim d_n^{-1}\varphi_n\sum_is_i^2\sigma_i^2E_\theta G_i^2
\lesssim d_n^{-1}\varphi_n$, that is, $\|\Var_\theta(\bm G)\|\lesssim d_n^{-1}\varphi_n$.

Since $\bm F'\widehat{\bm\Omega}\bm B=\bm0$, the terms in $b_i+b_j$ drop out of
$\bm F'\bm{\mathfrak r}=\sum_{i<j}F_{ij}\mathfrak r_{ij}$. With
$|F_{ij}|\lesssim\varphi_n$, $\widehat p_{ij}\le\rho_n\varphi_n$, and
$\sum_{i<j}\widehat\omega_{ij}\le nd_n\varphi_n$, the terms in $u_iu_j$ and
$\widehat p_{ij}\xi_{ij}$ contribute
$O(nd_n\epsilon_n^2(\epsilon_n+\rho_n)^2\varphi_n)=O((nd_n^{-3}+\rho_n)\varphi_n)$ and
$O(nd_n\rho_n\epsilon_n\varphi_n)=O(d_n\varphi_n)$. For the covariance term, let
$\bm\Phi$ be the symmetric $n\times n$ matrix with entries $F_{ij}\widehat\omega_{ij}$
off the diagonal and zeros on it, so that $\|\bm\Phi\|_F\lesssim n\rho_n\varphi_n=d_n\varphi_n$
and its trace norm, the sum of the absolute values of its eigenvalues, is at most
$n^{1/2}\|\bm\Phi\|_F$. Expanding $\bm\Phi$ in its orthonormal eigenvectors shows that
$|\tr(\bm\Phi\bm\Sigma)|$ is at most this trace norm times $\|\bm\Sigma\|$ for every $n\times n$
matrix $\bm\Sigma$. With
$\|\widetilde{\bm D}\|\lesssim\epsilon_n$
(Lemma~\ref{sm:S1:lem:inverse}\ref{sm:S1:lem:inverse:b}),
\begin{align*}
 \Big|\sum\nolimits_{i<j}F_{ij}\widehat\omega_{ij}
  \big[\Cov_\theta(G_i,G_j)-\widetilde D_{ij}\big]\Big|
 &=\tfrac12\big|\tr\big(\bm\Phi[\Var_\theta(\bm G)-\widetilde{\bm D}]\big)\big|\\
 &\le\tfrac12n^{1/2}\|\bm\Phi\|_F\big(\|\Var_\theta(\bm G)\|+\|\widetilde{\bm D}\|\big)
 \lesssim n^{1/2}\varphi_n.
\end{align*}
Hence $\|\bm F'\bm{\mathfrak r}\|\lesssim(n^{1/2}+d_n+nd_n^{-3})\varphi_n$, and
$(d_n^2/n)\|\bm F'\bm{\mathfrak r}\|\lesssim(n^{3/2-2\alpha}+n^{2-3\alpha}+n^{\alpha-1})\varphi_n\to0$
as $\alpha>3/4$. So $(d_n^2/n)\nabla_\gamma\Delta_n(\theta_{0,n})\pto-w_\gamma/12$.

Part~\extref{app:D:lem:signed:d}. Fix $0<\alpha<1$ and work on $\En(L)$. By
Lemma~\extref{app:D:lem:laplace-hessian},
$-\nabla^2_{\gamma\beta'}\ell_n^*=\bar H_{\gamma\beta'}+O(n\epsilon_n\varphi_n)$ uniformly
over $\Theta_n$. By \exteqref{app:C:eq:profile-hessian},
$\bm S\widehat{\bm D}=\widetilde{\bm D}\bm S^{-1}$, and
$\bm W'\widehat{\bm\Omega}\bm B\widetilde{\bm D}=\widehat{\bm\Xi}'\widehat{\bm K}\widetilde{\bm D}
=\widehat{\bm\Xi}'(\bm I_n-\bm S^{-2}\widetilde{\bm D})$,
\[
 \bar H_{\gamma\lambda'}
 =\widehat{\bm\Xi}'\bm S^{-2}\bm Z-\widehat{\bm\Xi}'\bm S^{-2}\widetilde{\bm D}\bm S^{-2}\bm Z
 \quad\text{and}\quad
 \bar H_{\gamma\varsigma_k}
 =2\widehat{\bm\Xi}'\bm S^{-1}\bm Z_k^d\widehat{\bm A}
 -2\widehat{\bm\Xi}'\bm S^{-2}\widetilde{\bm D}\bm S^{-1}\bm Z_k^d\widehat{\bm A},
\]
where the terms with $\widetilde{\bm D}$ are $O(n\epsilon_n\varphi_n)$, as
$\|\widehat{\bm\Xi}\|\lesssim n^{1/2}\varphi_n$, $\|\widetilde{\bm D}\|\lesssim\epsilon_n$, and
$\|\bm Z\|+\|\bm Z_k^d\widehat{\bm A}\|\lesssim(n\log n)^{1/2}$. By the bounds on $\widehat{\bm A}-\bm A$ and $\sigma_i-1$ and the bound on $\bm\Xi-\bm c$
with $r_n\lesssim\varpi_n$, uniformly over $\Nn$,
$\widehat{\bm\Xi}'\bm S^{-2}\bm Z=\sum_ic(X_i)z_i'+\Op(n\varpi_n)$ and
$\widehat{\bm\Xi}'\bm S^{-1}\bm Z_k^d\widehat{\bm A}=\sum_ic(X_i)z_{ik}A_i+\Op(n\varpi_n)$, where
$n^{-1}\sum_ic(X_i)z_i'=E[c(X)z']=\Gamma$ exactly and
$\sum_ic(X_i)z_{ik}A_i=\Op(n^{1/2})$ by Chebyshev's inequality. Hence
\[
 \sup_{\theta\in\Nn}\|n^{-1}[-\nabla^2_{\gamma\beta'}\ell_n^*(\theta)]-(\Gamma,\bm0)\|
 =\Op(\varpi_n+n^{-1/2}+\epsilon_n\varphi_n)=\op(1).\qedhere
\]
\end{proof}

\section{Simulations in larger networks}\label{sm:SE}\label{sm:SE:large-n}

Table~\ref{sm:SE:tab:large-n} repeats the experiment of
Section~\extref{sec:simulation-results} of the paper for ${n\in\{500,1{,}000,2{,}000\}}$ and
reports the statistics of its Table~\extref{tab:heteroskedastic-lmile}.

\begin{table}
\centering
\setstretch{1}\setlength{\tabcolsep}{3pt}\renewcommand{\arraystretch}{0.9}
\begin{threeparttable}
\caption{Finite-Sample Performance of the LMILE in Larger Networks}
\label{sm:SE:tab:large-n}
\begin{tabular}{D{.}{.}{1.3} *{9}{D{.}{.}{3.3}}}
\toprule
 & \multicolumn{3}{c}{$n=500$} & \multicolumn{3}{c}{$n=1{,}000$} & \multicolumn{3}{c}{$n=2{,}000$}\tabularnewline
\cmidrule(l){2-4}\cmidrule(l){5-7}\cmidrule(l){8-10}
\multicolumn{1}{c}{$\alpha$} & \multicolumn{1}{c}{Bias} & \multicolumn{1}{c}{RMSE} & \multicolumn{1}{c}{CP} & \multicolumn{1}{c}{Bias} & \multicolumn{1}{c}{RMSE} & \multicolumn{1}{c}{CP} & \multicolumn{1}{c}{Bias} & \multicolumn{1}{c}{RMSE} & \multicolumn{1}{c}{CP}\tabularnewline
\midrule
\multicolumn{10}{l}{\emph{Panel A: Location parameters}}\tabularnewline
\addlinespace[2pt]
\multicolumn{10}{c}{\bfseries $\gamma$}\tabularnewline
.00  & -.000  & .012  & .950  & .000  & .006  & .945  & -.000  & .003  & .947\tabularnewline
.25  & -.000  & .016  & .948  & -.000  & .008  & .951  & .000  & .004  & .949\tabularnewline
.50  & -.000  & .026  & .947  & .000  & .015  & .954  & -.000  & .008  & .950\tabularnewline
.75^{\dagger}  & .000  & .047  & .946  & .000  & .029  & .950  & -.000  & .018  & .953\tabularnewline
.90^{\ddagger}  & -.000  & .069  & .950  & -.000  & .046  & .952  & -.000  & .030  & .950\tabularnewline
1.00^{\S}  & -.000  & .092  & .953  & -.003  & .063  & .946  & -.003  & .043  & .950\tabularnewline
\addlinespace
\multicolumn{10}{c}{\bfseries $\delta$}\tabularnewline
.00  & .000  & .042  & .947  & -.001  & .029  & .953  & -.000  & .021  & .950\tabularnewline
.25  & .000  & .043  & .953  & .001  & .030  & .950  & -.000  & .021  & .953\tabularnewline
.50  & -.000  & .048  & .950  & .000  & .033  & .945  & -.000  & .022  & .953\tabularnewline
.75^{\dagger}  & .003  & .060  & .952  & .002  & .041  & .948  & .001  & .028  & .949\tabularnewline
.90^{\ddagger}  & .012  & .080  & .943  & .008  & .054  & .942  & .006  & .037  & .950\tabularnewline
1.00^{\S}  & .028  & .100  & .943  & .023  & .070  & .942  & .020  & .052  & .925\tabularnewline
\addlinespace
\multicolumn{10}{c}{\bfseries $\mu$}\tabularnewline
.00  & .001  & .091  & .943  & -.001  & .062  & .950  & -.001  & .045  & .951\tabularnewline
.25  & -.002  & .090  & .947  & -.001  & .063  & .948  & -.000  & .044  & .954\tabularnewline
.50  & .000  & .095  & .951  & .000  & .067  & .946  & .001  & .046  & .952\tabularnewline
.75^{\dagger}  & -.003  & .118  & .946  & -.001  & .079  & .946  & .000  & .055  & .945\tabularnewline
.90^{\ddagger}  & -.019  & .156  & .949  & -.016  & .106  & .946  & -.011  & .073  & .945\tabularnewline
1.00^{\S}  & -.058  & .214  & .942  & -.048  & .148  & .941  & -.044  & .107  & .932\tabularnewline
\midrule
\multicolumn{10}{l}{\emph{Panel B: Conditional-scale parameters}}\tabularnewline
\addlinespace[2pt]
\multicolumn{10}{c}{\bfseries $\sigma(0)$}\tabularnewline
.00  & -.003  & .030  & .947  & -.002  & .021  & .947  & -.001  & .015  & .953\tabularnewline
.25  & -.004  & .031  & .948  & -.002  & .022  & .952  & -.001  & .015  & .951\tabularnewline
.50  & -.008  & .037  & .943  & -.004  & .025  & .939  & -.002  & .017  & .947\tabularnewline
.75^{\dagger}  & -.009  & .052  & .952  & -.007  & .034  & .953  & -.005  & .023  & .947\tabularnewline
.90^{\ddagger}  & .003  & .073  & .956  & .005  & .049  & .949  & .005  & .034  & .948\tabularnewline
1.00^{\S}  & .032  & .104  & .923  & .036  & .078  & .903  & .038  & .062  & .855\tabularnewline
\addlinespace
\multicolumn{10}{c}{\bfseries $\zeta$}\tabularnewline
.00  & .001  & .033  & .948  & .000  & .023  & .947  & -.000  & .016  & .957\tabularnewline
.25  & .001  & .036  & .950  & .000  & .024  & .956  & .000  & .017  & .942\tabularnewline
.50  & .004  & .042  & .953  & .003  & .028  & .946  & .002  & .019  & .955\tabularnewline
.75^{\dagger}  & -.001  & .060  & .949  & -.001  & .039  & .955  & -.000  & .027  & .948\tabularnewline
.90^{\ddagger}  & -.019  & .085  & .929  & -.020  & .059  & .919  & -.017  & .042  & .909\tabularnewline
1.00^{\S}  & -.052  & .119  & .889  & -.054  & .092  & .844  & -.054  & .075  & .774\tabularnewline
\bottomrule
\end{tabular}
\begin{tablenotes}[flushleft]\footnotesize
\item Notes: The marks on $\alpha$ give the scope of Theorem~\extref{thm:lmile} of the paper: normal limits for all parameters at unmarked values and for $\gamma$ alone at~$\dagger$, only consistency at~$\ddagger$, and no result at~$\S$.
\end{tablenotes}
\end{threeparttable}
\end{table}

Every RMSE in the table falls as $n$ grows. For ${\alpha\leq.75}$, which includes
the boundary ${\alpha=3/4}$ of the range in which Theorem~\extref{thm:lmile}\extref{thm:lmile:d} gives
centered joint normality, every coverage probability at ${n=2{,}000}$ lies between
.942 and .957. At ${\alpha=.9}$ the intervals for $\gamma$, $\delta$, $\mu$, and
$\sigma(0)$ still cover with probability between .945 and .950 at ${n=2{,}000}$,
but the coverage for $\zeta$ falls from .929 to .909 as $n$ grows from 500 to
2{,}000, while the bias of $\widehat\zeta^*$ stays between $-.020$ and $-.017$
and its RMSE falls from .085 to .042, so that the bias grows relative to the
Monte Carlo standard deviation. This is consistent with the centering error that the theory
allows beyond ${\alpha=3/4}$. The proof of Theorem~\extref{thm:lmile} bounds it by order
$n^{2\alpha-3/2}$ relative to the standard error, up to a subpolynomial factor, and by
Theorem~\extref{thm:lmile}\extref{thm:lmile:e} the range ${\alpha<3/4}$ of centered joint
normality is sharp.

At ${\alpha=1}$, outside the theory, the coverage for $\zeta$ falls further, to
.889, .844, and .774 at the three sizes, while its bias stays between $-.054$
and $-.052$, and at ${n=2{,}000}$ the intervals for $\sigma(0)$, $\delta$, and
$\mu$ undercover as well, with coverage .855, .925, and .932. Only the intervals
for $\gamma$ remain close to nominal.

\end{document}